\pdfoutput=1
\documentclass[a4paper,11pt]{article}
\usepackage[a4paper,margin=1.25in]{geometry}
\usepackage{graphicx}
\usepackage{xcolor}
\usepackage{amsmath,amssymb,amsfonts,amsthm,mathtools}
\usepackage{physics}
\usepackage{enumitem}
\usepackage{booktabs}
\usepackage{tikz}
\usetikzlibrary{calc,positioning,backgrounds,arrows.meta,decorations.pathreplacing}
\definecolor{qnavy}{HTML}{2B2F6E}
\definecolor{qblue}{HTML}{5BC8EC}
\definecolor{qpink}{HTML}{D46AAE}
\definecolor{qpinklight}{HTML}{F3C6E2}
\definecolor{qred}{HTML}{E8505B}
\definecolor{qgreen}{HTML}{3DBFB0}
\tikzset{
  wire/.style={draw=qnavy, line width=0.9pt},
  awire/.style={draw=qblue, line width=0.9pt},
  cwire/.style={draw=qpink, double=white, double distance=1.2pt, line width=0.5pt},
  gate/.style={draw=qnavy, fill=white, text=qnavy, line width=0.9pt, rounded corners=3pt,
               minimum width=7mm, minimum height=6.5mm, font=\sffamily\bfseries},
  bigbox/.style={draw=qnavy, fill=white, text=qnavy, line width=0.9pt, rounded corners=9pt,
               minimum width=11mm, minimum height=8mm},
  corr/.style={draw=qred, fill=white, text=qred, line width=0.9pt, rounded corners=3pt,
               minimum height=6mm, inner sep=2pt, font=\small},
  cbox/.style={draw=qpink, fill=qpinklight, text=black, line width=0.9pt, rounded corners=5pt,
               inner sep=4pt, font=\sffamily\small},
  slice/.style={draw=qnavy, dashed, line width=1.2pt},
  region/.style={draw=qnavy, densely dashed, line width=0.5pt, rounded corners=2pt},
  ctrl/.style={circle, fill=qnavy, inner sep=0pt, minimum size=4.5pt},
  qnode/.style={circle, draw=qnavy, fill=white, line width=0.9pt, inner sep=0pt, minimum size=6.5mm, font=\scriptsize},
  qin/.style={qnode, fill=qnavy, text=white},
  qout/.style={qnode, fill=qblue, draw=qblue},
  qT/.style={qnode, draw=qpink, fill=qpinklight},
  lbl/.style={font=\small, text=qnavy},
}
\newcommand{\meas}[3]{\node[gate, draw=qnavy, minimum width=8mm] (#1) at #2 {};
  \draw[qnavy, line width=0.7pt] ($(#1.center)+(-2.6mm,-1.3mm)$) arc[start angle=160, end angle=20, radius=2.75mm];
  \draw[qnavy, line width=0.7pt, -{Stealth[length=1.5mm]}] ($(#1.center)+(0,-1.4mm)$) -- ++(55:3.3mm);
  \node[font=\scriptsize, text=qnavy, below=0.5mm of #1] {#3};
}
 \usepackage{xspace}
\usepackage{xurl}
\usepackage[colorlinks=true,linkcolor=blue,citecolor=gray,urlcolor=blue,
  pdftitle={Shallow quantum circuits are deeper than you think},
  pdfauthor={Marten Folkertsma and Florian Speelman}]{hyperref}
\usepackage[capitalize,nosort]{cleveref}

\usepackage{aliascnt}
\newtheorem{theorem}{Theorem}[section]
\newcommand{\sharedthm}[3]{\newaliascnt{#1}{theorem}\newtheorem{#1}[#1]{#2}\aliascntresetthe{#1}\crefname{#1}{#2}{#3}\Crefname{#1}{#2}{#3}}
\sharedthm{lemma}{Lemma}{Lemmas}
\sharedthm{corollary}{Corollary}{Corollaries}
\sharedthm{proposition}{Proposition}{Propositions}
\sharedthm{claim}{Claim}{Claims}
\sharedthm{conjecture}{Conjecture}{Conjectures}
\theoremstyle{definition}
\sharedthm{definition}{Definition}{Definitions}
\sharedthm{example}{Example}{Examples}
\sharedthm{remark}{Remark}{Remarks}

\newcommand{\newclass}[2]{\newcommand{#1}{{\text{\upshape\sffamily #2}}\xspace}}
\newclass{\LAQCC}{LAQCC}
\newclass{\QACz}{QAC$^0$}
\newclass{\QNCz}{QNC$^0$}
\newclass{\QNCzf}{QNC$^0_f$}
\newclass{\QACzf}{QAC$^0_f$}
\newclass{\QTCzf}{QTC$^0_f$}
\newclass{\QNCone}{QNC$^1$}
\newclass{\QNC}{QNC}
\newclass{\ACz}{AC$^0$}
\newclass{\TCz}{TC$^0$}
\newclass{\NC}{NC}
\newclass{\NCone}{NC$^1$}

\newcommand{\mO}{\mathcal{O}}
\newcommand{\poly}{\mathsf{poly}}
\newcommand{\polylog}{\mathsf{polylog}}
\newcommand{\C}{\mathbb{C}}
\newcommand{\R}{\mathbb{R}}
\newcommand{\F}{\mathbb{F}}

\newcommand{\Wd}{W}                                                                                     \newcommand{\eps}{\varepsilon}

\newcommand{\FO}{\mathsf{FANOUT}}
\newcommand{\TOF}{\mathsf{TOF}}
\newcommand{\CNOT}{\mathsf{CNOT}}
\newcommand{\SWAP}{\mathsf{SWAP}}

\title{Shallow quantum circuits are deeper than you think}
\author{Marten Folkertsma\\[0.2em]
\normalsize QuSoft, University of Amsterdam\\
\normalsize\texttt{m.j.folkertsma@uva.nl}
\and
Florian Speelman\\[0.2em]
\normalsize QuSoft, University of Amsterdam\\
\normalsize\texttt{f.speelman@uva.nl}}
\date{\today}

\begin{document}
\maketitle

\begin{abstract}
In a surprising result, Nehoran, Slote and Yuen~\cite{nsy} proved that all unitary matrices can be implemented in constant depth with access to fanout, using an exponential number of auxiliary qubits.
Their construction scales only with the number of qubits that the unitary acts on. In this work we introduce a different method for flattening quantum circuits with fanout, which scales with the depth of the circuit.
Our method builds on measurement-based quantum computation, where it has long been known that any Clifford circuit can be flattened using gate teleportation.
In effect, after every gate the quantum state is teleported back to the start of the circuit, where it arrives up to a Pauli correction. This correction can be moved to the end of a Clifford circuit, because Clifford circuits map Paulis to Paulis.
The method breaks down for the $T$ gate, whose Pauli correction becomes an $S$ correction. To include $T$ gates we build a new gadget, inspired by correction protocols in non-local quantum computation, where partial information already suffices to correct an $S$ gate, at the cost of entanglement exponential in the $T$-depth.

This construction yields the following result: every bounded-arity Clifford+$T$ circuit on $n$ qubits of depth $D$ admits an
exact, constant-depth unitary implementation with unbounded fanout and width $\poly(n)\,2^{\mO(D^2)}$. Moreover, we refine the result to circuits of $T$-depth $d$ whose intermediate Clifford circuits have spread at most $\ell$, a measure of how much a Clifford circuit can mix the Paulis between two layers of $T$ gates. Applied to shallow circuits, these techniques give the following results.
Clifford+$T$ circuits of depth $\mO(\sqrt{\log n})$ are in \QNCzf (and hence \QACzf). Using the compiler of Vasconcelos~\cite{vas}, which synthesizes general rotations directly from $T$ gates, we bootstrap this result to arbitrary bounded-arity quantum circuits of almost the same depth, up to a small approximation error. Additionally, we show that the whole $\QNC$ hierarchy can be simulated in \QACzf with a quasipolynomial number of auxiliary qubits.
Finally, our new technique gives a direct compiler that collapses any constant-$T$-depth Clifford+$T$ circuit with access to fanout to an absolute constant depth $h_*$, showing that any polynomial-width circuit family in \QACzf can be approximated (nonuniformly, to inverse-polynomial diamond-norm error) by a circuit of depth at most $h_*$ using only Clifford+$T$ gates and fanout. As a direct consequence, the magic hierarchy collapses to an absolute constant level (exactly for constant-depth Clifford+$T$ local circuits, and approximately in the nonuniform setting for arbitrary two-qubit local gates).
\end{abstract}

\tableofcontents

\section{Introduction}\label{sec:intro}

What is the power of constant-depth quantum computation, if we allow the width of the circuit to be large? This is a hard question for quantum circuits, in sharp contrast to the classical world where it is easy to see that any circuit can be written in constant depth if unbounded fan-in is allowed with exponential width, by writing out the truth table of the circuit.
Nehoran, Slote and Yuen~\cite{nsy} have recently shown striking depth reductions in the quantum world, exponentially improving on Rosenthal's $\widetilde{\mO}(2^{n/2})$ generic depth bound~\cite{rosenthal26}, and proving that general quantum circuits can be implemented exactly in exponential-width $\QACzf$ (constant-depth quantum circuits with multi-controlled Toffoli and fanout gates), as well as in linear depth with two-qubit gates (see also~\cite{cao26}).

These results allow for very large depth reductions of quantum circuits, but they work generically for any target circuit; the constructions give a $2^{\mO(n)}$ width bound, regardless of whether the target unitary is very simple or very complicated. In this work, we therefore study the following question:

\begin{quote}\centering\emph{How does the width of an exact constant-depth fanout implementation scale with the depth $D$ of the target circuit?}
\end{quote}

To set expectations, consider the classical analogue: compressing a bounded-arity circuit of depth $D$ into constant depth with unbounded fan-in gates.
Because an output bit's light cone can contain $2^D$ inputs, the elementary truth-table compression costs double-exponential size $2^{2^D}$.
A double-exponential blowup $2^{2^{\Omega(D)}}$ is provably unavoidable in constant depth using $\mathsf{AND}/\mathsf{OR}$ gates (already for parity~\cite{hastad86}), even when also allowing for parity gates (already for majority~\cite{razborov87,smolensky87}).
Even with threshold gates,\footnote{Since $\QACzf = \QTCzf$~\cite{tt} (and unbounded fanout already yields approximate threshold~\cite{hs}), classical threshold circuits ($\TCz$) are the fair benchmark, even though our own circuits use only Clifford+$T$ gates together with unbounded fanout.} no better upper bound is known for general $\NCone$ (depth $\mO(\log n)$): while smaller subclasses such as $\mathsf{ACC}^0$ collapse to fixed depth two (with a symmetric top gate) at quasipolynomial size~\cite{yao90,bt94}, the best known bounds for $\NCone$ remain the elementary subexponential block truth-table size $2^{n^\delta}$ in constant depth (cf.~\cite{ak10}), and depth $\mO(\log n / \log\log n)$ at polynomial size.

In this work, we show that quantum circuits with unbounded fanout break through this double-exponential scaling.
Specifically, there is a single absolute constant $h_*$ such that every bounded-arity Clifford+$T$ circuit of depth $D$ on $n$ qubits admits an exact, clean implementation of depth at most $h_*$ when adding unbounded fanout, with width $\poly(n)\,2^{\mO(D^2)}$.
In particular, circuits of depth $\mO(\sqrt{\log n})$ compress to fixed depth $h_*$ with only polynomially many auxiliary qubits.
This surpasses both classical upper bounds for $\NCone$: for $\NCone$ and
Clifford+$T$ $\QNCone$, we get polynomial-width fanout depth $\mO(\sqrt{\log n})$
by compiling the circuit in $\sqrt{\log n}$-layer chunks, and fixed depth $h_*$
at quasipolynomial width $2^{\mO(\log^2 n)}$ by compiling it all at once.
Our construction also tracks $T$-depth separately from arbitrary intervening Cliffords.
Every Clifford+$T$ circuit of constant $T$-depth can therefore be implemented
exactly at fanout depth $h_*$ and polynomial width. Combined with single-qubit
synthesis~\cite{vas}, this lets us approximate any circuit family in $\QACzf$
or at any fixed level of the magic hierarchy~\cite{parham} to arbitrary
inverse-polynomial error, using nonuniform circuits of the same fanout depth
$h_*$ and polynomial width.

To achieve this, we combine teleportation-based depth reduction and coherent $T$-correction gadgets inspired by non-local quantum computation with a new pairwise merging procedure for Hadamard--diagonal circuits.

\paragraph{Depth reduction by teleporting back in time.}
How can sequential layers of a quantum circuit be executed at the same time?
Using gate teleportation, one can apply every layer in parallel on halves of pre-prepared Bell pairs and join consecutive layers with Bell measurements, effectively teleporting the quantum state ``back in time'' from each layer into the next~\cite{td04,jozsa06}.
The catch is that each teleportation leaves a random Pauli correction between layers.
For Clifford circuits, this causes no delay: all Clifford operations can already be executed before any correction is done, because Pauli byproducts commute past Cliffords into a single final Pauli correction whose bits are parities of the measurement outcomes.
Computing those parities coherently in constant depth is precisely what an unbounded fanout gate (a $\CNOT$ with arbitrarily many targets, equivalent to parity up to Hadamards) provides, compiling every Clifford circuit to constant fanout depth and polynomial width~\cite{mn01,rbb,td04,ag04,bkp,gs20,fmss26}.
Constant-depth circuits with unbounded fanout define the classes $\QNCzf$ and $\QACzf$~\cite{moore99,ghmp02,hs}; see Section~\ref{sec:related} for further background.

However, this teleportation-based parallelization stalls when non-Clifford $T$ gates enter.
Commuting a Pauli $X$ correction past a $T$ gate produces an extra $S$ gate; this is not a Pauli, and ordinarily must be corrected before the next non-Clifford operation acts.
Existing parallelization methods~\cite{bk,bkp,fowler12,amm14,ggm19} therefore handle the non-Clifford layers sequentially, giving depth $\mO(d)$ for a circuit of $T$-depth $d$.
To overcome this barrier for general Clifford+$T$ circuits, we build coherent $T$ gadgets that can be applied without performing earlier corrections first, using extra clean auxiliary qubits to bring the fanout depth down to a constant independent of $d$.

\paragraph{Non-local quantum computation.}
To build such $T$ gadgets, we use the setting of non-local quantum computation (NLQC)~\cite{vaidman03,bcfgos14} as a source of inspiration.
This is a task in which multiple parties want to simulate a target quantum operation using entanglement and a single simultaneous round of communication.
Because all remaining corrections after the communication round are local, much of the computation has to ``already happen'' beforehand, making the parties' actions parallel.
In NLQC, for an arbitrary target operation, a generic protocol achieving any target approximation error $\eps > 0$ with exponential entanglement (scaling polynomially in $1/\eps$) is possible using port-based teleportation~\cite{ih08,bk11}, a primitive that can also be used for approximate generic shallow circuit parallelization in exponential width~\cite{ssw26,an26}.

For Clifford+$T$ circuits, however, NLQC protocols are known~\cite{speelman}
that use $n^{\mO(d)}$ EPR pairs for an $n$-qubit circuit of $T$-depth $d$.
For constant $T$-depth, polynomial entanglement therefore suffices.
The analysis uses the garden-hose model~\cite{bfss} to bound the complexity
of the Pauli keys produced by repeated teleportation.
Especially relevant here is the multiparty protocol of Girish, May, Parham, and Yuen~\cite{girish}, which tracks limited light cones in the intermediate Clifford layers and improves the bounds in terms of ordinary circuit depth.
Because these protocols convert adaptive operations into entanglement, they could be a promising toolkit to attempt to use for circuit depth reduction.
Yet they do not reduce depth by themselves: the parties act on halves of Bell pairs locally in an adaptive, high-depth way.\footnote{While finalizing this manuscript, we found a note by Yu, Xu, Wang, and Yang~\cite{yxwy23} reporting on attempts to use NLQC for depth reduction in 2023; they indeed encountered such a barrier.}

A first attempt would be to apply these techniques directly to Clifford+$T$ circuits, building a teleportation gadget for each $T$ gate whose size scales with its past light cone (the arity raised to the depth), and then flattening each gadget with generic exponential-width constant-depth synthesis~\cite{nsy,cao26}.
Because generic flattening treats each gadget as an arbitrary unitary and ignores the structure of the corrections, it incurs a second exponential blowup, giving a double-exponential width $2^{2^{\mO(D)}}$ that stays polynomial only up to depth $\mO(\log \log n)$.

In this paper, we avoid that second exponential blowup by exploiting the structure of these corrections directly.
Running the routing coherently compiles the circuit into an alternating sequence of Hadamard layers and bounded-degree diagonal blocks, which initially still run sequentially because of the intervening Hadamards.
Our core technical step is a rewrite rule that merges neighboring diagonal blocks in pairs across the intervening Hadamards without increasing the depth of the compiled circuit, using a catalyst gadget to keep the diagonal degree bounded and pushing the new resource preparations into fresh parallel registers.
Repeating this halving step $\mO(\log D)$ times leaves a constant number of blocks at fixed fanout depth $h_*$ and total width $\poly(n)\,2^{\mO(D^2)}$ (see Section~\ref{sec:proof-overview} for a brief overview).

\subsection{Our results}\label{sec:summary}
We now state our main depth-reduction theorem and summarize its main consequences.

\begin{theorem}\label{thm:main}
There is an absolute constant $h_*$ such that every bounded-arity
Clifford+$T$ circuit acting on $n$ qubits (including any input auxiliary qubits) admits an exact, clean unitary
implementation of depth at most $h_*$ over $\{H, S, T, \CNOT, \FO\}$
(preserving arbitrary superpositions and entanglement with any reference)
with total width
\[
    \Wd_{\mathrm{ord}}(n,D) \le \poly(n)\,2^{\mO(D^2)}
\]
for ordinary depth $D$, and
\[
    \Wd_{T}(n,d,\ell) \le \poly(n)\,2^{\mO(d^2\log\ell)} = \poly(n)\,\ell^{\mO(d^2)}
\]
for $d$ layers of $T$ gates separated by arbitrary Clifford circuits (including an initial and a final Clifford layer) of
spread at most $\ell \ge 2$ (including dense Cliffords with $\ell \le 2n$). Here the spread of a Clifford unitary is the largest Hamming weight
of a row or column of its $2n\times 2n$ binary symplectic matrix (Definition~\ref{def:spread}).
\end{theorem}

(The ordinary-depth bound is listed separately for clarity, but it follows as a special case of the $T$-depth bound: splitting each layer into its Clifford and $T$ gates, and inserting empty $T$ layers where needed, gives $d \le D$ layers of $T$ gates, each separated by a single bounded-arity Clifford layer of constant spread $\ell = \mO(1)$.)
The constant $h_*$ can be made explicit: a rough, unoptimized count in Remark~\ref{rem:explicit-depth} gives $h_* \le 10^4$ (with output $T$-depth at most $122$).
In the ordinary-depth bound, the width remains polynomial in $n$ up to
$D = \mO(\sqrt{\log n})$ and subexponential throughout $D = o(\sqrt{n})$,
improving on the $2^{\mO(n)}$ width of universal constant-depth
synthesis~\cite{nsy,cao26}.

Theorem~\ref{thm:main} has two groups of direct consequences, which we prove in Section~\ref{sec:consequences}.

\paragraph{The $\QNC$ hierarchy with fanout.}
The first group is in Section~\ref{sec:cons-qnc}. As stated above, Clifford+$T$ circuits of depth $\mO(\sqrt{\log n})$ are in $\QACzf$ as a direct consequence of the method. This extends to general circuits, with arbitrary rotations instead of only $T$ gates, through the compiler of Vasconcelos~\cite{vas}, which builds an arbitrary rotation up to error $\epsilon$ from $\mO(\log(1/\epsilon))$ gates in depth $\mO(\log\log(1/\epsilon))$. For $\epsilon = 1/\poly(n)$ this means that any circuit of depth $\mO(\sqrt{\log n}/\log\log n)$ is in $\QACzf$ up to approximation (Corollary~\ref{cor:shallow}).
Deeper circuits can be cut into chunks that are compiled one after the other, reusing the auxiliary qubits: $r$ chunks give fanout depth at most $r h_*$ and width $\poly(n)\,2^{\mO(\lceil D/r\rceil^2)}$ (Proposition~\ref{prop:chunks}). With chunks of $\sqrt{\log n}$ layers, every Clifford+$T$ circuit in $\QNC^k$ becomes a polynomial-width fanout circuit of depth $\mO(\log^{k-1/2} n)$, and general circuits lose one more factor $\log\log n$, up to small error $\epsilon$ (Corollary~\ref{cor:nc1}(i) and~(iii)). Read the other way, fanout circuits of depth $\mO(\log^k n)$ can simulate circuits of depth $\mO(\log^{k+1/2}(n)/\log\log n)$.
For $k=1$ this covers classical circuits as well: every clean oracle $\ket{x,y}\mapsto\ket{x,y\oplus f(x)}$ with $f\in\NCone$ has a polynomial-width fanout circuit of depth $\mO(\sqrt{\log n})$ (Corollary~\ref{cor:nc1}(i)). This is below the classical depth $\mO(\log n/\log\log n)$ for $\NCone$, which is the best known even with threshold gates.
If we loosen the size restriction of $\QACzf$, we can go all the way to constant depth. Write $\QNCzf[w(n)]$ for $\QNCzf$ circuits of total width $\mO(w(n))$ (Definition~\ref{def:qnc0f-w}). Then every Clifford+$T$ circuit in $\QNC^k$ compiles to the fixed depth $h_*$ at width $2^{\mO(\log^{2k} n)}$, so Clifford+$T$ $\QNC$, and likewise classical $\mathsf{NC}$, lie in $\QNCzf[2^{\polylog(n)}]$; for arbitrary gates the same holds up to small approximation (Corollary~\ref{cor:nc1}(ii) and~(iii)). In the classical setting it is still open whether $\NCone \subseteq \mathsf{qTC}^0$~\cite{barrington92,ct19}. Grier and Schaeffer conjecture that $\NCone \not\subseteq \QNCzf$~\cite[Conjecture~8]{gs20}; our bound rules out the quasipolynomial-width version of this conjecture and leaves the polynomial-width version open.

\paragraph{Collapse of constant-depth circuits.}
The second group is in Section~\ref{sec:cons-collapse}. Setting $\ell=2n$ and constant $d$ in Theorem~\ref{thm:main} gives polynomial width $n^{\mO(d^2)}$ even with arbitrary dense Clifford layers in between: every Clifford+$T$ circuit of constant $T$-depth compiles cleanly to absolute fanout depth $h_*$.
Because $\FO$ is a Clifford gate, expanding each fanout of arity $w$ into a clean depth-$\mO(\log w)$ $\CNOT$ circuit preserves the $T$-depth bound in ordinary bounded-arity Clifford+$T$.
This collapses every constant-$T$-depth circuit to absolute $T$-depth at most $h_*$ (in fact at most $122$, by Remark~\ref{rem:explicit-depth}) with polynomial width and total bounded-arity depth $\mO(\log n)$ (Corollary~\ref{cor:const-t}). Again this generalizes, up to small approximation, to general constant-depth circuits with arbitrary rotation gates, by the compiler of Vasconcelos~\cite{vas}. We use its bounded-arity version (Lemma~\ref{lem:vas-bounded}), which turns each rotation into a Clifford+$T$ circuit of depth $\mO(\log\log n)$ on $\polylog(n)$ qubits. Theorem~\ref{thm:main} then flattens each of these small circuits to constant depth at width $n^{o(1)}$ (Lemma~\ref{lem:synth}).
In particular, any $\QACzf$ circuit can be simulated by another $\QACzf$ circuit of depth at most $h_*$, up to small approximation: we first remove the generalized Toffoli gates with $\QACzf = \QNCzf$~\cite{tt}, then compile the rotations, and then collapse the result. The new circuit uses only the gates $\{H, S, T, \CNOT, \FO\}$, and it approximates the old one to any inverse-polynomial error in diamond norm, nonuniformly (Corollary~\ref{cor:approximate-magic-hierarchy}).
This collapses the magic hierarchy of Parham~\cite{parham} to a fixed level, exactly when the local layers are Clifford+$T$ circuits and approximately for arbitrary local gates, and so answers Open Problem~5 of that paper~\cite[\S1.6]{parham} in the negative for approximate state preparation. It also shows that a fixed universal gate set suffices for $\QNCzf$ and $\QACzf$ in this approximate setting, the first half of Open Question~1 of~\cite{vas}, and that the $\QNCz$ depth hierarchy of~\cite{hsieh26} does not extend to parity-assisted circuits above a fixed depth.
The collapse also holds in more generality. Take any circuit $C$ of depth $c\cdot f(n)$, for a constant $c$, in a circuit class that allows polynomial width and has access to the fanout gate. Then there is another circuit $C'$ of depth $h_*\cdot f(n)$ and polynomial width that simulates $C$ up to small approximation (Corollary~\ref{cor:general-collapse}).

\subsection{Proof overview}\label{sec:proof-overview}
The proof of Theorem~\ref{thm:main} proceeds in four stages.
\begin{enumerate}
    \item \emph{Coherent $T$-correction gadgets (Sections~\ref{sec:teleportation} and~\ref{sec:construction}).}
    The goal of the first stage is to rewrite a Clifford+$T$ circuit as a parallel gate-teleportation circuit with coherent $T$-gate corrections in the middle.
    Whenever a $T$ gate acts on a qubit carrying a Pauli frame $X^x Z^z$, commuting the Pauli past $T$ leaves an additional $x$-dependent $S$ gate: $T X^x Z^z \ket{\psi} = e^{-i\pi x/4}\,S^x X^x Z^z T\ket{\psi}$ (and analogously $S^{\dagger x}$ for $T^\dagger$).
    To remove this $S^x$ error without classically controlled Clifford gates, we build a routing gadget from graph-state computation: two rail swaps surrounding a fixed $S^\dagger$ gate on an auxiliary rail.
    Choosing $X$ or $Z$ measurements on the bridges routes the live qubit either straight past $S^\dagger$ (for $x=0$) or across through $S^\dagger$ and back (for $x=1$).
    We make this gadget coherent by fixing every measurement to be an $X$ measurement (realized as a Hadamard gate whose outcome stays on the wire as a computational-basis record) and toggling the graph edges with an $x$-controlled diagonal phase instead.
    This transforms the entire gadget into a circuit of the form $H D H$, where $H$ is a layer of Hadamards and $D$ is a diagonal phase.
    We insert one such gadget after each $T$ gate inside a back-in-time gate-teleportation circuit, where all gates act in parallel on halves of Bell pairs and Bell measurements wire each output back into the next layer.
    Because each $T$ gadget needs the incoming $X$-frame bit $x$ to select its route, and $x$ depends on earlier teleportation outcomes and earlier $T$-gadget records, the correction gadgets cannot yet run simultaneously.
    This rewrites the full circuit as a constant-depth gate-teleportation preparation followed by a sequential chain of diagonal blocks separated by layers of Hadamard gates.

    \item \emph{Bounded-degree Hadamard--diagonal chains (Section~\ref{sec:construction}).}
    The Hadamard--diagonal chain that comes out of this rewrite has two problems.
    First, repeatedly substituting earlier Pauli frames into later ones can raise the phase degree at every subsequent diagonal $D_j$.
    Second, every diagonal $D_j$ has to read the entire Pauli frame produced by all the coherent measurements before it.
    We start by simplifying this structure.
    The main insight here is to extend every diagonal block $D_j$ by making it write down its incoming Pauli frame onto fresh target qubits (via a phase followed by its readout Hadamards), while using that same frame internally to decide whether to activate each $T$-correction gadget.
    As an additional advantage, having every $D_j$ write down its Pauli frame and gadget records means that the next diagonal $D_{j+1}$ only needs to receive information from $D_j$ together with precomputed linear combinations of the initial teleportation records.
    This removes the long-range dependence across earlier layers, and also restricts the internal degree of every block to a constant (at most $4$), with the wiring between neighboring blocks controlled by the Clifford spread $\ell$.
    We therefore show that every Clifford+$T$ circuit can be rewritten as a constant-depth teleportation circuit at the start, followed by an adjacent-block Hadamard--diagonal chain of bounded degree in which each diagonal reads only the previous block's written record and the teleportation record (Lemma~\ref{lem:relayed}).
    This will be the starting point of our construction.

    \item \emph{Pairwise merging of Hadamard--diagonal chains (Section~\ref{sec:counting}).}
    Given this chain of diagonal blocks separated by Hadamard gates, we develop a general merge technique that combines neighboring blocks in pairs, halving the chain length on each pass.
    The main idea is as follows: write two consecutive blocks to be merged as $D_2 H_{Y_1} D_1$ (with $D_1$ acting first and $D_2$ second), where $Y_1$ is the register on which they overlap.
    To merge them, we want to move $D_2$ across $H_{Y_1}$.
    If it happens that every monomial in $D_2$ is only linear in the record on $Y_1$, meaning it touches at most one qubit of $Y_1$, then after hopping $Y_1$ across $H_{Y_1}$ onto a fresh work register the resulting phase correction is linear in the readout of $Y_1$, and we can use the trick $ZH = HX$.
    This turns those phase gates into multi-controlled $X$ gates (generalized Toffolis, acting as measurement-based uncomputation in reverse) sitting before $H_{Y_1}$.
    These multi-controlled $X$ gates can then be commuted past $D_1$, increasing its degree, after which both diagonals are merged into one.
    In reality, $D_2$ is generally not linear in $Y_1$, so this does not hold directly.
    To change this, we use the fact that any degree-$k$ monomial satisfies an integer identity writing $2^{k-1} x_1\cdots x_k$ as a signed sum of parities of its inputs.
    We introduce a pre-prepared catalyst state (using fewer than $4^k$ auxiliary qubits, exponential only in the constant degree $k$) that splits each high-degree monomial into parity-controlled swap permutations on disjoint registers.
    Under Bell readout of the catalyst, each shift produces a controlled phase $(-1)^{h\,\Delta q}$ that depends only linearly on the written records, and in particular linearly on $Y_1$, so it can now commute backwards past its readout Hadamard via $ZH = HX$.
    On its own, commuting those popped-out switches past $D_1$ would still allow the degree of $D_1$ to grow from pass to pass.
    To keep the degree constant in every merge step, we also break $D_1$ apart with catalysts and add a second layer of inner catalysts (in the Bell basis of $D_2$'s swap pairs) to absorb the byproducts passing from $D_1$ to $D_2$ without disturbing $D_2$'s outer readout, so that every gate now depends only linearly on earlier readout records.
    This lets us first teleport the pair's registers onto fresh work registers, since the extra Pauli byproducts from the Bell measurements can again be absorbed cleanly into those linear readouts.
    Each popped-out switch then substitutes only into quadratic readout kernels (degree at most $4$), and writing each pair's incoming frame onto fresh targets caps the frame degree between pairs at $6$, keeping the merged diagonal at degree at most $6+4=10$.
    Finally, we show that two diagonal blocks can be merged while keeping their degree constant, at the cost of preparing a new set of catalyst and teleportation resource states on fresh wires.
    All of these additional resource preparations run in parallel in constant fanout depth, with width polynomial in the current pass's description.

    \item \emph{Incidence counting and clean restoration (Section~\ref{sec:counting}).}
    Finally, we need to account for the complexity of the merged circuit. The merge step keeps the degree of the new combined diagonal $D_{\rm combined}$ at most $10$, at the cost of introducing additional monomials. The final complexity of the circuit is dominated by the number of monomials contained in $D_{\rm combined}$. H{\o}yer and {\v{S}}palek~\cite{hs} showed that any circuit of commuting diagonal phase gates of bounded degree can be run in parallel using fanout, at the cost of a width that grows with the number of gates. This is where the real cost in width of the circuit comes from.
    To keep track of the growth of the number of monomials per merge step we introduce two parameters: $L$, a bound on the total number of monomials, and $a$, the incidence, which tracks how many monomials of one block share a wire with a single monomial of a neighboring block. It turns out that at every merge step we can bound the new total number of monomials after one round as $L_{i+1} \leq K L_{i} a_{i}^5$, with $K$ a constant depending only on the maximum gate degree. Similarly, we can bound the increase of the maximum incidence between every pair of blocks after one merge step as $a_{i+1} \leq Ka_{i}^4$, where again $K$ depends only on the maximum degree.
    These two bounds let us count the final number of monomials in the fully combined diagonals. Starting from $d+1$ diagonal blocks, halving the block count on every pass takes $J = \mO(\log d)$ passes to reduce to at most four blocks. Tracking the logarithms gives $\log(a_J) = \mO(\log(a_0^{4^J})) = \mO(4^J\log(a_0))$ and $\log(L_J) = \log(L_0) + \mO(4^J\log(a_0))$, and summing the resources across passes yields total width $\poly(w_0 + L_0)\,2^{\mO(d^2\log(a_0))}$.
    Finally, to restore all auxiliary qubits cleanly to $\ket 0$, we apply this compression to a $T$-flagged version of the circuit (switching between $U$ and its underlying Clifford product $C_0$~\cite{kl25}) and run a forward--flip--$C_0$--inverse erasure~\cite{bennett73,kt26} (Corollary~\ref{cor:main-from-hd}).
\end{enumerate}

\subsection{Related work}\label{sec:related}

\paragraph{Shallow fanout circuits.}
Beyond Clifford parallelization, the role of unbounded fanout in constant-depth quantum circuits has been studied extensively.
Without fanout, constant-depth quantum circuits augmented with multi-controlled Toffoli gates define $\QACz$.
By analogy with classical $\ACz$, Moore~\cite{moore99} conjectured that $\QACz$ cannot compute parity; following auxiliary-qubit- and depth-restricted lower bounds~\cite{npvy24,jtvw26}, this separation was recently proved in a formalized preprint~\cite{openai26parity}.
Adding unbounded fanout gives $\QACzf$ and $\QNCzf$, enabling parity and modular counting~\cite{moore99,ghmp02}, approximate threshold, counting, and an approximate quantum Fourier transform~\cite{hs} (shown to require fanout~\cite{gj26}), and even pseudorandom unitaries~\cite{fpvy26}.
Over arbitrary single-qubit rotations, Takahashi and Tani~\cite{tt} proved the exact collapse $\QNCzf = \QACzf = \QTCzf$.
Constant-$T$-depth compilation has also been obtained for specific targets such as single-qubit rotations and controlled operations, using supplied catalytic states~\cite{kim26,kl25} or generalized Toffolis as primitives~\cite{vas,gmw26}.
Parallel Clifford teleportation likewise underlies the power of constant-round local adaptive circuits ($\LAQCC$)~\cite{bfln} and relates closely to depth reduction in measurement-based quantum computation (MBQC)~\cite{bk,bkp}.
For geometrically local one-dimensional circuits of depth $\mO(\log n)$, light cones have size only $\mO(\log n)$, and Cao~\cite{cao26} observes that partitioning into two layers of disjoint $\mO(\log n)$-qubit blocks already yields exact constant-depth compilation with polynomially many auxiliary qubits using mid-circuit measurements, feedforward, and continuous gates; by contrast, the exponentially growing light cones of general all-to-all circuits rule out such blockwise generic compilation.

\paragraph{Applications of non-local quantum computation.}
The Clifford+$T$ garden-hose techniques from NLQC~\cite{bfss,speelman} that inspired our coherent $T$-correction gadgets have also found applications in quantum homomorphic encryption~\cite{dss16}, communication complexity~\cite{gmpy25}, and information-theoretic cryptography~\cite{abmsvl24,girish}; NLQC protocols exploiting small light cones in bounded-depth circuits were also studied by Dolev and Cree~\cite{dc22}.

\subsection{AI statement}
We started this project shortly after the release of the result of Nehoran, Slote and Yuen~\cite{nsy} in early October 2026, with the aim of applying NLQC techniques to circuit depth reduction.
At a high level, our idea was to use garden-hose-type routing to correct the intermediate $S$ gates that arise from the $T$ gates, in a constant-depth circuit, with the multi-party correction gadget from the NLQC literature~\cite{girish}. We assigned every qubit to a separate party and applied the general correction gadget per qubit in constant depth, using the construction of Nehoran, Slote and Yuen to implement a correction instrument.
Done directly, this gave a doubly exponential scaling in the circuit depth: one exponential comes from the total number of Paulis that need to be corrected per gate, and the other from the general unitary reduction of Nehoran, Slote and Yuen.

We realized, however, that the correction gadget has a lot of internal structure, and that replacing the general gadget might improve on this. We gave this problem and this structure to ChatGPT-Astra 6.2, and it came up with a construction that scales as $2^{\poly(D)}$, with $D$ the circuit depth.
This raised the natural question of what the optimal exponent could be. We gave the construction of Astra 6.2 to Claude Fable 5.2 and Gemini Neon, and through iterative improvements by all three AI models, working interactively and mostly with Astra 6.2, we arrived at the final construction with exponent $2$, on which this paper is based.
We suggested methods to make this work, and the models added tricks of their own, most notably the construction of the catalyst state and the bookkeeping of the coherent rewrites. We would not easily have found these ourselves, and certainly not at this speed.
We then reorganized the resulting construction to match our own understanding and to use ingredients that we are more familiar with. Several AI models, including Gemini Neon, Claude Opus and Claude Fable, assisted in writing out that version, both by drafting first versions of some parts of the technical construction and by proofreading and editing.

We understand all the parts of the construction and wrote up a version including our intuitive understanding of every step. The presentation of the final merging gadget, with all its moving parts, is still written in a complex form, that is harder to understand than we would like. We are looking for an extra layer of abstraction that lets a reader not only verify the separate parts of the construction, but understand the final merge step better as a whole.
We invite anyone who is interested and has a good idea for such a layer of abstraction to contact us and collaborate on a future version. To facilitate this, there is an open GitHub repository\footnote{\url{https://github.com/marten2/shallow-circuits-additional-material}} that contains a Lean proof of the manuscript and an interactive HTML artifact with graphical explanations of the gadgets used in the paper. We keep improving both the write-up and the graphical explanations.

\subsection{Organization}\label{sec:intro-org}
Section~\ref{sec:prelims} sets up the circuit models ($\QNCzf$, $\QACzf$) and fanout parallelization lemmas.
Section~\ref{sec:teleportation} introduces the main ingredients of our proof: back-in-time gate teleportation, graph-state rail swaps, the measured $T$-correction gadget (Lemma~\ref{lem:t-measured}), and catalytic splitting of multi-controlled phase gates (Lemma~\ref{lem:catalyst}), before turning to coherent records.
Section~\ref{sec:construction} makes the $T$-correction gadget coherent and reduces every Clifford+$T$ circuit to an adjacent-block Hadamard--diagonal chain (Lemma~\ref{lem:relayed}).
Section~\ref{sec:counting} proves our general depth-compression theorem for Hadamard--diagonal chains (Theorem~\ref{thm:hd-compression}) via catalytic pairwise merging and wire-incidence counting (Lemma~\ref{lem:count}), and deduces Theorem~\ref{thm:main} (Corollary~\ref{cor:main-from-hd}).
Section~\ref{sec:consequences} presents consequences of the theorem, and Section~\ref{sec:open} discusses open problems. \section{Preliminaries}\label{sec:prelims}

In this section we first define the circuit classes required for the rest of the paper, and then collect several existing tools that our construction builds on.

\subsection{Notation}
Let $[n] := \{1,\dots,n\}$, and write $\F_2 = \{0,1\}$ with addition $\oplus$ (or $+$ when working over $\F_2$).
For any register $W$ of qubits, we write $\ket{0}_W := \ket{0}^{\otimes |W|}$ and $\ket{+}_W := \ket{+}^{\otimes |W|}$.
Circuit diagrams are read from left to right, whereas operator products act from right to left; unless stated otherwise, unitary identities hold up to global phase.

\subsection{Computational model}\label{sec:model}

\begin{definition}[Pauli matrices]\label{def:pauli}
The Pauli matrices are
\[
    I = \begin{pmatrix} 1 & 0 \\ 0 & 1 \end{pmatrix},\qquad
    X = \begin{pmatrix} 0 & 1 \\ 1 & 0 \end{pmatrix},\qquad
    Y = \begin{pmatrix} 0 & -i \\ i & 0 \end{pmatrix},\qquad
    Z = \begin{pmatrix} 1 & 0 \\ 0 & -1 \end{pmatrix}.
\]
They satisfy $XZ=-ZX$ and $Y=iXZ$.
For $a,b\in\F_2^n$ we write $X^aZ^b := X^{a_1}Z^{b_1}\otimes\cdots\otimes X^{a_n}Z^{b_n}$.
The $n$-qubit Pauli group is $\mathcal{P}_n := \{i^k X^aZ^b : k\in\{0,1,2,3\},\ a,b\in\F_2^n\}$.
Up to phase, a Pauli operator is fixed by its binary label $(a,b)\in\F_2^{2n}$.
The Clifford group is the set of $n$-qubit unitaries $C$ with $C\mathcal{P}_nC^\dagger=\mathcal{P}_n$.
\end{definition}

\begin{definition}[Symplectic representation and spread]\label{def:spread}
Conjugation by an $n$-qubit Clifford unitary $C$ acts linearly on Pauli labels via a binary symplectic matrix $M_C \in \F_2^{2n\times 2n}$~\cite{ddm03,ag04}: for every $a,b \in \F_2^n$, we have $C X^a Z^b C^\dagger \propto X^{a'} Z^{b'}$ with $(a',b')^T = M_C (a,b)^T$.
The \emph{spread} $\ell$ of $C$ is the maximum Hamming weight of a row or column of $M_C$ (so $1 \le \ell \le 2n$; cf.~\cite{girish}), measuring how many Pauli coordinates can influence, or be influenced by, a single coordinate under conjugation by $C$.
\end{definition}

\begin{definition}[Clifford+$T$ gate set]\label{def:cliffordT}
The Clifford+$T$ gate set $\mathcal{G}_{\mathrm{CT}}$ consists of the gates $H$, $S$, $T$ and $\CNOT$, with
\[
    H = \frac{1}{\sqrt2}\begin{pmatrix} 1 & 1 \\ 1 & -1 \end{pmatrix},\qquad
    S = \begin{pmatrix} 1 & 0 \\ 0 & i \end{pmatrix},\qquad
    T = \begin{pmatrix} 1 & 0 \\ 0 & e^{i\pi/4} \end{pmatrix},
\]
and $\CNOT\ket{a,b} = \ket{a,\,b\oplus a}$ for $a,b \in \{0,1\}$.
The gates $H$, $S$, and $\CNOT$ generate the Clifford group up to global phase.
Adding $T$ gives a universal gate set.
Every gate in $\mathcal{G}_{\mathrm{CT}}$ acts on at most two qubits.
For $k \ge 1$, we also write $C_k Z$ for the $k$-qubit multi-controlled phase gate $C_k Z\ket{x_1,\dots,x_k} = (-1)^{x_1\cdots x_k}\ket{x_1,\dots,x_k}$ (so $C_1 Z = Z$, $C_2 Z = CZ$, and $C_3 Z = CCZ$; note that $C_k Z$ acts on $k$ qubits in total, whereas $\TOF_k$ below acts on $k+1$ qubits).
\end{definition}

\begin{definition}[Quantum circuit]\label{def:circuit}
Fix a gate set $\mathcal{G}$.
A quantum circuit $C$ over $\mathcal{G}$ on $n$ data (input) qubits and $w_{\mathrm{aux}}$ auxiliary qubits is a sequence of layers $L_1,\dots,L_D$ acting on $n+w_{\mathrm{aux}}$ qubits, where the $w_{\mathrm{aux}}$ auxiliary qubits are initialized in $\ket{0}$.
Each layer $L_j$ is a set of gates from $\mathcal{G}$ that act on pairwise disjoint qubits.
The circuit implements the unitary
\[
    U_C = U_{L_D}\cdots U_{L_2}U_{L_1}, \qquad U_{L_j} = \bigotimes_{g\in L_j} g ,
\]
so $L_1$ acts first.
The \emph{depth} of $C$ is $D$, the \emph{width} is $\Wd = n + w_{\mathrm{aux}}$, and the \emph{size} is the total number of gates.
A circuit family has \emph{bounded arity} if there is a fixed constant $k$ such that every gate acts on at most $k$ qubits.
Unless we say otherwise, two-qubit gates may act on every pair of qubits (all-to-all connectivity).
\end{definition}

\begin{definition}[Clean implementation]\label{def:clean}
A circuit $C$ on $n$ data qubits and $w_{\mathrm{aux}}$ auxiliary qubits \emph{cleanly implements} an $n$-qubit unitary $U$ if there is a global phase $e^{i\phi}$ such that
\[
    U_C\bigl(\ket{\psi}\otimes\ket{0^{w_{\mathrm{aux}}}}\bigr) = e^{i\phi}\bigl(U\ket{\psi}\bigr)\otimes\ket{0^{w_{\mathrm{aux}}}}
\]
for every $n$-qubit state $\ket{\psi}$.
By linearity, the same relation holds when $\ket{\psi}$ is entangled with an arbitrary reference system.
\end{definition}

In this work we simulate bounded-arity circuits using much shallower circuits with access to unbounded fanout gates.

\begin{definition}[Fanout gate]\label{def:fanout}
For $k\ge1$, the fanout gate $\FO_k$ acts on one control qubit and $k$ target qubits as
\[
    \FO_k\ket{b,y_1,\dots,y_k} = \ket{b,\,y_1\oplus b,\dots,\,y_k\oplus b}, \qquad b,y_i\in\{0,1\} \text{ for } i \in [k],
\]
and is counted as a single depth-$1$ gate for every $k \ge 1$.
We write $\FO$ when $k$ is clear from context.
The gate equals a product of $k$ $\CNOT$ gates with distinct targets and a shared control, and is therefore a Clifford unitary.
\end{definition}

\begin{remark}[Fanout and parity]\label{rem:fanout-parity}
Fanout is equal to parity up to local Hadamards.
Let $\mathsf{PARITY}_k\ket{b,y_1,\dots,y_k} = \ket{b\oplus y_1\oplus\cdots\oplus y_k,\,y_1,\dots,y_k}$.
Then
\[
    H^{\otimes(k+1)}\,\FO_k\,H^{\otimes(k+1)} = \mathsf{PARITY}_k .
\]
The reason is that Hadamards on both qubits reverse a $\CNOT$: $(H\otimes H)\,\CNOT_{1\to2}\,(H\otimes H) = \CNOT_{2\to1}$.
So the $k$ outgoing $\CNOT$ gates from the control become $k$ incoming $\CNOT$ gates into it, which add the parity of the targets to the first qubit.
Hence a constant-depth circuit with fanout computes parity in constant depth, and the converse also holds~\cite{moore99,hs}.
\end{remark}

\begin{definition}[Constant-depth circuit classes $\QNCzf$, $\QACzf$, and $\QACz$]\label{def:qnc0f-w}
For $k\ge 1$, the \emph{generalized Toffoli gate} $\TOF_k$ acts on $k$ controls and one target as $\TOF_k\ket{x_1,\dots,x_k,y} = \ket{x_1,\dots,x_k,\,y\oplus x_1\cdots x_k}$, and is counted as a single depth-$1$ gate for every $k$.
For a function $w:\mathbb{N}\to\mathbb{N}$ with $w(n) \ge n$, the class $\QNCzf[w]$ consists of all unitary families $\{U_n\}$ admitting constant-depth clean implementations (Definition~\ref{def:clean}) of total width $\mO(w(n))$ over arbitrary single-qubit gates, $\CNOT$, and unbounded fanout $\FO_k$.
We set $\QNCzf := \bigcup_{c\ge 1}\QNCzf[n^c]$, and define $\QACzf[w]$ and $\QACzf := \bigcup_{c\ge 1}\QACzf[n^c]$ identically while also allowing generalized Toffoli gates $\TOF_k$ (and $\QACz$ with $\TOF_k$ but without $\FO_k$).
By default, these circuit classes are nonuniform.
\end{definition}

\begin{remark}
In the exact setting the classes $\QNCzf$ and $\QACzf$ coincide~\cite{tt}.
The construction in Theorem~\ref{thm:main} uses only the fixed finite local gate set $\{H,S,T,\CNOT\}$ together with unbounded $\FO$, yielding clean $\QNCzf$ circuits at the width stated in the theorem.
\end{remark}

\paragraph{Parallel commuting gates.}
Building on early results showing that fanout adds parity and modular counting to shallow quantum circuits~\cite{moore99,ghmp02}, H{\o}yer and \v{S}palek~\cite{hs} showed that fanout lets commuting gates act at the same time.
This is one of the main tools that turns a sequence of gates into constant depth.

\begin{lemma}[{Parallelization~\cite[Theorem 3.2]{hs}, as stated in~\cite[Lemma 2.8]{bfln}}]\label{lem:hs-parallel}
Let $U_1,\dots,U_m$ be pairwise commuting gates on the same $k$ qubits.
Let $V$ be a unitary that diagonalizes all of them, so $U_i = V D_i V^\dagger$ with $D_i$ diagonal.
Let $U_i^{x_i}$ be $U_i$ controlled by a qubit $\ket{x_i}$, where the $m$ control qubits are pairwise distinct and disjoint from the $k$ target qubits.
Then a circuit with fanout gates applies $\prod_{i=1}^m U_i^{x_i}$ with
\begin{align*}
    \operatorname{depth} &\le \max_i \operatorname{depth}(U_i^{x_i}) + 4\,\operatorname{depth}(V) + 2, \\
    \operatorname{size}  &\le \textstyle\sum_i \operatorname{size}(U_i^{x_i}) + (2m+2)\,\operatorname{size}(V) + 2k,
\end{align*}
and $(m-1)k$ clean auxiliary qubits.
\end{lemma}

\begin{proof}[Proof sketch]
Apply $V^\dagger$ to the target register.
Then the target is $\sum_a c_a\ket a$ in the computational basis.
Fan out each target qubit into $m-1$ fresh qubits, forming $m-1$ additional $k$-qubit registers.
This takes $k$ fanout gates in one layer and gives $\sum_a c_a\ket a^{\otimes m}$.
Apply the controlled diagonal gate $D_i^{x_i}$ to copy $i$, for all $i$ at once.
The copies are disjoint, and each $D_i^{x_i}$ multiplies $\ket a$ by its phase $D_i[a]^{x_i}$.
So the state becomes $\sum_a c_a\prod_i D_i[a]^{x_i}\ket a^{\otimes m}$.
Undo the fanout, which returns the copies to $\ket0$, and apply $V$.
The result is $(I\otimes V)\bigl(\prod_i D_i^{x_i}\bigr)(I\otimes V^\dagger) = \prod_i U_i^{x_i}$.
Each $D_i^{x_i} = (I\otimes V^\dagger) U_i^{x_i} (I\otimes V)$ has depth at most $\operatorname{depth}(U_i^{x_i})+2\,\operatorname{depth}(V)$, which gives the depth bound.
\end{proof}

\begin{remark}
For us the target register is small, and $V$ is a constant-depth Clifford, usually a layer of Hadamards.
Then every commuting family of diagonal or $X$-type gates acts in constant depth.
This incurs a width overhead of one copy of the target register per gate.
Examples are the parity computations of Section~\ref{sec:teleportation} and the diagonal blocks of Section~\ref{sec:construction}.
\end{remark}

\begin{corollary}[Parallel bounded-degree phase gates]\label{cor:parallel-phases}
Let $g_1,\dots,g_m$ be diagonal gates on $n$ qubits.
Gate $g_j$ acts on a set $S_j\subseteq[n]$ with $|S_j|\le k$, and has a clean circuit of depth at most $h$ using at most $a_0$ clean internal auxiliary qubits.
Then a circuit with fanout applies $\prod_{j=1}^m g_j$ in depth $h+2$ with at most $(k+a_0)m$ clean auxiliary qubits.
\end{corollary}

\begin{proof}
All $g_j$ are diagonal, so they commute.
Let $c_q$ be the number of gates whose support contains qubit $q$.
For each qubit $q$ with $c_q \ge 2$, fan out $q$ into $c_q-1$ fresh auxiliary qubits.
This is one layer of fanout gates and makes $c_q$ copies of every active wire $x_q$ in the computational basis (unused wires with $c_q = 0$ require no copies).
Give each gate $g_j$ its own copies of the qubits in $S_j$ together with its own $a_0$ private clean auxiliary qubits.
Now the gates act on disjoint wires, so they all fit in one block of depth $h$.
A diagonal gate on a copy of $\ket{x_q}$ gives the same phase as on $\ket{x_q}$ itself.
Each gate returns its private auxiliary qubits to $\ket0$, and undoing the fanout returns all copy qubits to $\ket0$.
The number of copy qubits is $\sum_q \max(c_q-1, 0) \le \sum_j |S_j| \le km$, so the total number of clean auxiliary qubits is at most $(k+a_0)m$.
This is Lemma~\ref{lem:hs-parallel} with $V=I$, where each gate gets copies of only its own support.
\end{proof}

\noindent For a binary phase $(-1)^{p(x)}$ with $p\in\F_2[x]$ of degree at most $k$, each monomial of degree $r \le k$ is a $C_r Z$ gate on $r$ qubits.
For $r\le 3$ this is $Z$, $CZ$, or $CCZ$, which have exact constant-depth Clifford+$T$ circuits without extra workspace~\cite{selinger13}.
For $r \ge 4$, $C_r Z$ admits an exact Clifford+$T$ circuit of depth $\mO(\log r)$ using $r - 3$ clean auxiliary qubits, by computing partial $\mathsf{AND}$s in a binary Toffoli tree down to three wires, applying $CCZ$, and uncomputing (in particular, $C_4 Z$ uses one clean scratch qubit to compute $x_1 x_2$, applies $CCZ$ on that bit and $x_3, x_4$, and uncomputes).

\paragraph{From Clifford+$T$ to arbitrary rotations.}
Our construction works with the Clifford+$T$ gate set. To reach arbitrary single-qubit gates we use two compilers of Vasconcelos~\cite{vas} as black boxes. Both are fully unitary, need no catalyst, and approximate a gate $U$ up to a phase on clean auxiliary qubits. The first uses only bounded-arity gates, and the second trades depth for wide gates.

\begin{lemma}[{Bounded-arity synthesis~\cite[Theorem~8 and Lemma~6]{vas}}]\label{lem:vas-bounded}
For every single-qubit unitary $U$ and every $\eps\in(0,1)$ there is a circuit $C_{U,\eps}$ over the gate set $\{H, X, Z, S, S^\dagger, \CNOT, CZ, \mathrm{Toffoli}\}$, with $a=\mO(\log(1/\eps))$ auxiliary qubits, and a phase $\varphi\in\R$ such that for every state $\ket\psi$,
\[
    \bigl\| C_{U,\eps}\ket{0^a}\ket\psi - e^{i\varphi}\ket{0^a}\,U\ket\psi \bigr\| \le \eps .
\]
The circuit has depth $\mO(\log\log(1/\eps))$ and $\mO(\log(1/\eps))$ gates.
\end{lemma}

\begin{lemma}[{Constant-depth synthesis with wide gates~\cite[Corollary~1 and Lemma~6]{vas}}]\label{lem:vas-wide}
Fix a constant $\gamma\in(0,1)$. For every single-qubit unitary $U$ and every $\eps\in(0,1)$ there is a circuit $C^{(\gamma)}_{U,\eps}$ that satisfies the same bound as in \cref{lem:vas-bounded}, over the gate set $\{H, X, Z, S, S^\dagger, \CNOT, CZ\}$ together with fanout gates on $\mO_\gamma(\log^{1/2+\gamma}(1/\eps))$ targets and generalized Toffoli gates on $\mO(\log(1/\eps))$ qubits.
The circuit has depth $\mO_\gamma(1)$, $\mO_\gamma(\log(1/\eps))$ gates, and $a=\mO_\gamma(\log^{1+\gamma}(1/\eps))$ auxiliary qubits.
\end{lemma}

\begin{remark}\label{rem:vas-gates}
Both statements are for a rotation $R_z(\theta)$ in~\cite{vas}; the Euler decomposition $U=e^{i\alpha}R_z(\beta)HR_z(\gamma')HR_z(\delta)$ extends them to every $U$ with three rotations at error $\eps/3$ each, which changes only the constants~\cite[Lemma~6]{vas}.
The Toffoli gate has an exact constant-depth Clifford+$T$ circuit~\cite{selinger13}, so the circuit of \cref{lem:vas-bounded} is a bounded-arity Clifford+$T$ circuit of the same depth.
The circuit of \cref{lem:vas-wide} is not a Clifford+$T$ circuit with fanout as it stands, because it contains generalized Toffoli gates.
The auxiliary qubits are returned to $\ket0$ only up to the error $\eps$.
\end{remark}

 \section{Teleportation, graph-state routing, and catalyst splitting}\label{sec:teleportation}
Over the next three sections we prove \cref{thm:main}.
This section introduces the main ingredients of the construction: gate teleportation and circuit flattening, graph-state routing for $T$-gate corrections, and a catalyst gadget for splitting multi-controlled phase gates.
In \cref{sec:construction} we make the $T$-correction gadget coherent to reduce any Clifford+$T$ circuit to an adjacent-block Hadamard--diagonal chain (\cref{def:hd-chain}), and in \cref{sec:counting} we compress that chain to constant fanout depth.

Gate teleportation and graph-state computation both use pre-prepared entanglement and measurements to trade circuit depth for width.
For Clifford circuits, they already achieve constant quantum depth with a single round of Pauli corrections.
When $T$ gates enter, however, standard magic-state injection~\cite{zlc00,bk05} leaves a non-Pauli $S$ byproduct that ordinarily costs an extra adaptive round per $T$ layer.
We first review how circuit flattening works for Cliffords and where it stalls at $T$ gates, before presenting the routing and catalyst gadgets used to overcome this barrier.

\subsection{Teleportation and the Pauli frame}\label{sec:pauli-frame}
We use the Bell basis $\{(X^xZ^z\otimes I)\ket{\Phi^+}\}_{x,z\in\{0,1\}}$, with $\ket{\Phi^+}=(\ket{00}+\ket{11})/\sqrt2$.
Measure an input qubit $\ket\psi$ and one half of $\ket{\Phi^+}$ in this basis.
On outcome $(x,z)$ the other half is in the state $X^xZ^z\ket\psi$.
The Pauli $X^xZ^z$ is the \emph{byproduct}. A Pauli byproduct does not need to be corrected at once.
For an $n$-qubit state, we record the byproducts in a \emph{Pauli frame}: a vector $f=(f_X,f_Z)\in\F_2^{2n}$ such that the physical state on the qubits is $X^{f_X}Z^{f_Z}\ket\psi$, where $\ket\psi$ is the ideal logical state.

\subsection{Gate teleportation and circuit flattening}\label{sec:flatten}

Quantum teleportation~\cite{bbcjpw} moves an unknown state using one Bell pair and a Bell measurement.
Gottesman and Chuang~\cite{gc} showed that teleporting through a pre-prepared Choi state applies a gate $U$ offline, leaving the state $UP\ket\psi = (UPU^\dagger)U\ket\psi$ (so the output byproduct $UPU^\dagger$ is again a Pauli when $U$ is Clifford).

\begin{lemma}[Gate teleportation~\cite{gc}]\label{lem:gate-teleport}
Let $U$ act on $k$ qubits, and let $\ket\psi$ be a $k$-qubit input state (possibly entangled with a reference).
Prepare the Choi state $(I\otimes U)\ket{\Phi^+}^{\otimes k}$ and Bell-measure each input qubit with the matching qubit of the first half.
On outcome $P=\bigotimes_{i=1}^k X^{x_i}Z^{z_i}$, the second half is in the state (up to global phase)
\[
    U P\ket{\psi} = \bigl(UPU^\dagger\bigr)\, U\ket{\psi}.
\]
\end{lemma}

Applying this to two consecutive gates $U_1, U_2$ lets them act in parallel (\cref{fig:gate-teleport}): apply $U_1$ to $\ket\psi$ and $U_2$ to the second half of a Bell pair simultaneously, then Bell-measure the output of $U_1$ with the first half of the pair.
On outcome $P = X^x Z^z$ this yields
\[
    \bigl(\bra{\Phi^+}(P^\dagger\otimes I)\otimes I\bigr)\bigl(U_1\otimes I\otimes U_2\bigr)\ket{\psi}\ket{\Phi^+}
    = \frac12\, U_2\, P^\dagger\, U_1\ket{\psi} = \frac12\,(-1)^{xz}\, U_2\, P\, U_1\ket{\psi},
\]
effectively teleporting the state \emph{back in time} into $U_2$ (with $U_1=I$ recovering \cref{lem:gate-teleport}).

\begin{figure}[tbp]
\centering
\begin{tikzpicture}[x=0.95cm,y=0.88cm]
  \tikzset{lgateL/.style={bigbox, minimum width=7.5mm, minimum height=13.5mm, font=\small},
           lgateR/.style={bigbox, minimum width=7.5mm, minimum height=11.5mm, font=\small},
           tgate/.style={gate, draw=qpink, fill=qpinklight, font=\small}}
\foreach \i/\y in {1/1.6, 2/0.6, 3/-0.4} {
    \draw[wire] (0,\y) -- (3.2,\y);
    \node[lbl, left] at (0,\y) {$q_{\i}$};
  }
  \node[lgateL] at (0.85,1.1)  {$C_1$};
  \node[lgateL] at (1.85,0.1)  {$C_2$};
  \node[tgate]  at (2.70,-0.4) {$T$};
  \node[font=\Large, text=qnavy] at (3.85,0.6) {$\to$};

\begin{scope}[shift={(5.3,0)}]
\draw[slice] (3.55,-2.35) -- (3.55,3.55);
    \node[font=\scriptsize, text=qnavy, anchor=south east] at (3.45,3.20) {round 1};
    \node[font=\scriptsize, text=qnavy, anchor=south west] at (3.65,3.20) {round 2};
\foreach \i/\y in {1/3.0, 2/2.2, 3/-0.1} {
      \draw[wire] (-0.55,\y) -- (1.0,\y);
      \node[lbl, left] at (-0.55,\y) {$q_{\i}$};
    }
\draw[wire] (1.0,3.0)  -- (6.65,3.0);
    \draw[wire] (1.0,0.7)  -- (6.65,0.7);
    \draw[wire] (1.0,-1.6) -- (6.65,-1.6);
\foreach \yout/\yin in {2.2/0.7, -0.1/-1.6} {
      \draw[wire]  (1.0,\yout) -- (2.4,\yout) arc[start angle=90, end angle=0, radius=0.35];
      \draw[awire] (1.0,\yin)  -- (0.15,\yin) arc[start angle=270, end angle=90, radius=0.40]
                   -- (2.4,{\yin+0.80}) arc[start angle=-90, end angle=0, radius=0.35];
    }
\node[lgateR] at (1.0,2.6)  {$C_1$};
    \node[lgateR] at (1.0,0.3)  {$C_2$};
    \node[tgate]  at (1.0,-1.6) {$T$};
    \node[font=\scriptsize, text=qnavy, anchor=south] at (1.0,3.35) {one layer};
\meas{bm1}{(2.75,1.85)}{}
    \meas{bm2}{(2.75,-0.45)}{}
\node[corr, minimum width=11mm, line width=1.2pt] (sx) at (4.35,-1.6) {$S^{\dagger x_{\rm tot}}$};
    \node[font=\scriptsize, text=qred, anchor=north west, align=left] at (3.68,-2.08) {not a Pauli:\\[-1pt]must wait for $x_{\rm tot}$};
\node[corr, minimum width=6mm] (c2) at (5.35,0.7)  {$P$};
    \node[corr, minimum width=6mm] (c3) at (5.95,-1.6) {$P$};
\node[cbox, align=center, minimum width=23mm] (fr) at (5.25,1.85) {Pauli frame\\[-1pt]$f=Mr$};
    \draw[cwire] (bm1.east) -- (fr.west);
    \draw[cwire] (bm2.east) -- (3.75,-0.45) -- (3.75,1.62) -- (fr.west |- 0,1.62);
    \draw[cwire] (sx.north |- fr.south) -- (sx.north);
    \node[font=\scriptsize, text=qpink, anchor=west] at (4.42,-0.20) {$x_{\rm tot}$};
    \draw[cwire] (c2.north |- fr.south) -- (c2.north);
    \draw[cwire] (c3.north |- fr.south) -- (c3.north);
  \end{scope}
\end{tikzpicture}
 \caption{Flattening a line circuit by back-in-time gate teleportation, after~\cite[Figure 3]{bfln}. Time flows to the right.
Left: two Clifford gates $C_1,C_2$ followed by a $T$ gate.
Right: all three gates execute in one parallel layer, connected by Bell measurements (caps) and Bell pairs (light-blue cups).
Behind the Cliffords the byproducts stay Paulis and enter the linear frame $f=Mr$ (pink), yielding final Pauli corrections $P$ (red).
Behind the $T$ gate, the total incoming $X$-frame bit $x_{\rm tot}$ (computed in $f=Mr$ from both Bell measurements) produces the non-Pauli error $S^{x_{\rm tot}}$, whose correction $S^{\dagger x_{\rm tot}}$ must wait for $x_{\rm tot}$ (round~2, dashed line).}
\label{fig:flatten}
\end{figure}
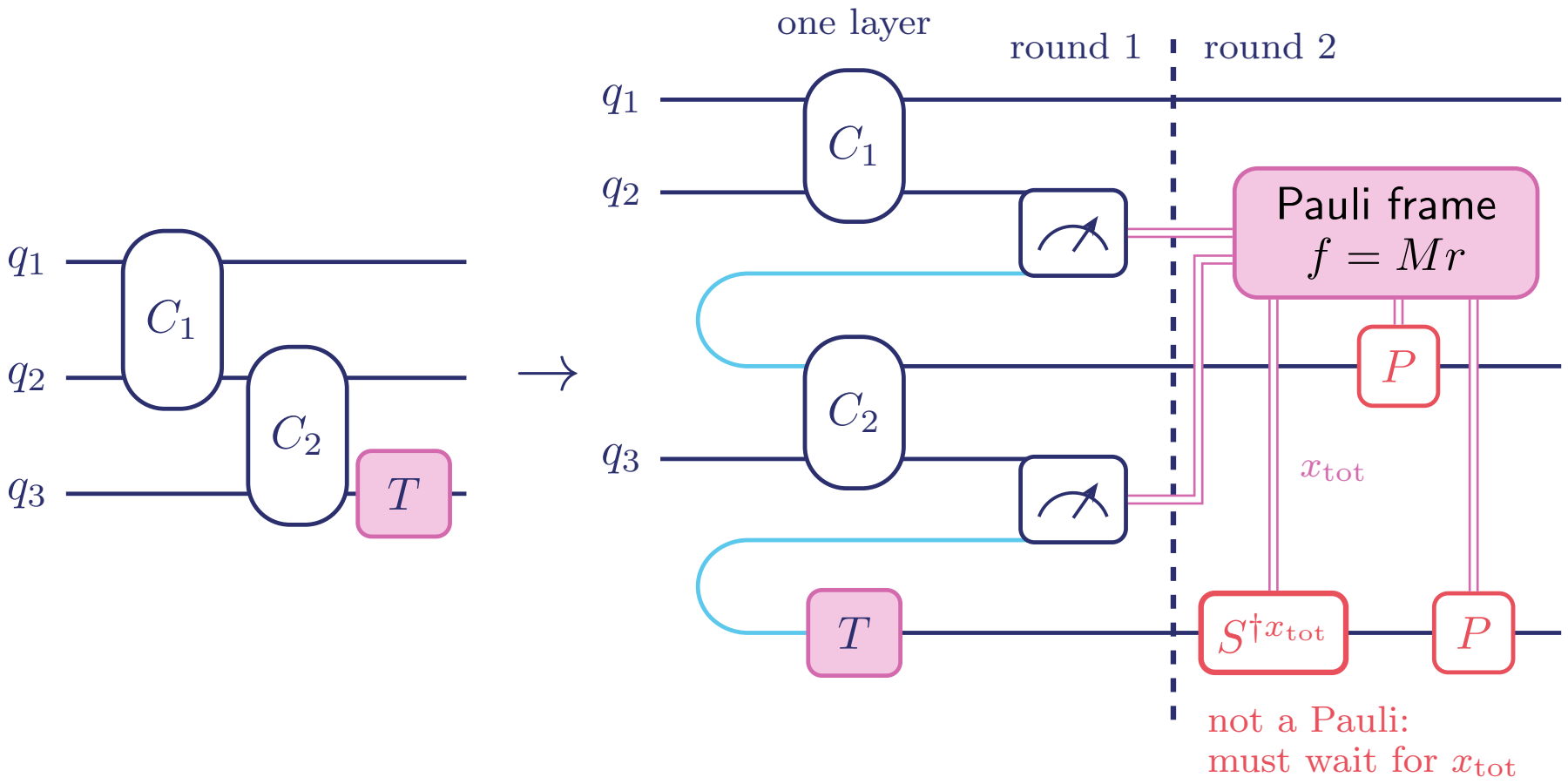

Iterating the same trick across all layers of a depth-$D$ circuit $C = L_D\cdots L_1$ on $n$ qubits flattens the circuit into a single parallel layer of gates followed by one layer of Bell measurements on $n+2n(D-1)$ qubits~\cite{td04,jozsa06,bfln} (\cref{fig:flatten}): apply $L_1$ to the input, apply each $L_j$ ($j\ge 2$) to the second halves of $n$ Bell pairs, and Bell-measure the output of $L_j$ with the first halves for $L_{j+1}$.
The output state is
\[
    L_D\,P_{D-1}\,L_{D-1}\cdots P_2\,L_2\,P_1\,L_1\ket\psi ,
\]
where $P_j=\bigotimes_{i} X^{x_{j,i}}Z^{z_{j,i}}$ collects the outcomes of the $j$-th column of Bell measurements.

\paragraph{Clifford layers.}
If every layer $L_j$ is Clifford, each Pauli byproduct commutes past subsequent layers to the end:
\[
    L_D\,P_{D-1}\cdots P_1\,L_1\ket\psi = i^{k(r)}\,P_{\rm fin}\,L_D\cdots L_1\ket\psi ,
\]
where $k(r)\in\{0,1,2,3\}$ depends only on the vector $r$ of Bell outcomes and $P_{\rm fin} = X^{f_X}Z^{f_Z}$ is tracked in the Pauli frame $f = (f_X, f_Z)$.
Since conjugating a Pauli by a Clifford acts linearly on its binary label and multiplying Paulis adds labels, the final frame is a linear function $f = M r$ over $\F_2$, where $M \in \F_2^{2n\times 2n(D-1)}$ depends only on the circuit.
Each entry of $f$ is a parity of outcomes, which fanout computes in constant depth (\cref{rem:fanout-parity,lem:hs-parallel}).
Every Clifford circuit therefore admits a constant-depth, polynomial-width implementation in $\QNCzf$~\cite{rbb,td04,jozsa06,bkp}.

\begin{figure}[tbp]
\centering
\begin{tikzpicture}[x=1cm,y=1cm]
\begin{scope}[shift={(0,-1)}]
    \draw[wire] (0,0) -- (2.9,0);
    \node[gate] at (0.9,0) {$U_1$};
    \node[gate] at (2.0,0) {$U_2$};
    \node[lbl, left] at (0,0) {$\ket{\psi}$};
    \node[lbl, right] at (2.9,0) {$U_2U_1\ket{\psi}$};
  \end{scope}
  \node[font=\Large, text=qnavy] at (4.75,-1) {$=$};

\begin{scope}[shift={(6.2,0)}]
\draw[qblue, opacity=0.35, line width=3.5pt, line cap=round, -{Stealth[length=3mm,width=4mm]}]
      (-0.25,0.2) -- (2.4,0.2) arc[start angle=90, end angle=-90, radius=0.7]
      -- (0.45,-1.2) arc[start angle=90, end angle=270, radius=0.3]
      -- (3.7,-1.8);
    \node[font=\scriptsize, text=qblue!70!black] at (2.50,-1.50) {back in time};
\draw[region] (0.62,0.50) rectangle (1.58,-2.45);
    \node[font=\scriptsize, text=qnavy, anchor=south] at (1.1,0.52) {one layer};
\draw[wire] (-0.3,0) -- (2.4,0);
    \node[lbl, left] at (-0.3,0) {$\ket{\psi}$};
    \node[gate] at (1.1,0) {$U_1$};
\draw[awire] (0.6,-1) -- (0.45,-1) arc[start angle=90, end angle=270, radius=0.5] -- (0.6,-2);
    \draw[awire] (0.6,-1) -- (2.4,-1);
    \draw[wire] (0.6,-2) -- (5.2,-2);
    \node[gate] at (1.1,-2) {$U_2$};
    \node[font=\scriptsize, text=qblue!70!black, anchor=east] at (-0.1,-1.5) {$\ket{\Phi^+}$};
\draw[wire] (2.4,0) arc[start angle=90, end angle=-90, radius=0.5];
    \meas{bm}{(3.25,-0.5)}{Bell}
    \draw[wire] (2.9,-0.5) -- (bm.west);
\draw[cwire] (bm.east) -- (4.15,-0.5) -- (4.15,-1.68);
    \node[font=\scriptsize, text=qpink, right] at (4.15,-0.95) {$x,z$};
    \node[corr] at (4.15,-2) {$P'$};
    \node[lbl, right] at (5.2,-2) {$U_2U_1\ket{\psi}$};
  \end{scope}
\end{tikzpicture}
 \caption{Gate teleportation in the back-in-time view.
Left: $U_1$ and then $U_2$.
Right: $U_1$ acts on $\ket\psi$ and $U_2$ acts on one half of a Bell pair, in the same layer.
The Bell measurement sends the state back in time through $U_2$ (light-blue path), giving $U_2PU_1\ket\psi$ with $P=X^xZ^z$.
For Clifford $U_2$, the byproduct moves to the end and is removed by the Pauli correction $P'=(U_2PU_2^\dagger)^\dagger$ (red), fixed by the outcome $(x,z)$.}
\label{fig:gate-teleport}
\end{figure}
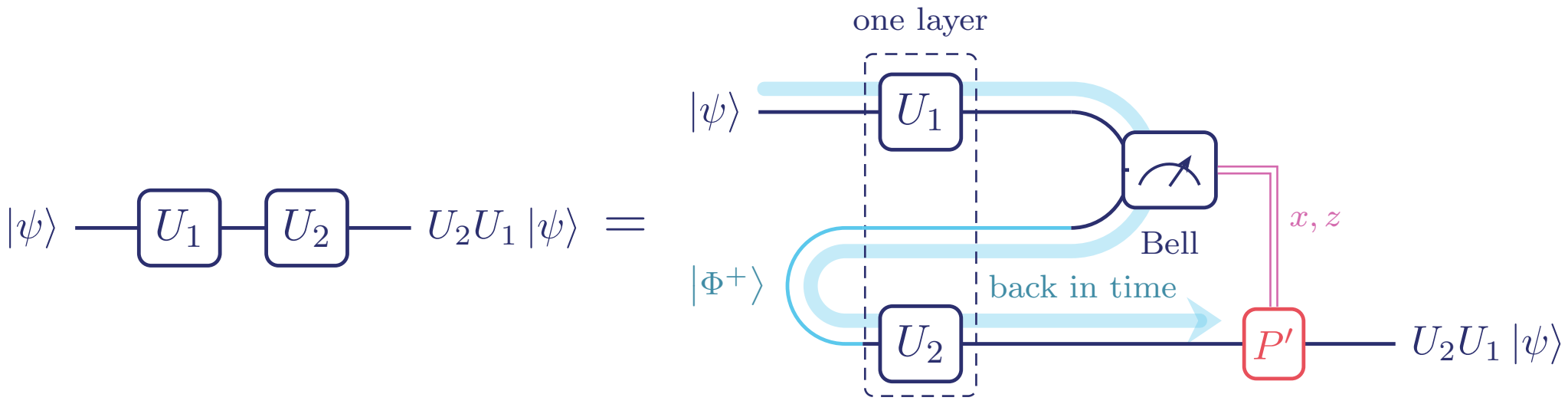

\paragraph{Non-Clifford $T$ layers.}
Since $TX = e^{-i\pi/4}\,SXT$, an $X$ byproduct preceding a $T$ gate produces a non-Pauli Clifford error $S$ requiring correction $S^\dagger$.
Because $S$ depends on earlier measurement outcomes and does not commute past subsequent non-diagonal layers, it cannot join the Pauli frame and ordinarily forces a new round of adaptivity at every $T$ layer.
We next introduce graph-state routing to apply $S^\dagger$ conditionally via Pauli measurements alone, setting up our coherent construction in \cref{sec:construction}.

\subsection{Graph states and measurement-based computation}\label{sec:mbqc}

Briegel and Raussendorf introduced cluster states~\cite{br}, and showed that they are a universal resource for the \emph{one-way quantum computer}~\cite{rb,rbb}.
There all entanglement is prepared first, and the computation consists only of adaptive single-qubit measurements.
Hein, Eisert and Briegel generalized cluster states to graph states~\cite{hein}, and Browne, Kashefi and Perdrix related measurement depth to circuit depth with fanout~\cite{bkp}.

\begin{definition}[Graph state]\label{def:graph-state}
Let $G=(V,E)$ be a graph.
The graph state is
\[
    \ket{G} = \prod_{\{u,v\}\in E} CZ_{uv}\,\ket{+}^{\otimes V}.
\]
It is the unique joint $+1$ eigenstate of the stabilizers $K_v = X_v\prod_{u\in N(v)} Z_u$ for $v\in V$, where $N(v) := \{u\in V : \{u,v\}\in E\}$ is the neighborhood of $v$.
\end{definition}

We only need measurements in the Pauli bases $X$ and $Z$.
Two standard rules describe their effect on a graph state~\cite{rbb,hein}.
\begin{itemize}
    \item \textbf{$Z$ measurement cuts.} Measuring a vertex $v$ in the $Z$ basis with outcome $t$ removes $v$ and all its edges.
    The neighbors of $v$ receive the byproduct $Z^t$.
    \item \textbf{$X$ measurement passes on.} Apply $CZ$ to $\ket\psi\otimes\ket+$ and measure the first qubit in the $X$ basis with outcome $s$.
    The second qubit is then in the state $X^sH\ket\psi$.
    Along a path, two consecutive $X$ measurements with outcomes $s_1, s_2$ therefore move a state two steps and apply $X^{s_2}H X^{s_1}H = X^{s_2}Z^{s_1}$.
\end{itemize}
Both rules are Clifford, so all such measurements can be made in one round, and the byproducts form a Pauli frame.

\begin{figure}[tbp]
\centering
\begin{tikzpicture}[x=1cm,y=1cm]
  \tikzset{
    qoff/.style={qnode, draw=gray!60, fill=gray!15, text=gray!70!black},
    eoff/.style={draw=gray!50, densely dashed, line width=0.7pt},
    eon/.style={wire, line width=1.3pt},
  }
  \foreach \ox/\title/\xval in {0/{$x=0$: straight}/0, 5.4/{$x=1$: swap}/1} {
    \begin{scope}[shift={(\ox,0)}]
\coordinate (A)  at (0,0);        \coordinate (m1) at (1.6,0);      \coordinate (Ap) at (3.2,0);
      \coordinate (B)  at (0,-2.4);     \coordinate (m4) at (1.6,-2.4);   \coordinate (Bp) at (3.2,-2.4);
      \coordinate (m2) at (1.0,-0.75);  \coordinate (m3) at (2.2,-0.75);
      \ifnum\xval=0
        \draw[eon] (A) -- (m1) -- (Ap);  \draw[eon] (B) -- (m4) -- (Bp);
        \draw[eoff] (A) -- (m2) -- (Bp); \draw[eoff] (B) -- (m3) -- (Ap);
        \node[qnode] at (m1) {$X$}; \node[qnode] at (m4) {$X$};
        \node[qoff] at (m2) {$Z$};  \node[qoff] at (m3) {$Z$};
      \else
        \draw[eoff] (A) -- (m1) -- (Ap); \draw[eoff] (B) -- (m4) -- (Bp);
        \draw[eon] (A) -- (m2) -- (Bp);  \draw[eon] (B) -- (m3) -- (Ap);
        \node[qoff] at (m1) {$Z$};  \node[qoff] at (m4) {$Z$};
        \node[qnode] at (m2) {$X$}; \node[qnode] at (m3) {$X$};
      \fi
      \node[qin] at (A) {$X$}; \node[qin] at (B) {$X$};
      \node[qout] at (Ap) {};  \node[qout] at (Bp) {};
      \node[lbl, left=3mm]  at (A)  {$A$};
      \node[lbl, left=3mm]  at (B)  {$B$};
      \node[lbl, right=3mm] at (Ap) {$A'$};
      \node[lbl, right=3mm] at (Bp) {$B'$};
      \node[font=\scriptsize, text=qnavy, above=3.2mm] at (m1) {$m_1$};
      \node[font=\scriptsize, text=qnavy, below=3.2mm] at (m4) {$m_4$};
      \node[font=\scriptsize, text=qnavy, below left=2.2mm and 2.2mm] at (m2) {$m_2$};
      \node[font=\scriptsize, text=qnavy, below right=2.2mm and 2.2mm] at (m3) {$m_3$};
      \node[font=\small, text=qnavy] at (1.6,0.95) {\title};
    \end{scope}
  }
\end{tikzpicture}
 \caption{The rail swap gadget, with byproduct \eqref{eq:rail-swap}.
Inputs $A,B$ (navy) connect to outputs $A',B'$ (light blue) through four bridges.
Letters give the measurement basis.
The $Z$ measurements (gray) cut their bridge, and $X$ measurements pass the state on.
Left: $x=0$ keeps the rails straight. Right: $x=1$ swaps them.}
\label{fig:rail-swap}
\end{figure}
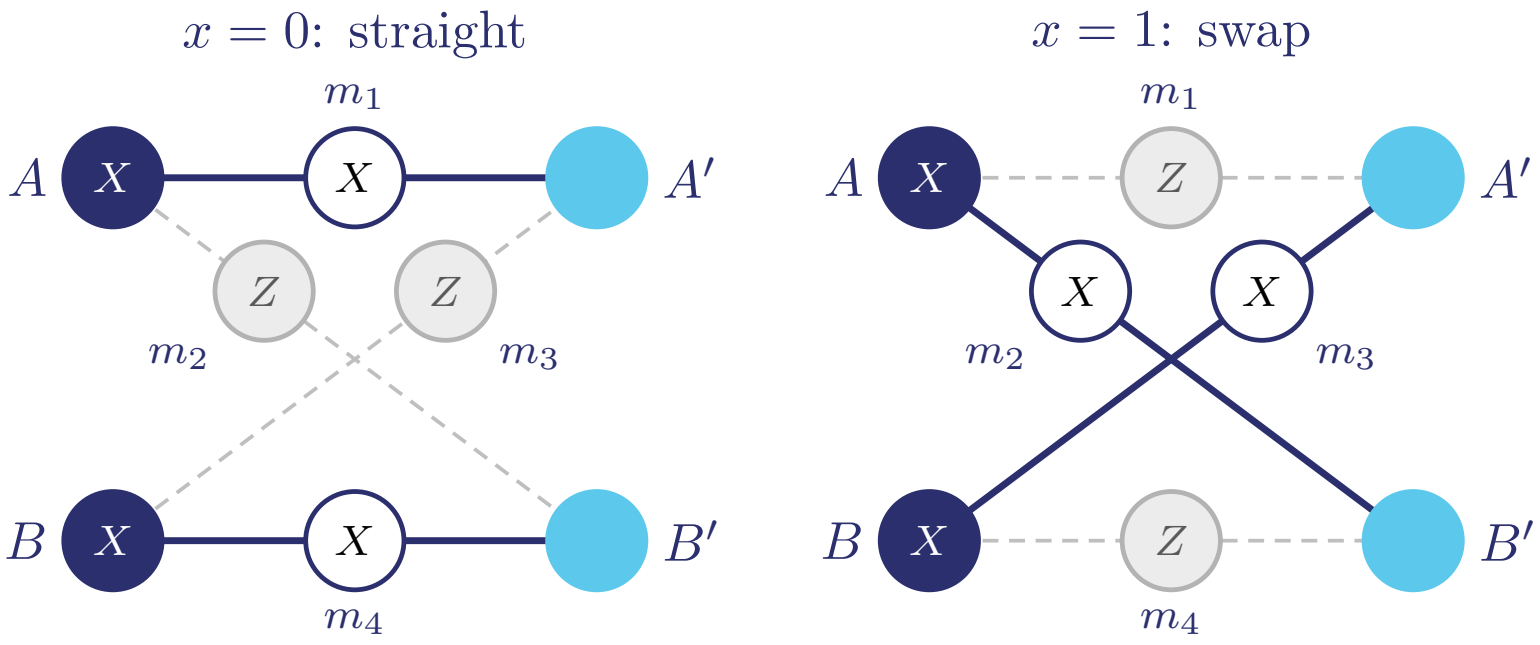

\paragraph{The rail swap gadget.}
In \cref{sec:construction} we use a graph-state routing gadget (cf.~\cite{rbb,hein}) with two possible routes, a straight rail or a crossed rail, selected by a bit $x$.
It is a graph-state version of the straight-or-crossed connections of the garden-hose model of Buhrman, Fehr, Schaffner and Speelman~\cite{bfss}, where pipes are shared Bell pairs and the qubit is routed by the choice of Bell measurements.
Take input vertices $A,B$ holding the two-qubit input state, together with six fresh qubits initialized in $\ket{+}$ (output vertices $A',B'$ and four bridge vertices $m_1,\dots,m_4$), linked by $CZ$ gates along the edges
\[
    A - m_1 - A', \qquad A - m_2 - B', \qquad B - m_3 - A', \qquad B - m_4 - B'.
\]
Each input has one bridge to each output (\cref{fig:rail-swap}).
Measure $A$ and $B$ in the $X$ basis.
For $x=0$, measure $m_1,m_4$ in $X$ and $m_2,m_3$ in $Z$.
For $x=1$, swap the roles: measure $m_2,m_3$ in $X$ and $m_1,m_4$ in $Z$.

The outputs then carry $\ket\psi_{AB}$, possibly entangled with a reference, for $x=0$, and $\ket\psi$ with $A$ and $B$ swapped for $x=1$, up to a Pauli byproduct.
For each output, let $s_{\rm in}$ be the outcome of the input routed to it and $s_{\rm br}$ the outcome of the $X$-measured bridge on its path.
Let $t_1,t_2$ be the outcomes of the two $Z$-measured bridges.
The output receives
\begin{equation}\label{eq:rail-swap}
    X^{s_{\rm br}}\,Z^{s_{\rm in}+t_1+t_2}.
\end{equation}
The two $Z$ measurements cut the two unused bridges, which leaves two disjoint paths input $-$ bridge $-$ output.
On each path the two $X$ measurements give $X^{s_{\rm br}}Z^{s_{\rm in}}$.
Each cut bridge touches one vertex of each path (one touches the output directly, and the other touches the input before two $X$-measurement hops, which carry $Z$ through as $H^2 Z H^2 = Z$), so every output also collects $Z^{t_1}Z^{t_2}$.

Two features matter for us.
First, the bit $x$ enters only through the choice between two Pauli bases.
Second, written uniformly in $x$, a selected outcome is $s_{\rm sel} = s_{0} + x\,(s_{0}+s_{1})$.
So the byproduct has degree at most two over $\F_2$ in $x$ and the outcomes.
The edge-switched coherent rail swap of \cref{sec:construction} performs the same routing and preserves this degree-two bound, though with a simpler record formula.

\subsection{The \texorpdfstring{$T$}{T} correction gadget with measured outcomes}\label{sec:t-measured}
With the machinery of graph-state computation we can now build the circuit for correcting the $S$ byproduct.
Here we still read out every measurement; \cref{sec:construction} makes the same gadget coherent.
The main idea is to route the state, after applying the $T$ gate, through two possible paths, one containing an $S^\dagger$ gate and one just being the identity.
Routing the state around a pre-applied $S^\dagger$ gate to handle $T$ corrections is also used in garden-hose protocols for non-local quantum computation and quantum homomorphic encryption~\cite{speelman,dss16}; here our constraint is bounded adaptivity rather than non-locality.

Because the correction $S^\dagger$ is a Clifford gate, Pauli byproducts commute past it and remain Paulis.
We can therefore prepare $S^\dagger$ offline on a separate rail and teleport into it, just as for the Clifford layers of \cref{sec:flatten}; only the choice of whether to route the state through that rail depends on $x$, and the rail swap implements this choice using $X$ and $Z$ measurements alone.

\paragraph{Step 1: teleport through $T$.}
In a circuit the qubit does not arrive clean.
Earlier teleportations have left a Pauli frame on it, so it enters as $X^{f_X}Z^{f_Z}\ket\psi$.
By Lemma~\ref{lem:gate-teleport} with $U=T$, the Bell outcome $(x_0,z_0)$ leaves
\[
    T\,X^{x_0}Z^{z_0}\,X^{f_X}Z^{f_Z}\ket\psi = (-1)^{z_0f_X}\,T X^x Z^z\ket\psi,
    \qquad x = x_0+f_X,\quad z = z_0+f_Z .
\]
So the gadget sees the total byproduct $(x,z)$: the new Bell outcome plus the incoming frame.
For an isolated $T$ gate, $(f_X,f_Z)=(0,0)$ and $(x,z)=(x_0,z_0)$.
Since $TXT^\dagger = e^{-i\pi/4}SX$, commuting the Pauli byproduct past $T$ incurs an $x$-dependent Clifford correction:
\[
    S^{\dagger x}\, T X^x Z^z = e^{-i\pi x/4}\, X^x Z^z\, T .
\]
We therefore need to apply $S^\dagger$ when $x=1$ and the identity when $x=0$ (since $TZ=ZT$, the $Z$ bit requires no correction, whereas $x=x_0+f_X$ depends on the incoming frame and hence on earlier measurement outcomes).

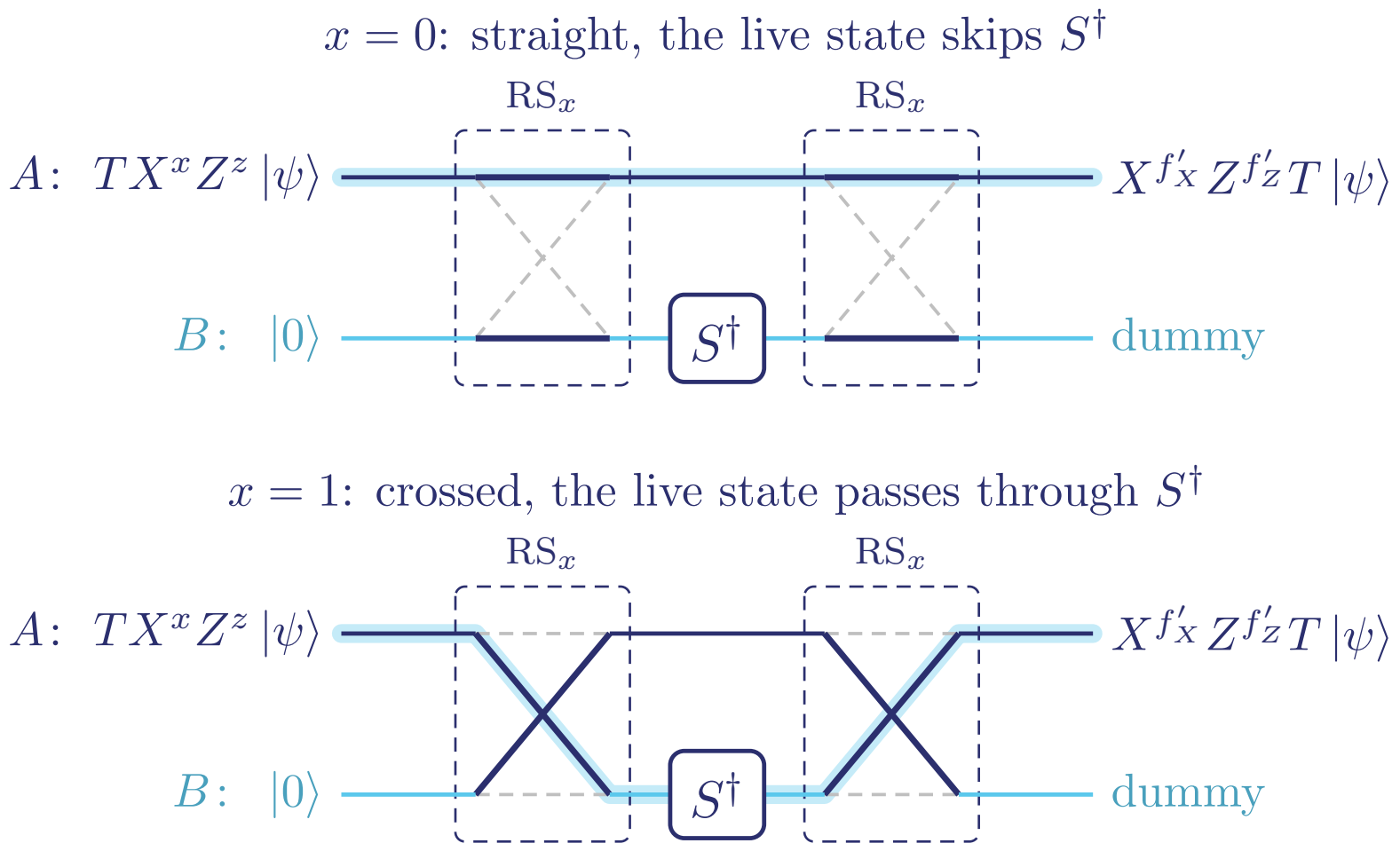
\begin{figure}[tbp]
\centering
\begin{tikzpicture}[x=1cm,y=1cm]
  \tikzset{
    eoff/.style={draw=gray!50, densely dashed, line width=0.7pt},
    eon/.style={wire, line width=1.3pt},
    band/.style={qblue, opacity=0.35, line width=4pt, line cap=round, line join=round},
  }
  \foreach \oy/\xval/\title in {0/0/{$x=0$: straight, the live state skips $S^{\dagger}$},
                                 -3.4/1/{$x=1$: crossed, the live state passes through $S^{\dagger}$}} {
    \begin{scope}[shift={(0,\oy)}]
\ifnum\xval=0
        \draw[band] (0,0) -- (5.6,0);
      \else
        \draw[band] (0,0) -- (1.0,0) -- (2.0,-1.2) -- (3.6,-1.2) -- (4.6,0) -- (5.6,0);
      \fi
\foreach \sx in {1.0,3.6} {
        \draw[region] (\sx-0.15,0.35) rectangle (\sx+1.15,-1.55);
        \node[font=\scriptsize, text=qnavy, anchor=south] at (\sx+0.5,0.35) {RS$_x$};
        \ifnum\xval=0
          \draw[eoff] (\sx,0) -- (\sx+1,-1.2);  \draw[eoff] (\sx,-1.2) -- (\sx+1,0);
          \draw[eon] (\sx,0) -- (\sx+1,0);      \draw[eon] (\sx,-1.2) -- (\sx+1,-1.2);
        \else
          \draw[eoff] (\sx,0) -- (\sx+1,0);     \draw[eoff] (\sx,-1.2) -- (\sx+1,-1.2);
          \draw[eon] (\sx,0) -- (\sx+1,-1.2);   \draw[eon] (\sx,-1.2) -- (\sx+1,0);
        \fi
      }
\draw[wire]  (0,0) -- (1.0,0);    \draw[wire] (2.0,0) -- (3.6,0);    \draw[wire] (4.6,0) -- (5.6,0);
      \draw[awire] (0,-1.2) -- (1.0,-1.2); \draw[awire] (2.0,-1.2) -- (3.6,-1.2); \draw[awire] (4.6,-1.2) -- (5.6,-1.2);
\node[gate] at (2.8,-1.2) {$S^{\dagger}$};
\node[lbl, left] at (0,0) {$A\colon\ TX^{x}Z^{z}\ket{\psi}$};
      \node[lbl, left, text=qblue!80!black] at (0,-1.2) {$B\colon\ \ket{0}$};
      \node[lbl, right] at (5.6,0) {$X^{f'_X}Z^{f'_Z}T\ket{\psi}$};
      \node[lbl, right, text=qblue!80!black] at (5.6,-1.2) {dummy};
      \node[font=\small, text=qnavy, anchor=south] at (2.8,0.75) {\title};
    \end{scope}
  }
\end{tikzpicture}
 \caption{The $T$ correction gadget with measured outcomes.
The live state $T X^xZ^z\ket\psi$ enters on rail $A$, and a dummy $\ket0$ enters on rail $B$.
Each rail swap RS$_x$ (dashed box, byproduct \eqref{eq:rail-swap}) offers two straight and two crossing connections.
Bold lines are selected by the total $X$-frame bit $x = x_0 + f_X$, and dashed gray lines are cut.
Top, $x=0$: both swaps go straight, so the live state (light blue) stays on $A$ and skips $S^\dagger$; the dummy absorbs it.
Bottom, $x=1$: both swaps cross, so the live state moves to $B$, passes through $S^\dagger$, and returns to $A$.
In both cases rail $A$ ends with $X^{f'_X}Z^{f'_Z}T\ket\psi$, where $(f'_X,f'_Z)$ combines $(x,z)$ with the rail-swap Pauli byproducts (\cref{lem:t-measured}).
The gadget works because $S^\dagger$ is Clifford: the Pauli byproducts of the teleportations pass through it.}
\label{fig:t-measured}
\end{figure}

\paragraph{Step 2: apply $S^{\dagger x}$ with two rail swaps.}
Put the live state on rail $A$ and a dummy qubit $\ket0$ on rail $B$.
Apply the rail swap with bit $x$, then the fixed gate $S^\dagger$ on rail $B$, then the rail swap with bit $x$ again (\cref{fig:t-measured}).
\begin{itemize}
    \item For $x=0$ both swaps keep the rails straight. The live state stays on $A$, and the dummy absorbs $S^\dagger$.
    \item For $x=1$ the first swap moves the live state to $B$, where it receives $S^\dagger$. The second swap moves it back to $A$.
\end{itemize}
In both cases, modulo the Pauli byproducts of the two rail swaps tracked in \cref{lem:t-measured}, rail $A$ ends with
\[
    S^{\dagger x}\, T X^x Z^z\ket\psi = e^{-i\pi x/4}\, X^x Z^z\, T\ket\psi .
\]
This phase, like the signs above, depends only on measurement outcomes and never on $\ket\psi$: in each outcome branch it is a global phase, and in the coherent version it stays with the measurement outcomes (the records of \cref{sec:plan}) and does not affect $\ket\psi$.
No gate is classically controlled: $x$ only selects the measurement bases inside the two rail swaps.

\paragraph{Parallelizing a full $T$ layer.}
The gadget acts on one qubit and uses a constant number of fresh qubits: one Bell pair, one dummy and two rail swaps.
For a layer of $T$ gates we run one gadget per $T$ gate.
The gadgets act on disjoint qubits, and each one switches on its own bit $x_i = x_{0,i} + f_{X,i}$.
All gadgets in the layer therefore run in parallel in the same depth as a single gadget.
Since each bit $x_i$ must be known before the rail swaps choose their measurement bases, a layer of $T$ gates takes one adaptive measurement round after the $T$-teleportation Bell measurement, regardless of how many $T$ gates it contains.

\begin{lemma}[Measured $T$-correction gadget]\label{lem:t-measured}
Given an input qubit in state $X^{f_X}Z^{f_Z}\ket\psi$, gate teleportation through $T$ (with Bell outcome $(x_0,z_0)$) followed by two rail swaps controlled on $x = x_0 + f_X$ around a fixed $S^\dagger$ gate on a dummy rail outputs $X^{f'_X}Z^{f'_Z}T\ket\psi$ (up to an outcome-dependent global phase) using $\mO(1)$ fresh qubits and one adaptive measurement round after the Bell measurement.
The updated Pauli frame $(f'_X,f'_Z)$ is
\[
    f'_X = f_X + x_0 + a_1 + a_2, \qquad f'_Z = f_Z + z_0 + c_1 + c_2 + a_1 x ,
\]
where $(a_k,c_k)$ is the byproduct \eqref{eq:rail-swap} of rail swap $k\in\{1,2\}$.
Each of $f'_X, f'_Z$ has degree at most $2$ over $\F_2$ in $(f_X,f_Z,x_0,z_0)$ and the rail-swap outcomes.
\end{lemma}

\begin{proof}
Steps~1 and~2 above implement $S^{\dagger x} T X^x Z^z\ket\psi = e^{-i\pi x/4} X^x Z^z T\ket\psi$ using $\mO(1)$ auxiliary qubits and one adaptive round after the Bell measurement.
Rail swap $k\in\{1,2\}$ leaves the Pauli byproduct $X^{a_k}Z^{c_k}$ on the live state as in \eqref{eq:rail-swap}.
When $x=1$, the first swap's byproduct passes through $S^\dagger$, and since $S^\dagger XS \propto XZ$ and $S^\dagger ZS = Z$, this adds $Z^{a_1 x}$ to the frame.
Collecting the incoming frame $(f_X,f_Z)$, the Bell outcome $(x_0,z_0)$, and both swap byproducts gives the stated expressions for $f'_X$ and $f'_Z$.
Because each $a_k, c_k$ is a routing selection such as $a_1 = s_{m_1} + x\,(s_{m_1}+s_{m_2})$ (where $s_{m_i}$ is the outcome of bridge $m_i$ of the first swap) and $x^2=x$, every term is at most quadratic in $(f_X,f_Z,x_0,z_0)$ and the swap outcomes.
\end{proof}

After a single $T$ gadget, the Pauli frame is therefore a polynomial of degree two in the past outcomes rather than a linear map, so parity computations alone no longer suffice.
Compounding this, because the next $T$ gadget switches on $x_0+f_X$, subsequent layers multiply these polynomials further and increase the degree.
In \cref{sec:construction} we keep the same two routes, but switch the graph edges directly rather than the measurement bases; this changes which readout bits enter the Pauli frame while keeping the update degree at most two, and we introduce frame relaying to prevent the degree from growing across layers.

\subsection{Splitting phase monomials using a catalyst}\label{sec:catalyst-gadget}
In our construction we require one more gadget, for reducing the degree of phase monomials.
It is first used in \cref{sec:counting} to merge diagonal layers, so readers following the $T$-correction gadget may skip ahead to \cref{sec:construction} and return here later.
A phase monomial of degree $k$ is the gate $C_k Z\ket{x_1,\dots,x_k} = (-1)^{x_1x_2\cdots x_k}\ket{x_1,\dots,x_k}$ (\cref{def:cliffordT}). The goal of this gadget is to split a high-degree $C_kZ$ gate into many low-degree gates interacting with a catalyst state.

There are two tricks that make the gadget work. The first trick comes from a classical identity: the scaled product $2^{k-1} x_1\cdots x_k$ is a signed sum of the parities of the inputs (\cref{lem:catalyst}) over the integers, evaluating to $2^{k-1}$ when $x_1\cdots x_k = 1$ and to $0$ otherwise.
This identity is a key ingredient for phase-polynomial synthesis.
Selinger~\cite{selinger13} and Amy, Maslov and Mosca~\cite{amm14} build $CCZ$ and other diagonal gates from $T$ gates in this way, with a $T$ or $T^\dagger$ on each parity.
If all three qubits are in the $1$ state, four $T$ gates are activated and together they form the $-1$ phase required.
Extending this trick directly to monomials of $k$ variables requires a gate applying the angle $\pi/2^{k-1}$, which is not in Clifford+$T$ for $k>3$.
Instead, we take inspiration from Gidney~\cite{gidney18}, who applies phases by summing bits into a counter register (Hamming-weight phasing) and by adding values into a prepared register so that the phase kicks back.
We combine both without ever computing the sum, using a catalyst state $\ket\kappa$ (cf.~\cite{gf19,kim26}) instead: each parity applies controlled swaps representing $\pm1$ on a register in $\mathbb Z_N$, and $\ket\kappa$ turns a total change of $N/2$ into the sign and is returned unchanged.

\begin{figure}[tbp]
\centering
\begin{tikzpicture}[x=1cm,y=1cm]
  \tikzset{
    sh/.style={gate, draw=qpink, fill=qpinklight, minimum width=8mm, font=\small},
    bundle/.style={draw=qnavy, line width=1.8pt},
    note/.style={font=\scriptsize, text=qnavy, align=center},
    targ/.style={circle, draw=qnavy, fill=white, line width=0.8pt, inner sep=0pt, minimum size=2.7mm,
                 path picture={\draw[qnavy, line width=0.7pt] (path picture bounding box.north) -- (path picture bounding box.south)
                                (path picture bounding box.west) -- (path picture bounding box.east);}},
  }
  \newcommand{\swapx}[1]{\draw[qnavy, line width=0.9pt] ($#1+(-0.09,-0.09)$) -- ($#1+(0.09,0.09)$) ($#1+(-0.09,0.09)$) -- ($#1+(0.09,-0.09)$);}
\node[font=\small\bfseries, text=qnavy] at (-1.2,0.8) {(a)};
  \def\yxa{0} \def\yxb{-0.75} \def\yp{-1.5} \def\yaa{-2.65} \def\yab{-3.40} \def\yac{-4.15}
\foreach \y/\l in {\yxa/{$x_1$}, \yxb/{$x_2$}} {\draw[wire] (0,\y) -- (1.6,\y); \node[lbl, left] at (0,\y) {\l};}
  \foreach \y in {\yaa,\yab,\yac} \draw[bundle] (0,\y) -- (1.6,\y);
  \node[ctrl] at (0.8,\yxa) {}; \node[ctrl] at (0.8,\yxb) {};
  \draw[qnavy, line width=0.9pt] (0.8,\yxa) -- (0.8,\yxb);
  \node[note] at (0.8,0.42) {$CZ$};
  \draw[decorate, decoration={brace, amplitude=4pt, mirror}, qnavy] (-0.15,{\yaa+0.2}) -- (-0.15,{\yac-0.2})
    node[midway, left=5pt, font=\small, text=qnavy] {$\ket\kappa$};
  \node[font=\large, text=qnavy] at (2.1,{(\yxa+\yac)/2}) {$=$};
\def\xs{2.7} \def\xe{11.2}
  \foreach \y/\l in {\yxa/{$x_1$}, \yxb/{$x_2$}} {\draw[wire] (\xs,\y) -- (\xe,\y); \node[lbl, left] at (\xs,\y) {\l};}
  \draw[awire] (3.4,\yp) -- (10.45,\yp);
  \node[lbl, left] at (3.4,\yp) {$\ket0$}; \node[lbl, right] at (10.45,\yp) {$\ket0$};
  \node[note, anchor=south] at (5.08,{\yp+0.05}) {$p_{12}$};
  \foreach \y/\l in {\yaa/{$\kappa_1$}, \yab/{$\kappa_2$}, \yac/{$\kappa_{12}$}} {
    \draw[bundle] (\xs,\y) -- (\xe,\y); \node[lbl, left] at (\xs,\y) {\l};
    \draw[qnavy, line width=0.6pt] ({\xs+0.35},{\y-0.14}) -- ({\xs+0.55},{\y+0.14});
    \node[font=\tiny, text=qnavy] at ({\xs+0.45},{\y+0.3}) {$\mathbb Z_4$};
  }
\foreach \x/\yc in {3.95/\yxa, 4.50/\yxb, 9.45/\yxb, 10.00/\yxa} {
    \draw[qnavy, line width=0.9pt] (\x,\yc) -- (\x,\yp);
    \node[ctrl] at (\x,\yc) {}; \node[targ] at (\x,\yp) {};
  }
  \node[note, anchor=north] at (4.22,{\yp-0.2}) {$p_{12}=x_1\oplus x_2$};
  \node[note, anchor=north] at (9.72,{\yp-0.2}) {Uncompute $p_{12}$};
\foreach \x/\yc/\yt/\s in {6.15/\yxa/\yaa/{$+1$}, 7.00/\yxb/\yab/{$+1$}, 7.85/\yp/\yac/{$-1$}} {
    \draw[qnavy, line width=0.9pt] (\x,\yc) -- (\x,\yt);
    \node[ctrl] at (\x,\yc) {};
    \node[sh] at (\x,\yt) {\s};
  }
  \draw[region] (5.65,0.42) rectangle (8.35,{\yac-0.52});
  \node[note, anchor=north] at (7.0,{\yac-0.60}) {Commuting single-bit shifts\\(any order, or one parallel layer)};
  \draw[decorate, decoration={brace, amplitude=4pt}, qnavy] ({\xe+0.15},{\yaa+0.2}) -- ({\xe+0.15},{\yac-0.2})
    node[midway, right=5pt, font=\small, text=qnavy] {$\ket\kappa$};
  \node[note, anchor=south] at (7.0,0.48) {Total shift: $x_1+x_2-(x_1\oplus x_2)=2x_1x_2$};

\begin{scope}[yshift=-7.45cm]
    \node[font=\small\bfseries, text=qnavy] at (-1.2,0.8) {(b)};
    \def\ye{0.55}
    \draw[wire] (0,0) -- (5.0,0); \node[lbl, left] at (0,0) {$p_S$};
    \foreach \i in {0,...,3} {
      \draw[wire] (0,{-0.8-\i*\ye}) -- (5.0,{-0.8-\i*\ye});
      \node[lbl, left] at (0,{-0.8-\i*\ye}) {$e_{\i}$};
    }
    \draw[decorate, decoration={brace, amplitude=4pt, mirror}, qnavy] (-0.5,-0.65) -- (-0.5,{-0.8-3*\ye-0.15})
      node[midway, left=5pt, font=\scriptsize, text=qnavy, align=right] {One-hot\\$\kappa_S\in\mathbb Z_4$};
\draw[qnavy, line width=0.9pt] (1.25,0) -- (1.25,{-0.8-3*\ye});
    \node[ctrl] at (1.25,0) {}; \swapx{(1.25,{-0.8-1*\ye})} \swapx{(1.25,{-0.8-3*\ye})}
\draw[qnavy, line width=0.9pt] (3.25,0) -- (3.25,{-0.8-1*\ye});
    \node[ctrl] at (3.25,0) {}; \swapx{(3.25,-0.8)} \swapx{(3.25,{-0.8-1*\ye})}
    \draw[qnavy, line width=0.9pt] (3.85,0) -- (3.85,{-0.8-3*\ye});
    \node[ctrl] at (3.85,0) {}; \swapx{(3.85,{-0.8-2*\ye})} \swapx{(3.85,{-0.8-3*\ye})}
    \node[note, anchor=north] at (1.25,{-0.8-3*\ye-0.25}) {$A_+\!: j\mapsto -j$};
    \node[note, anchor=north] at (3.55,{-0.8-3*\ye-0.25}) {$B\!: j\mapsto 1-j$};
    \node[note, anchor=west, align=left] at (5.4,{-0.8-1.5*\ye})
      {Controlled shift $\kappa_S\mathrel{+}=p_S$ via $BA_+$ ($j\mapsto j+1$).\\
       Each layer applies controlled swaps on disjoint\\
       targets (using fanout copies of $p_S$).\\
       For $-1$, use $A_-\!: j\mapsto 2-j$ ($BA_-\!: j\mapsto j-1$).};
  \end{scope}
\end{tikzpicture}
 \caption{The catalyst construction of $CZ$.
(a)~The catalyst $\ket\kappa$ lives on three registers $\kappa_1,\kappa_2,\kappa_{12}$ modulo $4$.
The parity $p_{12}=x_1\oplus x_2$ is computed into a fresh auxiliary qubit and uncomputed afterwards.
Three controlled-swap blocks (pink) each read one bit: $\kappa_1\mathrel{+}=x_1$, $\kappa_2\mathrel{+}=x_2$, $\kappa_{12}\mathrel{-}=p_{12}$.
Together they change the sum by $2x_1x_2$, which flips the sign of $\ket\kappa$ exactly when $x_1x_2=1$, and returns $\ket\kappa$.
The three shift blocks commute, so they can be applied in any order (or in parallel once each control bit is copied across its swaps).
(b)~Implementing $+1=BA_+$ on a one-hot register as two layers of controlled swaps.}
\label{fig:catalyst}
\end{figure}
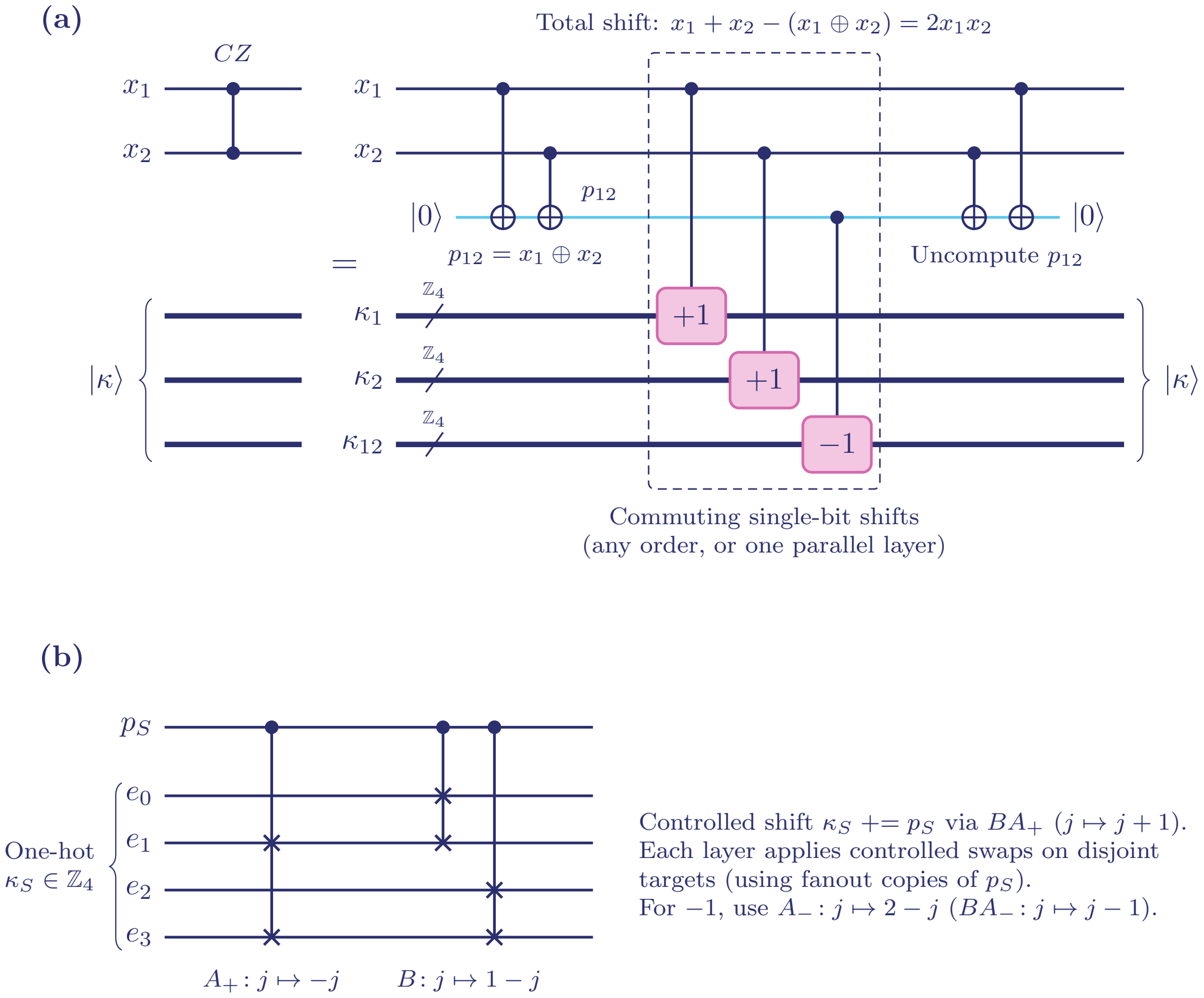

So the catalyst gadget breaks $C_kZ$ into $2^k-1$ commuting shift blocks acting on separate registers.
Each piece is controlled by a single bit, a parity of the inputs, so it is of degree one in the $x_i$.
The catalyst absorbs the pieces one by one and returns unchanged, up to the desired sign.
The gadget is exact in Clifford+$T$ for every $k$. We first introduce it for the $CZ$ gate and then give the general lemma.
\Cref{fig:catalyst} shows the circuit for $CZ$.
\Cref{sec:catalyst} uses the gadget for merging diagonal unitaries separated by a layer of Hadamard gates.

\paragraph{The CZ gate.}
The starting point is an identity over the integers:
\[
    x_1 + x_2 - (x_1\oplus x_2) = 2\,x_1x_2 .
\]
Take three registers $\kappa_1,\kappa_2,\kappa_{12}$, each holding a number modulo $4$, encoded one-hot on four qubits $e_0,e_1,e_2,e_3$ (so value $j\in\mathbb{Z}_4$ places a single $\ket1$ on qubit $e_j$ and $\ket0$ on the other three).
Let $\ket{C_j}$ be the uniform superposition over all $(\kappa_1,\kappa_2,\kappa_{12})$ with $\kappa_1+\kappa_2+\kappa_{12}\equiv j \pmod 4$.
The catalyst is
\[
    \ket\kappa = \tfrac{1}{\sqrt2}\big(\ket{C_0}-\ket{C_2}\big) .
\]
On a one-hot register, adding $+1\pmod 4$ is the cyclic qubit permutation $e_0\to e_1\to e_2\to e_3\to e_0$, which factors into two layers of disjoint swaps, $+1=BA_+$ (\cref{fig:catalyst}b), while $-1=BA_-$ uses the same second layer $B$:
\begin{itemize}
    \item \emph{First swap layer $A_+$ (for $+1$):} $j\mapsto -j\pmod 4$, which swaps $e_1\leftrightarrow e_3$ and leaves $e_0,e_2$ fixed.
    \item \emph{First swap layer $A_-$ (for $-1$):} $j\mapsto 2-j\pmod 4$, which swaps $e_0\leftrightarrow e_2$ and leaves $e_1,e_3$ fixed.
    \item \emph{Second swap layer $B$ (shared by both):} $j\mapsto 1-j\pmod 4$, which swaps $e_0\leftrightarrow e_1$ and $e_2\leftrightarrow e_3$ in parallel, pairing every qubit with no fixed qubits.
\end{itemize}
Each layer is a product of disjoint two-qubit swaps (so $A_+^2=A_-^2=B^2=I$), and composing them gives $(BA_+)(j)=1-(-j)=j+1\pmod 4$ and $(BA_-)(j)=1-(2-j)=j-1\pmod 4$.
Controlling both swap layers by a single bit applies the three operations
\[
    \kappa_1 \mathrel{+}= x_1,\qquad
    \kappa_2 \mathrel{+}= x_2,\qquad
    \kappa_{12} \mathrel{-}= x_1\oplus x_2 .
\]
On the catalyst state $\ket\kappa$, each active $\pm1$ swap moves the value of its register by $\pm1$ modulo $4$ and therefore maps $\ket{C_j}$ to $\ket{C_{j\pm1}}$.
So together the controlled swaps move the sum by $x_1+x_2-(x_1\oplus x_2)=2x_1x_2$.
For $x_1x_2=0$ nothing changes.
For $x_1x_2=1$ the sum moves by $2$, which swaps $\ket{C_0}$ and $\ket{C_2}$, so $\ket\kappa\mapsto-\ket\kappa$.
Hence
\[
    \ket{x_1x_2}\ket\kappa \;\mapsto\; (-1)^{x_1x_2}\ket{x_1x_2}\ket\kappa ,
\]
which is a $CZ$, with the catalyst returned.
Each of the three shift blocks reads a single bit ($x_1$, $x_2$, or $p_{12}=x_1\oplus x_2$), and because they act as additions in $\mathbb{Z}_4$ on disjoint registers, they commute and can be applied in any order (and in parallel after copying each shared control bit across the swaps of its block).
The decomposition generalizes to any $C_kZ$ gate using $\mO(2^k)$ parity computations.

\begin{lemma}[Catalyst splitting]\label{lem:catalyst}
For every $k\ge1$ and $N=2^k$, there is a catalyst state $\ket\kappa$ on $(2^k-1)\,2^k<4^k$ qubits (one one-hot $\mathbb{Z}_N$ register $\kappa_S$ per nonempty subset $S\subseteq[k]$, preparable exactly by a clean Clifford+$T$ circuit of size depending only on $k$) such that a $C_kZ$ gate decomposes into $2^k-1$ commuting shift blocks (comprising $(2^k-1)^2<4^k$ controlled swaps in total) acting on $\ket\kappa$:
\[
    \Big(\prod_{\emptyset\ne S\subseteq[k]} V_S\Big)\,\ket{x}\ket\kappa = (-1)^{x_1x_2\cdots x_k}\,\ket{x}\ket\kappa
    \qquad\text{for all } x\in\{0,1\}^k .
\]
Here the $2^k-1$ shift blocks $V_S=(BA_S)^{p_S}$ act on disjoint registers $\kappa_S$ and commute; each $V_S$ applies two ordered matchings of disjoint swaps ($A_S$ with $N/2-1$ swaps, then $B$ with $N/2$ swaps, adding $(-1)^{|S|-1}p_S\bmod N$ to $\kappa_S$), all controlled by the single parity $p_S=\bigoplus_{i\in S}x_i$ (computed and uncomputed with $\CNOT$s on $2^k-1-k$ clean auxiliary qubits for $|S|\ge2$; fanning out $p_S$ or copying it via a depth-$\mO(k)$ $\CNOT$ tree lets each controlled matching execute in one layer).
\end{lemma}

\begin{proof}
Let $\ket{C_j}$ be the uniform superposition over all tuples $(\kappa_S)_S$ with $\sum_S \kappa_S\equiv j\pmod N$, and set $\ket\kappa=(\ket{C_0}-\ket{C_{N/2}})/\sqrt2$.
Adding $\pm1$ to one register maps $\ket{C_j}$ to $\ket{C_{j\pm1}}$.
So the product of all $V_S$ adds $\sum_S(-1)^{|S|-1}p_S$ to the sum.
The parities satisfy the integer identity (cf.~\cite{selinger13,amm14,valiron14})
\[
    \sum_{\emptyset\ne S\subseteq[k]} (-1)^{|S|-1}\,\bigoplus_{i\in S}x_i \;=\; 2^{k-1}\,x_1x_2\cdots x_k = \tfrac N2\,x_1\cdots x_k .
\]
Indeed, if some $x_i=0$, pairing each subset $S\not\ni i$ with $S\cup\{i\}$ matches equal parities with opposite signs, so the sum vanishes; if all $x_i=1$, exactly the $2^{k-1}$ odd-sized subsets have parity $1$ and each contributes $+1$.
For $x_1\cdots x_k=0$ nothing changes.
For $x_1\cdots x_k=1$ the sum moves by $N/2$, which swaps $\ket{C_0}$ and $\ket{C_{N/2}}$, so $\ket\kappa\mapsto-\ket\kappa$.
The $V_S$ are additions in $\mathbb{Z}_N$ on different registers, so they commute.
On one-hot qubits, $+1=BA_+$ with $A_+(j)=-j$ and $B(j)=1-j$, and $-1=BA_-$ with $A_-(j)=2-j$.
Each of $A_\pm$ and $B$ is a product of disjoint swaps ($A_\pm$ has $N/2-1$ swaps and $B$ has $N/2$, giving $N-1=2^k-1$ controlled swaps per $V_S$); copying $p_S$ onto private clean auxiliary qubits via fanout (or a binary $\CNOT$ tree of depth $\mO(k)$) lets all controlled swaps of $A_S$, and then all controlled swaps of $B$, act in parallel before uncomputing the copies.
To prepare $\ket\kappa$, start with $R=2^k-1$ binary registers of $k$ qubits each: apply $H^{\otimes k}$ to the first $R-1$ registers to make them uniform, and apply $X$ then $H$ to the most-significant qubit of the last register (leaving its other $k-1$ qubits in $\ket0$) to prepare $\ket{-}\ket{0^{k-1}}=(\ket0-\ket{N/2})/\sqrt2$.
Next, reversibly subtract the first $R-1$ registers from the last modulo $N$, which produces $(\ket{C_0}-\ket{C_{N/2}})/\sqrt2$ in binary.
Finally, convert each binary register $\ket a$ to its $N$-qubit one-hot state $\ket{e_a}$ by flipping fresh qubit $e_j$ controlled on $a=j$ for each $j\in\mathbb Z_N$, and cleanly erase each binary bit $a_m$ back to $\ket0$ by applying $\CNOT$ from every qubit $e_j$ whose $m$-th bit is $1$.
Every step (Hadamards, reversible binary modular subtraction, multi-controlled $X$ for one-hot conversion, and $\CNOT$ uncomputation) is an exact clean Clifford+$T$ circuit of size depending only on $k$.
\end{proof}

For $CZ$ the lemma gives the three pieces of \cref{fig:catalyst} on $3\cdot4=12$ qubits.
For bounded degree $k$ the cost is a constant per gate.

\paragraph{Consuming the catalyst.}
If the catalyst is not needed afterwards, the second swap layer $B$ can be replaced by a measurement.
The layer $B$ pairs every qubit of a register, and each Bell state is an eigenstate of the swap on its pair.
So a Bell measurement along the pairs of $B$ performs $B^{p_S}$ as a sign, and that sign is a Pauli $Z$ on the data.
On each pair $\tau$, write $\alpha_\tau$ and $\beta_\tau$ for the eigenbits of $XX$ and $ZZ$ (namely $\alpha_\tau = z_\tau$ and $\beta_\tau = x_\tau$ in the Bell basis $(X^{x_\tau}Z^{z_\tau}\otimes I)\ket{\Phi^+}$ of \cref{sec:pauli-frame}); the singlet is the only Bell state with $\alpha_\tau=\beta_\tau=1$, so $\SWAP_\tau$ has eigenvalue $(-1)^{\alpha_\tau\beta_\tau}$.

\begin{lemma}[Catalyst splitting with Bell readout]\label{lem:catalyst-bell}
Take $k$, $\ket\kappa$, $A_S$, $B$, and $p_S$ as in \cref{lem:catalyst}.
Apply only the first layers $\prod_S A_S^{p_S}$, and measure each register $\kappa_S$ in the Bell basis along the pairs of $B$.
Let $\bra\gamma$ be the outcome, and let $m_S=\sum_{\tau}\alpha_\tau\beta_\tau \bmod 2$ be the singlet parity on $\kappa_S$, summed over the pairs $\tau$ of $B$ on $\kappa_S$.
Then for all $x\in\{0,1\}^k$,
\[
    \bra\gamma \Big(\prod_{\emptyset\ne S\subseteq[k]} A_S^{p_S}\Big)\ket{x}\ket\kappa
    \;=\; \braket{\gamma}{\kappa}\,(-1)^{x_1x_2\cdots x_k}\,\prod_{i=1}^{k} Z_i^{\,z_i}\,\ket{x},
    \qquad
    z_i=\sum_{S\ni i} m_S \bmod 2 .
\]
So the outcome $\gamma$ has probability $|\braket{\gamma}{\kappa}|^2$, independent of $x$.
The data receive $C_kZ$ followed by the Pauli $Z^{z}$, where each $z_i$ is quadratic in the Bell outcomes.
The catalyst is consumed, and each block $V_S$ needs one layer of controlled swaps instead of two.
\end{lemma}

\begin{proof}
Since $p_S$ is a bit and $B^2=I$, we have $A_S^{p_S}=B^{p_S}(BA_S)^{p_S}=B^{p_S}V_S$.
Each Bell bra on a pair $\tau$ of $B$ is an eigenbra of $\SWAP_\tau$ with eigenvalue $(-1)^{\alpha_\tau\beta_\tau}$, so $\bra\gamma B=(-1)^{m_S}\bra\gamma$ on $\kappa_S$.
Hence $\bra\gamma\prod_S A_S^{p_S}=(-1)^{\sum_S m_Sp_S}\bra\gamma\prod_S V_S$, because the blocks act on different registers.
By \cref{lem:catalyst}, $\prod_S V_S\ket x\ket\kappa=(-1)^{x_1\cdots x_k}\ket x\ket\kappa$.
Finally $(-1)^{m_Sp_S}=\prod_{i\in S}(-1)^{m_Sx_i}$, which on $\ket x$ is $\prod_{i\in S}Z_i^{\,m_S}$.
Collecting the factors over all $S$ gives $Z_i^{\,z_i}$.
\end{proof}

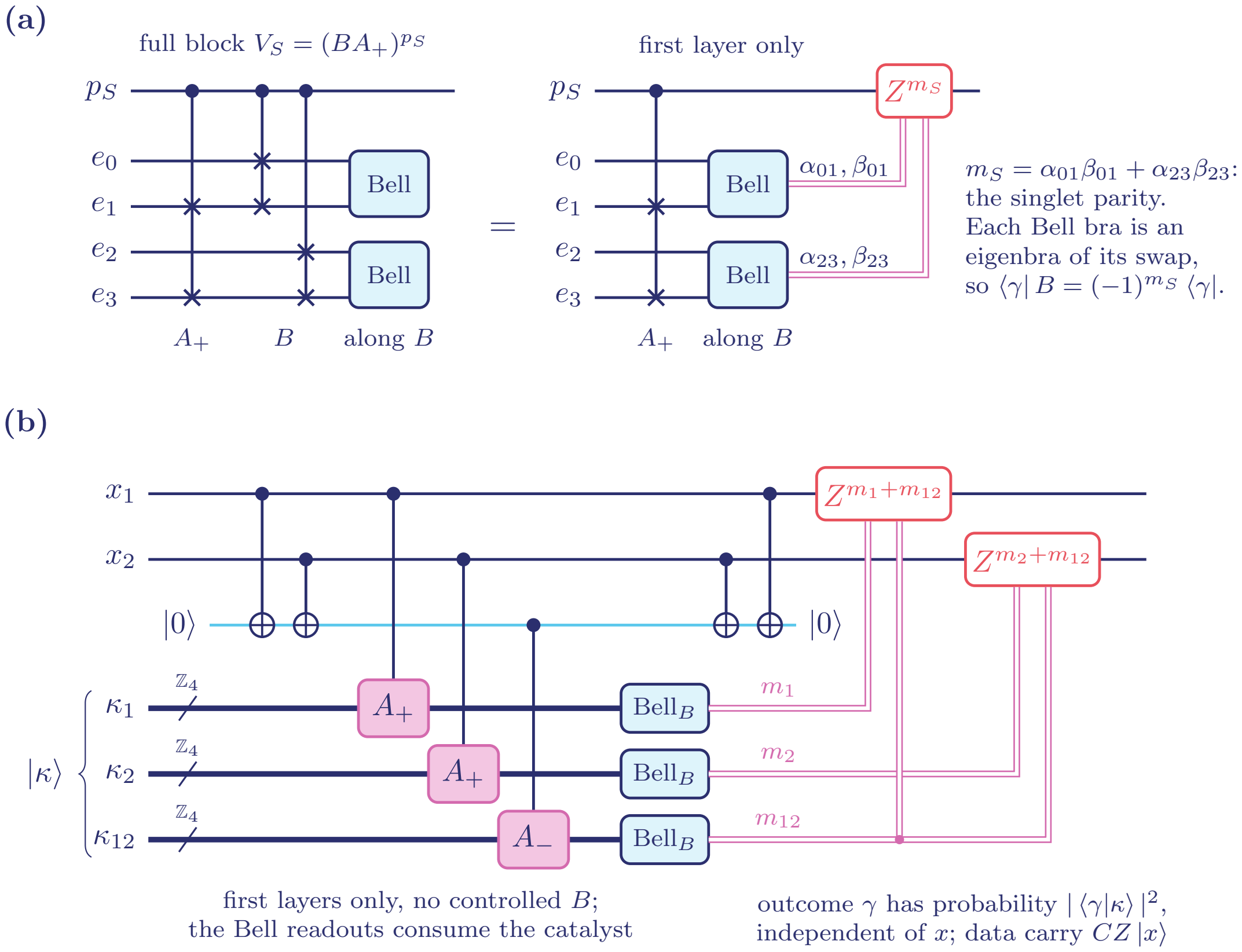
\begin{figure}[tbp]
\centering
\begin{tikzpicture}[x=1cm,y=1cm]
  \tikzset{
    sh/.style={gate, draw=qpink, fill=qpinklight, minimum width=8mm, font=\small},
    bundle/.style={draw=qnavy, line width=1.8pt},
    bell/.style={draw=qnavy, fill=qblue!20, text=qnavy, line width=0.9pt, rounded corners=3pt, font=\scriptsize},
    note/.style={font=\scriptsize, text=qnavy, align=center},
    eq/.style={font=\large, text=qnavy},
    targ/.style={circle, draw=qnavy, fill=white, line width=0.8pt, inner sep=0pt, minimum size=2.7mm,
                 path picture={\draw[qnavy, line width=0.7pt] (path picture bounding box.north) -- (path picture bounding box.south)
                                (path picture bounding box.west) -- (path picture bounding box.east);}},
  }
  \newcommand{\swapx}[1]{\draw[qnavy, line width=0.9pt] ($#1+(-0.09,-0.09)$) -- ($#1+(0.09,0.09)$) ($#1+(-0.09,0.09)$) -- ($#1+(0.09,-0.09)$);}
\node[font=\small\bfseries, text=qnavy] at (-1.2,0.8) {(a)};
  \def\ye{0.52}
  \def\ey#1{-0.8-#1*\ye}
\draw[wire] (0,0) -- (3.7,0); \node[lbl, left] at (0,0) {$p_S$};
  \foreach \i in {0,...,3} {\draw[wire] (0,{\ey{\i}}) -- (2.75,{\ey{\i}}); \node[lbl, left] at (0,{\ey{\i}}) {$e_{\i}$};}
\draw[qnavy, line width=0.9pt] (0.7,0) -- (0.7,{\ey{3}}); \node[ctrl] at (0.7,0) {};
  \swapx{(0.7,{\ey{1}})} \swapx{(0.7,{\ey{3}})}
\draw[qnavy, line width=0.9pt] (1.5,0) -- (1.5,{\ey{1}}); \node[ctrl] at (1.5,0) {};
  \swapx{(1.5,{\ey{0}})} \swapx{(1.5,{\ey{1}})}
  \draw[qnavy, line width=0.9pt] (2.0,0) -- (2.0,{\ey{3}}); \node[ctrl] at (2.0,0) {};
  \swapx{(2.0,{\ey{2}})} \swapx{(2.0,{\ey{3}})}
  \node[note, anchor=north] at (0.7,{\ey{3}-0.22}) {$A_+$};
  \node[note, anchor=north] at (1.75,{\ey{3}-0.22}) {$B$};
  \node[bell, minimum width=9mm, minimum height=7.5mm] at (2.95,{\ey{0.5}}) {Bell};
  \node[bell, minimum width=9mm, minimum height=7.5mm] at (2.95,{\ey{2.5}}) {Bell};
  \node[note, anchor=north] at (2.95,{\ey{3}-0.22}) {along $B$};
  \node[note, anchor=south] at (1.75,0.25) {full block $V_S=(BA_+)^{p_S}$};

  \node[eq] at (4.25,{\ey{1.5}}) {$=$};

\def\xo{5.3}
  \draw[wire] (\xo,0) -- ({\xo+4.4},0); \node[lbl, left] at (\xo,0) {$p_S$};
  \foreach \i in {0,...,3} {\draw[wire] (\xo,{\ey{\i}}) -- ({\xo+1.55},{\ey{\i}}); \node[lbl, left] at (\xo,{\ey{\i}}) {$e_{\i}$};}
  \draw[qnavy, line width=0.9pt] ({\xo+0.7},0) -- ({\xo+0.7},{\ey{3}}); \node[ctrl] at ({\xo+0.7},0) {};
  \swapx{({\xo+0.7},{\ey{1}})} \swapx{({\xo+0.7},{\ey{3}})}
  \node[note, anchor=north] at ({\xo+0.7},{\ey{3}-0.22}) {$A_+$};
  \node[bell, minimum width=9mm, minimum height=7.5mm] (b01) at ({\xo+1.75},{\ey{0.5}}) {Bell};
  \node[bell, minimum width=9mm, minimum height=7.5mm] (b23) at ({\xo+1.75},{\ey{2.5}}) {Bell};
  \node[note, anchor=north] at ({\xo+1.75},{\ey{3}-0.22}) {along $B$};
\node[corr] (zm) at ({\xo+3.65},0) {$Z^{m_S}$};
  \draw[cwire] (b01.east) -- ({\xo+3.52},{\ey{0.5}}) -- ({\xo+3.52},{0}|-zm.south);
  \draw[cwire] (b23.east) -- ({\xo+3.78},{\ey{2.5}}) -- ({\xo+3.78},{0}|-zm.south);
  \node[note, anchor=west] at ({\xo+2.2},{\ey{0.5}+0.2}) {$\alpha_{01},\beta_{01}$};
  \node[note, anchor=west] at ({\xo+2.2},{\ey{2.5}+0.2}) {$\alpha_{23},\beta_{23}$};
  \node[note, anchor=south] at ({\xo+1.45},0.25) {first layer only};
  \node[note, anchor=west, align=left] at ({\xo+4.1},{\ey{1.5}})
    {$m_S=\alpha_{01}\beta_{01}+\alpha_{23}\beta_{23}$:\\the singlet parity.\\Each Bell bra is an\\eigenbra of its swap,\\so $\bra\gamma B=(-1)^{m_S}\bra\gamma$.};

\begin{scope}[yshift=-4.6cm]
    \node[font=\small\bfseries, text=qnavy] at (-1.2,0.8) {(b)};
    \def\yxa{0} \def\yxb{-0.75} \def\yp{-1.5} \def\yaa{-2.45} \def\yab{-3.2} \def\yac{-3.95}
    \def\xs{0.2} \def\xe{11.6}
    \foreach \y/\l in {\yxa/{$x_1$}, \yxb/{$x_2$}} {\draw[wire] (\xs,\y) -- (\xe,\y); \node[lbl, left] at (\xs,\y) {\l};}
    \draw[awire] (0.9,\yp) -- (7.6,\yp);
    \node[lbl, left] at (0.9,\yp) {$\ket0$}; \node[lbl, right] at (7.6,\yp) {$\ket0$};
    \foreach \y/\l in {\yaa/{$\kappa_1$}, \yab/{$\kappa_2$}, \yac/{$\kappa_{12}$}} {
      \draw[bundle] (\xs,\y) -- (5.9,\y); \node[lbl, left] at (\xs,\y) {\l};
      \draw[qnavy, line width=0.6pt] ({\xs+0.35},{\y-0.14}) -- ({\xs+0.55},{\y+0.14});
      \node[font=\tiny, text=qnavy] at ({\xs+0.45},{\y+0.3}) {$\mathbb Z_4$};
    }
    \draw[decorate, decoration={brace, amplitude=4pt, mirror}, qnavy] (-0.45,{\yaa+0.2}) -- (-0.45,{\yac-0.2})
      node[midway, left=5pt, font=\small, text=qnavy] {$\ket\kappa$};
\foreach \x/\yc in {1.5/\yxa, 2.0/\yxb, 6.8/\yxb, 7.3/\yxa} {
      \draw[qnavy, line width=0.9pt] (\x,\yc) -- (\x,\yp);
      \node[ctrl] at (\x,\yc) {}; \node[targ] at (\x,\yp) {};
    }
\foreach \x/\yc/\yt/\s in {3.0/\yxa/\yaa/{$A_+$}, 3.8/\yxb/\yab/{$A_+$}, 4.6/\yp/\yac/{$A_-$}} {
      \draw[qnavy, line width=0.9pt] (\x,\yc) -- (\x,\yt);
      \node[ctrl] at (\x,\yc) {};
      \node[sh] at (\x,\yt) {\s};
    }
    \node[note, anchor=north] at (3.2,{\yac-0.45}) {first layers only, no controlled $B$;\\the Bell readouts consume the catalyst};
\foreach \y in {\yaa, \yab, \yac} {
      \node[bell, minimum width=10mm, minimum height=5.5mm] at (6.1,\y) {Bell$_B$};
    }
\node[corr] (z1) at (8.6,\yxa) {$Z^{m_1+m_{12}}$};
    \node[corr] (z2) at (10.3,\yxb) {$Z^{m_2+m_{12}}$};
\draw[cwire] (6.6,\yaa) -- (8.42,\yaa) -- (8.42,\yxa |- z1.south);
    \node[font=\scriptsize, text=qpink, anchor=south] at (7.4,\yaa) {$m_1$};
    \draw[cwire] (6.6,\yab) -- (10.12,\yab) -- (10.12,\yxb |- z2.south);
    \node[font=\scriptsize, text=qpink, anchor=south] at (7.4,\yab) {$m_2$};
    \draw[cwire] (6.6,\yac) -- (10.48,\yac) -- (10.48,\yxb |- z2.south);
    \draw[cwire] (8.78,\yac) -- (8.78,\yxa |- z1.south);
    \fill[qpink] (8.78,\yac) circle (1.5pt);
    \node[font=\scriptsize, text=qpink, anchor=south] at (7.4,\yac) {$m_{12}$};
    \node[note, anchor=north, align=center] at (9.5,{\yac-0.45}) {outcome $\gamma$ has probability $|\braket{\gamma}{\kappa}|^2$,\\independent of $x$; data carry $CZ\ket{x}$};
  \end{scope}
\end{tikzpicture}
 \caption{Catalyst splitting with Bell readout (\cref{lem:catalyst-bell}).
(a)~One block on a $\mathbb Z_4$ register. The full block $(BA_+)^{p_S}$ followed by a Bell readout along the pairs of $B$ equals the first layer $A_+^{p_S}$ alone, the same readout, and the correction $Z^{m_S}$ on the control. Each Bell bra is an eigenbra of the swap on its pair, so the readout performs $B^{p_S}$ as the sign $(-1)^{m_Sp_S}$.
(b)~$CZ$ with a consumed catalyst. Only the first swap layers act; each register is read out along $B$. The singlet parities $m_1,m_2,m_{12}$ give the Pauli correction on $x_1,x_2$.}
\label{fig:catalyst-bell}
\end{figure}

For $CZ$, $B$ pairs $(e_0,e_1)$ and $(e_2,e_3)$ on each register, so $m_S=\alpha_{01}\beta_{01}+\alpha_{23}\beta_{23}$.
The correction is $Z_1^{\,m_1+m_{12}}Z_2^{\,m_2+m_{12}}$ (\cref{fig:catalyst-bell}).
\Cref{sec:catalyst} uses this readout for every catalyst of the merge, and switches the pairing when a record controls the layer $A_S$.

\subsection{Coherent measurements and records}\label{sec:plan}
To eliminate adaptive measurement rounds in \cref{sec:construction,sec:counting}, we defer every measurement and perform all teleportations and corrections coherently~\cite{bkp}.
An $X$-basis measurement becomes a Hadamard gate, and a Bell measurement becomes a $\CNOT$ followed by a Hadamard on the control qubit (equivalently $H_u H_v\,CZ_{uv}\,H_v$), leaving the would-be measurement outcomes on their wires in the computational basis.
We call these wires \emph{records}, while the $n$ qubits carrying the logical state $\ket\psi$ are the \emph{data}; all remaining qubits are auxiliary.
Coherently, for a Clifford segment a Pauli correction becomes a $\CNOT$ or $CZ$ controlled by a parity of records (computed in constant depth with fanout), whereas after $T$ gadgets the frame becomes a higher-degree polynomial and a routing choice such as the rail swap becomes a record-controlled diagonal phase, which we construct next in \cref{sec:construction}.
 \section{From Clifford+\texorpdfstring{$T$}{T} to Hadamard--diagonal chains}\label{sec:construction}
This section converts any Clifford+$T$ circuit into an adjacent-block Hadamard--diagonal chain (\cref{def:hd-chain}) ready for the compression algorithm of \cref{sec:counting}.
In \cref{sec:coherent,sec:hdh}, we turn the measured $T$-correction gadget of \cref{lem:t-measured} into a coherent Hadamard--diagonal--Hadamard circuit by toggling graph edges with diagonal phases rather than changing measurement bases.
In \cref{sec:compose}, combining these gadgets with back-in-time gate teleportation turns the full circuit into a constant-depth preparation followed by one diagonal block per $T$ layer, whose phase degree grows with the layer index.
Finally, in \cref{sec:relay}, writing each incoming Pauli frame onto fresh target wires freezes every diagonal at degree at most $4$ and restricts interactions to adjacent blocks (\cref{lem:relayed}).

\subsection{Making the \texorpdfstring{$T$}{T} gadget coherent}\label{sec:coherent}
We start by building a coherent version of the $T$-correction gadget (\cref{lem:t-measured}), treating the routing bit $x$ as a qubit rather than a classical bit.
A natural first idea is to apply Hadamards controlled on $x$ to the measurement stations and delay the measurements.
That would make the gadget coherent, but those controlled basis changes would not commute with the rest of the circuit.
We can do something cleaner: instead of changing the measurement basis depending on $x$, we keep every measurement in the $X$ basis and change the graph itself, toggling its edges with an $x$-controlled diagonal phase so that all gates inside the gadget commute.

\paragraph{Graph states as diagonal phases.}
Because all $CZ$ gates are diagonal, any graph state $\ket{G}$ can be written directly as a quadratic phase state~\cite{ddm03,hein,vdn},
\[
    \ket{G} = 2^{-|V|/2}\sum_{y\in\{0,1\}^V} (-1)^{G(y)}\ket{y},
    \qquad G(y) = \sum_{\{u,v\}\in E} y_u y_v .
\]
Here we slightly abuse notation and write $G(y)$ for the edge polynomial of $G$.
Preparing $\ket{G}$ therefore amounts to applying the diagonal phase $(-1)^{G(y)}$ to $\ket+^{\otimes V}$.

\begin{figure}[ht]
\centering
\begin{tikzpicture}[x=1cm,y=1cm]
  \tikzset{
    v/.style={qnode, minimum size=5.5mm, font=\scriptsize},
    vin/.style={v, fill=qnavy, text=white},
    vout/.style={v, fill=qblue, draw=qblue},
    gedge/.style={draw=qpink, line width=1.2pt},
    sedge/.style={wire, line width=1.2pt},
    lab/.style={font=\small, text=qnavy},
  }
\newcommand{\hop}[3]{\begin{scope}[shift={(#1,0)}]
      \coordinate (A) at (0,0); \coordinate (B) at (0,-1.3);
      \coordinate (Ap) at (1.5,0); \coordinate (Bp) at (1.5,-1.3);
      #2
      \node[vin] at (A) {$A$}; \node[vin] at (B) {$B$};
      \node[vout] at (Ap) {$A'$}; \node[vout] at (Bp) {$B'$};
      \node[lab] at (0.75,-2.05) {#3};
    \end{scope}}
  \hop{0}{\draw[sedge] (A) -- (Ap); \draw[sedge] (B) -- (Bp);}{straight, $G_0$}
  \node[font=\Large, text=qnavy] at (2.55,-0.65) {$\times$};
  \hop{3.6}{\draw[gedge] (A) -- (Ap); \draw[gedge] (B) -- (Bp); \draw[gedge] (A) -- (Bp); \draw[gedge] (B) -- (Ap);}{$(-1)^{xG_{\rm sw}}\ (x=1)$}
  \node[font=\Large, text=qnavy] at (6.15,-0.65) {$=$};
  \hop{7.2}{\draw[sedge] (A) -- (Bp); \draw[sedge] (B) -- (Ap);}{crossed, $G_1$}
\end{tikzpicture}
 \caption{Switching a graph by a phase. Multiplying the straight graph by $(-1)^{xG_{\rm sw}}$ yields the crossed graph for $x=1$ and leaves it straight for $x=0$. The phase $(-1)^{G_{\rm sw}}$ applies a $CZ$ on every pair across the hop (pink, the complete bipartite graph $K_{2,2}$), toggling each edge.}
\label{fig:edge-toggle}
\end{figure}
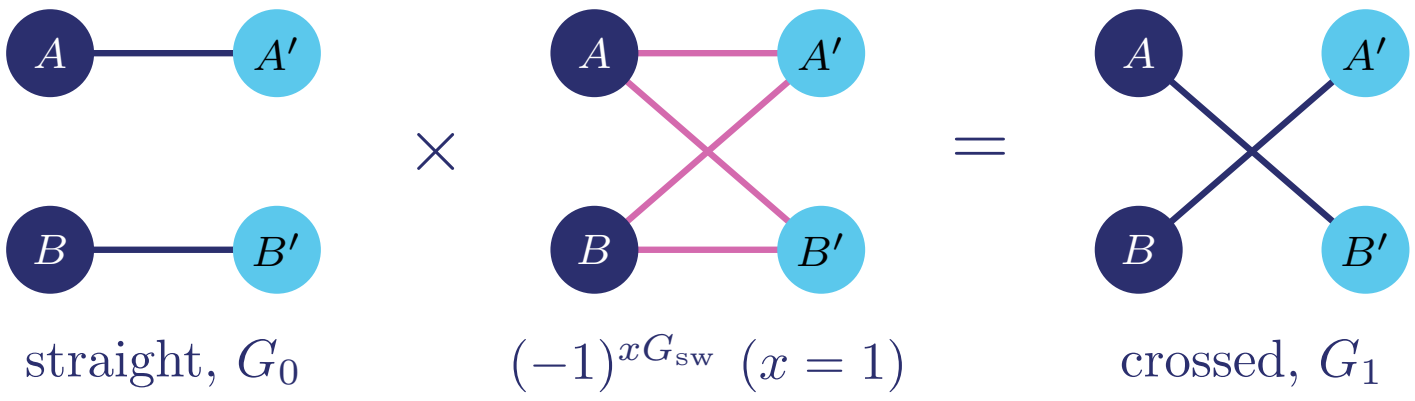

\paragraph{Switching edges via a phase.}
Take rails $A,B$ and fresh outputs $A',B'$.
The straight and crossed graphs have
\[
    G_0(y) = y_Ay_{A'} + y_By_{B'}, \qquad G_1(y) = y_Ay_{B'} + y_By_{A'} .
\]
Their difference is again a graph, the \emph{switch graph}
\[
    G_{\rm sw}(y) = G_0(y) + G_1(y) = (y_A+y_B)(y_{A'}+y_{B'}),
\]
the complete bipartite graph $K_{2,2}$ across the hop.
Thus $(-1)^{G_{\rm sw}}$ applies a $CZ$ gate on each of the four pairs across the hop.
Because a $CZ$ gate toggles an edge of a graph state, starting from the straight graph and conditionally applying $(-1)^{xG_{\rm sw}}$ removes the two straight edges and adds the two crossed edges for $x=1$, while leaving the straight graph unchanged for $x=0$ (\cref{fig:edge-toggle}).

Initialize the fresh outputs $A',B'$ in $\ket{+}$, apply the phase $(-1)^{G_0(y) + x\,G_{\rm sw}(y)}$, and measure $A$ and $B$ in the $X$ basis.
For $x=0$ this produces the straight graph, and for $x=1$ the crossed graph, routing the state accordingly while keeping every measurement basis fixed; the bit $x$ enters only through the phase.
Since a single hop leaves $X^sH\ket\psi$ on the next vertex, we follow the switched hop by a fixed straight hop so that the two Hadamards cancel, just as the two-step paths of \eqref{eq:rail-swap} do.
We call this pair of hops a \emph{coherent rail swap}.
Only the switch depends on $x$; the straight hops are fixed phases that can be prepared beforehand.
The explicit phase and Pauli byproduct are given in \cref{app:coherent-rail-swap}.

\paragraph{Coherent control.}
Now let $x$ be a qubit.
The phase $(-1)^{x\,G_{\rm sw}(y)}$ is a product of $CCZ$ gates, one per term $x\,y_uy_v$ (forming a hypergraph-state phase~\cite{ggm19}).
These are diagonal and commute, so they run in constant depth with fanout (\cref{cor:parallel-phases}).
The routing then holds in superposition over $x$.
The $X$ measurements become Hadamards, and their outcomes stay on the wires as records.

\subsection{The full gadget as Hadamard--diagonal--Hadamard}\label{sec:hdh}
We now write the whole correction step of the $T$ gadget as one circuit.
The input is the live state $T X^xZ^z\ket\psi$ on rail $A$, a dummy $\ket0$ on rail $B$, and the frame bit $x$ as a qubit.
The goal is to apply $S^{\dagger x}$.

\paragraph{The graph.}
Use five columns of two vertices, $(A_k,B_k)$ for $k=0,\dots,4$.
Column $0$ holds the live state and the dummy; all other vertices start in $\ket0$.
These form two coherent rail swaps (\cref{sec:coherent}), on columns $0\to2$ and $2\to4$:
the hops $0\to1$ and $2\to3$ are switched, and the hops $1\to2$ and $3\to4$ are straight.
For $x=0$ the live state stays on rail $A$ along $A_0,A_1,A_2,A_3,A_4$ while the dummy absorbs $S^\dagger$ on $B_2$; for $x=1$ it crosses along $A_0,B_1,B_2,A_3,A_4$, picking up $S^\dagger$ at $B_2$ after the first coherent rail swap cancels its Hadamard.

\begin{figure}[!htbp]
\centering
\begin{tikzpicture}[x=1cm,y=1cm]
  \tikzset{
    vs/.style={qnode, minimum size=6.5mm, font=\scriptsize},
    vin/.style={vs, fill=qnavy, text=white},
    vout/.style={vs, fill=qblue, draw=qblue},
    xedge/.style={draw=qpink, densely dashed, line width=1pt},
    pbox/.style={draw=qnavy, fill=white, line width=0.9pt, rounded corners=4pt, minimum width=20.5mm, minimum height=21mm, inner sep=2pt, font=\footnotesize, align=center},
    sbox/.style={pbox, draw=qpink, fill=qpinklight},
    smallS/.style={gate, minimum width=7mm, minimum height=6mm, font=\small, inner sep=1pt},
    ptitle/.style={font=\small\bfseries, text=qnavy, anchor=west},
    steplbl/.style={font=\small, text=qnavy, anchor=west, align=left},
  }
  \def\dx{2.75}
\begin{scope}
    \node[ptitle] at (-1.6,1.0) {(a) The graph};
    \foreach \k in {0,1,2,3,4} { \coordinate (a\k) at (\k*\dx,0); \coordinate (b\k) at (\k*\dx,-1.4); }
    \foreach \k/\l in {0/1,2/3} {
      \draw[wire] (a\k) -- (a\l); \draw[wire] (b\k) -- (b\l);
      \draw[xedge] (a\k) -- (b\l); \draw[xedge] (b\k) -- (a\l);
    }
    \foreach \k/\l in {1/2,3/4} { \draw[wire] (a\k) -- (a\l); \draw[wire] (b\k) -- (b\l); }
    \node[vin] at (a0) {};
    \node[vs, fill=qblue!25] at (b0) {};
    \foreach \k in {1,2,3} { \node[vs] at (a\k) {}; }
    \foreach \k in {1,3} { \node[vs] at (b\k) {}; }
    \node[vs, draw=qpink, fill=qpinklight, inner sep=0pt] at (b2) {$S^{\dagger}$};
    \node[vout] at (a4) {}; \node[vout] at (b4) {};
    \node[lbl, left=3mm] at (a0) {live};
    \node[lbl, left=3mm] at (b0) {$\ket0$};
    \node[lbl, right=3mm] at (a4) {out};
    \node[lbl, right=3mm] at (b4) {dummy};
    \foreach \k in {0,...,4} \node[font=\scriptsize, text=qnavy] at (\k*\dx,0.55) {column \k};
    \node[font=\scriptsize, text=qnavy, text height=1.5ex, text depth=0.25ex] at (0.5*\dx,-2.25) {switched};
    \node[font=\scriptsize, text=qnavy, text height=1.5ex, text depth=0.25ex] at (1.5*\dx,-2.25) {straight};
    \node[font=\scriptsize, text=qnavy, text height=1.5ex, text depth=0.25ex] at (2.5*\dx,-2.25) {switched};
    \node[font=\scriptsize, text=qnavy, text height=1.5ex, text depth=0.25ex] at (3.5*\dx,-2.25) {straight};
  \end{scope}

  \draw[qnavy, line width=0.8pt, -{Stealth[length=2.5mm]}] (2*\dx,-2.70) -- (2*\dx,-3.55);
  \node[steplbl] at (2*\dx+0.3,-3.12) {a graph is a phase;\\ a switch is a phase controlled by $x$};

\begin{scope}[shift={(0,-5.65)}]
    \node[ptitle] at (-1.6,1.65) {(b) Controlled phases};
    \foreach \k in {0,1,2,3,4} { \coordinate (a\k) at (\k*\dx,0); \coordinate (b\k) at (\k*\dx,-1.4); }
    \draw[wire] (-0.5,1.0) -- (4*\dx+0.5,1.0);
    \node[lbl, left] at (-0.5,1.0) {$x$};
    \draw[wire] (a0) -- (a4); \draw[wire] (b0) -- (b4);
    \foreach \k in {0,2} {
      \node[sbox] (sw\k) at ({(\k+0.5)*\dx},-0.7) {$(-1)^{G_0}$\\[2pt]$\cdot\,(-1)^{x\,G_{\rm sw}}$};
      \node[ctrl, minimum size=5pt] at ({(\k+0.5)*\dx},1.0) {};
      \draw[wire] ({(\k+0.5)*\dx},1.0) -- (sw\k.north);
    }
    \foreach \k in {1,3} \node[pbox] at ({(\k+0.5)*\dx},-0.7) {$(-1)^{G_0}$};
    \foreach \k in {0,...,4} { \node[ctrl, minimum size=5pt] at (a\k) {}; }
    \foreach \k in {0,1,3,4} { \node[ctrl, minimum size=5pt] at (b\k) {}; }
    \node[smallS, draw=qpink, fill=qpinklight, minimum width=5mm, minimum height=5mm, font=\scriptsize] at (b2) {$S^\dagger$};
    \node[lbl, left=3mm] at (a0) {live};
    \node[lbl, left=3mm] at (b0) {$\ket0$};
    \foreach \k in {0,...,3} \node[font=\scriptsize, text=qnavy] at (\k*\dx,-2.35) {record};
    \node[font=\scriptsize, text=qnavy] at (4*\dx,-2.35) {output};
  \end{scope}

  \draw[qnavy, line width=0.8pt, -{Stealth[length=2.5mm]}] (2*\dx,-8.55) -- (2*\dx,-9.40);
  \node[steplbl] at (2*\dx+0.3,-8.97) {all phases are diagonal and commute:\\ collect them into one $D(x,y)$};

\begin{scope}[shift={(1.5,-10.55)}]
    \node[ptitle] at (-3.1,0.55) {(c) Circuit};
    \foreach \y/\lab in {0/{$x$}, -0.75/{column 0}, -1.5/{columns 1--3}, -2.25/{column 4}} {
      \draw[wire] (0,\y) -- (7.4,\y);
      \node[lbl, left] at (0,\y) {\lab};
    }
    \foreach \y/\n in {-0.75/2, -1.5/6, -2.25/2} {
      \draw[qnavy, line width=0.6pt] (0.35,\y-0.12) -- (0.55,\y+0.12);
      \node[font=\scriptsize, text=qnavy, above] at (0.5,\y+0.08) {\n};
    }
    \node[gate] at (1.5,-1.5) {$H$};
    \node[gate] at (1.5,-2.25) {$H$};
    \node[gate, draw=qpink, fill=qpinklight, minimum width=20mm, minimum height=29mm, font=\normalsize] at (3.3,-1.125) {$D(x,y)$};
    \node[gate] at (5.1,-0.75) {$H$};
    \node[gate] at (5.1,-1.5) {$H$};
    \node[lbl, right] at (7.4,0) {$x$};
    \draw[decorate, decoration={brace, amplitude=4pt}, qnavy, line width=0.7pt] (7.55,-0.55) -- (7.55,-1.70)
      node[midway, right=5pt, lbl] {records $r$};
    \node[lbl, right] at (7.4,-2.25) {live, dummy};
    \node[font=\scriptsize, text=qnavy] at (1.5,-2.95) {fresh $\ket{+}$};
    \node[font=\scriptsize, text=qnavy] at (5.1,-2.95) {no measurement: kept as records};
  \end{scope}
\end{tikzpicture}
 \caption{Three views of the coherent $T$ correction.
(a)~The graph: five columns on two rails. Hops $0\to1$ and $2\to3$ are switched: straight (solid) for $x=0$, crossed (pink, dashed) for $x=1$. Vertex $B_2$ (pink) carries the phase $S^\dagger$; columns $0$ to $3$ end as records.
(b)~Every hop becomes a phase: $(-1)^{G_0}$ for a straight hop and $(-1)^{G_0+xG_{\rm sw}}$ for a switched hop, controlled by the qubit $x$; $S^\dagger$ is a diagonal gate on rail $B$ at column $2$.
(c)~All phases are diagonal and commute, so the gadget is $H$ on the fresh columns, one diagonal $D(x,y)$, and $H$ on columns $0$ to $3$, whose values stay on the wires as records; nothing is measured.}
\label{fig:hdh}
\end{figure}
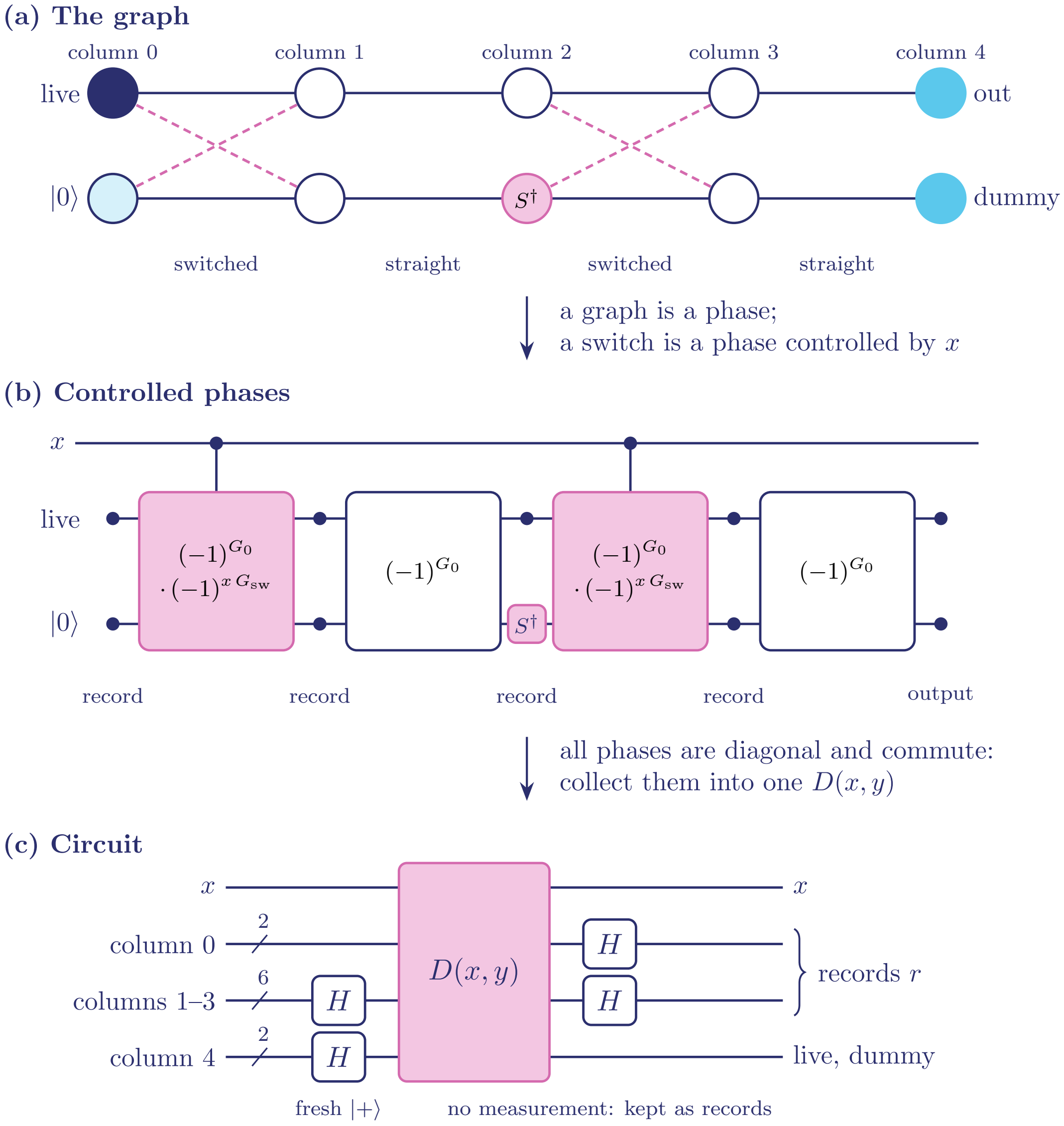

\paragraph{The circuit.}
Each piece of the gadget is diagonal or a Hadamard.
Fresh vertices start as $H\ket0$, all graph edges and switches are the phase of \cref{sec:coherent}, $S^\dagger$ is diagonal, and an $X$ measurement is a Hadamard followed by a record.
All diagonal pieces commute, so they collect into one phase (\cref{fig:hdh}).
The whole gadget is
\[
    U = H_{\mathrm{cols}\,0\text{--}3}\; D(x,y)\; H_{\mathrm{cols}\,1\text{--}4},
    \qquad D(x,y) = D_{\rm sw}(x,y)\,(-1)^{Q_0(y)}\,S^\dagger_{B_2},
\]
where $S^\dagger_{B_2}\ket{y} = (-i)^{y_{B_2}}\ket{y}$ acts on $B_2$, and the Boolean phases are
\begin{align*}
    Q_0(y) &= \sum_{k=0}^{3}\bigl(y_{A_k}y_{A_{k+1}} + y_{B_k}y_{B_{k+1}}\bigr), \\
    D_{\rm sw}(x,y) &= (-1)^{\,x\sum_{k\in\{0,2\}}(y_{A_k}+y_{B_k})(y_{A_{k+1}}+y_{B_{k+1}})} .
\end{align*}
The straight-rail phase $(-1)^{Q_0(y)}$ and $S^\dagger_{B_2}$ do not depend on $x$ and commute with $D_{\rm sw}(x,y)$, so when assembling a full circuit we fold them into the initial preparation.
Only the Boolean switch phase $D_{\rm sw}(x,y)$ depends on $x$, and it touches only columns $0$ through $3$; the values of those eight vertices after $H_{\mathrm{cols}\,0\text{--}3}$ are the new records $r\in\F_2^8$.

In a larger circuit, the control bit $x$ is replaced by the incoming frame polynomial $f_X(R)$ of earlier records; the next lemma states the resulting coherent circuit and its exact frame update.

\begin{lemma}[Coherent $T$ correction]\label{lem:coherent-gadget}
Let earlier records sit on a register $\ket R$, and let $(f_X,f_Z)$ be the incoming Pauli frame: polynomials over $\F_2$ of degree at most $\delta$ in $R$, already including the Bell outcome of the $T$ teleportation.
The input state is
\[
    \sum_{R}\gamma_R\,\ket{R}\otimes T X^{f_X(R)}Z^{f_Z(R)}\ket\psi ,
\]
with the live qubit possibly entangled with a reference.
Then there is a circuit
\begin{align*}
    U &= H_{\mathrm{cols}\,0\text{--}3}\; D_{\rm sw}\,(-1)^{Q_0}\,S^\dagger_{B_2}\; H_{\mathrm{cols}\,1\text{--}4}, \\
    Q_0(y) &= \sum_{k=0}^{3}\bigl(y_{A_k}y_{A_{k+1}} + y_{B_k}y_{B_{k+1}}\bigr), \\
    D_{\rm sw} &= (-1)^{\,f_X(R)\sum_{k\in\{0,2\}}(y_{A_k}+y_{B_k})(y_{A_{k+1}}+y_{B_{k+1}})},
\end{align*}
acting on the earlier records $\ket R$, the live input qubit on $A_0$, a dummy $\ket0$ on $B_0$, and eight fresh qubits initialized in $\ket0$ on columns $1$ through $4$.
Let $r=(r_{A_0},r_{B_0},\dots,r_{A_3},r_{B_3})\in\F_2^{8}$ be the \emph{new records}: the values of columns $0$ to $3$ after the last Hadamards.
The circuit has the following properties.
\begin{enumerate}[label=(\alph*)]
    \item \emph{Diagonal.} The fixed preparation phase $(-1)^{Q_0}S^\dagger_{B_2}$ is independent of $R$, and $D_{\rm sw}$ is a Boolean diagonal phase of degree at most $\delta+2$ touching only $R$ and columns $0$ to $3$.
    \item \emph{Output.} The register $\ket R$ is only read, since $D_{\rm sw}$ is diagonal on it. The new records stay on columns $0$ to $3$, and the output is entangled with $(R,r)$ as
    \[
        \sum_{R}\sum_{r\in\F_2^8} \gamma_R\,\beta_{R,r}\,\ket{R}\ket{r}\otimes X^{f_X'}Z^{f_Z'}\,T\ket\psi\otimes\ket{d(f_X,r)} ,
    \]
    where the branch amplitudes $\beta_{R,r}$ depend only on $(R,r)$ and not on $\ket\psi$.
    In branch $(R,r)$, the live qubit on $A_4$ carries the outgoing Pauli frame
    \[
        f_X' = f_X + a_1 + a_2, \qquad f_Z' = f_Z + c_1 + c_2 + a_1 f_X ,
    \]
    where, writing $J=A$ for $f_X=0$ and $J=B$ for $f_X=1$, the byproducts of the two coherent rail swaps are $(a_1,c_1)=(r_{J_1},r_{A_0})$ and $(a_2,c_2)=(r_{A_3},r_{J_2})$.
    Explicitly,
    \begin{align*}
        f_X' &= f_X + r_{A_1} + r_{A_3} + f_X\,(r_{A_1}+r_{B_1}), \\
        f_Z' &= f_Z + r_{A_0} + r_{A_2} + f_X\,(r_{B_1}+r_{A_2}+r_{B_2}) .
    \end{align*}
    \item \emph{Degree.} As polynomials in $(R,r)$, we have $\deg f_X',\, \deg f_Z' \le \delta+1$.
    \item \emph{Leftovers.} The dummy on $B_4$ ends in the computational basis state $\ket{d(f_X,r)}$ with $d(f_X,r) = r_{B_1}+r_{B_3}+f_X(r_{A_1}+r_{B_1})$, and all relative branch phases (including $e^{-i\pi f_X/4}$) are absorbed into $\beta_{R,r}$, independent of $\ket\psi$.
    \item \emph{Depth.} For any bounded incoming degree $\delta=\mO(1)$, the circuit $U$ has constant depth with fanout (\cref{cor:parallel-phases}); in general, the depth depends only on $\delta$.
\end{enumerate}
\end{lemma}

\begin{proof}
The circuit $U$ is linear and diagonal on $\ket R$, so fix a computational-basis value of the record register $\ket R$ and write $x=f_X(R)\in\{0,1\}$.
Part~(a) follows because $f_X(R)$ has degree at most $\delta$ and multiplies quadratic switch graphs on columns $0$ through $3$.

For~(b), apply the two-hop rule of \cref{app:coherent-rail-swap} (two $X$ readouts with outcomes $s_1,s_2$ along a path give $X^{s_2}Z^{s_1}$).
For $x=0$, the live qubit follows $A_0\to A_1\to A_2\to A_3\to A_4$, missing $S^\dagger$ on $B_2$, and collects $(a_1,c_1)=(r_{A_1},r_{A_0})$ on the first swap and $(a_2,c_2)=(r_{A_3},r_{A_2})$ on the second.
For $x=1$, it follows $A_0\to B_1\to B_2\to A_3\to A_4$, collecting $(a_1,c_1)=(r_{B_1},r_{A_0})$ before $S^\dagger$ at $B_2$ and $(a_2,c_2)=(r_{A_3},r_{B_2})$ afterwards.
Writing $J=A$ for $x=0$ and $J=B$ for $x=1$ gives $(a_1,c_1)=(r_{J_1},r_{A_0})$ and $(a_2,c_2)=(r_{A_3},r_{J_2})$, so $a_1=r_{A_1}+x(r_{A_1}+r_{B_1})$, $c_1=r_{A_0}$, $a_2=r_{A_3}$, and $c_2=r_{A_2}+x(r_{A_2}+r_{B_2})$.
When $x=1$, commuting $X^{a_1}Z^{c_1}$ past $S^\dagger$ adds $Z^{a_1}$ (up to a phase depending only on $a_1$), and $S^{\dagger x}TX^xZ^{f_Z} = e^{-i\pi x/4}X^xZ^{f_Z}T$.
Combining the incoming frame $(x,f_Z)$ with $(a_1,c_1)$, $(a_2,c_2)$, and $Z^{a_1 x}$ (using $x^2=x$, so $a_1x=xr_{B_1}$) yields the stated formulas for $f_X'$ and $f_Z'$, with all commutation signs and $e^{-i\pi x/4}$ depending only on $(R,r)$.

Part~(c) follows immediately because every nonlinear term is $f_X$ times a single record bit $r_v$.
For~(d), the dummy $\ket0$ on $B_0$ follows $B_0\to B_1\to B_2\to B_3\to B_4$ for $x=0$ (receiving $X^{r_{B_1}+r_{B_3}}$ and diagonal $Z$/$S^\dagger$ phases) and $B_0\to A_1\to A_2\to B_3\to B_4$ for $x=1$ (receiving $X^{r_{A_1}+r_{B_3}}$ and diagonal phases), ending in $\ket{d(f_X,r)}$ with all phases absorbed into $\beta_{R,r}$.
For~(e), expanding $D_{\rm sw}$ into monomials gives commuting $C_kZ$ gates of degree at most $\delta+2$; each such gate has depth depending only on $\delta$, so \cref{cor:parallel-phases} runs all of them in parallel in depth depending only on $\delta$ (constant for $\delta=\mO(1)$).
\end{proof}

Both the branch amplitudes $\beta_{R,r}$ and the dummy bit $d(f_X,r)$ depend only on $(R,r)$ and never on $\ket\psi$; they stay behind in the auxiliary state and are uncomputed at the end to yield a clean circuit (\cref{cor:main-from-hd}).

\subsection{From gadgets to the whole circuit}\label{sec:compose}\label{sec:hd-layers}
We now assemble the coherent $T$-correction gadgets across an entire Clifford+$T$ circuit of $T$-depth $d$, rewriting the circuit into the form
\[
    F_{\rm out}\; \bigl(H_{y_d} D_d\bigr)\cdots\bigl(H_{y_2} D_2\bigr)\bigl(H_{y_1} D_1\bigr)\; V_{\rm prep}\,\ket\psi\ket0 \;=\; U\ket\psi\otimes\ket\eta ,
\]
where $V_{\rm prep}$ is a single constant-depth preparation circuit (combining the parallel gate-teleportation circuit $V_{\rm tel}$ with the input-independent parts of every gadget), $D_j$ is the Boolean switch diagonal for $T$ layer $j$ acting on its gadget register $y_j$, and $F_{\rm out}$ is the final frame correction: the Pauli controlled by the final frame.
The auxiliary state $\ket\eta$ holds the records, leftover dummies, and record-only branch phases; it is independent of $\ket\psi$, so the data exits as $U\ket\psi$, and $\ket\eta$ is later uncomputed to obtain a clean circuit (\cref{cor:main-from-hd}).

\paragraph{Composing gadgets across a $T$ layer.}
A layer of $T$ gates uses one gadget per $T$ gate, on disjoint vertices.
Every piece of every gadget is a Hadamard or diagonal, so the gadgets together form one big graph operation.
Gadget $i$ switches on its own bit $f_{X,i}(R)$, the $X$ component of the incoming frame of its qubit (\cref{lem:coherent-gadget}).
Collecting all fixed preparation phases $(-1)^{Q_0}S^\dagger_{B_2}$ with the initial Hadamards, the $R$-dependent part of the layer is a single Boolean diagonal
\[
    D_j = \prod_i D_{\rm sw}\bigl(f_{X,i}(R), y^{(i)}\bigr),
\]
followed by the readout Hadamards $H_{y_j}$ on columns $0$ through $3$ of every gadget in layer $j$.

Let $T_j$ be the $j$-th layer of $T$ gates; it is applied by gate teleportation in $V_{\rm tel}$, not by the gadgets.
The state that enters the gadgets is a superposition over the record register,
\[
    \sum_R\gamma_R\,\ket R\otimes T_j\,X^{f_X(R)}Z^{f_Z(R)}\ket{\phi},
\]
where $\ket\phi$ is the logical state entering layer $j$ (possibly entangled with a reference) and each branch $R$ carries its own Pauli frame (including the Bell outcomes of the $T$ teleportation).
The gadgets append their new records $r_j$ to the register, growing it to $R'=(R,r_j)$, and \cref{lem:coherent-gadget}(b) yields
\[
    \sum_{R'}\gamma'_{R'}\,\ket{R'}\otimes X^{f'_X(R')}Z^{f'_Z(R')}\,T_j\ket{\phi}\otimes\ket{d_j(R')} ,
\]
where $\ket{d_j(R')}$ collects the decoupled column-$4$ leftover dummies of \cref{lem:coherent-gadget}(d), and neither $\gamma'_{R'}$ nor $\ket{d_j(R')}$ depends on $\ket\phi$.
The gadgets thus commute the Pauli frame past $T_j$ while keeping it a Pauli, with the outgoing frame $(f'_X,f'_Z)$ depending on both the previous record $R$ and the new records $r_j$.
Because the next $T$ layer switches on $f'_X(R')$, every subsequent layer can end up depending on records from every earlier layer.

\begin{figure}[p]
\centering
\begin{minipage}{\textwidth}\small\textbf{(a)}\end{minipage}\par
\begin{tikzpicture}[x=1cm,y=1cm]
  \tikzset{lgate/.style={bigbox, minimum width=10mm, minimum height=7mm, font=\small},
           tgate/.style={gate, draw=qpink, fill=qpinklight, font=\small},
           dblk/.style={draw=qpink, fill=qpinklight, line width=0.9pt, rounded corners=4pt, minimum width=12mm, minimum height=8mm, font=\small},
           note/.style={font=\scriptsize, text=qnavy, align=center}}
  \begin{scope}[x=0.72cm, rotate=-90]
\draw[wire] (0,-1.4) -- (0,-0.35);
  \node[lbl, left] at (0,-1.4) {$\ket\psi$};
\draw[wire] (0,0.35) -- (0,1.0) arc[start angle=180, end angle=0, radius=0.4];
  \draw[awire] (0.8,1.0) -- (0.8,-0.9) arc[start angle=180, end angle=360, radius=0.5] -- (1.8,-0.35);
\draw[wire] (1.8,0.35) -- (1.8,1.2);
  \draw[wire] (1.8,2.0) -- (1.8,2.2) arc[start angle=180, end angle=0, radius=0.4];
  \draw[awire] (2.6,2.2) -- (2.6,-0.9) arc[start angle=180, end angle=360, radius=0.5] -- (3.6,-0.35);
\draw[wire] (3.6,0.35) -- (3.6,1.0) arc[start angle=180, end angle=0, radius=0.4];
  \draw[awire] (4.4,1.0) -- (4.4,-0.9) arc[start angle=180, end angle=360, radius=0.5] -- (5.4,-0.35);
\draw[wire] (5.4,0.35) -- (5.4,3.0);
  \draw[wire] (5.4,3.8) -- (5.4,4.0) arc[start angle=180, end angle=0, radius=0.4];
  \draw[awire] (6.2,4.0) -- (6.2,-0.9) arc[start angle=180, end angle=360, radius=0.5] -- (7.2,-0.35);
\draw[wire] (7.2,0.35) -- (7.2,4.9);
  \node[lbl, right, align=left] at (7.2,4.9) {$X^{f_X}Z^{f_Z}\,U\ket\psi$\\[-1pt]{\scriptsize before $F_{\rm out}$}};
\node[lgate] at (0,0) {$C_1$};
  \node[tgate] at (1.8,0) {$T$};
  \node[lgate] at (3.6,0) {$C_2$};
  \node[tgate] at (5.4,0) {$T$};
  \node[lgate] at (7.2,0) {$C_3$};
  \node[note, anchor=north] at (7.75,0) {one layer: all gates ($V_{\rm tel}$)};
\foreach \x/\y/\k in {0.4/1.4/1, 2.2/2.6/2, 4.0/1.4/3, 5.8/4.4/4} {
    \node[circle, fill=qpink, inner sep=0pt, minimum size=4.5pt] at (\x,\y) {};
    \node[font=\scriptsize, text=qpink!80!black, anchor=west] at (\x,\y) {\,$b_{\k}$};
  }
\node[dblk] (d1) at (1.8,1.6) {$HD_1H$};
  \node[dblk] (d2) at (5.4,3.4) {$HD_2H$};
  \draw[qnavy, line width=0.8pt, -{Stealth[length=2mm]}]
    ($(d1.south)+(0,0.25)$) .. controls (3.3,1.85) and (3.9,3.10) .. (d2.north)
    node[pos=0.58, right=3pt, note] {records};
\node[note, anchor=north, text=qblue!70!qnavy] at (2.6,0.55) {back to the start};
  \end{scope}
\end{tikzpicture}
 \par\bigskip
\begin{minipage}{\textwidth}\small\textbf{(b)}\end{minipage}\par
\begin{tikzpicture}[x=1cm,y=1cm]
  \tikzset{
    dbox/.style={draw=qpink, fill=qpinklight, line width=0.9pt, rounded corners=4pt, minimum width=12mm, font=\small, align=center},
    hg/.style={gate, minimum width=6mm, minimum height=5.5mm, font=\small},
  }
  \def\yd{0.9}
\draw[wire] (0,\yd) -- (12.2,\yd);
  \node[lbl, left] at (0,\yd) {$\ket\psi$};
  \draw[wire] (1.5,0) -- (12.2,0);
  \foreach \y/\lab in {-0.9/{$y_1$}, -1.8/{$y_2$}, -2.7/{$y_3$}} {
    \draw[wire] (1.6,\y) -- (12.2,\y);
    \node[lbl, left] at (1.6,\y) {\lab};
  }
\node[gate, fill=qblue!12, minimum width=13mm, minimum height=17mm, font=\small, align=center] (vt) at (0.85,0.45) {$V_{\rm tel}$};
  \node[lbl, above] at (1.85,0.0) {\scriptsize $b$};
\foreach \y in {-0.9,-1.8,-2.7} \node[hg] at (2.3,\y) {$H$};
  \node[font=\scriptsize, text=qnavy, align=center] at (2.3,-3.45) {prepare\\[-2pt](fresh)};
\node[dbox, minimum height=15mm] at (3.7,-0.45) {$D_1$\\[-1pt]\scriptsize deg $3$};
  \node[hg] at (4.85,-0.9) {$H$};
\node[dbox, minimum height=24mm] at (6.2,-0.9) {$D_2$\\[-1pt]\scriptsize deg $\le4$};
  \node[hg] at (7.35,-1.8) {$H$};
\node[dbox, minimum height=33mm] at (8.7,-1.35) {$D_3$\\[-1pt]\scriptsize deg $\le5$};
  \node[hg] at (9.85,-2.7) {$H$};
\node[gate, draw=qred, text=qred, minimum width=12mm, font=\small] (co) at (11.1,\yd) {$F_{\rm out}$};
  \draw[qnavy, line width=0.8pt] (11.1,-2.7) -- (co.south);
  \foreach \y in {0,-0.9,-1.8,-2.7} \node[ctrl] at (11.1,\y) {};
\node[lbl, right] at (12.2,\yd) {$U\ket\psi$};
  \foreach \y/\r in {0/{$b$}, -0.9/{$r_1$}, -1.8/{$r_2$}, -2.7/{$r_3$}} \node[lbl, right] at (12.2,\y) {\r};
  \draw[decorate, decoration={brace, amplitude=4pt}, qnavy] (12.75,0.15) -- (12.75,-2.85)
    node[midway, right=5pt, font=\small, text=qnavy] {$\ket\eta$};
\foreach \x/\t in {3.7/{layer 1}, 6.2/{layer 2}, 8.7/{layer 3}} \node[font=\scriptsize, text=qnavy] at (\x,1.45) {\t};
\end{tikzpicture}
 \caption{The compiled circuit, in two views; time flows to the right.
All gates, Cliffords $C_j$ and $T$ gates (pink), are gate-teleported at once in $V_{\rm tel}$; nothing is measured, and every Bell measurement leaves a record on its wires.
The correction blocks run one after the other, because $D_{j+1}$ reads the records of the earlier layers.
(a)~Where the state goes, in the back-in-time picture of \cref{fig:flatten} (shown for two $T$ layers). All gates sit in one layer on the left. Caps are coherent Bell measurements, each leaving a raw Bell record $b_k$ (pink dot); cups (light blue) are Bell pairs. After each $T$ gate the state passes through its correction gadget, then through a cap and a cup back to the start, into the next gate (because column~$4$ carries only fixed straight edges, the caps $b_2,b_4$ commute to the start inside $V_{\rm prep}$ before $D_1,D_2$ act). The output still carries the final frame $X^{f_X}Z^{f_Z}$.
(b)~Schematic time order of the compiled blocks (shown for three $T$ layers). The input $\ket\psi$ enters $V_{\rm tel}$, which leaves the raw Bell records $b$; together with the preparation $H$ gates on the fresh vertices of $y_j$ (and the fixed straight edges, $T$-Choi ports on $A_0$, and $S^\dagger$ gates), this forms $V_{\rm prep}$. Diagonal $D_j$ acts on the gadget register $y_j$ (columns $0$ through $3$), controlled by $b$ and all earlier records $r_1,\dots,r_{j-1}$, forming a staircase of growing degree; the readout Hadamards after $D_j$ turn $y_j$ into the records $r_j$. The final correction $F_{\rm out}$, controlled by all records, removes the final frame so the data leave as $U\ket\psi$ and the records form $\ket\eta$.}
\label{fig:compiled}
\end{figure}
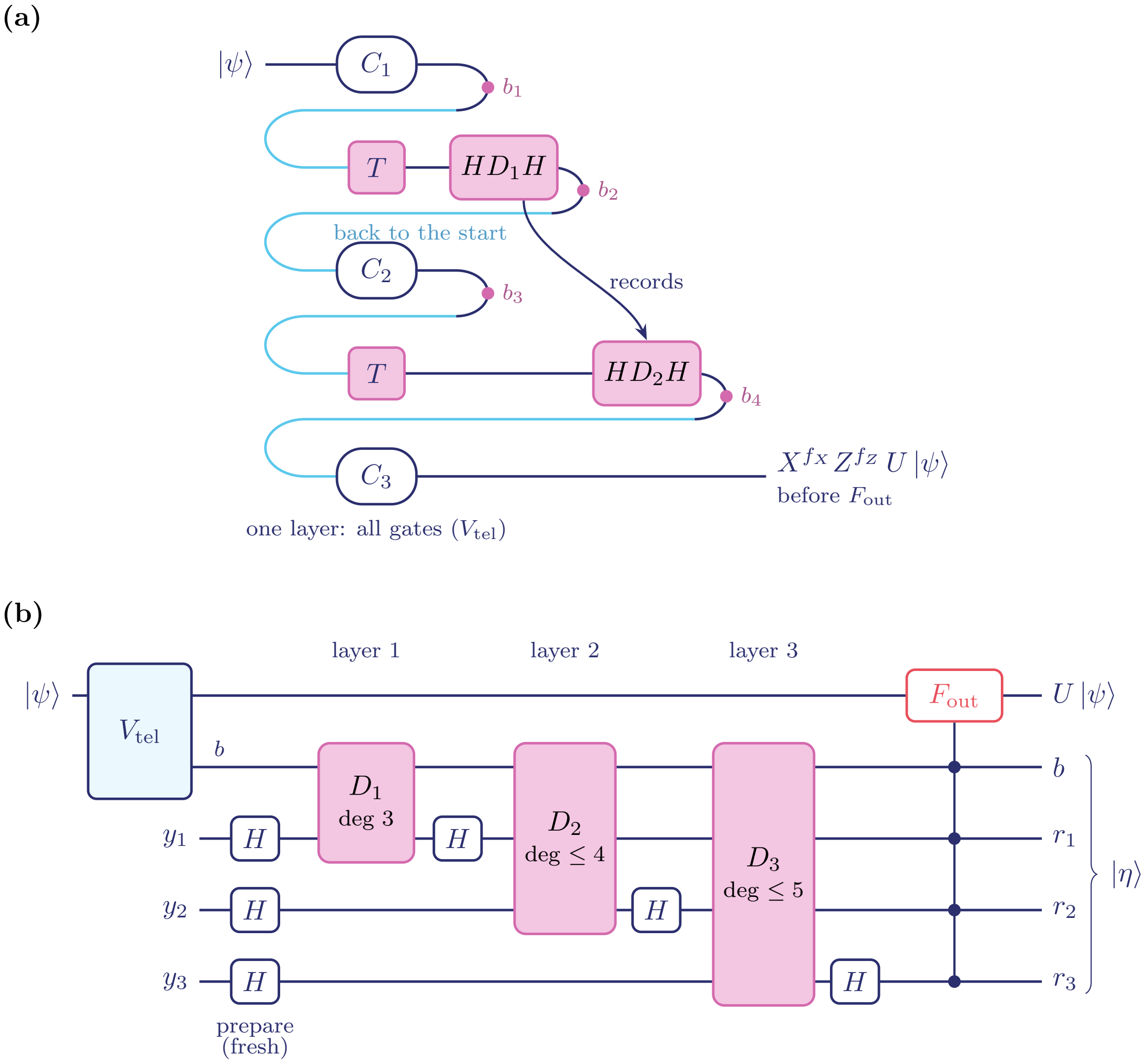

\paragraph{Parallelizing all gates and preparations in $V_{\rm prep}$.}
Gate teleportation flattens the whole circuit, Cliffords and $T$ gates alike (\cref{sec:flatten}).
Every gate is stored in its own Choi state, prepared at the start, and consecutive gates are joined by Bell connections, which teleport the state back in time.
The only new piece is the correction gadget, sitting between the output of each $T$-Choi state and the next Bell connection (\cref{fig:compiled}a).
The live state enters the gadget at vertex $A_0$ (the output of the $T$-Choi state) and leaves at vertex $A_4$ of column $4$.
That output vertex is Bell-connected to the Choi state of the next gate, so the state teleports back in time into the rest of the circuit.
Crucially, this Bell connection can also be made at the start: column $4$ carries only the fixed straight edges to column $3$, which do not depend on any record.
Likewise, for every gadget, the fresh-vertex Hadamards $H_{\mathrm{cols}\,1\text{--}4}$, all fixed straight edges $(-1)^{Q_0}$, and $S^\dagger_{B_2}$ act independently of all records and commute past earlier blocks to the start.
Collecting $V_{\rm tel}$ together with all of these fixed gadget preparations forms one constant-depth circuit $V_{\rm prep}$, leaving only the Boolean switch diagonals $D_j$ and their readout Hadamards $H_{y_j}$ (on columns $0$ through $3$) to act afterwards (\cref{fig:compiled}).

\paragraph{Sequential blocks and degree growth.}
Why can we not simply merge all the diagonals $D_1,\dots,D_d$ into one giant phase?
Each block $D_{j+1}$ switches on the Pauli frame produced by layer $j$, which depends on the gadget records $r_j$; those records appear in the computational basis only after the readout Hadamards $H_{y_j}$.
Those intervening Hadamards prevent us from combining the diagonals directly, so the blocks must run one after another (mirroring the role of Hadamards as the parallelization barrier in phase-polynomial compilation~\cite{amm14} and hypergraph-state MBQC~\cite{ggm19}).

If we keep expressing every Pauli frame all the way back in terms of the raw records, the complexity also snowballs from layer to layer.
Before the first $T$ layer the frame is linear in the raw Bell teleportation records $b$ (\cref{sec:flatten}), so $D_1$ consists of degree-$3$ ($CCZ$) gates.
Each subsequent $T$ layer multiplies its incoming frame by new record bits (\cref{lem:coherent-gadget}(c)), raising the frame degree by at most one at each step: by layer $j$, the incoming frame has degree at most $j$, and $D_j$ has degree at most $j+2$.
Because a degree-$k$ phase on $m$ record wires can expand into $\mO(m^k)$ monomials, parallelizing this staircase directly via \cref{cor:parallel-phases} gives width $m^{\mO(d)}$ in the $T$-depth $d$. This does not solve the problem. The $d$ diagonals are still separated by Hadamard layers, so the depth is still $\mO(d)$. And for circuits of bounded spread and small $d$, the width $m^{\mO(d)}$ is already above our target $\poly(n)\,2^{\mO(d^2)}$.
\Cref{fig:compiled}b shows this staircase at gate level: $D_j$ acts on the gadget register $y_j$, controlled by $b$ and all earlier records $r_1,\dots,r_{j-1}$, with both support and degree growing at every step.

\subsection{Adding the Pauli frame labels}\label{sec:relay}
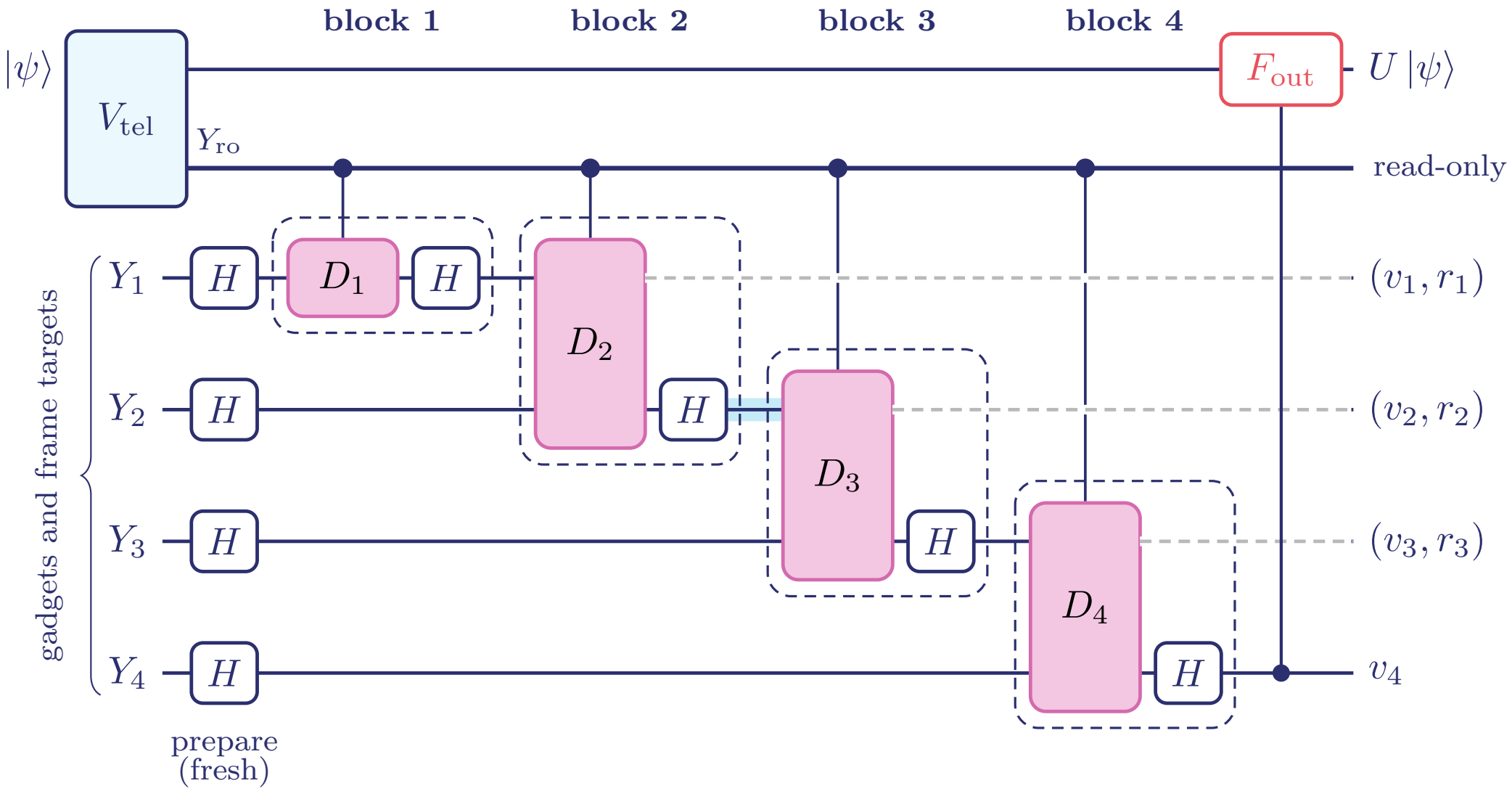
\begin{figure}[tbp]
\centering
\begin{tikzpicture}[x=0.94cm,y=1cm]
  \tikzset{
    dbox/.style={draw=qpink, fill=qpinklight, line width=0.9pt, rounded corners=4pt, minimum width=10mm, font=\small, align=center},
    hg/.style={gate, minimum width=6mm, minimum height=5.5mm, font=\small},
    blk/.style={draw=qnavy, densely dashed, line width=0.6pt, rounded corners=6pt},
    idle/.style={draw=gray!55, densely dashed, line width=0.9pt},
    ovl/.style={qblue, opacity=0.35, line width=6pt, line cap=round},
    note/.style={font=\scriptsize, text=qnavy, align=left},
  }
  \def\dy{1.2}
\def\ydat{1.9}
  \draw[wire] (-0.9,\ydat) -- (11.55,\ydat);
  \node[lbl, left] at (-0.9,\ydat) {$\ket\psi$};
  \draw[wire, line width=1.2pt] (0.15,1.0) -- (11.55,1.0);
  \node[gate, fill=qblue!12, minimum width=11mm, minimum height=16mm, font=\small] (vt) at (-0.35,1.45) {$V_{\rm tel}$};
  \node[font=\scriptsize, text=qnavy, anchor=south] at (0.55,1.0) {$Y_{\rm ro}$};
  \foreach \j in {1,...,4} {
    \draw[wire] (0,{-(\j-1)*\dy}) -- (11.55,{-(\j-1)*\dy});
    \node[lbl, left] at (0,{-(\j-1)*\dy}) {$Y_{\j}$};
    \node[hg] at (0.60,{-(\j-1)*\dy}) {$H$};
  }
  \node[note, anchor=north, align=center] at (0.60,{-3*\dy-0.45}) {prepare\\[-2pt](fresh)};
\draw[decorate, decoration={brace, amplitude=5pt, mirror}, qnavy] (-0.6,0.2) -- (-0.6,{-3*\dy-0.2})
    node[midway, left=6pt, rotate=90, anchor=south, font=\scriptsize, text=qnavy] {gadgets and frame targets};
\foreach \j/\X in {1/1.75, 2/4.15, 3/6.55, 4/8.95} {
    \pgfmathsetmacro{\ybot}{-(\j-1)*\dy}
    \ifnum\j=1
      \node[dbox, minimum height=7mm] (d\j) at (\X,0) {$D_{1}$};
      \pgfmathsetmacro{\ytop}{0}
    \else
      \pgfmathsetmacro{\ytop}{-(\j-2)*\dy}
      \node[dbox, minimum height={(\dy+0.7)*1cm}] (d\j) at (\X,{(\ytop+\ybot)/2}) {$D_{\j}$};
    \fi
    \node[hg] (h\j) at (\X+1.0,\ybot) {$H$};
\node[ctrl, minimum size=5pt] at (\X,1.0) {};
    \draw[qnavy, line width=0.7pt] (\X,1.0) -- (d\j.north);
\draw[blk] (\X-0.68,{\ytop+0.55}) rectangle (\X+1.45,{\ybot-0.5});
    \node[font=\scriptsize\bfseries, text=qnavy] at (\X+0.38,2.35) {block \j};
  }
\foreach \j/\x in {1/4.68, 2/7.08, 3/9.48} {
    \draw[white, line width=2.5pt] (\x,{-(\j-1)*\dy}) -- (11.53,{-(\j-1)*\dy});
    \draw[idle] (\x,{-(\j-1)*\dy}) -- (11.55,{-(\j-1)*\dy});
  }
\begin{scope}[on background layer]
    \draw[ovl] (5.50,-\dy) -- (6.00,-\dy);
  \end{scope}
\node[gate, draw=qred, text=qred, minimum width=11mm, font=\small] (co) at (10.85,\ydat) {$F_{\rm out}$};
  \draw[qnavy, line width=0.8pt] (10.85,{-3*\dy}) -- (co.south);
  \node[ctrl] at (10.85,{-3*\dy}) {};
  \node[lbl, right] at (11.55,\ydat) {$U\ket\psi$};
\foreach \j in {1,2,3} \node[lbl, right] at (11.55,{-(\j-1)*\dy}) {$(v_{\j},r_{\j})$};
  \node[lbl, right] at (11.55,{-3*\dy}) {$v_4$};
  \node[note, anchor=west] at (11.60,1.0) {read-only};
\end{tikzpicture}
 \caption{The relayed circuit broken into adjacent blocks (here for $d=3$ layers of $T$ gates plus a final frame-writing block $j=4$). Time flows right.
The native wires $Y_{\rm ro}$ (top) hold the precomputed shifts $s_j$ and are read-only.
Each adaptive register $Y_j=(y_j,t_j)$ holds columns $0\text{--}3$ of the gadgets in $T$ layer $j$ together with the $2n$ incoming-frame targets $t_j$ (its fresh vertices and targets are prepared by $H$ inside $V_{\rm prep}$, alongside the fixed straight edges and $S^\dagger$).
After $D_j$ and the readout Hadamards $H_{Y_j}$, the register $Y_j$ holds $(v_j,r_j)$, is read by $D_{j+1}$, and is never touched again (dashed gray); the final register $Y_4=t_4$ holds only the final frame $v_4$.
Thus $D_j$ acts only on $Y_{j-1}$, $Y_j$, and $Y_{\rm ro}$: consecutive diagonals meet only on $Y_{j-1}$ (highlighted for $j=3$), with incidence $a_0=\mO(\ell)$, while diagonals two or more blocks apart share only $Y_{\rm ro}$.
At the end, $F_{\rm out}$ reads $v_4$ directly from $Y_4$ to remove the final Pauli frame.}
\label{fig:blocks}
\end{figure}

In the staircase of \cref{fig:compiled}b, $D_j$ reads the records of \emph{all} earlier layers because each Pauli frame is repeatedly expanded back to the raw records, causing both support and degree to compound.
We break this chain by letting each block $j$ write its \emph{incoming} Pauli frame $v_j$ onto $2n$ fresh target wires $t_j$.
After the readout Hadamards on block $j$, both $v_j$ and the new gadget records $r_j$ sit ready in the computational basis, so block $j+1$ can compute the outgoing frame $f_j(v_j,r_j)$ on the fly without looking further back (\cref{fig:blocks}).
This achieves two things: every diagonal has degree at most $4$, and every block reads only the block immediately before it.
What it does not bound is how many wires of block $j-1$ a gadget in block $j$ reads; that is governed by the spread $\ell$ of the intervening Clifford layers (\cref{def:spread}), which enters the width bound of \cref{sec:counting}.
Bounded-arity Clifford layers of depth $b$ have $\ell\le2^{\mO(b)}$, while dense Cliffords can have $\ell$ up to $2n$.

\paragraph{Native and gadget records.}
Two kinds of records already appear in the circuit.
\begin{itemize}
    \item \emph{Native shifts} $s_j\in\F_2^{2n}$: the Pauli frame contributed to layer $j$ by the raw Bell outcomes $b$ from $V_{\rm tel}$ (through $C_j$ and the $T$-Choi states, and similarly $s_{d+1}$ for a trailing Clifford $C_{d+1}$). Since each bit $s_{j,i}$ is a parity of raw Bell outcomes in $b$, we precompute all $s_1,\dots,s_{d+1}$ in constant depth with fanout (\cref{rem:fanout-parity}) inside $V_{\rm prep}$, putting each bit $s_{j,i}$ on its own read-only wire in the register $Y_{\rm ro}$.
    \item \emph{Gadget records} $r_j\in\F_2^{8\tau_j}$: the values of columns $0$ through $3$ of the $\tau_j$ gadgets of layer $j$, after the readout Hadamards $H_{y_j}$.
\end{itemize}
In the unrolled staircase of \cref{sec:compose}, $D_j$ depends on all earlier records $s_1,\dots,s_j$ and $r_1,\dots,r_{j-1}$.

\paragraph{Incoming labels and outgoing frames.}
To localize dependencies to adjacent blocks, we distinguish the Pauli frame at two points of layer $j$.
\begin{itemize}
    \item The \emph{incoming label} $v_j=(v_j^X,v_j^Z)\in\F_2^{2n}$ is the Pauli frame entering the $T$ gates of layer $j$; the gadgets of layer $j$ switch on $v_j^X$. It equals the previous outgoing frame conjugated through the Clifford part $C_j$, plus the native shift:
    \[
        v_1 = s_1, \qquad v_j = s_j + M_j\,f_{j-1},
    \]
    where $M_j\in\F_2^{2n\times 2n}$ is the symplectic frame map of $C_j$ (\cref{def:spread}).
    \item The \emph{outgoing frame} $f_j=(f_j^X,f_j^Z)\in\F_2^{2n}$ is the Pauli frame leaving the gadgets of layer $j$. By \cref{lem:coherent-gadget}(b), on a qubit with a $T$ gate (whose gadget records are $r_{A_0},\dots,r_{B_3}$),
    \[
        f_j^X = v_j^X + r_{A_1} + r_{A_3} + v_j^X(r_{A_1}+r_{B_1}), \qquad
        f_j^Z = v_j^Z + r_{A_0} + r_{A_2} + v_j^X(r_{B_1}+r_{A_2}+r_{B_2}) ,
    \]
    and on a qubit without a $T$ gate, $f_j=v_j$. Thus $f_j=f(v_j,r_j)$ has degree at most $2$ in $(v_j,r_j)$.
\end{itemize}
(In the notation of \cref{lem:coherent-gadget}, $v_j$ is $(f_X,f_Z)$ and $f_j$ is $(f_X',f_Z')$.)
Block $j$ evaluates the polynomial $v_j = s_j + M_j f_{j-1}(v_{j-1},r_{j-1})$ from the already-readout wires of $(Y_{\rm ro}, Y_{j-1})$ and writes its value onto fresh targets $t_j$ to summarize everything earlier.
While $D_j$ acts, $t_j$ is still in $\ket{+}$; after $H_{Y_j}$, the wires of $t_j$ hold the stored bit string $v_j$ for block $j+1$.
(Block $j$ cannot write $f_j$ directly because $r_j$ appears only after $H_{y_j}$, so block $j+1$ computes $f_j(v_j,r_j)$ on the fly from $(v_j,r_j)$.)

\paragraph{Writing frame labels into fresh registers.}
Sandwiched between Hadamards, a phase $(-1)^{v\cdot t}$ acts as $X^v$ on a fresh register $t$, copying the bit string $v$ into the computational basis:
\[
    H\,(-1)^{v\cdot t}\,H\ket{0} = \ket{v} .
\]
We give each block $j$ a register $t_j$ of $2n$ fresh target wires (one $X$ bit and one $Z$ bit per data qubit, prepared in $\ket+$ inside $V_{\rm prep}$), and let $Y_j = (y_j, t_j)$, where $y_j$ holds columns $0$ through $3$ of the $\tau_j$ gadgets in layer $j$.
Because $V_{\rm prep}$ already includes all fixed straight edges $(-1)^{Q_0}$ and $S^\dagger_{B_2}$ gates (using $S_{B_2}$ in place of $S^\dagger_{B_2}$ for any $T^\dagger$ gate, since $S^x T^\dagger X^x Z^z = e^{i\pi x/4}\,X^x Z^z T^\dagger$ and $S X S^\dagger \propto XZ$ produces the same binary Pauli-frame update), as well as the Bell connections from column $4$, the block-$j$ diagonal is the purely Boolean phase
\[
    D_j = (-1)^{\,v_j^X\cdot G_j(y_j)\;+\;v_j\cdot t_j},
    \qquad
    v_j = s_j + M_j f_{j-1}(v_{j-1},r_{j-1}) ,
\]
where $G_j$ collects the switch graphs of layer $j$ (\cref{sec:coherent}).
Thus $D_j$ does two jobs at once: the first term switches the gadgets on $v_j^X$, while the second encodes $v_j$ into the phase of $t_j$ so that the readout Hadamards $H_{Y_j}$ leave both $r_j$ and $v_j$ ready in the computational basis for the next block.
Because $v_j$ is at most quadratic in the previous block's records and $G_j$ is quadratic in $y_j$, every diagonal $D_j$ has degree at most $4$ and touches only $Y_{\rm ro}$, $Y_{j-1}$, and $Y_j$ (\cref{fig:blocks}).
After the last $T$ layer (and any trailing Clifford $C_{d+1}$), one final block $j=d+1$ with no gadgets simply writes the final Pauli frame $v_{d+1}$ onto $t_{d+1}$ via $(-1)^{v_{d+1}\cdot t_{d+1}}$ and $H_{t_{d+1}}$; the final correction $F_{\rm out}$ then reads $v_{d+1}$ directly off $t_{d+1}$ in depth $2$ (one $\CNOT$ and one $CZ$ per data qubit, controlled on its $X$ and $Z$ bits in $t_{d+1}$).

\paragraph{Spread and incidence.}
While frame labels freeze the phase degree at $4$, the number of wires connecting adjacent blocks is governed by the spread $\ell$ of the intervening Clifford layers (\cref{def:spread}): the maximum row or column weight of each symplectic map $M_j$ (for instance, a single $\CNOT$ maps $X_1\mapsto X_1X_2$ and $Z_2\mapsto Z_1Z_2$, giving $\ell=2$; a bounded-arity Clifford circuit of depth $b$ has $\ell\le 2^{\mO(b)}$ by its light cone, and $\ell\le 2n$ always).
The spread enters $D_j$ in two ways:
\begin{itemize}
    \item \emph{Rows.} Each label bit $v_{j,i}=s_{j,i}+\sum_{k:(M_j)_{ik}=1}f_{j-1,k}$ sums $s_{j,i}$ and at most $\ell$ frame bits, each with at most $6$ monomials, so $v_{j,i}$ has $\mO(\ell)$ monomials. Each wire of $Y_j$ (whether a target $t_{j,i}$ or a gadget vertex in $G_j$) therefore appears in $\mO(\ell)$ monomials of $D_j$.
    \item \emph{Columns.} Each wire of $Y_{j-1}$ belongs to a single qubit of layer $j-1$ and enters its outgoing frame bits $f_{j-1,k}$ in $\mO(1)$ monomials; by column weight at most $\ell$ of $M_j$, those feed into at most $2\ell$ label bits of $v_j$, each multiplying one target and at most one $8$-edge switch graph. Each wire of $Y_{j-1}$ therefore appears in $\mO(\ell)$ monomials of $D_j$.
\end{itemize}
Following \cref{def:hd-chain} in \cref{sec:counting}, define the \emph{incidence} $a$ between adjacent blocks as the maximum number of monomials in block $j-1$ (or block $j+1$) that share a wire of $Y_{j-1}$ (or $Y_j$) with a given monomial of block $j$.
Because every monomial of $D_j$ touches at most two wires of $Y_{j-1}$ and at most two wires of $Y_j$, and each wire of $Y_{j-1}$ or $Y_j$ is touched by $\mO(\ell)$ monomials on either side, the relayed chain has incidence $a_0 = \mO(\ell)$.
\Cref{sec:counting} tracks $a$ through each merge pass, which is how $\ell$ enters the final width bound.

Collecting the construction above yields the relayed Hadamard--diagonal form used in \cref{sec:counting}.

\begin{lemma}[Hadamard--diagonal form with frame labels]\label{lem:relayed}
Let $U = C_{d+1} T_d C_d \cdots T_1 C_1$ be a Clifford+$T$ circuit on $n$ qubits with $T$-depth $d$, where each $T_j$ is a layer of $\tau_j$ gates from $\{T,T^\dagger\}$ and each $C_j$ is an $n$-qubit Clifford unitary with symplectic frame map $M_j := M_{C_j}$ (\cref{def:spread}).
Set $\tau = \sum_{j=1}^d \tau_j$, and let $\ell \le 2n$ bound the row and column weights of every $M_j$.
Then
\[
    F_{\rm out}\;H_{Y_{m}}D_{m}\cdots H_{Y_2}D_2\,H_{Y_1}D_1\;V_{\rm prep}\,\ket\psi\ket0 \;=\; U\ket\psi\otimes\ket\eta ,
\]
with an auxiliary state $\ket\eta$ independent of $\ket\psi$, and with the following properties.
\begin{enumerate}[label=(\alph*)]
    \item \emph{Blocks.} There are $m=d+1$ blocks: one per $T$ layer and a final block $j=d+1$ ($\tau_{d+1}=0$) that only writes the last frame $v_{d+1}$.
    \item \emph{Adjacent use.} Each diagonal $D_j$ acts only on read-only native wires $Y_{\rm ro}$ (holding the precomputed shifts $s_j$), on $Y_{j-1}$ after $H_{Y_{j-1}}$, and on $Y_j$. Diagonals two or more blocks apart share only $Y_{\rm ro}$.
    \item \emph{Degree.} Every $D_j$ is a Boolean phase of degree at most $4$ (and at most $3$ for $j=d+1$).
    \item \emph{Registers.} The register sizes are $|Y_j|=8\,\tau_j+2n$ for $j\le d$ (the eight vertices in columns $0\text{--}3$ of each $T$ gadget plus $2n$ label targets) and $|Y_{d+1}|=2n$. The remaining $2\tau$ column-$4$ vertices (live outputs Bell-connected inside $V_{\rm prep}$ and leftover dummies) sit outside the chain registers.
    \item \emph{Terms.} Each diagonal $D_j$ has $\mO(\ell\,(\tau_j+n))$ monomials, for $L_0 = \mO(\ell\,(\tau+n(d+1)))$ monomials in total.
    \item \emph{Width.} The chain blocks use $\sum_j|Y_j| = 8\tau+2n(d+1)$ register wires, $2\tau$ column-$4$ wires, and at most $5L_0 = \mO(\ell\,(\tau+n(d+1)))$ clean auxiliary qubits for \cref{cor:parallel-phases} (at most $4L_0$ fanout copies plus at most $L_0$ internal scratch qubits for degree-$4$ $C_4Z$ gates). Preparing each intervening Clifford layer as a single $2n$-qubit Choi state (locally Clifford-equivalent to a graph state~\cite{ddm03,vdn}) together with the $T$-Choi states and the native shift parities $s_1,\dots,s_{d+1}$ in $V_{\rm prep}$ uses $\mO(n^2(d+1))$ wires; in total, the circuit has width $\mO(n^2(d+1))$.
    \item \emph{Depth.} The circuits $V_{\rm prep}$ (gate teleportation, native shift parities, and fixed gadget preparations), $F_{\rm out}$, and each block $H_{Y_j}D_j$ (\cref{cor:parallel-phases}) all have constant depth with fanout. The total depth is $\mO(d+1)$.
    \item \emph{Incidence.} Each wire of $Y_j$ is touched by $\mO(\ell)$ monomials in $D_j$ and in $D_{j+1}$, so the incidence is $a_0=\mO(\ell)$. When $\ell=\mO(1)$ (for example, when every clock layer is its own block), $a_0=\mO(1)$.
\end{enumerate}
\end{lemma}

\begin{proof}
\emph{The identity.} Write $\ket{\phi_j}=C_jT_{j-1}C_{j-1}\cdots T_1C_1\ket\psi$ for the ideal state just before the $T$ gates of layer $j$, and let $R_j$ collect all records made before block $j$: the raw Bell outcomes $b$, and the contents $(v_i,r_i)$ of $Y_i$ for $i<j$.
We show by induction on $j$ that after $V_{\rm prep}$ and the first $j-1$ blocks the state is
\[
    \sum_{R_j}\gamma_{R_j}\,\ket{R_j}\otimes T_j\,X^{v_j^X}Z^{v_j^Z}\ket{\phi_j},
    \qquad v_1=s_1,\quad v_j=s_j+M_jf_{j-1}(v_{j-1},r_{j-1}),
\]
together with the untouched fresh wires of the later blocks, where the amplitudes $\gamma_{R_j}$ do not depend on $\ket\psi$, and where every $Y_i$ with $i<j$ holds $(v_i,r_i)$ in the computational basis.
For $j=1$ this is gate teleportation (\cref{lem:gate-teleport,sec:flatten}): $V_{\rm tel}$ inside $V_{\rm prep}$ applies every $C_j$ and $T_j$ at once, the amplitudes are uniform, and the frame in front of $T_1$ is the parity $s_1$ of raw Bell outcomes.

For the step, assume the claim for $j$. The first factor $(-1)^{v_j^X\cdot G_j(y_j)}$ of $D_j$ is the product of the switch diagonals $D_{\rm sw}$ of the gadgets of layer $j$, each switching on the bit of $v_j^X$ of its own qubit (\cref{sec:compose}). The fixed parts of the gadgets are already in $V_{\rm prep}$.
The polynomial $v_j$ is evaluated on wires that hold its arguments in the computational basis: $s_j$ on $Y_{\rm ro}$, and $(v_{j-1},r_{j-1})$ on $Y_{j-1}$, by the induction hypothesis. $D_j$ is diagonal, so it only reads these wires.
By \cref{lem:coherent-gadget}(b), applied to every gadget with incoming frame $(f_X,f_Z)=v_j$, the readout Hadamards $H_{y_j}$ leave the new records $r_j$ on $y_j$ and the frame $f_j=f(v_j,r_j)$ on the live qubits, which are now in the state $X^{f_j^X}Z^{f_j^Z}\,T_j\ket{\phi_j}$. The new branch amplitudes depend only on the records.
The second factor $(-1)^{v_j\cdot t_j}$ acts on the fresh targets $t_j$ in $\ket+$ and commutes with the first, and $H_{t_j}$ turns it into $\ket{v_j}$ on $t_j$. So $Y_j$ holds $(v_j,r_j)$.
Finally, $C_{j+1}$ and $T_{j+1}$ were already applied by the teleportation. Moving the frame $f_j$ through $C_{j+1}$ gives $M_{j+1}f_j$, with a sign that depends only on the records, and the Bell outcomes of that teleportation add the native shift $s_{j+1}$. So the frame in front of $T_{j+1}$ is $v_{j+1}=s_{j+1}+M_{j+1}f_j$, which is the claim for $j+1$.

After block $d$ the same step, without a $T$ layer, shows that the data carry the frame $v_{d+1}=s_{d+1}+M_{d+1}f_d$ on the state $U\ket\psi$. Block $d+1$ writes $v_{d+1}$ onto $t_{d+1}$, and $F_{\rm out}$ applies the Pauli $X^{v_{d+1}^X}Z^{v_{d+1}^Z}$ controlled by $t_{d+1}$, up to a sign that depends only on the records. The data are then in the state $U\ket\psi$ on every branch. All amplitudes depend only on the records, so the remaining wires are in a state $\ket\eta$ that does not depend on $\ket\psi$; it is normalized because the circuit is unitary.

\emph{Parts (a)--(c).} Part~(a) is the construction: one block per $T$ layer, and the final block that writes $v_{d+1}$.
For~(b), the polynomial of $D_j$ has the variables $s_j$ on $Y_{\rm ro}$, $(v_{j-1},r_{j-1})$ on $Y_{j-1}$, and $(y_j,t_j)$ on $Y_j$; for $j=1$ there is no $Y_0$ and $v_1=s_1$. So $D_j$ and $D_{j+2}$ meet only on $Y_{\rm ro}$.
For~(c), $M_j$ is linear and $f_{j-1}$ has degree at most $2$, so $v_j$ has degree at most $2$ in $(v_{j-1},r_{j-1})$. The switch graphs $G_j$ are quadratic in $y_j$, so $v_j^X\cdot G_j$ has degree at most $4$ and $v_j\cdot t_j$ has degree at most $3$. The last block has only the write term.

\emph{Parts (d)--(h).}
For (d), each gadget's readout register $y_j$ consists of columns $0\text{--}3$ ($8$ vertices per $T$ gate, \cref{sec:hdh}), and $t_j$ holds the $2n$ label bits.
For (e), each frame bit has at most $6$ monomials and each label bit sums $s_{j,i}$ and at most $\ell$ frame bits, so a label bit has at most $1+6\ell$ monomials. The write term multiplies each of the $2n$ label bits by one target, which gives $\mO(\ell n)$ monomials. The switch term multiplies one label bit by the $8$ edges of each of the $\tau_j$ switch graphs, which gives $\mO(\ell\tau_j)$ monomials.
For (f), each monomial of degree at most $4$ uses at most $4$ fanout copies and at most $1$ clean internal scratch qubit (for $C_4Z$, as noted after \cref{cor:parallel-phases}), giving at most $5L_0$ clean auxiliary qubits across the blocks. In $V_{\rm prep}$, each $2n$-qubit Clifford Choi state is locally Clifford-equivalent to a graph state~\cite{ddm03,vdn} (with at most $\binom{2n}{2}$ pairwise $CZ$ gates), taking $\mO(n^2)$ clean auxiliary qubits via \cref{cor:parallel-phases}; each $s_j$ is a linear map of the $\mO(n)$ raw Bell outcomes of layer $j$, so computing all $2n$ parities in parallel with fanout likewise uses $\mO(n^2)$ workspace per layer, giving $\mO(n^2(d+1))$ wires in total.
For (g), each monomial has degree at most $4$, so it has an exact constant-depth Clifford+$T$ circuit using at most one clean scratch qubit on its own copies (\cref{cor:parallel-phases}), and \cref{cor:parallel-phases} runs all monomials of $D_j$ in parallel in constant depth; running the $d+1$ blocks in sequence gives total depth $\mO(d+1)$.
For (h), apply the row and column counts above together with the fact that each monomial touches at most $2$ wires of $Y_{j-1}$ and at most $2$ wires of $Y_j$.
\end{proof}

After adding the frame labels, the depth remains $\mO(d+1)$, but every block now has bounded degree and interacts only with its immediate neighbors.
\Cref{sec:counting} uses exactly these properties to merge blocks in pairs.

 \section{Compressing Hadamard--diagonal chains}\label{sec:counting}
This section develops a general depth-compression algorithm for circuits factored into a chain of bounded-degree Boolean diagonals separated by Hadamard layers, providing the main new machinery of our proof.
The algorithm is general purpose and relies on three structural properties of the diagonals: every gate has bounded degree, each diagonal acts only on its immediate neighboring registers (plus a fixed-basis read-only register), and consecutive blocks have bounded incidence across their shared register.

At a high level, we merge consecutive blocks by teleporting the second block back in time onto a fresh parallel register.
Doing this in the graph-state picture produces the intervening Hadamard layer for free, but introduces Pauli $X$ byproducts that shift the inputs of the second diagonal and alter the phase it applies.
Correcting that phase directly requires knowing the teleportation outcomes, which reappear only after the Hadamard layer.
Our key observation is that when the phase correction is linear in those outcomes (so each correcting multi-controlled $Z$ gate acts on only a single qubit behind the Hadamard layer), the identity $ZH = HX$ commutes it backwards past the Hadamard into a multi-controlled $X$ (generalized Toffoli) gate.
That multi-controlled $X$ gate then commutes past the preceding diagonal into an offline preparation (at the cost of substituting into the diagonal's inputs).
In general, however, a multi-controlled $Z$ gate in the second block acts on several wires behind the Hadamard layer, so this commutation fails directly.

To handle arbitrary multi-wire gates and keep the phase degree from growing, we split every $C_kZ$ gate with the catalyst gadget of \cref{sec:catalyst-gadget}, turning it into $2^k-1$ controlled-swap blocks each controlled by a single parity of its inputs, which shifts linearly under Pauli $X$ flips.
Using this catalytic merge, a single parallel pass pairs adjacent blocks and halves the length of the chain (adding at most one terminal block to write out the updated Pauli frame), while keeping every resulting diagonal at degree at most $10$.
After $\mO(\log m)$ passes on fresh registers, only a constant number of blocks remain, all preparations commute to the start in parallel, and the entire circuit runs in constant depth with fanout (\cref{thm:hd-compression}).
At the end of the section (\cref{cor:main-from-hd}), plugging the relayed Clifford+$T$ form of \cref{lem:relayed} into \cref{thm:hd-compression} yields \cref{thm:main}.

The price of constant depth is width, and the last part of the section explains where it comes from (\cref{sec:count-wires,sec:passes}).
Every merge creates corrections, and each correction lands on the gates next to the gate that caused it.
So after a merge there are more gates than before, and each gate shares wires with more other gates.
The next merge has to give every one of these gates its own catalyst, and it creates new corrections for all of their neighbors.
The growth feeds itself: the more neighbors a gate has, the more gates the next pass creates.
We follow this growth through the logarithmically many passes, and it is what gives the final width of \cref{thm:hd-compression}.

\subsection{Hadamard--diagonal chains}\label{sec:attributes}
\begin{figure}[tbp]
\centering
\begin{tikzpicture}[x=0.92cm,y=1cm]
  \tikzset{
    dbox/.style={draw=qpink, fill=qpinklight, text=qnavy, line width=0.9pt, rounded corners=4pt, minimum width=11mm, font=\small, align=center},
    hg/.style={gate, text=qnavy, minimum width=6mm, minimum height=5.5mm, font=\small},
    blk/.style={draw=qnavy, densely dashed, line width=0.6pt, rounded corners=6pt},
    idle/.style={draw=gray!55, densely dashed, line width=0.9pt},
    ovl/.style={qblue, opacity=0.35, line width=6pt, line cap=round},
    note/.style={font=\scriptsize, text=qnavy, align=left},
    callout/.style={draw=qnavy, -{Stealth[length=1.4mm]}, line width=0.6pt},
  }
  \def\yN{1.05}
  \def\yone{0.0}
  \def\ytwo{-1.15}
  \def\ymprev{-2.95}
  \def\ym{-4.10}

\draw[wire, line width=1.2pt] (0,\yN) -- (11.5,\yN);
  \node[lbl, left] at (0,\yN) {$Y_{\rm ro}$};
  \node[note, anchor=west] at (11.6,\yN) {read-only\\(fixed basis)};

\draw[wire] (0,\yone) -- (4.9,\yone);
  \draw[idle] (4.9,\yone) -- (11.5,\yone);
  \node[lbl, left] at (0,\yone) {$Y_1$};

  \draw[wire] (0,\ytwo) -- (6.25,\ytwo);
  \node[lbl] at (6.6,\ytwo) {$\cdots$};
  \node[lbl, left] at (0,\ytwo) {$Y_2$};

  \node[lbl] at (-0.42,{(\ytwo+\ymprev)/2 + 0.06}) {$\vdots$};

  \draw[wire] (0,\ymprev) -- (6.35,\ymprev);
  \node[lbl] at (6.75,\ymprev) {$\cdots$};
  \draw[wire] (7.15,\ymprev) -- (9.8,\ymprev);
  \draw[idle] (9.8,\ymprev) -- (11.5,\ymprev);
  \node[lbl, left] at (0,\ymprev) {$Y_{m-1}$};

  \draw[wire] (0,\ym) -- (11.5,\ym);
  \node[lbl, left] at (0,\ym) {$Y_m$};

\draw[decorate, decoration={brace, amplitude=5pt, mirror}, qnavy] (-1.05,0.22) -- (-1.05,{\ym-0.22})
    node[midway, left=6pt, rotate=90, anchor=south, font=\scriptsize, text=qnavy] {disjoint registers $Y_1,\dots,Y_m$};

\def\xone{1.3}
  \node[dbox, minimum height=7mm] (d1) at (\xone,\yone) {$D_1$};
  \node[ctrl, minimum size=5pt] at (\xone,\yN) {};
  \draw[qnavy, line width=0.7pt] (\xone,\yN) -- (d1.north);
  \node[hg] (h1) at (\xone+1.08,\yone) {$H$};
  \draw[blk] (\xone-0.72,{\yone+0.5}) rectangle (\xone+1.5,{\yone-0.48});
  \node[font=\scriptsize\bfseries, text=qnavy] at (\xone+0.39,1.52) {block $1$};

\def\xtwo{4.4}
  \node[dbox, minimum height=18.5mm] (d2) at (\xtwo,{(\yone+\ytwo)/2}) {$D_2$};
  \node[ctrl, minimum size=5pt] at (\xtwo,\yN) {};
  \draw[qnavy, line width=0.7pt] (\xtwo,\yN) -- (d2.north);
  \node[hg] (h2) at (\xtwo+1.08,\ytwo) {$H$};
  \draw[blk] (\xtwo-0.72,{\yone+0.5}) rectangle (\xtwo+1.5,{\ytwo-0.48});
  \node[font=\scriptsize\bfseries, text=qnavy] at (\xtwo+0.39,1.52) {block $2$};

\begin{scope}[on background layer]
    \draw[ovl] (2.78,\yone) -- (3.76,\yone);
    \draw[ovl] (8.18,\ymprev) -- (8.72,\ymprev);
  \end{scope}

\node[lbl, font=\large] at (6.95,{(\ytwo+\ymprev)/2 + 0.08}) {$\ddots$};
  \node[note, align=center] at (6.95,1.52) {$\cdots$};
\node[hg] (hmprev) at (7.82,\ymprev) {$H$};

\def\xm{9.25}
  \node[dbox, minimum height=18.5mm] (dm) at (\xm,{(\ymprev+\ym)/2}) {$D_m$};
  \node[ctrl, minimum size=5pt] at (\xm,\yN) {};
  \draw[qnavy, line width=0.7pt] (\xm,\yN) -- (dm.north);
  \node[hg] (hm) at (\xm+1.08,\ym) {$H$};
  \draw[blk] (\xm-0.72,{\ymprev+0.5}) rectangle (\xm+1.5,{\ym-0.48});
  \node[font=\scriptsize\bfseries, text=qnavy] at (\xm+0.39,1.52) {block $m$};

\node[note, align=center] (cutlbl) at (2.45,{-2.22}) {shared cut $Y_1$:\\basis change $H$,\\incidence $\le a$};
  \draw[callout] (cutlbl.north) -- (3.18,{\yone-0.14});

  \node[note, align=center] (idlelbl) at (7.55,\yone+0.42) {unused after block $2$};
  \draw[callout] (idlelbl.south) -- (7.05,\yone+0.06);

  \node[note, align=center] at (5.3,{\ym-0.75}) {each $D_j$: commuting $C_kZ$ gates of degree $k \le k_{\max}$ ($L$ monomials total across $m$ blocks)};
\end{tikzpicture}
 \caption{An adjacent-block Hadamard--diagonal chain $V = H_{Y_m}D_m\cdots H_{Y_2}D_2\,H_{Y_1}D_1$ (\cref{def:hd-chain}). Time flows left to right. Read-only wires $Y_{\rm ro}$ stay in one basis and feed every diagonal $D_j$. Each $D_j$ is a product of commuting $C_kZ$ gates of degree at most $k_{\max}$ acting only on $Y_{\rm ro}$, the previous register $Y_{j-1}$ after $H_{Y_{j-1}}$, and its own register $Y_j$; non-adjacent blocks share only $Y_{\rm ro}$. Two consecutive blocks meet only on the highlighted shared register $Y_{j-1}$ (apart from $Y_{\rm ro}$, with incidence at most $a$ per monomial), after which $Y_{j-1}$ is unused (dashed gray).}
\label{fig:hd-chain}
\end{figure}
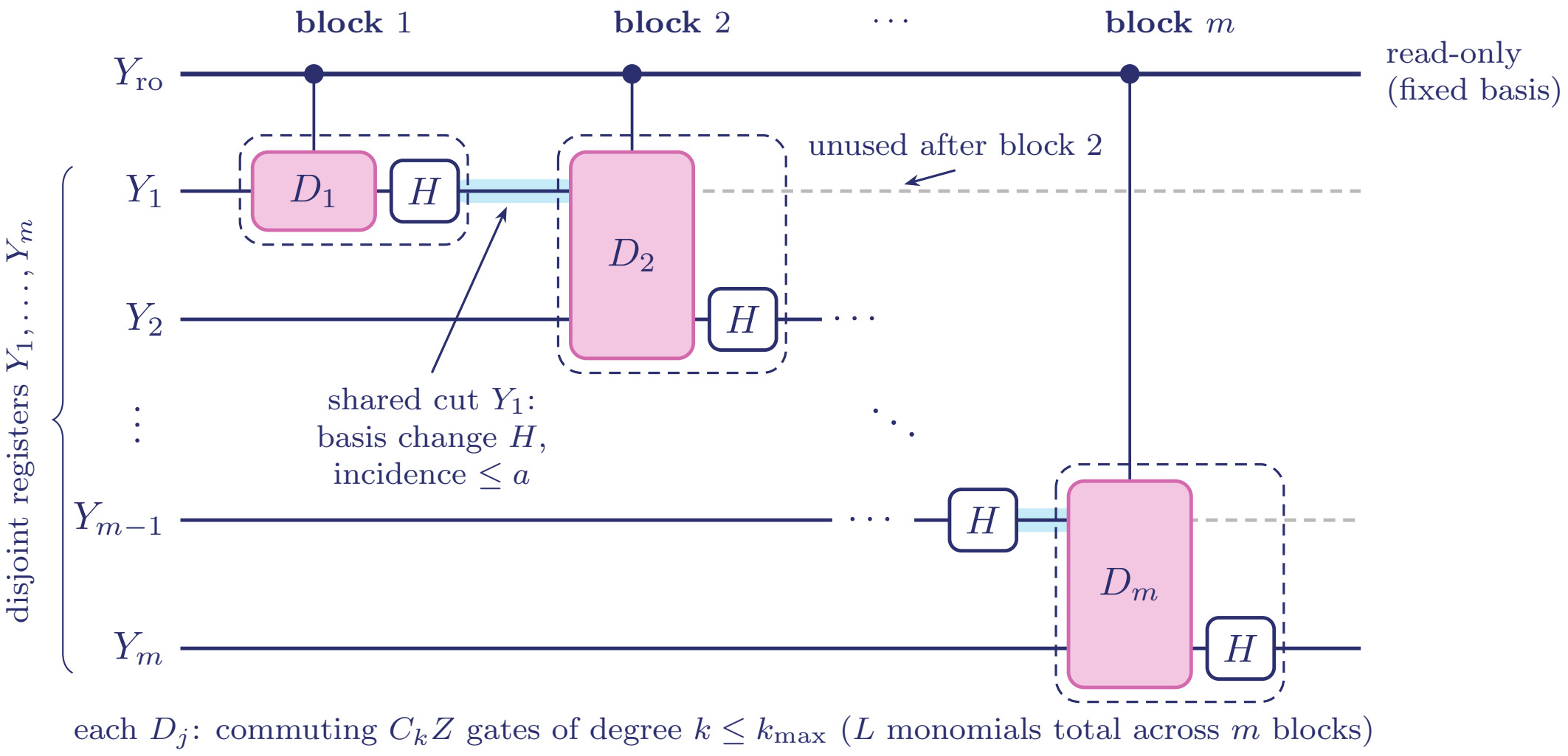

We work with chains of Boolean diagonal blocks acting on a read-only register $Y_{\rm ro}$ and disjoint adaptive registers $Y_1,\dots,Y_m$ (\cref{fig:hd-chain}).
Each merge pass of our compression algorithm takes a Hadamard--diagonal chain obeying \cref{def:hd-chain} and returns a shorter Hadamard--diagonal chain of the same form while maintaining two rewrite invariants noted below.

\begin{definition}[Adjacent-block Hadamard--diagonal chain]\label{def:hd-chain}
An \emph{adjacent-block Hadamard--diagonal chain} with parameters $(m, k_{\max}, L, a)$ is a circuit of the form
\[
    V \;=\; H_{Y_m}D_m\cdots H_{Y_2}D_2\,H_{Y_1}D_1
\]
acting on arbitrary inputs over a register $Y_{\rm ro}$ of read-only wires and $m \ge 1$ pairwise disjoint registers $Y_1,\dots,Y_m$, where $H_{Y_j}$ applies a Hadamard to every wire of $Y_j$ and each $D_j$ is a Boolean diagonal unitary written as a product of commuting multi-controlled $Z$ gates ($C_kZ$, one per monomial of its phase).
Its parameters $(m, k_{\max}, L, a)$ and register structure satisfy the following properties:
\begin{enumerate}[label=(\roman*)]
    \item \textbf{Length ($m$).} There are $m \ge 1$ Hadamard--diagonal blocks $H_{Y_j}D_j$.
    \item \textbf{Bounded gate degree ($k_{\max}$).} Every $C_kZ$ gate in every $D_j$ has degree $k \le k_{\max}$.
    \item \textbf{Monomial count ($L$).} Across all $m$ blocks, the diagonals $D_1,\dots,D_m$ contain $L \ge 1$ monomials ($C_kZ$ gates) in total.
    \item \textbf{Adjacent registers.} Block $j$ acts only on $Y_{j-1}$ (after $H_{Y_{j-1}}$), its own register $Y_j$, and the read-only register $Y_{\rm ro}$ (with $Y_0 = \emptyset$ for $j=1$). Only $Y_{j-1}$ changes basis between $D_{j-1}$ and $D_j$, and diagonals two or more blocks apart share only $Y_{\rm ro}$.
    \item \textbf{Bounded incidence ($a$).} The \emph{incidence} between adjacent blocks is at most $a \ge 1$ (viewed as a padded upper bound, so taking $a\ge 2$ accommodates chains with lower or zero actual incidence): every monomial of $D_j$ shares wires of $Y_{j-1}$ with at most $a$ monomials of $D_{j-1}$, and shares wires of $Y_j$ with at most $a$ monomials of $D_{j+1}$.
\end{enumerate}
Additionally, when a chain arises from teleportation or a merge pass, the inputs of block $j$ may carry Pauli byproducts from earlier blocks; the preceding block's written records sit inside $Y_{j-1}$ (for example, $(v_{j-1},r_{j-1})$ in \cref{lem:relayed}, from which block $j$ evaluates its incoming frame $v_j = s_j + M_j f_{j-1}$ together with $s_j \in Y_{\rm ro}$ and writes $v_j$ onto fresh targets in $Y_j$).
\end{definition}

Throughout the recursive compression, each merge pass also maintains two structural invariants:
\begin{enumerate}[label=(\alph*)]
    \item \textbf{Destination-specific copies.} Whenever a pass forwards a record wire from an old monomial (or host) to several receivers in the next block, it creates one copy per receiving old edge, host, or terminal write (shared among all expanded monomials of that receiver, retaining one wire for $C_{\rm out}$ when there are no next-block receivers), so each copy identifies a single old edge or host.
    \item \textbf{Fresh resources.} Every new wire created by a merge pass (Bell wires, work wires, catalysts, copies, and label targets) belongs to a fresh register $R$ disjoint from all earlier registers, so the preparation of each pass acts only on its own register $R$ and commutes to the start in parallel.
\end{enumerate}
The compression algorithm of this section applies to every Hadamard--diagonal chain (possibly preceded by a fixed constant-depth preparation circuit and followed by a final Clifford correction).
In particular, \cref{lem:relayed} supplies such a chain between its preparation $V_{\rm prep}$ and its final frame correction $F_{\rm out}$, with $m=d+1$, $k_{\max}=4$, $L_0=\mO(\ell(\tau+n(d+1)))$, and $a_0=\mO(\ell)$.
When isolating a generic consecutive pair of blocks below, we index them as $H_{Y_2}D_2 H_{Y_1}D_1$ and write $Y_0$ for the preceding block's register (empty for the first pair).

Two of the four parameters are the counts to watch: the number of monomials $L$ and the incidence $a$.
The first says how many gates the chain has, and the second how many gates of a neighboring block a single gate shares a wire with.
The length $m$ only sets the number of passes, and the degree $k_{\max}$ stays bounded.
But every merge makes $L$ and $a$ larger, and their growth is what decides the final width (\cref{sec:count-wires}).

\subsection{Intuition: merging two diagonals under a one-wire restriction}\label{sec:merge-two}
We first explain the core merge mechanism on two consecutive blocks $H_{Y_2} D_2 H_{Y_1} D_1$ of a Hadamard--diagonal chain (\cref{def:hd-chain}), where $D_1$ and $D_2$ have maximum gate degree $k_{\max}$, contain $L_1$ and $L_2$ monomials respectively, and have maximum incidence $a \ge 1$.
To isolate the main idea, we make two temporary simplifications.
First, we drop the read-only register $Y_{\rm ro}$, so $D_1$ acts on $(Y_0,Y_1)$ and $D_2$ acts on $(Y_1,Y_2)$, separated by $H_{Y_1}$ on their shared register $Y_1$ (with $(Y_1,Y_2)$ disjoint from $Y_0$ and all earlier blocks).
Second, we assume that every gate of $D_2$ touches at most one wire of $Y_1$ (an assumption that does not hold for the chain of \cref{lem:relayed}).
In \cref{sec:catalyst} we lift both simplifications, using the catalyst of \cref{lem:catalyst} for multi-wire gates and restoring $Y_{\rm ro}$ as external controls.

The key idea is that if a phase gate after $H_{Y_1}$ touches only one qubit of $Y_1$, the identity $ZH = HX$ commutes it backwards past $H_{Y_1}$ into a multi-controlled $X$ gate (the reverse of measurement-based uncomputation~\cite{gidney18,luongo24}), which can then move into an offline preparation unitary.
Rather than applying this commutation directly to every gate of $D_2$, we break the merge into three steps followed by a degree analysis.
In Step~1 we apply the Hadamard gadget~\cite{bjs10} (used in Clifford+$T$ compilation by Heyfron and Campbell~\cite{hc} and de Beaudrap, Bian and Wang~\cite{dbw}): replacing each Hadamard of $H_{Y_1}$ by a fresh auxiliary qubit, a $CZ$, and an $X$ measurement merges $D_1$ and $D_2$ into one diagonal, at the cost of Pauli $X$ byproducts that shift the inputs to $D_2$ and alter the phase it applies.
Under the one-wire assumption, the compensating phase correction is linear in the hop outcomes, so each correcting gate acts on only one wire behind $H_{Y_1}$.
In Step~2 we commute these phase gates backwards through $H_{Y_1}$ via $ZH = HX$, turning them into multi-controlled $X$ gates targeting $Y_1$.
In Step~3 we commute those multi-controlled $X$ gates past the input-dependent part of $D_1$ into preparation, raising the degree of the merged diagonal, which we then bound in the degree analysis.

\paragraph{Step 1: the teleportation hop.}
Replace the Hadamard on each wire $y_i^{(1)}$ of $Y_1$ by a teleportation hop onto a fresh \emph{hop wire} $w_i$ of a new \emph{hop register} $W_1$: prepare $w_i$ in $\ket+$, apply a $CZ$ between $y_i^{(1)}$ and $w_i$, and measure $y_i^{(1)}$ in the $X$ basis with outcome $r_i$~\cite{bjs10,hc,dbw}.
Writing $r = (r_i)$ for the vector of hop outcomes, the $X$-measurement rule of \cref{sec:mbqc} moves the state from $Y_1$ to $W_1$ with $X^{r}H$ applied.
Now $D_2$ acts on $W_1$ instead of $Y_1$ (acting on $Y_2$ as before, so we suppress $y^{(2)}$ and write $D_2(w)$) and commutes past the $X$ measurements on $Y_1$; thus $D_1$, the hop edges $(-1)^{y^{(1)}\cdot w}$, and $D_2$ combine into a single diagonal $D := D_1(y^{(0)},y^{(1)})\,(-1)^{y^{(1)}\cdot w}\,D_2(w)$, shown on $W_1$ and $Y_1$ below:
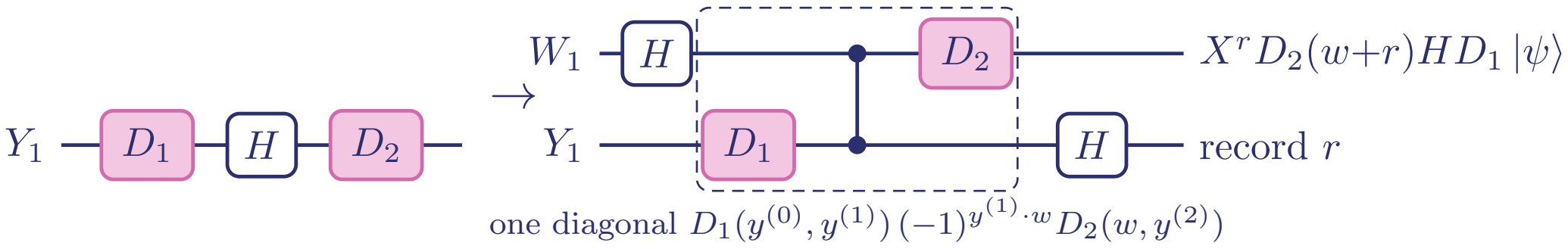
\begin{center}
\begin{tikzpicture}[x=1cm,y=1cm]
  \tikzset{
    dbox/.style={draw=qpink, fill=qpinklight, text=qnavy, line width=0.9pt, rounded corners=3pt, minimum height=6mm, minimum width=8mm, font=\small},
    hg/.style={gate, text=qnavy, minimum width=6mm, minimum height=5.5mm, font=\small},
    note/.style={font=\scriptsize, text=qnavy, align=center},
    eq/.style={font=\large, text=qnavy},
    grp/.style={draw=qnavy, densely dashed, line width=0.5pt, rounded corners=3pt},
  }
  \draw[wire] (0,-0.8) -- (3.5,-0.8); \node[lbl, left] at (0,-0.8) {$Y_1$};
  \node[dbox] at (0.75,-0.8) {$D_1$}; \node[hg] at (1.75,-0.8) {$H$}; \node[dbox] at (2.75,-0.8) {$D_2$};
  \node[eq] at (3.95,-0.4) {$\to$};
  \draw[wire] (4.7,0) -- (9.8,0); \node[lbl, left] at (4.7,0) {$W_1$};
  \draw[wire] (4.7,-0.8) -- (9.8,-0.8); \node[lbl, left] at (4.7,-0.8) {$Y_1$};
  \node[hg] at (5.2,0) {$H$};
  \node[dbox] at (6.0,-0.8) {$D_1$};
  \draw[qnavy, line width=0.9pt] (6.95,0) -- (6.95,-0.8); \node[ctrl] at (6.95,0) {}; \node[ctrl] at (6.95,-0.8) {};
  \node[dbox] at (7.9,0) {$D_2$};
  \node[hg] at (9.0,-0.8) {$H$};
  \node[lbl, right] at (9.8,0) {$X^r D_2(w{+}r)HD_1\ket\psi$};
  \node[lbl, right] at (9.8,-0.8) {record $r$};
  \draw[grp] (5.55,0.4) rectangle (8.35,-1.2);
  \node[note] at (6.95,-1.45) {one diagonal $D_1(y^{(0)},y^{(1)})\,(-1)^{y^{(1)}\cdot w}D_2(w,y^{(2)})$};
\end{tikzpicture}
 \end{center}

Because the hop places $X^r$ on $W_1$ before $D_2(w)$ acts, commuting $D_2(w)$ past $X^r$ shifts its inputs from $w$ to $w+r$:
\[
    D_2(w)\,X^{r}\,H\,D_1\ket\psi \;=\; X^{r}\,D_2(w+r)\,H\,D_1\ket\psi .
\]
Here is where the one-wire assumption enters: every term in the phase of $D_2$ that touches $W_1$ is linear in $w$, so we can collect all such terms as $w\cdot\Phi(y^{(2)}) = \sum_i w_i\,\Phi_i(y^{(2)})$, where $\Phi_i(y^{(2)})$ gathers the remaining variables of every gate of $D_2$ acting on $w_i$.
Since every gate has degree at most $k_{\max}$, each polynomial $\Phi_i$ has degree at most $k_{\max}-1$, and shifting $w\mapsto w+r$ simply factors out an error phase linear in $r$:
\[
    D_2(w+r) \;=\; (-1)^{r\cdot\Phi(y^{(2)})}\,D_2(w) .
\]
The state on $(Y_0,W_1,Y_2)$ is therefore $X^{r}\,(-1)^{r\cdot\Phi(y^{(2)})}\,D_2(w)\,H\,D_1\ket\psi$.
Because no later block acts on $W_1$, the Pauli $X^r$ can wait until the end of the circuit.
That leaves only the unwanted phase $(-1)^{r\cdot\Phi(y^{(2)})}$ to cancel; since it depends on the hop outcomes $r$ (available only after $H_{Y_1}$), Step~2 pulls this phase correction backwards through $H_{Y_1}$.

\paragraph{Step 2: the multi-controlled $X$ pops out.}
Each factor $(-1)^{r_i\Phi_i(y^{(2)})}$ of $(-1)^{r\cdot\Phi(y^{(2)})}$ acts after $H_{Y_1}$ on only one wire $y_i^{(1)}$ of $Y_1$, while its controls live in $Y_2$.
Viewing $y_i^{(1)}$ as the target, this gate is a $Z$ on $y_i^{(1)}$ controlled by $\Phi_i(y^{(2)})$, written $C_{\Phi_i(y^{(2)})}Z_{y_i^{(1)}}$.
Because only $y_i^{(1)}$ carries a Hadamard from $H_{Y_1}$, the identity $ZH=HX$ commutes $C_{\Phi_i(y^{(2)})}Z_{y_i^{(1)}}$ in front of $H_{y_i^{(1)}}$ into a multi-controlled $X$ gate. On that wire the commutation identity is
\[
    \bigl(C_{\Phi_i(y^{(2)})}Z_{y_i^{(1)}}\bigr)\,H_{y_i^{(1)}} \;=\; H_{y_i^{(1)}}\,\bigl(C_{\Phi_i(y^{(2)})}X_{y_i^{(1)}}\bigr) .
\]
This step crucially requires each factor to act on only one wire of $Y_1$: if a phase gate acts on two or more wires of $Y_1$, conjugating it by $H_{Y_1}$ does not yield a basis permutation, so Step~3 cannot commute it back through the diagonal.
Combining all wires $y_i^{(1)}$ of $Y_1$ gives the unitary identity
\[
    \Bigl(\prod_i C_{\Phi_i(y^{(2)})}Z_{y_i^{(1)}}\Bigr)\,H_{Y_1} \;=\; H_{Y_1}\,U_F ,
    \qquad
    U_F\ket{y^{(1)},y^{(2)}}=\ket{y^{(1)}+\Phi(y^{(2)}),\,y^{(2)}} .
\]
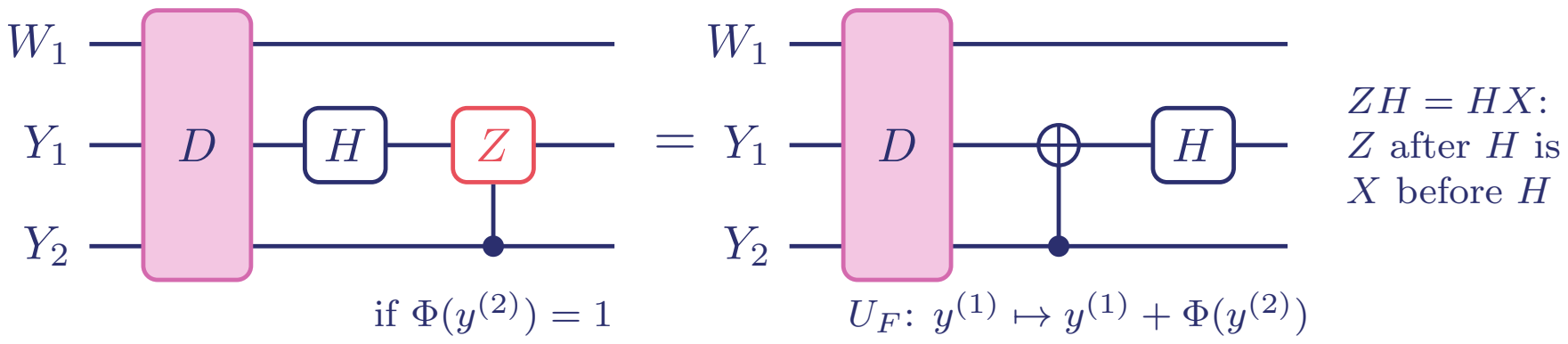
\begin{center}
\begin{tikzpicture}[x=1cm,y=1cm]
  \tikzset{
    dbox/.style={draw=qpink, fill=qpinklight, text=qnavy, line width=0.9pt, rounded corners=3pt, minimum height=6mm, minimum width=8mm, font=\small},
    hg/.style={gate, text=qnavy, minimum width=6mm, minimum height=5.5mm, font=\small},
    zg/.style={gate, draw=qred, text=qred, minimum width=6mm, minimum height=5.5mm, font=\small},
    targ/.style={circle, draw=qnavy, fill=white, line width=0.8pt, inner sep=0pt, minimum size=3mm,
                 path picture={\draw[qnavy, line width=0.7pt] (path picture bounding box.north) -- (path picture bounding box.south)
                                (path picture bounding box.west) -- (path picture bounding box.east);}},
    note/.style={font=\scriptsize, text=qnavy, align=center},
    eq/.style={font=\large, text=qnavy},
  }
  \draw[wire] (0,0) -- (3.9,0); \node[lbl, left] at (0,0) {$W_1$};
  \draw[wire] (0,-0.75) -- (3.9,-0.75); \node[lbl, left] at (0,-0.75) {$Y_1$};
  \draw[wire] (0,-1.5) -- (3.9,-1.5); \node[lbl, left] at (0,-1.5) {$Y_2$};
  \node[dbox, minimum height=20mm] at (0.8,-0.75) {$D$};
  \node[hg] at (1.9,-0.75) {$H$};
  \node[zg] (z) at (3.0,-0.75) {$Z$};
  \draw[qnavy, line width=0.9pt] (z.south) -- (3.0,-1.5); \node[ctrl] at (3.0,-1.5) {};
  \node[note, anchor=north] at (3.0,-1.7) {if $\Phi(y^{(2)})=1$};
  \node[eq] at (4.35,-0.75) {$=$};
  \draw[wire] (5.2,0) -- (8.9,0); \node[lbl, left] at (5.2,0) {$W_1$};
  \draw[wire] (5.2,-0.75) -- (8.9,-0.75); \node[lbl, left] at (5.2,-0.75) {$Y_1$};
  \draw[wire] (5.2,-1.5) -- (8.9,-1.5); \node[lbl, left] at (5.2,-1.5) {$Y_2$};
  \node[dbox, minimum height=20mm] at (6.0,-0.75) {$D$};
  \draw[qnavy, line width=0.9pt] (7.2,-0.75) -- (7.2,-1.5); \node[targ] at (7.2,-0.75) {}; \node[ctrl] at (7.2,-1.5) {};
  \node[note, anchor=north] at (7.35,-1.7) {$U_F$: $y^{(1)}\mapsto y^{(1)}+\Phi(y^{(2)})$};
  \node[hg] at (8.2,-0.75) {$H$};
  \node[note, anchor=west, align=left] at (9.2,-0.75) {$ZH=HX$:\\$Z$ after $H$ is\\$X$ before $H$};
\end{tikzpicture}
 \end{center}
Each monomial of $\Phi_i$ contributes one multi-controlled $X$ gate targeting $y_i^{(1)}$ with at most $k_{\max}-1$ controls in $Y_2$ (a $\CNOT$ for a linear term, a Toffoli for a quadratic term).
Conjugating the target register $Y_1$ by $H_{Y_1}$ turns $U_F$ into a product of commuting $C_rZ$ gates of degree $r\le k_{\max}$ on $(Y_1,Y_2)$, so \cref{cor:parallel-phases} implements $U_F$ in constant depth with fanout for bounded $k_{\max}$.
The map $F(y^{(1)},y^{(2)})=(y^{(1)}+\Phi(y^{(2)}),y^{(2)})$, which fixes $w$, is an involution, so $U_F^2=I$.
No gate now needs the records $r$ after $H_{Y_1}$: the correction sits before $H_{Y_1}$ as the basis permutation $U_F$.

\paragraph{Step 3: commuting $U_F$ back changes the diagonal.}
Now $U_F$ sits between the merged diagonal and $H_{Y_1}$.
Any basis permutation moves past a diagonal by substitution: since $F=F^{-1}$,
\[
    U_F\,(-1)^{g} = (-1)^{\,g\circ F}\,U_F
    \qquad\text{for every phase } g ,
\]
where $g\circ F$ replaces $y^{(1)}$ by $y^{(1)}+\Phi(y^{(2)})$ inside $g$.
Because this substitution introduces extra variables from $Y_2$ and can raise the degree of $g$, we want to commute $U_F$ past as little of the combined diagonal $D_1(y^{(0)},y^{(1)})\,(-1)^{y^{(1)}\cdot w}\,D_2(w,y^{(2)})$ as possible.
To separate what must stay in the block from what can be prepared offline, we split the combined diagonal into two commuting factors:
\begin{itemize}
    \item \emph{Input-independent factor $(-1)^{Q_0(y^{(1)},w,y^{(2)})}$:} all terms touching only $(Y_1,W_1,Y_2)$, including the hop edges, all of $D_2$, and the terms of $D_1$ that do not read $Y_0$.
    \item \emph{Input-dependent factor $(-1)^{g_1(y^{(0)},y^{(1)})}$:} the terms of $D_1$ that read $Y_0$, grouped by their $Y_0$-monomials $\mu$ as $g_1(y^{(0)},y^{(1)}) = \sum_\mu \mu(y^{(0)})\,q_\mu(y^{(1)})$.
\end{itemize}

Because $(-1)^{Q_0}$ never reads $Y_0$ (and $(Y_1,W_1,Y_2)$ are disjoint from all earlier blocks), it can run offline inside a preparation unitary $U_{\rm prep}$ before the preceding block produces $Y_0$, so $U_F$ does not need to commute past it.
By contrast, $(-1)^{g_1}$ reads $Y_0$ and must remain after preparation as the merged diagonal block, so $U_F$ commutes past it (the untouched register $Y_0$ is omitted from the diagram below):
\begin{align*}
    U_F\,(-1)^{g_1}\,(-1)^{Q_0}
    &\;=\;
    (-1)^{\,\tilde g_1}\;\underbrace{U_F\,(-1)^{Q_0}}_{\text{preparation}}, \\
    \tilde g_1 &\;=\; \sum_\mu \mu(y^{(0)})\,\tilde q_\mu(y^{(1)},y^{(2)}),
    \qquad
    \tilde q_\mu = q_\mu\circ F .
\end{align*}
\begin{center}
\resizebox{\textwidth}{!}{\begin{tikzpicture}[x=1cm,y=1cm]
  \tikzset{
    dbox/.style={draw=qpink, fill=qpinklight, text=qnavy, line width=0.9pt, rounded corners=3pt, minimum height=14mm, minimum width=9mm, font=\small},
    qbox/.style={draw=qnavy, fill=qblue!22, text=qnavy, line width=0.9pt, rounded corners=3pt, minimum height=14mm, minimum width=8.5mm, font=\small},
    hg/.style={gate, text=qnavy, minimum width=6mm, minimum height=5.5mm, font=\small},
    targ/.style={circle, draw=qnavy, fill=white, line width=0.8pt, inner sep=0pt, minimum size=3mm,
                 path picture={\draw[qnavy, line width=0.7pt] (path picture bounding box.north) -- (path picture bounding box.south)
                                (path picture bounding box.west) -- (path picture bounding box.east);}},
    note/.style={font=\scriptsize, text=qnavy, align=center},
    eq/.style={font=\large, text=qnavy},
  }
  \draw[wire] (0,0) -- (4.7,0); \node[lbl, left] at (0,0) {$W_1$};
  \draw[wire] (0,-0.75) -- (4.7,-0.75); \node[lbl, left] at (0,-0.75) {$Y_1$};
  \draw[wire] (0,-1.5) -- (4.7,-1.5); \node[lbl, left] at (0,-1.5) {$Y_2$};
  \node[qbox, minimum height=20mm] at (0.75,-0.75) {$Q_0$};
  \node[dbox, minimum height=6.5mm] at (1.9,-0.75) {$g_1$};
  \draw[qnavy, line width=0.9pt] (2.95,-0.75) -- (2.95,-1.5); \node[targ] at (2.95,-0.75) {}; \node[ctrl] at (2.95,-1.5) {};
  \node[note, anchor=north] at (2.95,-1.65) {$U_F$};
  \node[hg] at (3.95,-0.75) {$H$};
  \node[eq] at (5.15,-0.75) {$=$};
  \draw[wire] (6.1,0) -- (10.8,0); \node[lbl, left] at (6.1,0) {$W_1$};
  \draw[wire] (6.1,-0.75) -- (10.8,-0.75); \node[lbl, left] at (6.1,-0.75) {$Y_1$};
  \draw[wire] (6.1,-1.5) -- (10.8,-1.5); \node[lbl, left] at (6.1,-1.5) {$Y_2$};
  \node[qbox, minimum height=20mm] at (6.85,-0.75) {$Q_0$};
  \draw[qnavy, line width=0.9pt] (7.8,-0.75) -- (7.8,-1.5); \node[targ] at (7.8,-0.75) {}; \node[ctrl] at (7.8,-1.5) {};
  \node[dbox, minimum height=13mm, minimum width=10mm] at (8.95,-1.125) {$\tilde g_1$};
  \node[hg] at (10.1,-0.75) {$H$};
  \draw[decorate, decoration={brace, amplitude=3pt, mirror}, qnavy] (6.4,-1.9) -- (8.1,-1.9)
    node[midway, below=3pt, note] {preparation: $U_F(-1)^{Q_0}$};
  \node[note, anchor=west, align=left] at (11.05,-0.75) {$\tilde g_1 = g_1\circ F$\\$y^{(1)}\mapsto y^{(1)}{+}\Phi(y^{(2)})$};
\end{tikzpicture}
 }
\end{center}
Crucially, $y^{(0)}$ is neither hopped nor changed by $U_F$, because $y^{(0)}$ lives outside $Y_1$.
Since $U_F$ modifies only $y^{(1)}\in Y_1$ via $y^{(1)}\mapsto y^{(1)}+\Phi(y^{(2)})$, it substitutes only into each factor $q_\mu$, leaving the single merged diagonal $(-1)^{\tilde g_1}$ on $(Y_0,Y_1,Y_2)$ after the preparation $U_{\rm prep}$ on $(Y_1,W_1,Y_2)$.

\paragraph{Degree analysis.}
We now track how the degree changes through Steps~1--3:
\begin{itemize}
    \item \emph{Hop:} the hop step does not change the degree of $D_1$ or $D_2$; it only adds the quadratic hop terms, so the combined degree is $\max(\deg D_1,\deg D_2,2)$, with $D_2$ shifted by $r$.
    \item \emph{Pop-out:} the linear record error $r\cdot\Phi(y^{(2)})$ becomes $U_F$, without raising the degree.
    \item \emph{Substitution:} commuting $U_F$ past $(-1)^{g_1}$ replaces each $q_\mu$ by $\tilde q_\mu=q_\mu\circ F$, with $\deg\tilde q_\mu\le\deg q_\mu\cdot\max\{1,\deg\Phi\}$.
\end{itemize}
In general $\deg\Phi\le k_{\max}-1$, so the degree can grow by a factor $k_{\max}-1$. This highlights a second limitation of the naive merge step: not only is it restricted to the one-wire setting, it also allows the degree of the merged diagonal to grow.
The next subsections show how catalysts keep the degree under control: both the internal polynomial $q$ and the shift polynomial $\Phi$ become quadratic ($\deg q \le 2$, $\deg\Phi \le 2$), so $\deg\tilde q \le 2\cdot 2 = 4$ on every pass.

We summarize Steps~1--3 and the parameter bounds in the following lemma.

\begin{lemma}[One-wire diagonal merge]\label{lem:one-wire-merge}
Let $H_{Y_2}D_2H_{Y_1}D_1$ be two consecutive blocks of a Hadamard--diagonal chain with parameters $(m,k_{\max},L,a)$ (\cref{def:hd-chain}), where $D_1$ and $D_2$ have $L_1$ and $L_2$ monomials and act on $(Y_0, Y_1)$ and $(Y_1, Y_2)$, respectively.
Assume additionally that every gate in $D_2$ touches at most one wire of $Y_1$. Then, given a fresh hop register $W_1$ of $|Y_1|$ qubits, there exist a circuit $U_{\rm prep}$ acting on $(Y_1, W_1, Y_2)$ and a combined diagonal $D_{\rm combined}$ acting on $(Y_0,Y_1,Y_2)$ such that, for every state $\ket\psi$ on $(Y_0,Y_1,Y_2)$,
\[
    \CNOT_{Y_1\to W_1}\,H_{Y_2}H_{Y_1}\,D_{\rm combined}\,U_{\rm prep}\,\ket\psi\ket0_{W_1} \;=\; \ket{+}_{Y_1}\otimes\bigl(H_{Y_2}D_2H_{Y_1}D_1\ket\psi\bigr)_{Y_1\to W_1} ,
\]
where $\CNOT_{Y_1\to W_1}$ applies a $\CNOT$ from each wire of $Y_1$ to its partner in $W_1$, and the subscript $Y_1\to W_1$ means that the output of $Y_1$ sits on $W_1$. For bounded $k_{\max}=\mO(1)$, the preparation $U_{\rm prep}$ can be implemented in constant depth with fanout (in general, its depth depends only on $k_{\max}$), and the parameters of $D_{\rm combined}$ satisfy
\[
    k'_{\max} \le k_{\max}^2,
    \qquad
    L_{D_{\rm combined}} \le L_1(1+a)^{k_{\max}-1},
    \qquad
    a' \le a\,(1+a)^{k_{\max}-1},
\]
where $L_{D_{\rm combined}}$ counts the monomials of $D_{\rm combined}$.
\end{lemma}

\begin{proof}
Take
\[
    U_{\rm prep} = U_F\,(-1)^{Q_0}\,H_{W_1},
    \qquad
    D_{\rm combined} = (-1)^{\tilde g_1},\qquad \tilde g_1 = \sum_\mu \mu(y^{(0)})\,(q_\mu\circ F) .
\]
Steps~1--3 give the identity: the hop teleports $Y_1$ onto $W_1$, the permutation $U_F$ is the popped-out correction of Step~2, and Step~3 moves it in front of $(-1)^{g_1}$.
On the branch $\ket r_{Y_1}$ the output on $W_1$ still carries the hop byproduct $X_{W_1}^r$; applying $\CNOT_{Y_1\to W_1}$ cancels $X_{W_1}^r$ on every branch and disentangles $Y_1$ into $\ket+_{Y_1}$.
Because $(-1)^{Q_0}$ has degree at most $k_{\max}$ and $H_{Y_1} U_F H_{Y_1}$ is a product of commuting $C_rZ$ gates of degree $r\le k_{\max}$, both run in depth depending only on $k_{\max}$ (constant for $k_{\max}=\mO(1)$) by \cref{cor:parallel-phases}.

For the parameters, let $M$ be a monomial of $D_1$ with a wire in $Y_0$; all other terms, including all of $D_2$, lie in $Q_0$. Then $M$ has $j\le k_{\max}-1$ wires in $Y_1$, and each is replaced by $y_i^{(1)}+\Phi_i(y^{(2)})$ with $\deg\Phi_i\le k_{\max}-1$:
\begin{itemize}
    \item \emph{Degree:} $k'_{\max}\le (k_{\max}-j)+j(k_{\max}-1)\le (k_{\max}-1)^2+1\le k_{\max}^2$.
    \item \emph{Monomials:} $M$ shares wires of $Y_1$ with at most $a$ monomials of $D_2$, so each of its $\Phi_i$ has at most $a$ monomials, and $M$ expands into at most $(1+a)^{k_{\max}-1}$ monomials. Hence $L_{D_{\rm combined}}\le L_1(1+a)^{k_{\max}-1}$.
    \item \emph{Incidence:} across $Y_0$, each expanded monomial keeps the $Y_0$ wires of $M$ (meeting at most $a$ preceding monomials), while a preceding monomial meets at most $a$ such $M$ and hence at most $a(1+a)^{k_{\max}-1}$ expanded monomials.
    Across $Y_2$, if $k_{\max}=1$ then $j=0$ and $D_{\rm combined}$ does not touch $Y_2$.
    For $k_{\max}\ge 2$, each expanded monomial picks up at most $j\le k_{\max}-1$ monomials of $D_2$, each meeting at most $a$ monomials of the next block, for at most $(k_{\max}-1)a \le a(1+a)^{k_{\max}-1}$ neighbors.
    Conversely, a monomial of the next block meets at most $a$ monomials of $D_2$, each meeting at most $a$ monomials $M$; since each gate of $D_2$ touches at most one wire of $Y_1$, fixing that gate fixes the choice on one wire of $M$, and expanding the remaining $j-1\le k_{\max}-2$ wires of $M$ gives at most $a^2(1+a)^{k_{\max}-2}\le a(1+a)^{k_{\max}-1}$ neighbors.\qedhere
\end{itemize}
\end{proof}
In the actual merge we do not apply $\CNOT_{Y_1\to W_1}$. Instead we leave $Y_1$ unmeasured after $H_{Y_1}$ as a coherent record register; the branch with hop record $r$ carries the Pauli byproduct $X_{W_1}^r$ on $W_1$, which joins the Pauli frame and is corrected only at the end. Additionally, the parameter bounds in this lemma are deliberately loose; the catalyst construction below gives much sharper control.

\paragraph{Why the one-wire merge is not yet enough.}
\Cref{lem:one-wire-merge} dropped the read-only register $Y_{\rm ro}$, which returns as external controls in \cref{sec:catalyst}, and still leaves two obstacles unresolved.
First, a single gate of $D_2$ can touch several wires of $Y_1$.
Under the hop shift $w\mapsto w+r$, a multi-wire gate such as $(-1)^{w_1w_2\,y_1^{(2)}y_2^{(2)}}$ expands as
\[
    (w_1{+}r_1)(w_2{+}r_2)\,y_1^{(2)}y_2^{(2)} \;=\; w_1w_2\,y_1^{(2)}y_2^{(2)}+r_1\,w_2\,y_1^{(2)}y_2^{(2)}+r_2\,w_1\,y_1^{(2)}y_2^{(2)}+r_1r_2\,y_1^{(2)}y_2^{(2)} ,
\]
introducing an error phase $(-1)^{r_1r_2\,y_1^{(2)}y_2^{(2)}}$ that acts on two wires behind $H_{Y_1}$.
We cannot absorb this error into the frame (it is a record-controlled $CZ$), we cannot apply it after $H_{Y_1}$ (that would recreate a diagonal after the Hadamards), and pushing it before $H_{Y_1}$ conjugates $CZ$ by $H\otimes H$ instead of using $ZH=HX$, yielding a controlled $(H\otimes H)\,CZ\,(H\otimes H)$ that is not a basis permutation and cannot commute back through the diagonal.
Second, even under the one-wire assumption, substituting $F$ into $D_1$ can square the gate degree ($k'_{\max}\le k_{\max}^2$) at every merge pass.
In \cref{sec:catalyst,sec:shared-port,sec:stage2} we lift both obstacles using catalysts (first splitting $D_2$, and then splitting $D_1$ as well to keep the degree bounded across all passes).

\subsection{The general catalytic merge gadget}\label{sec:catalyst}
We now return to two consecutive blocks $H_{Y_2}D_2H_{Y_1}D_1$ of a Hadamard--diagonal chain (\cref{def:hd-chain}), dropping the simplifications of \cref{sec:merge-two}: a gate of $D_2$ may touch several wires of $Y_1$, and $D_1$ may read the read-only register $Y_{\rm ro}$ and incoming labels.
The merge follows the same three steps (hop, pop-out, and commuting $U_F$ back) together with the degree analysis.
The catalyst of \cref{lem:catalyst} makes Steps~2 and~3 work in general, solving three problems:
\begin{enumerate}
    \item \emph{Multi-wire gates.} A gate of $D_2$ on several wires of $Y_1$ gives record products such as $r_1r_2$ after the hop. The error is then not linear in the records and does not pop out (\cref{sec:merge-two}). The catalyst splits each gate into pieces controlled by parities, and a parity shifts linearly: $p_S(w\oplus r)=p_S(w)\oplus h_S(r)$.
    \item \emph{Degree growth.} In \cref{lem:one-wire-merge} the shift polynomial has $\deg\Phi\le k_{\max}-1$, so the degree can square at every merge. With catalysts, $q$ and $\Phi$ are quadratic, and the merged diagonal has degree at most $10$ on every pass.
    \item \emph{Corrections from $D_1$.} In a full pass, $D_1$ is itself split by catalysts. Their Bell readouts leave Pauli $Z$ byproducts on $Y_1$, which $H_{Y_1}$ converts into Pauli $X$ flips ($HZ=XH$) that shift the controls of the catalyst pieces of $D_2$ by products of up to three records and labels. A second, inner catalyst splits these products again.
\end{enumerate}
For now, the read-only register $Y_{\rm ro}$ enters only $D_1$, where $D_1$ stays unsplit and $Y_{\rm ro}$ acts as external controls. Before Stage~2 splits both $D_1$ and $D_2$ with catalysts, a short depth-$1$ fanout preprocessing at the start of \cref{sec:shared-port} eliminates $Y_{\rm ro}$ into private copies inside the adaptive registers $Y_j$, ensuring that every catalyst switch depends only on fixed teleportation and readout outcomes even for arbitrary coherent inputs on $Y_{\rm ro}$.

We keep the notation of \cref{sec:merge-two}: $y^{(0)}$, $y^{(1)}$, and $y^{(2)}$ denote the bitstrings on $Y_0$, $Y_1$, and $Y_2$, and $y_{\rm ro}$ denotes the bitstring on $Y_{\rm ro}$.
Stage~1 (this subsection) splits every gate of $D_2$ and merges the pair (\cref{lem:one-pass-merge}) using one additional tool, the switched Bell readout (\cref{lem:switched-readout}), solving problem~1.
\Cref{sec:shared-port} then supplies the inputs via Bell teleportation into prepared registers, and Stage~2 (\cref{sec:stage2}, \cref{lem:general-merge}) splits $D_1$ as well and adds an inner catalyst, solving problems~2 and~3.

\paragraph{Stage 1: splitting every gate of $D_2$ across the hop.}
We follow the three steps of \cref{sec:merge-two}.
In Step~1, replacing $H_{Y_1}$ by a teleportation hop moves each wire $y_i^{(1)}$ of $Y_1$ onto a fresh hop wire $w_i\in W_1$ with record $r_i$, so $D_2$ now acts on $W_1$ with each hop wire carrying the shifted bit $w_i\oplus r_i$.
In \cref{sec:merge-two} this shift could be corrected directly: every gate of $D_2$ read one hopped wire, so the error $(-1)^{r\cdot\Phi}$ was linear in $r$. A gate on several hopped wires instead gives products such as $r_1r_2$ (problem~1).
We therefore first split every gate of $D_2$ with a catalyst (\cref{lem:catalyst}): each piece is then controlled by a parity of a subset of its input wires, and a parity shifts linearly under $w_i\mapsto w_i\oplus r_i$.

Concretely, replace every monomial gate $C_kZ$ of $D_2$ by its own private catalyst from \cref{lem:catalyst}: $2^k-1$ commuting controlled-swap blocks $V_S = (B A_S)^{p_S}$ acting on disjoint one-hot $\mathbb Z_{2^k}$ registers $\kappa_S$, where $p_S$ is the parity of the gate inputs indexed by $S$ and $A_S\in\{A_+,A_-\}$ is chosen according to $(-1)^{|S|-1}$.
(We collect the full wire and monomial counts in \cref{lem:one-pass-merge}.)

Now perform the teleportation hop on $Y_1$, moving each $y_i^{(1)}$ onto $w_i\in W_1$ with Pauli byproduct $X^{r_i}$.
Each controlled-swap block sees the shifted bits $w_i\oplus r_i$, and unlike a monomial $(w_1\oplus r_1)(w_2\oplus r_2)$, a subset parity splits linearly:
\[
    p_S(w\oplus r,\,y^{(2)}) \;=\; p_S(w,y^{(2)})\oplus h_S(r),
    \qquad
    h_S(r) \;=\; \bigoplus_{i\in S\cap W_1} r_i .
\]
Because $A_S^2 = I$, the controlled-swap block $V_S = (B A_S)^{p_S\oplus h_S}$ factors as
\[
    (B A_S)^{p_S\oplus h_S} \;=\; B^{p_S\oplus h_S}\,A_S^{h_S}\,A_S^{p_S} .
\]
Of these three factors, the rightmost (first in time), $A_S^{p_S(w,y^{(2)})}$, acts only on $\kappa_S$ controlled by $(W_1,Y_2)$, so it commutes with the hop edges $(-1)^{y^{(1)}\cdot w}$ and runs offline inside $U_{\rm prep}$.
The leftmost factor, $B^{p_S\oplus h_S}$, is absorbed by consuming the catalyst with the Bell readout of \cref{lem:catalyst-bell}, measuring $\kappa_S$ in a Bell basis $\bra{\gamma'}$ paired along $B$: since $\bra{\gamma'}B = (-1)^{m_S}\bra{\gamma'}$ with singlet parity $m_S$,
\[
    \bra{\gamma'}B^{p_S\oplus h_S} \;=\; (-1)^{m_S(p_S\oplus h_S)}\bra{\gamma'} .
\]
This is \cref{lem:catalyst-bell} with control bit $p_S\oplus h_S$ in place of $p_S$.
It leaves $Z^{m_S}$ on the wires of $S$ in $W_1$ and $Y_2$, together with the scalar branch sign $(-1)^{m_S h_S(r)}$, which depends only on the readout outcomes $(r,\gamma')$ (and cancels identically once the Pauli-$Z$ byproducts on $W_1$ are ordered to the right of $X_{W_1}^r$, see \cref{lem:one-pass-merge}).
Thus only the middle, record-controlled swap layer $A_S^{h_S}$ remains to be implemented before the Bell readout:
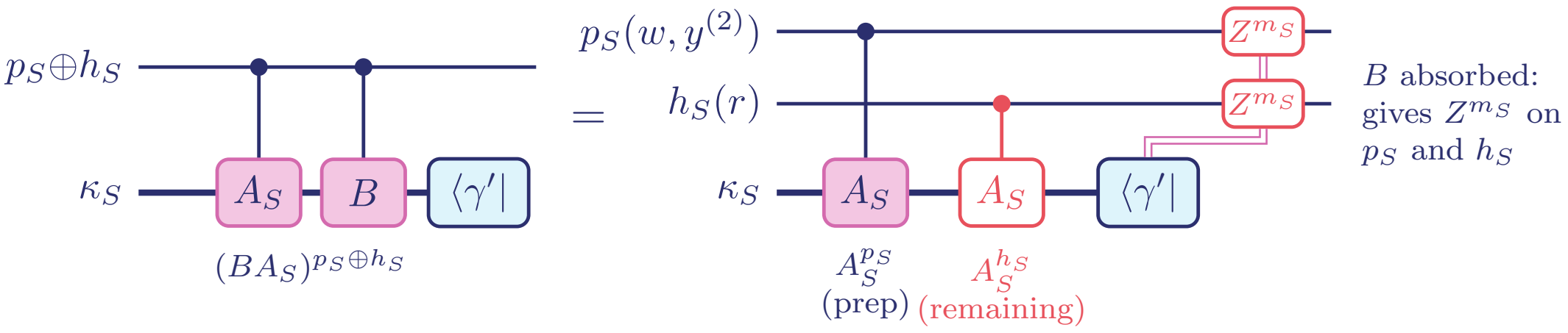
\begin{center}
\begin{tikzpicture}[x=0.94cm,y=1cm]
  \tikzset{
    swbox/.style={draw=qpink, fill=qpinklight, text=qnavy, line width=0.9pt, rounded corners=3pt, minimum height=6mm, minimum width=7.5mm, font=\small},
    rbox/.style={draw=qred, fill=white, text=qred, line width=0.9pt, rounded corners=3pt, minimum height=6mm, minimum width=7.5mm, font=\small},
    mbox/.style={draw=qnavy, fill=qblue!20, text=qnavy, line width=0.9pt, rounded corners=3pt, minimum height=6mm, minimum width=9mm, font=\small},
    bundle/.style={draw=qnavy, line width=1.6pt},
    note/.style={font=\scriptsize, text=qnavy, align=center},
    eq/.style={font=\large, text=qnavy},
  }
\draw[wire] (0,-0.32) -- (3.8,-0.32); \node[lbl, left] at (0,-0.32) {$p_S{\oplus}h_S$};
  \draw[bundle] (0,-1.45) -- (3.5,-1.45); \node[lbl, left] at (0,-1.45) {$\kappa_S$};
  \draw[qnavy, line width=0.9pt] (1.15,-0.32) -- (1.15,-1.45);
  \node[ctrl] at (1.15,-0.32) {};
  \node[swbox] at (1.15,-1.45) {$A_S$};
  \draw[qnavy, line width=0.9pt] (2.15,-0.32) -- (2.15,-1.45);
  \node[ctrl] at (2.15,-0.32) {};
  \node[swbox] at (2.15,-1.45) {$B$};
  \node[mbox] at (3.25,-1.45) {$\bra{\gamma'}$};
  \node[note, anchor=north] at (1.65,-1.82) {$(B A_S)^{p_S\oplus h_S}$};

  \node[eq] at (4.3,-0.8) {$=$};

\draw[wire] (6.1,0) -- (11.4,0); \node[lbl, left] at (6.1,0) {$p_S(w,y^{(2)})$};
  \draw[wire] (6.1,-0.65) -- (11.4,-0.65); \node[lbl, left] at (6.1,-0.65) {$h_S(r)$};
  \draw[bundle] (6.1,-1.45) -- (10.1,-1.45); \node[lbl, left] at (6.1,-1.45) {$\kappa_S$};
  \draw[qnavy, line width=0.9pt] (6.95,0) -- (6.95,-1.45);
  \node[ctrl] at (6.95,0) {};
  \node[swbox] at (6.95,-1.45) {$A_S$};
  \node[note, anchor=north] at (6.95,-1.82) {$A_S^{p_S}$\\(prep)};
  \draw[qred, line width=0.9pt] (8.25,-0.65) -- (8.25,-1.45);
  \node[ctrl, fill=qred] at (8.25,-0.65) {};
  \node[rbox] at (8.25,-1.45) {$A_S$};
  \node[note, text=qred, anchor=north] at (8.25,-1.82) {$A_S^{h_S}$\\(remaining)};
  \node[mbox] (gm) at (9.65,-1.45) {$\bra{\gamma'}$};
  \node[corr, minimum height=4.2mm, inner sep=1pt, font=\scriptsize] (zp) at (10.75,0) {$Z^{m_S}$};
  \node[corr, minimum height=4.2mm, inner sep=1pt, font=\scriptsize] (zh) at (10.75,-0.65) {$Z^{m_S}$};
  \draw[cwire] (gm.north) -- (9.65,-0.98) -- (10.75,-0.98) -- (zh.south);
  \draw[cwire] (zh.north) -- (zp.south);
  \node[note, anchor=west, align=left] at (11.55,-0.75) {$B$ absorbed:\\gives $Z^{m_S}$ on\\$p_S$ and $h_S$};
\end{tikzpicture}
 \end{center}
\paragraph{Switching the Bell readout.}
Recall from \cref{lem:catalyst,lem:catalyst-bell} that $B$ is a fixed perfect matching pairing every even wire of $\kappa_S$ with an odd wire (by abuse of notation, $B$ also denotes the swap unitary exchanging each pair), while $A_S$ is a layer of disjoint swaps preserving wire parity.
We do not apply the remaining swap layer $A_S^{h_S}$ as a gate either.
Swapping wires just before a Bell measurement along $B$ is the same as measuring along the switched pairing $A_S^{h_S} B A_S^{h_S}$: the record $h_S$ only selects which pairing of $\kappa_S$ is measured.
For example, on $\mathbb Z_4$, $B$ pairs $(0,1),(2,3)$ and $A_+$ swaps $e_1\leftrightarrow e_3$, so putting $A_+$ before the $B$-pairing measures the pairs $(0,3),(2,1)$:
\begin{center}
\begin{tikzpicture}[x=1cm,y=1cm]
  \tikzset{
    bell/.style={draw=qnavy, fill=qblue!20, text=qnavy, line width=0.9pt, rounded corners=3pt, font=\scriptsize},
    note/.style={font=\scriptsize, text=qnavy, align=left},
    eq/.style={font=\large, text=qnavy},
  }
  \newcommand{\swapx}[1]{\draw[qnavy, line width=0.9pt] ($#1+(-0.09,-0.09)$) -- ($#1+(0.09,0.09)$) ($#1+(-0.09,0.09)$) -- ($#1+(0.09,-0.09)$);}
  \def\dy{0.52}
\foreach \i in {0,...,3} {
    \draw[wire] (0,{-\i*\dy}) -- (3.0,{-\i*\dy});
    \node[lbl, left] at (0,{-\i*\dy}) {$e_{\i}$};
  }
  \draw[qnavy, line width=0.9pt] (1.05,{-\dy}) -- (1.05,{-3*\dy});
  \swapx{(1.05,{-\dy})} \swapx{(1.05,{-3*\dy})}
  \node[note, align=center, anchor=north] at (1.05,{-3*\dy-0.18}) {$A_+$};
\node[bell, minimum width=9mm, minimum height=7.5mm] at (2.75,{-0.5*\dy}) {Bell};
  \node[bell, minimum width=9mm, minimum height=7.5mm] at (2.75,{-2.5*\dy}) {Bell};
  \node[note, align=center, anchor=north] at (2.75,{-3*\dy-0.18}) {$\bra{\gamma'}$ on $B$};

  \node[eq] at (3.95,{-1.5*\dy}) {$=$};

\foreach \i in {0,...,3} {
    \draw[wire] (4.8,{-\i*\dy}) -- (6.3,{-\i*\dy});
    \node[lbl, left] at (4.8,{-\i*\dy}) {$e_{\i}$};
  }
\draw[wire] (6.3,{-\dy}) -- (6.7,{-\dy});
  \draw[wire] (6.3,{-2*\dy}) -- (6.7,{-2*\dy});
  \node[bell, minimum width=9mm, minimum height=7.5mm] at (6.7,{-1.5*\dy}) {Bell};
\draw[wire] (6.3,0) -- (7.9,0) -- (7.9,{-0.65*\dy});
  \draw[wire] (6.3,{-3*\dy}) -- (7.9,{-3*\dy}) -- (7.9,{-2.35*\dy});
  \node[bell, minimum width=9mm, minimum height=7.5mm] at (7.9,{-1.5*\dy}) {Bell};
  \node[note, align=center, anchor=north] at (7.3,{-3*\dy-0.18}) {$\bra{\gamma}$ on $A_+BA_+$};

  \node[note, anchor=west] at (8.75,{-1.5*\dy}) {$\bra{\gamma'}A_+ = \bra{\gamma}$:\\swapping $e_1\leftrightarrow e_3$ before\\measuring $(0,1),(2,3)$\\measures $(0,3),(2,1)$};
\end{tikzpicture}
 \end{center}
Writing each Bell measurement as a $CZ$ layer boxed in by Hadamards turns the switch $A_S^{h_S}$ into $CZ$ gates with a single control on $h_S$, while absorbing $B^{p_S\oplus h_S}$ updates the Pauli frame by $Z^{m_S}$.

\begin{lemma}[Switched Bell readout]\label{lem:switched-readout}
Let $\kappa_S$ carry a perfect matching $B$ pairing every even wire with an odd wire, and a swap layer $A$ preserving wire parity, with $A^2=B^2=I$.
Let $H_{\rm odd}$ apply Hadamards to the odd-indexed wires of $\kappa_S$, write the Bell readout along $B$ as $R_B = H_{\kappa_S}(-1)^{q_0}H_{\rm odd}$ with $q_0(z)=\sum_{(u,v)\in B}z_uz_v$, and set $q_{ABA}(z)=\sum_{(u,v)\in ABA}z_uz_v$ and $\Delta q(z)=q_0(z)+q_{ABA}(z)=\sum_{(u,v)\in B\triangle ABA}z_uz_v$.
Then for all control bits $p,h\in\{0,1\}$ and every raw Bell outcome $\beta'_{\kappa_S}\in\F_2^{|\kappa_S|}$, writing $\beta_{\kappa_S} := A^h\beta'_{\kappa_S}$ for the relabeled \emph{Bell string},
\[
    \bra{\beta'_{\kappa_S}}\,R_B\,(BA)^{p\oplus h}
    \;=\;
    (-1)^{m_S(p\oplus h)}\,\bra{\beta_{\kappa_S}}\,H_{\kappa_S}\,(-1)^{h\,\Delta q}\,(-1)^{q_0}\,H_{\rm odd}\,A^p ,
\]
where the singlet parity $m_S$ is given by
\[
    m_S \;=\; q_0(\beta'_{\kappa_S}) \;=\; q_0(\beta_{\kappa_S}) + h\,\Delta q(\beta_{\kappa_S}) \pmod 2 .
\]
In particular, the remaining swap layer $A^h$ becomes a layer of $CCZ$ gates on $B\triangle ABA$ controlled on $h$ (boxed between $H_{\rm odd}$ and $H_{\kappa_S}$), and when $h$ is linear in earlier records, $m_S$ has degree at most $3$ in those records and $\beta_{\kappa_S}$.
\end{lemma}

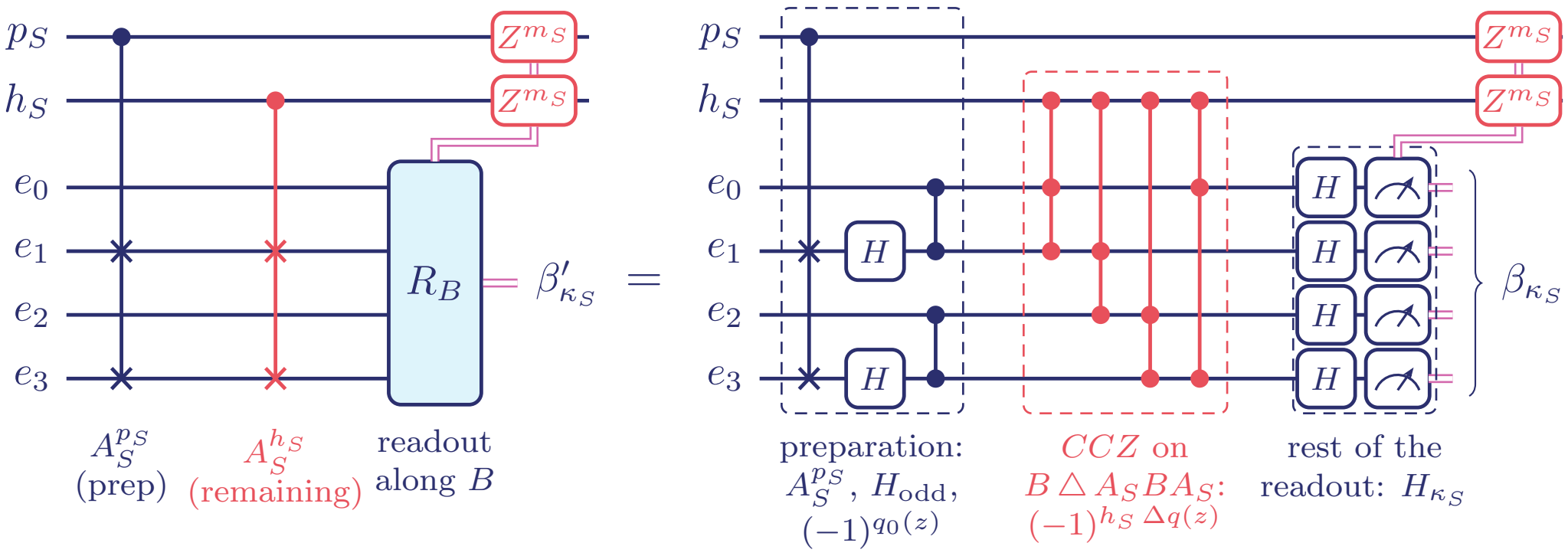
\begin{figure}[tbp]
\centering
\begin{tikzpicture}[x=0.95cm,y=1cm]
  \tikzset{
    hg/.style={gate, minimum width=5mm, minimum height=5mm, inner sep=1pt, font=\scriptsize},
    note/.style={font=\scriptsize, text=qnavy, align=center},
    eq/.style={font=\large, text=qnavy},
    rc/.style={circle, fill=qred, inner sep=0pt, minimum size=4.5pt},
    rbig/.style={draw=qnavy, fill=qblue!20, text=qnavy, line width=0.9pt, rounded corners=3pt, font=\small},
  }
  \newcommand{\swapx}[2][qnavy]{\draw[#1, line width=0.9pt] ($#2+(-0.09,-0.09)$) -- ($#2+(0.09,0.09)$) ($#2+(-0.09,0.09)$) -- ($#2+(0.09,-0.09)$);}
  \newcommand{\measb}[2]{\node[gate, minimum width=5.5mm, minimum height=5mm, inner sep=0pt] (mb) at (#1,#2) {};
    \draw[qnavy, line width=0.6pt] ($(mb.center)+(-1.9mm,-1.0mm)$) arc[start angle=160, end angle=20, radius=2.0mm];
    \draw[qnavy, line width=0.6pt, -{Stealth[length=1.1mm]}] ($(mb.center)+(0,-1.0mm)$) -- ++(55:2.4mm);}
  \def\dy{0.55}
  \def\ey#1{-0.75-#1*\dy}
  \def\yp{0.55}
\draw[wire] (0,\yp) -- (4.75,\yp); \node[lbl, left] at (0,\yp) {$p_S$};
  \draw[wire] (0,0) -- (4.75,0); \node[lbl, left] at (0,0) {$h_S$};
  \foreach \i in {0,...,3} {\draw[wire] (0,{\ey{\i}}) -- (3.00,{\ey{\i}}); \node[lbl, left] at (0,{\ey{\i}}) {$e_{\i}$};}
\draw[qnavy, line width=0.9pt] (0.50,\yp) -- (0.50,{\ey{3}}); \node[ctrl] at (0.50,\yp) {};
  \swapx{(0.50,{\ey{1}})} \swapx{(0.50,{\ey{3}})}
\draw[qred, line width=0.9pt] (1.90,0) -- (1.90,{\ey{3}}); \node[rc] at (1.90,0) {};
  \swapx[qred]{(1.90,{\ey{1}})} \swapx[qred]{(1.90,{\ey{3}})}
\node[rbig, minimum width=8mm, minimum height=21mm] (rb) at (3.35,{\ey{1.5}}) {$R_B$};
  \draw[cwire] (rb.east) -- (4.10,{\ey{1.5}});
  \node[font=\small, text=qnavy, anchor=west] at (4.12,{\ey{1.5}}) {$\beta'_{\kappa_S}$};
  \node[note, anchor=north] at (0.50,{\ey{3}-0.3}) {$A_S^{p_S}$\\(prep)};
  \node[note, anchor=north, text=qred] at (1.90,{\ey{3}-0.3}) {$A_S^{h_S}$\\(remaining)};
  \node[note, anchor=north] at (3.35,{\ey{3}-0.3}) {readout\\along $B$};
\node[corr, minimum height=4.2mm, inner sep=1pt, font=\scriptsize] (zlp) at (4.25,\yp) {$Z^{m_S}$};
  \node[corr, minimum height=4.2mm, inner sep=1pt, font=\scriptsize] (zlh) at (4.25,0) {$Z^{m_S}$};
  \draw[cwire] (3.35,{\ey{1.5}+1.05}) -- (3.35,-0.36) -- (4.25,-0.36) -- (zlh.south);
  \draw[cwire] (zlh.north) -- (zlp.south);

  \node[eq] at (5.25,{\ey{1.5}}) {$=$};

\def\xo{6.3}
  \draw[wire] (\xo,\yp) -- ({\xo+7.3},\yp); \node[lbl, left] at (\xo,\yp) {$p_S$};
  \draw[wire] (\xo,0) -- ({\xo+7.3},0); \node[lbl, left] at (\xo,0) {$h_S$};
  \foreach \i in {0,...,3} {\draw[wire] (\xo,{\ey{\i}}) -- ({\xo+6.25},{\ey{\i}}); \node[lbl, left] at (\xo,{\ey{\i}}) {$e_{\i}$};}
\draw[qnavy, line width=0.9pt] ({\xo+0.45},\yp) -- ({\xo+0.45},{\ey{3}}); \node[ctrl] at ({\xo+0.45},\yp) {};
  \swapx{({\xo+0.45},{\ey{1}})} \swapx{({\xo+0.45},{\ey{3}})}
  \foreach \i in {1,3} \node[hg] at ({\xo+1.05},{\ey{\i}}) {$H$};
  \foreach \u/\v in {0/1,2/3} {\draw[qnavy, line width=0.9pt] ({\xo+1.6},{\ey{\u}}) -- ({\xo+1.6},{\ey{\v}}); \node[ctrl] at ({\xo+1.6},{\ey{\u}}) {}; \node[ctrl] at ({\xo+1.6},{\ey{\v}}) {};}
  \draw[region] ({\xo+0.2},{\yp+0.25}) rectangle ({\xo+1.85},{\ey{3}-0.3});
  \node[note, anchor=north] at ({\xo+1.02},{\ey{3}-0.35}) {preparation:\\$A_S^{p_S}$, $H_{\rm odd}$,\\$(-1)^{q_0(z)}$};
\foreach \x/\u/\v in {2.65/0/1, 3.1/1/2, 3.55/2/3, 4.0/0/3} {
    \draw[qred, line width=0.9pt] ({\xo+\x},0) -- ({\xo+\x},{\ey{\v}});
    \node[rc] at ({\xo+\x},0) {};
    \node[rc] at ({\xo+\x},{\ey{\u}}) {}; \node[rc] at ({\xo+\x},{\ey{\v}}) {};
  }
  \draw[region, draw=qred] ({\xo+2.4},0.25) rectangle ({\xo+4.25},{\ey{3}-0.3});
  \node[note, anchor=north, text=qred] at ({\xo+3.32},{\ey{3}-0.35}) {$CCZ$ on\\$B\,\triangle\,A_SBA_S$:\\$(-1)^{h_S\,\Delta q(z)}$};
\foreach \i in {0,...,3} \node[hg] at ({\xo+5.15},{\ey{\i}}) {$H$};
  \foreach \i in {0,...,3} {\measb{\xo+5.8}{\ey{\i}} \draw[cwire] ({\xo+6.08},{\ey{\i}}) -- ({\xo+6.3},{\ey{\i}});}
  \draw[region] ({\xo+4.85},{\ey{0}+0.35}) rectangle ({\xo+6.15},{\ey{3}-0.3});
  \node[note, anchor=north] at ({\xo+5.5},{\ey{3}-0.35}) {rest of the\\readout: $H_{\kappa_S}$};
  \draw[decorate, decoration={brace, amplitude=3pt}, qnavy] ({\xo+6.45},{\ey{0}+0.15}) -- ({\xo+6.45},{\ey{3}-0.15})
    node[midway, right=4pt, font=\small, text=qnavy] {$\beta_{\kappa_S}$};
\node[corr, minimum height=4.2mm, inner sep=1pt, font=\scriptsize] (zrp) at ({\xo+6.9},\yp) {$Z^{m_S}$};
  \node[corr, minimum height=4.2mm, inner sep=1pt, font=\scriptsize] (zrh) at ({\xo+6.9},0) {$Z^{m_S}$};
  \draw[cwire] ({\xo+5.8},{\ey{0}+0.26}) -- ({\xo+5.8},-0.33) -- ({\xo+6.9},-0.33) -- (zrh.south);
  \draw[cwire] (zrh.north) -- (zrp.south);
\end{tikzpicture}
 \caption{\Cref{lem:switched-readout} on $\mathbb Z_4$, with $A_S=A_+$ ($e_1\leftrightarrow e_3$) and $B=\{(0,1),(2,3)\}$. Left: $A_S^{p_S}$ in preparation, the remaining $A_S^{h_S}$, and $R_B$ along $B$ (with $B^{p_S\oplus h_S}$ absorbed). Right: writing $R_B = H_{\kappa_S}(-1)^{q_0}H_{\rm odd}$ puts $H_{\rm odd}$ and $(-1)^{q_0}$ into preparation, turns $A_S^{h_S}$ into $CCZ$ gates on the $4$-cycle $B\,\triangle\,A_SBA_S$ (each a $CZ$ controlled by $h_S$, giving $(-1)^{h_S\Delta q}$), and leaves $H_{\kappa_S}$ with outcome $\beta_{\kappa_S}=A_S^{h_S}\beta'_{\kappa_S}$. On both sides, absorbing $B^{p_S\oplus h_S}$ adds $Z^{m_S}$ to the Pauli frame on $p_S$ and the sign $(-1)^{m_S h_S}$, where the singlet parity is $m_S = q_0(\beta'_{\kappa_S}) = q_0(\beta_{\kappa_S}) + h_S\,\Delta q(\beta_{\kappa_S})$.}
\label{fig:switched-readout}
\end{figure}

\begin{proof}
A Bell measurement on an even--odd pair $(u,v)$ can be decomposed as $H_v$, followed by $CZ_{uv}$, followed by $H_uH_v$ (a single $CZ$ edge boxed in by Hadamards). Multiplying over all pairs of $B$ therefore gives $R_B=H_{\kappa_S}(-1)^{q_0}H_{\rm odd}$.

Because $A$ swaps wires while preserving even and odd parity, it commutes with both $H_{\rm odd}$ and $H_{\kappa_S}$ and merely relabels the $CZ$ edges of $B$ to the conjugated matching $ABA$.
Thus, when $h=1$, applying $A$ before $R_B$ replaces $(-1)^{q_0}$ by $(-1)^{q_{ABA}}$ and relabels the readout outcomes by $A$ (sending $\beta'_{\kappa_S}$ to $\beta_{\kappa_S}=A^h\beta'_{\kappa_S}$).
Since $CZ^2=I$, the difference between the two matchings is precisely the edges in their symmetric difference $B\,\triangle\,ABA$, so $(-1)^{h\,\Delta q}$ toggles between them just like the edge switching of \cref{sec:coherent}; on $\mathbb Z_4$ with $A=A_+$, this is the $4$-cycle $0\text{--}1\text{--}2\text{--}3\text{--}0$ (\cref{fig:switched-readout}).

Finally, factoring $(BA)^{p\oplus h} = B^{p\oplus h}A^hA^p$ leaves $A^p$ at the start, absorbs $B^{p\oplus h}$ into the Bell readout via \cref{lem:catalyst-bell} with sign $(-1)^{m_S(p\oplus h)}$, and turns $A^h$ into the switch $(-1)^{h\,\Delta q}$.
Under the outcome relabeling $\beta'_{\kappa_S}=A^h\beta_{\kappa_S}$, the singlet parity $m_S=q_0(\beta'_{\kappa_S})$ becomes $q_0(A^h\beta_{\kappa_S}) = q_0(\beta_{\kappa_S})+h\,\Delta q(\beta_{\kappa_S})$.
\Cref{app:switched-readout} gives the full algebraic verification.
\end{proof}
For each fixed pair $\tau=(u,v)$ of $B$, the raw Bell bits $\beta'_{\kappa_S,u},\beta'_{\kappa_S,v}$ are the eigenbits $\alpha_\tau,\beta_\tau$ of $XX$ and $ZZ$ in \cref{lem:catalyst-bell}, so $m_S = q_0(\beta'_{\kappa_S})$ is the singlet parity; under the relabeling $\beta_{\kappa_S} = A^h\beta'_{\kappa_S}$, this becomes $m_S = q_0(\beta_{\kappa_S}) + h\,\Delta q(\beta_{\kappa_S})$.
In Stage~1, the readout leaves $Z^{m_S}$ on every wire of $S$ in $W_1$ and $Y_2$ (together with the branch sign $(-1)^{m_S h_S}$).
Because $m_S = q_0(\beta_{\kappa_S}) + h_S\,\Delta q(\beta_{\kappa_S})$ depends on both the hop records $r$ and the Bell records $\beta_{\kappa_S}$, this byproduct is a $Z$ gate on $W_1$ and $Y_2$ controlled by post-Hadamard wires of $Y_1$ and $\kappa_S$; we keep it in the Pauli frame and handle it in Stage~2 and \cref{lem:pass-compose}.

\paragraph{Popping out the switched readout via $ZH=HX$.}
Applying \cref{lem:switched-readout} in Stage~1 with $A=A_S$, $p=p_S(w,y^{(2)})$, and $h=h_S(r)$ puts the swaps $A_S^{p_S}$ together with $H_{\rm odd}$ and $(-1)^{q_{0,S}}$ into the preparation (\cref{fig:switched-readout}), leaving $H_{\kappa_S}\,(-1)^{h_S\,\Delta q_S}$ after $H_{Y_1}$.
Because $h_S = \bigoplus_{i\in S\cap W_1} r_i$ is linear in the hop records, $(-1)^{h_S\Delta q_S}=\prod_i(-1)^{r_i\Delta q_S}$ splits into $CCZ$ gates with a single control $r_i$ behind $H_{Y_1}$ and two controls on catalyst wires in the computational basis.
By the $ZH=HX$ rule of Step~2 (\cref{sec:merge-two}), each gate commutes in front of $H_{Y_1}$ as a controlled-$X$ gate and joins $U_F$:
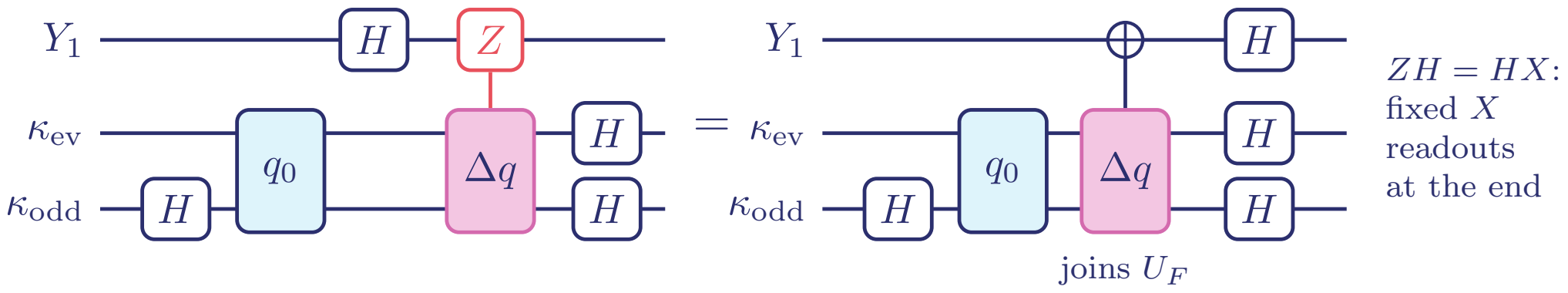
\begin{center}
\begin{tikzpicture}[x=1cm,y=1cm]
  \tikzset{
    hg/.style={gate, text=qnavy, minimum width=5.5mm, minimum height=5.2mm, font=\small},
    qbox/.style={draw=qnavy, fill=qblue!20, text=qnavy, line width=0.9pt, rounded corners=3pt, minimum height=10.5mm, minimum width=7.5mm, font=\small},
    dbox/.style={draw=qpink, fill=qpinklight, text=qnavy, line width=0.9pt, rounded corners=3pt, minimum height=10.5mm, minimum width=7.5mm, font=\small},
    zg/.style={gate, draw=qred, text=qred, minimum width=5.5mm, minimum height=5.2mm, font=\small},
    targ/.style={circle, draw=qnavy, fill=white, line width=0.8pt, inner sep=0pt, minimum size=3mm,
                 path picture={\draw[qnavy, line width=0.7pt] (path picture bounding box.north) -- (path picture bounding box.south)
                                (path picture bounding box.west) -- (path picture bounding box.east);}},
    note/.style={font=\scriptsize, text=qnavy, align=left},
    eq/.style={font=\large, text=qnavy},
  }
\draw[wire] (0,0) -- (4.85,0); \node[lbl, left] at (0,0) {$Y_1$};
  \draw[wire] (0,-0.8) -- (4.85,-0.8); \node[lbl, left] at (0,-0.8) {$\kappa_{\rm ev}$};
  \draw[wire] (0,-1.45) -- (4.85,-1.45); \node[lbl, left] at (0,-1.45) {$\kappa_{\rm odd}$};
  \node[hg] at (0.65,-1.45) {$H$};
  \node[qbox] at (1.55,-1.125) {$q_0$};
  \node[hg] at (2.35,0) {$H$};
  \node[zg] (z) at (3.35,0) {$Z$};
  \node[dbox] (dq) at (3.35,-1.125) {$\Delta q$};
  \draw[qred, line width=0.9pt] (z.south) -- (dq.north);
  \node[hg] at (4.35,-0.8) {$H$};
  \node[hg] at (4.35,-1.45) {$H$};

  \node[eq] at (5.25,-0.75) {$=$};

\draw[wire] (6.2,0) -- (10.7,0); \node[lbl, left] at (6.2,0) {$Y_1$};
  \draw[wire] (6.2,-0.8) -- (10.7,-0.8); \node[lbl, left] at (6.2,-0.8) {$\kappa_{\rm ev}$};
  \draw[wire] (6.2,-1.45) -- (10.7,-1.45); \node[lbl, left] at (6.2,-1.45) {$\kappa_{\rm odd}$};
  \node[hg] at (6.85,-1.45) {$H$};
  \node[qbox] at (7.75,-1.125) {$q_0$};
  \node[dbox] (dq2) at (8.8,-1.125) {$\Delta q$};
  \draw[qnavy, line width=0.9pt] (8.8,0) -- (dq2.north);
  \node[targ] at (8.8,0) {};
  \node[hg] at (9.95,0) {$H$};
  \node[hg] at (9.95,-0.8) {$H$};
  \node[hg] at (9.95,-1.45) {$H$};
  \node[note, align=center, anchor=north] at (8.8,-1.72) {joins $U_F$};
  \node[note, anchor=west] at (10.9,-0.75) {$ZH=HX$:\\fixed $X$\\readouts\\at the end};
\end{tikzpicture}
 \end{center}
Write $z$ for the computational-basis bitstring on all catalyst wires of $D_2$, and let $k_2$ bound the degree of every gate in $D_2$.
The degree of $\Delta q_S(z_S)$ is at most $2$, independently of $k_2$.
Writing $D_1 = (-1)^{f_1(y^{(0)},y_{\rm ro},y^{(1)})}$, commuting $U_F$ back past $D_1$ (Step~3 of \cref{sec:merge-two}) substitutes $y^{(1)} \mapsto y^{(1)} + \Phi(z)$ inside $f_1$, where each coordinate $\Phi_i(z)$ sums $\Delta q_S(z_S)$ over the catalyst registers touching wire $i$ (at most $a\cdot 4^{k_2}$ quadratic monomials whenever wire $i$ appears in $D_1$).
\paragraph{One lemma for the pop-out.}
The three steps used here, splitting a gate with a catalyst, switching the readout, and popping the switch out via $ZH=HX$, are used again in Stage~2 on other gates. We state them once, for a single monomial whose inputs are of three kinds.

\begin{lemma}[Catalytic pop-out]\label{lem:popout}
Let $(-1)^{x_1\cdots x_k}$ be a monomial gate whose $k$ inputs are of three kinds (with distinct record wires $\ell_i$):
\begin{itemize}
    \item \emph{prepared:} $x_i=z_i$, a wire in the computational basis that is available in the preparation;
    \item \emph{record:} $x_i=z_i\oplus\ell_i$, where $\ell_i$ is a record, a wire read out after its own Hadamard, and $z_i$ is a prepared wire or $0$;
    \item \emph{label:} $x_i=z_i\oplus v_i$, where $v_i$ is a fixed computational-basis label bit (such as a measurement outcome from an earlier stage) that no Hadamard touches, and $z_i$ is a prepared wire or $0$.
\end{itemize}
Replace the gate by its catalyst (\cref{lem:catalyst}), consumed by Bell readouts. The controlled-swap block for subset $S$ is then controlled by $p_S(z)\oplus h_S(\ell)\oplus g_S(v)$, the parities over $S$ of the three parts, and:
\begin{enumerate}[label=(\alph*)]
    \item \emph{Preparation.} The swaps $A_S^{p_S}$, $H_{\rm odd}$, and $(-1)^{q_{0,S}}$ act only on prepared and fresh catalyst wires and join $U_{\rm prep}$.
    \item \emph{Records.} Each record $\ell_i$ in $S$ controls $CCZ$ gates on the edges of $B\triangle A_SBA_S$. Each acts on a single wire behind its Hadamard, so $ZH=HX$ moves it before that Hadamard as a controlled-$X$ gate flipping the pre-Hadamard wire of $\ell_i$ conditioned on $\Delta q_S(z_S)$, which joins $U_F$.
    \item \emph{Labels.} Each label $v_i$ in $S$ gives the phase $(-1)^{v_i\,\Delta q_S(z_S)}$, which stays in the merged diagonal as an external control. This requires that $U_F$ does not modify any wire of $\kappa_S$.
    \item \emph{Byproducts.} The readout applies $Z^{m_S}$ to every prepared wire $z_i$ ($i\in S$, joining the Pauli frame) and multiplies the branch by the record-and-label sign
    \[
        (-1)^{\bigl(q_{0,S}(\beta_{\kappa_S})+\Delta q_S(\beta_{\kappa_S})\bigr)\,(h_S(\ell)\oplus g_S(v))} ,
    \]
    where $m_S = q_{0,S}(\beta_{\kappa_S}) + (h_S\oplus g_S)\,\Delta q_S(\beta_{\kappa_S}) \pmod 2$ has degree at most $3$ in $(\ell,v,\beta_{\kappa_S})$. In particular, when $g_S=0$, this sign equals $(-1)^{m_S h_S(\ell)}$.
    \item \emph{Cost.} The catalyst uses $(2^k-1)\,2^k$ fresh wires and adds at most $2^{2k-1}$ quadratic edge monomials (from the $2^{k-1}$ polynomials $\Delta q_S$ touching a record) to $U_F$ per record.
\end{enumerate}
\end{lemma}

\begin{figure}[tbp]
\centering
\begin{tikzpicture}[x=0.88cm,y=1cm]
  \tikzset{
    hg/.style={gate, text=qnavy, minimum width=5.6mm, minimum height=5.0mm, inner sep=1pt, font=\scriptsize},
    sbox/.style={draw=qpink, fill=qpinklight, text=qnavy, line width=0.9pt, rounded corners=3pt, minimum width=8.5mm, minimum height=5.8mm, font=\scriptsize},
    qbox/.style={draw=qnavy, fill=qblue!22, text=qnavy, line width=0.9pt, rounded corners=3pt, minimum width=7mm, minimum height=5.6mm, font=\scriptsize},
    dqbox/.style={draw=qpink, fill=qpinklight, text=qnavy, line width=0.9pt, rounded corners=3pt, minimum width=7.5mm, minimum height=5.6mm, font=\scriptsize},
    dmain/.style={draw=qpink, fill=qpinklight, text=qnavy, line width=0.9pt, rounded corners=4pt, minimum width=12mm, font=\small, align=center},
    targ/.style={circle, draw=qnavy, fill=white, line width=0.85pt, inner sep=0pt, minimum size=3.2mm,
                 path picture={\draw[qnavy, line width=0.75pt] (path picture bounding box.north) -- (path picture bounding box.south)
                                (path picture bounding box.west) -- (path picture bounding box.east);}},
    pbox/.style={draw=qred, fill=white, text=qred, line width=0.85pt, rounded corners=3pt, minimum height=5.2mm, inner sep=2.5pt, font=\scriptsize},
    rc/.style={circle, fill=qred, inner sep=0pt, minimum size=4.2pt},
    prepgrp/.style={draw=qnavy, densely dashed, line width=0.7pt, rounded corners=5pt},
    note/.style={font=\scriptsize, text=qnavy, align=center},
    hdr/.style={font=\scriptsize\bfseries, text=qnavy, align=center},
  }

\begin{scope}[yshift=4.95cm]
    \def\bx{0.80}
    \def\bY{0.00}
    \def\bu{-0.80}
    \node[hdr, anchor=west] at (-1.15,1.45) {Before: original pair $D_2\,H_{Y_1}\,D_1$};
\draw[wire] (1.2,\bx) -- (10.6,\bx); \node[lbl, left] at (1.2,\bx) {$Y_0,Y_{\rm ro}$};
    \draw[wire] (1.2,\bY) -- (10.6,\bY); \node[lbl, left] at (1.2,\bY) {$Y_1$};
    \draw[wire] (1.2,\bu) -- (10.6,\bu); \node[lbl, left] at (1.2,\bu) {$Y_2$};

\node[dmain, minimum height=14.5mm, minimum width=18mm] at (3.05,{(\bx+\bY)/2}) {$D_1$\\[-1pt]{\scriptsize$(-1)^{f_1(y^{(0)},y_{\rm ro},y^{(1)})}$}};

\node[hg, draw=qred, text=qred, minimum width=7mm, minimum height=6mm, font=\small] at (6.05,\bY) {$H_{Y_1}$};
    \node[font=\scriptsize, text=qred, anchor=south] at (6.05,{\bY+0.42}) {eliminated};

\node[dmain, minimum height=14.5mm, minimum width=18mm] at (8.85,{(\bY+\bu)/2}) {$D_2$\\[-1pt]{\scriptsize$(-1)^{f_2(y^{(1)},y^{(2)})}$}};

\node[font=\scriptsize, text=qnavy, anchor=west] at (10.65,\bx) {$Y_0,Y_{\rm ro}$};
    \node[font=\scriptsize, text=qnavy, anchor=west] at (10.65,\bY) {$Y_1$ out};
    \node[font=\scriptsize, text=qnavy, anchor=west] at (10.65,\bu) {$Y_2$ out};
  \end{scope}

\draw[qnavy, line width=1.0pt, -{Stealth[length=2.2mm]}] (5.90,3.45) -- (5.90,2.75);
  \node[note, anchor=west, align=left] at (6.15,3.10) {hop $H_{Y_1}$ onto $W_1\ket+$, split $D_2$ into\\outer catalysts $\kappa_S$, and pop out $U_F$};

\node[hdr, anchor=west] at (-1.15,2.35) {After: one-pass catalytic merge (\cref{lem:one-pass-merge})};

\def\yx{0.95}
  \def\yY{0.10}
  \def\yW{-0.75}
  \def\yu{-1.60}
  \def\yk{-2.50}

\draw[wire] (0,\yx) -- (12.25,\yx);
  \draw[wire] (0,\yY) -- (12.25,\yY);
  \draw[wire] (0,\yW) -- (12.25,\yW);
  \draw[wire] (0,\yu) -- (12.25,\yu);
  \draw[wire, line width=1.2pt] (0,\yk) -- (12.25,\yk);

\node[lbl, left] at (0,\yx) {$Y_0,Y_{\rm ro}$};
  \node[lbl, left] at (0,\yY) {$Y_1$};
  \node[lbl, left] at (0,\yW) {$W_1\;\ket{0}$};
  \node[lbl, left] at (0,\yu) {$Y_2$};
  \node[lbl, left] at (0,\yk) {$\kappa\;\ket{\kappa}$};

\node[hg] at (0.55,\yW) {$H$};
  \draw[qnavy, line width=0.9pt] (1.50,\yW) -- (1.50,\yk);
  \node[qbox,minimum height=10.5mm] at (1.50,{(\yW+\yu)/2}) {$p_S$};
  \node[sbox] at (1.50,\yk) {$A_S$};

\draw[qnavy, line width=0.9pt] (2.60,\yY) -- (2.60,\yW);
  \node[ctrl] at (2.60,\yY) {};
  \node[ctrl] at (2.60,\yW) {};
  \node[font=\tiny, text=qnavy, anchor=west] at (2.69,{(\yY+\yW)/2}) {hop $CZ$};

  \node[hg] at (3.25,\yk) {$H_{\rm odd}$};
  \node[qbox] at (4.30,\yk) {$q_0$};

\draw[qnavy, line width=0.9pt] (5.55,\yY) -- (5.55,\yk);
  \node[targ] at (5.55,\yY) {};
  \node[dqbox] at (5.55,\yk) {$\Delta q$};

\draw[prepgrp] (0.15,{\yY+0.44}) rectangle (6.25,{\yk-0.52});
  \node[hdr, anchor=south] at (3.35,{\yx+0.45}) {(1) fixed map $U_{\rm prep} = U_F\,C_{Q_0}\,U_{\rm sw}\,H_{W_1}$};

\node[note, anchor=north] at (1.15,{\yk-0.60}) {1. swaps\\$U_{\rm sw}$};
  \node[note, anchor=north] at (3.40,{\yk-0.60}) {2. fixed $C_{Q_0}$\\(hop, $H_{\rm odd}$, $q_0$)};
  \node[note, anchor=north] at (5.85,{\yk-0.60}) {3. perm.\ $U_F$\\$y^{(1)}\mathrel{+}=\Phi(z)$};

\draw[qpink, line width=1.4pt] (7.95,\yx) -- (7.95,\yk);
  \node[dmain, minimum height=14.5mm] at (7.95,{(\yx+\yY)/2}) {$D'$};
  \node[dmain, minimum height=6.4mm, font=\scriptsize] at (7.95,\yk) {$\Phi(z)$};
  \node[hdr, anchor=south] at (7.95,{\yx+0.45}) {(2) merged\\diagonal};
  \node[note, anchor=north] at (8.70,{\yk-1.15}) {$D'=(-1)^{f_1(y^{(0)},\,y_{\rm ro},\,y^{(1)}+\Phi(z))}$\\$\deg \le d_{Y_0}{+}d_{Y_{\rm ro}}{+}2d_{Y_1}$};

\node[hg] at (9.55,\yY) {$H$};
  \node[hg] at (9.55,\yk) {$H$};

  \draw[qred,line width=0.85pt] (10.15,\yY) -- (10.15,\yW);
  \node[rc] at (10.15,\yY) {};
  \node[targ,draw=qred] at (10.15,\yW) {};

\draw[qred,line width=0.85pt] (11.45,\yY) -- (11.45,\yk);
  \node[rc] at (11.45,\yY) {};
  \node[rc] at (11.45,\yk) {};
  \node[pbox] at (11.45,\yW) {$Z_{S\cap W_1}$};
  \node[pbox] at (11.45,\yu) {$Z_{S\cap Y_2}$};
  \node[note,anchor=north] at (11.45,{\yk-0.18}) {control $m_S(r,\beta_\kappa)$};

  \node[hdr, anchor=south] at (10.65,{\yx+0.45}) {(3) readout and\\corrections};

\node[font=\scriptsize, text=qnavy, anchor=west] at (12.28,\yx) {$Y_0,Y_{\rm ro}$};
  \node[font=\scriptsize, text=qnavy, anchor=west] at (12.28,\yY) {record $r$};
  \node[font=\scriptsize, text=qnavy, anchor=west] at (12.28,\yW) {$Y_1$ out (on $W_1$)};
  \node[font=\scriptsize, text=qnavy, anchor=west] at (12.28,\yu) {$Y_2$ out};
  \node[font=\scriptsize, text=qnavy, anchor=west] at (12.28,\yk) {outcome $\beta_\kappa$};
\end{tikzpicture}
 \caption{The original pair $D_2H_{Y_1}D_1$ (top) and its one-pass implementation (bottom), in time order.
The dashed box expands $U_{\rm prep}$ into $H_{W_1}$, the parity-controlled swaps, the hop $CZ$ and fixed Bell basis gates, and $U_F$.
The merged diagonal $D'=D_{\rm combined}$ precedes the readout Hadamards. The hop record controls a layer of $\CNOT$s ($\CNOT_{Y_1\to W_1}$) onto $W_1$.
Each singlet parity $m_S(r,\beta_\kappa)$ controls a $Z$ on every wire in $S\subseteq W_1\cup Y_2$.}
\label{fig:one-pass-merge}
\end{figure}
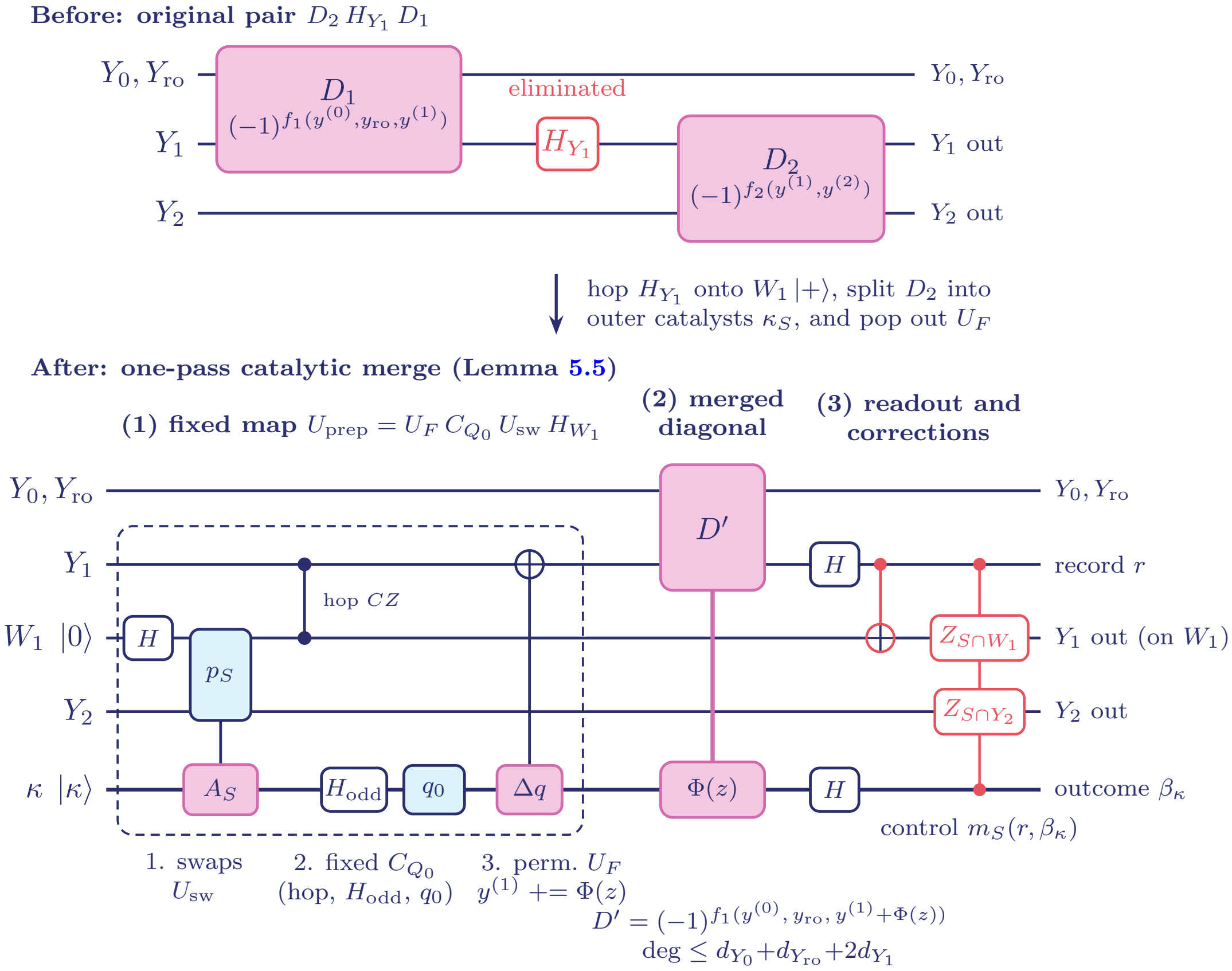

\begin{proof}
\Cref{lem:catalyst} splits the gate into pieces $(BA_S)^{x_S}$ with $x_S=\bigoplus_{i\in S}x_i=p_S\oplus h_S\oplus g_S$, which gives the controls and the wire count.
As in Stage~1, $(BA_S)^{p_S\oplus h_S\oplus g_S}=B^{p_S\oplus h_S\oplus g_S}A_S^{h_S\oplus g_S}A_S^{p_S}$. The layer $A_S^{p_S}$ reads only prepared wires, so it joins the preparation together with $H_{\rm odd}$ and $(-1)^{q_{0,S}}$ (\cref{lem:switched-readout}), giving~(a).
By \cref{lem:switched-readout} with switch bit $h_S\oplus g_S$, the remaining layer $A_S^{h_S\oplus g_S}$ becomes $(-1)^{(h_S\oplus g_S)\Delta q_S}$. The switch bit is a parity, so this splits into one factor per record and one per label.
A record factor $(-1)^{\ell_i\Delta q_S}$ has one control behind one Hadamard, so Step~2 of \cref{sec:merge-two} applies, giving~(b). A label factor stays diagonal. Since $\Delta q_S$ reads only $\kappa_S$, it commutes with $U_F$ whenever $U_F$ does not write into $\kappa_S$, giving~(c).
Absorbing $B$ leaves $(-1)^{m_S(p_S\oplus h_S\oplus g_S)}$. Because $(h_S\oplus g_S)^2 = h_S\oplus g_S \pmod 2$, the product $m_S(h_S\oplus g_S)$ simplifies modulo $2$ to $(q_{0,S}(\beta_{\kappa_S})+\Delta q_S(\beta_{\kappa_S}))(h_S\oplus g_S)$, giving~(d); $m_S$ has degree at most $3$ because $q_{0,S}$ and $\Delta q_S$ are quadratic and $h_S\oplus g_S$ is linear.
For~(e), each record lies in $2^{k-1}$ subsets $S$, and each switch has $|B\triangle A_SBA_S|\le 2^k$ edges.
\end{proof}
In Stage~1 the inputs of a gate of $D_2$ are records $w_i\oplus r_i$ on the hop wires and prepared wires $y^{(2)}$, and there are no labels. Applying \cref{lem:popout} to every gate of $D_2$ yields the standalone one-pass merge lemma (\cref{fig:one-pass-merge}).

\paragraph{The preparation unitary.}
All gates of the merge that do not read the input run in one fixed preparation on fresh wires,
\[
    U_{\rm prep}=U_F\,C_{Q_0}\,U_{\rm sw}\,H_{W_1} .
\]
In time order:
\begin{enumerate}
    \item The layer $H_{W_1}$ prepares the hop wires in $\ket+$.
    \item The swap layer $U_{\rm sw}=\prod_S A_S^{p_S(w,y^{(2)})}$ applies the controlled swaps of every catalyst piece.
    \item The fixed Clifford layer $C_{Q_0}$ applies the hop edges $(-1)^{y^{(1)}\cdot w}$ together with $H_{\rm odd}$ and the $CZ$ layer $(-1)^{q_{0,S}}$ of each catalyst's Bell readout.
    \item The permutation $U_F$ adds the popped-out shifts $\Phi_i(z)$ to the wires $y_i^{(1)}$.
\end{enumerate}
Three of these orders are forced: $H_{W_1}$ must precede $U_{\rm sw}$ because the swaps control on $W_1$; $U_{\rm sw}$ must precede $(-1)^{q_{0,S}}$ because a swap changes the readout matching, $(-1)^{q_{0,S}}A_S = A_S\,(-1)^{q_{A_S B A_S}}$; and $U_F$ must follow $C_{Q_0}$ because $U_F$ shifts $y^{(1)}$ (which the hop edges read) and controls on catalyst wires after $H_{\rm odd}$.
(Although $U_F$ commutes pairwise with $U_{\rm sw}$ in Stage~1 since $\Delta q_S$ is invariant under $A_S$, it still cannot move ahead of $C_{Q_0}$; Stage~2 loses even pairwise commutativity with $U_{\rm sw}$.)

\begin{lemma}[One-pass catalytic merge]\label{lem:one-pass-merge}
Let $D_1$ and $D_2$ be the diagonals of two consecutive blocks $H_{Y_2}D_2H_{Y_1}D_1$ of a Hadamard--diagonal chain with parameters $(m,k_{\max},L,a)$ (\cref{def:hd-chain}), where $D_1$ acts on $(Y_0,Y_{\rm ro},Y_1)$ with $L_1$ monomials of degree at most $d_{Y_0}$ in $Y_0$, $d_{Y_{\rm ro}}$ in $Y_{\rm ro}$, and $d_{Y_1}$ in $Y_1$, and $D_2$ acts on $(Y_1,Y_2)$ with $L_2$ monomials of degree at most $k_2$. A gate of $D_2$ may touch several wires of $Y_1$.
Give each monomial gate $g$ of $D_2$ its own private outer catalyst (\cref{lem:catalyst}), and abbreviate a pair $(g,S)$ (with nonempty $S\subseteq\operatorname{supp}(g)$) by $S$, collecting all catalyst registers $\kappa_S$ into $\kappa$ with state $\ket\kappa$.
Then, given a hop register $W_1$ of $|Y_1|$ qubits, there exist a circuit $U_{\rm prep}$ acting on $(Y_1,W_1,Y_2,\kappa)$ and a combined diagonal $D_{\rm combined}$ acting on $(Y_0,Y_{\rm ro},Y_1,\kappa)$ (never touching $Y_2$) such that, for every state $\ket\psi$ on $(Y_0,Y_{\rm ro},Y_1,Y_2)$,
\[
    C_{\rm correct}\,H_{Y_1,\kappa}\,D_{\rm combined}\,U_{\rm prep}\,\ket\psi\ket0_{W_1}\ket\kappa
    \;=\;
    \ket\eta_{Y_1,\kappa}\otimes\bigl(D_2H_{Y_1}D_1\ket\psi\bigr)_{Y_1\to W_1} ,
\]
where $\ket\eta$ is an auxiliary state independent of $\ket\psi$ (\cref{fig:one-pass-merge}).
On the branch with hop records $r$ on $Y_1$ and Bell records $\beta_\kappa=(\beta_{\kappa_S})_S$ on $\kappa$, one string per catalyst register $\kappa_S$, the correction $C_{\rm correct}$ removes the Pauli byproduct
\[
    P_{r,\beta_\kappa}=X_{W_1}^{\,r}\,Z_{W_1}^{\,z^{(W_1)}}\,Z_{Y_2}^{\,z^{(2)}},
    \qquad
    z^{(W_1)}_i=\sum_{S\ni i}m_S \pmod 2,
    \qquad
    z^{(2)}_j=\sum_{S\ni j}m_S \pmod 2,
\]
where $m_S(r,\beta_\kappa)$ are the singlet parities of \cref{lem:switched-readout}, each of degree at most $3$ in $(r,\beta_\kappa)$.
For bounded $k_2=\mO(1)$, the preparation $U_{\rm prep}$ runs in constant depth with fanout (in general, its depth depends only on $k_2$) and never touches $Y_0$ or $Y_{\rm ro}$. The parameters of $D_{\rm combined}$ satisfy
\[
    k'_{\max}\le d_{Y_0}+d_{Y_{\rm ro}}+2d_{Y_1},
    \qquad
    L_{D_{\rm combined}}\le L_1\,(1+a\,4^{k_2})^{d_{Y_1}},
    \qquad
    a'\le a\,(1+a\,4^{k_2})^{d_{Y_1}},
\]
where $a'$ is the incidence across the cut before $D_1$. The persistent resource uses $|W_1|+|\kappa|\le|Y_1|+L_2\,4^{k_2}$ fresh wires (excluding temporary clean fanout workspace inside $U_{\rm prep}$).
\end{lemma}

\begin{proof}
Take
\[
    U_{\rm prep}=U_F\,C_{Q_0}\,U_{\rm sw}\,H_{W_1},
    \qquad
    D_{\rm combined}=(-1)^{f_1(y^{(0)},\,y_{\rm ro},\,y^{(1)}+\Phi(z))},
\]
where $U_{\rm sw}=\prod_S A_S^{p_S(w,y^{(2)})}$ are the controlled swaps, $C_{Q_0}$ holds the hop edges and the fixed gates $(-1)^{q_{0,S}}H_{{\rm odd},S}$, and $U_F$ adds $\Phi_i(z)=\sum_{S\ni i}\Delta q_S(z_S)$ to $y_i^{(1)}$.
Stage~1 gives the identity: the hop teleports $Y_1$ onto $W_1$, \cref{lem:popout} applied to every gate of $D_2$ (records $w_i\oplus r_i$, prepared wires $y^{(2)}$) splits it and pops its switch out into $U_F$, and $U_F$ moves in front of $D_1$ as in Step~3 of \cref{sec:merge-two}.
The correction $C_{\rm correct}$ cancels the hop byproduct $X_{W_1}^r$ and the $Z^{m_S}$ byproducts left on $W_1$ and $Y_2$; in the order $X_{W_1}^rZ_{W_1}^{z^{(W_1)}}$ the record-only signs $(-1)^{m_Sh_S(r)}$ of \cref{lem:switched-readout} cancel, because moving $Z_{W_1}^{z^{(W_1)}}$ past $X_{W_1}^r$ gives the sign $(-1)^{z^{(W_1)}\cdot r}$ and
\[
    z^{(W_1)}\cdot r=\sum_i\Bigl(\sum_{S\ni i}m_S\Bigr)r_i=\sum_S m_S\,h_S(r)\pmod 2 .
\]
The preparation $U_{\rm prep}$ has depth depending only on $k_2$ (constant for $k_2=\mO(1)$): fanning out the control wires in $(W_1,Y_2)$ and each parity $p_S$ runs all controlled swaps of $U_{\rm sw}$ on disjoint catalyst registers in parallel, $C_{Q_0}$ is a fixed constant-depth Clifford layer, and $H_{Y_1} U_F H_{Y_1}$ is a product of commuting $C_3Z$ gates parallelized by \cref{cor:parallel-phases}.

For the parameters, whenever a wire $y_i^{(1)}$ appears in $D_1$, bounded incidence implies that at most $a$ gates of $D_2$ touch it; each contributes at most $2^{2k_2-1}<4^{k_2}$ quadratic terms by \cref{lem:popout}(e), so $\Phi_i(z)$ is quadratic with at most $a\cdot4^{k_2}$ terms. Substituting $y_i^{(1)}\mapsto y_i^{(1)}+\Phi_i(z)$ into a monomial of $D_1$ with at most $d_{Y_1}$ wires of $Y_1$ gives:
\begin{itemize}
    \item \emph{Degree:} at most $d_{Y_0}+d_{Y_{\rm ro}}+2d_{Y_1}$.
    \item \emph{Monomials:} at most $(1+a\,4^{k_2})^{d_{Y_1}}$ per monomial of $D_1$, hence the bound on $L_{D_{\rm combined}}$.
    \item \emph{Incidence:} an expanded monomial keeps the $(Y_0,Y_{\rm ro})$ wires of its monomial of $D_1$, so a monomial of the preceding block meets at most $a(1+a\,4^{k_2})^{d_{Y_1}}$ of them, and each meets at most $a$ preceding monomials. The diagonal $D_{\rm combined}$ does not touch $Y_2$.
    \item \emph{Width:} $|W_1|=|Y_1|$, and a gate of degree $k\le k_2$ uses $(2^k-1)\,2^k<4^{k_2}$ catalyst wires.
\end{itemize}
\end{proof}

In the actual merge we do not apply $C_{\rm correct}$; the branch with records $(r,\beta_\kappa)$ instead keeps the byproduct $P_{r,\beta_\kappa}=X_{W_1}^{\,r}Z_{W_1}^{\,z^{(W_1)}}Z_{Y_2}^{\,z^{(2)}}$ in the Pauli frame.

\paragraph{The next problem: the degree grows.}
\Cref{lem:one-pass-merge} removes $H_{Y_1}$, but the merged diagonal has higher degree than $D_1$. Each wire of $Y_1$ in a monomial of $D_1$ is replaced by $y_i^{(1)}+\Phi_i(z)$ with $\deg\Phi_i=2$, so its part on $Y_1$ doubles: $k'_{\max}\le d_{Y_0}+d_{Y_{\rm ro}}+2d_{Y_1}$.
In a later pass the merged block is merged again, the substitution repeats, and the degree can double every pass (problem~2 above). Stage~2 keeps the degree bounded by splitting the gates of $D_1$ with catalysts as well.

\subsection{Preparing the catalyst controls with Bell teleportation}\label{sec:shared-port}
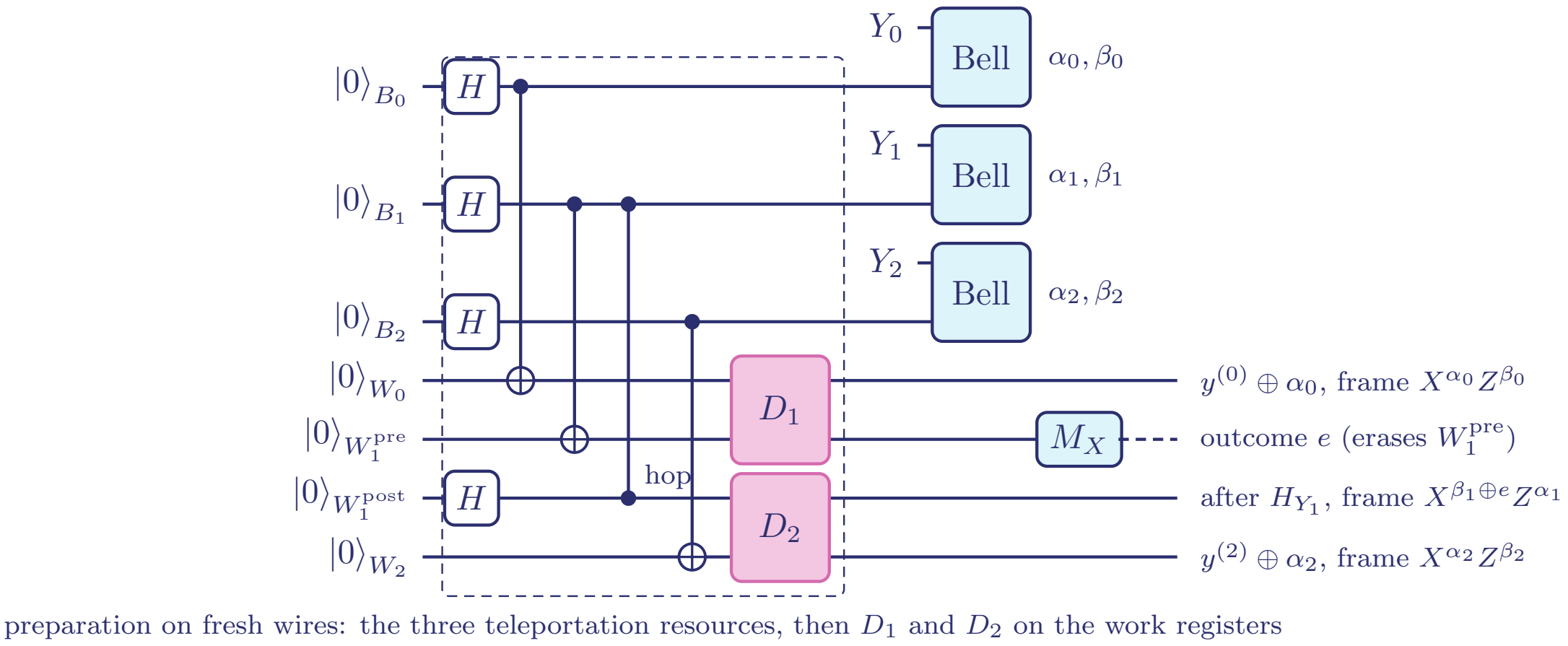
\begin{figure}[tbp]
\centering
\resizebox{\textwidth}{!}{\begin{tikzpicture}[x=1cm,y=1cm]
  \tikzset{
    dbox/.style={draw=qpink, fill=qpinklight, text=qnavy, line width=0.9pt, rounded corners=3pt, minimum width=10mm, font=\small},
    mbox/.style={draw=qnavy, fill=qblue!20, text=qnavy, line width=0.9pt, rounded corners=3pt, minimum height=6mm, minimum width=10mm, font=\small},
    hg/.style={gate, minimum width=5.5mm, minimum height=5.5mm, inner sep=1pt, font=\small},
    note/.style={font=\scriptsize, text=qnavy, align=left},
    targ/.style={circle, draw=qnavy, fill=white, line width=0.8pt, inner sep=0pt, minimum size=2.7mm,
                 path picture={\draw[qnavy, line width=0.7pt] (path picture bounding box.north) -- (path picture bounding box.south)
                                (path picture bounding box.west) -- (path picture bounding box.east);}},
  }
  \def\yya{0} \def\yna{-0.6} \def\yyb{-1.2} \def\ynb{-1.8} \def\yyc{-2.4} \def\ync{-3.0}
  \def\ywa{-3.6} \def\ywp{-4.2} \def\ywq{-4.8} \def\ywc{-5.4}
  \def\xb{5.7} \def\xe{7.7}
\foreach \y/\l in {\yna/{\ket0_{B_0}}, \ynb/{\ket0_{B_1}}, \ync/{\ket0_{B_2}}} {
    \draw[wire] (0,\y) -- (\xb,\y); \node[lbl, left] at (0,\y) {$\l$};
  }
\foreach \y/\l in {\ywa/{\ket0_{W_0}}, \ywq/{\ket0_{W_1^{\rm post}}}, \ywc/{\ket0_{W_2}}} {
    \draw[wire] (0,\y) -- (\xe,\y); \node[lbl, left] at (0,\y) {$\l$};
  }
  \draw[wire] (0,\ywp) -- (6.3,\ywp); \node[lbl, left] at (0,\ywp) {$\ket0_{W_1^{\rm pre}}$};
\node[hg] at (0.5,\yna) {$H$};
  \draw[qnavy, line width=0.9pt] (1.0,\yna) -- (1.0,\ywa); \node[ctrl] at (1.0,\yna) {}; \node[targ] at (1.0,\ywa) {};
\node[hg] at (0.5,\ynb) {$H$}; \node[hg] at (0.5,\ywq) {$H$};
  \draw[qnavy, line width=0.9pt] (1.55,\ynb) -- (1.55,\ywp); \node[ctrl] at (1.55,\ynb) {}; \node[targ] at (1.55,\ywp) {};
  \draw[qnavy, line width=0.9pt] (2.1,\ynb) -- (2.1,\ywq); \node[ctrl] at (2.1,\ynb) {}; \node[ctrl] at (2.1,\ywq) {};
  \node[font=\scriptsize, text=qnavy, anchor=west] at (2.13,{\ywq+0.22}) {hop};
\node[hg] at (0.5,\ync) {$H$};
  \draw[qnavy, line width=0.9pt] (2.75,\ync) -- (2.75,\ywc); \node[ctrl] at (2.75,\ync) {}; \node[targ] at (2.75,\ywc) {};
\node[dbox, minimum height=11mm] at (3.65,{(\ywa+\ywp)/2}) {$D_1$};
  \node[dbox, minimum height=11mm] at (3.65,{(\ywq+\ywc)/2}) {$D_2$};
  \draw[region] (0.2,-0.3) rectangle (4.3,-5.8);
  \node[note, anchor=north, align=center] at (2.25,-5.85) {preparation on fresh wires: the three teleportation resources, then $D_1$ and $D_2$ on the work registers};
\foreach \y/\yn/\l/\r in {\yya/\yna/{Y_0}/{\alpha_0,\beta_0}, \yyb/\ynb/{Y_1}/{\alpha_1,\beta_1}, \yyc/\ync/{Y_2}/{\alpha_2,\beta_2}} {
    \draw[wire] (5.05,\y) -- (\xb,\y); \node[lbl, left] at (5.05,\y) {$\l$};
    \node[mbox, minimum height=10mm] at (\xb,{(\y+\yn)/2}) {Bell};
    \node[note, anchor=west] at (6.25,{(\y+\yn)/2}) {$\r$};
  }
\node[mbox, minimum height=5mm, minimum width=8mm] at (6.7,\ywp) {$M_X$};
  \draw[wire, densely dashed] (7.1,\ywp) -- (\xe,\ywp);
\node[note, anchor=west] at (\xe+0.1,\ywa) {$y^{(0)}\oplus\alpha_0$, frame $X^{\alpha_0}Z^{\beta_0}$};
  \node[note, anchor=west] at (\xe+0.1,\ywp) {outcome $e$ (erases $W_1^{\rm pre}$)};
  \node[note, anchor=west] at (\xe+0.1,\ywq) {after $H_{Y_1}$, frame $X^{\beta_1\oplus e}Z^{\alpha_1}$};
  \node[note, anchor=west] at (\xe+0.1,\ywc) {$y^{(2)}\oplus\alpha_2$, frame $X^{\alpha_2}Z^{\beta_2}$};
\end{tikzpicture}
 }
\caption{Teleporting the registers of a pair. $Y_0$ and $Y_2$ use Bell teleportation through a Bell pair between $B_j$ and $W_j$. $Y_1$ uses gate teleportation through the hop: $B_1$ is copied onto $W_1^{\rm pre}$, and the $CZ$ to $W_1^{\rm post}$ is the hop. Inside the dashed box, prepared on fresh wires, $D_1$ acts on $(W_0,W_1^{\rm pre})$ and $D_2$ on $(W_1^{\rm post},W_2)$ before the inputs arrive. After the Bell measurements and the $X$-basis erasure $M_X$ of $W_1^{\rm pre}$ (outcome $e$), $D_1$ and $D_2$ act as shifted versions on the inputs, with the resulting Pauli frames shown on the right.}
\label{fig:teleport-y0-y2}
\end{figure}

To keep the degree of the combined diagonal from growing across passes, Stage~2 splits the gates of $D_1$ with catalysts as well.
Splitting $D_1$ introduces controlled swaps $A_{1,S}^{\,p_{1,S}}$ controlled by input parities on $Y_0$ and $Y_1$.
Just as the hop moved the swaps of $D_2$ onto fresh wires in Stage~1, we want all swaps of both $D_1$ and $D_2$ to run offline in the preparation, before the live inputs arrive (in particular, input-dependent swaps $A_{1,S}^{\,p_{1,S}}$ on $Y_1$ would otherwise fail to commute past the permutation $U_F$ produced by $D_2$).
To achieve this, we teleport all three registers $Y_0$, $Y_1$, and $Y_2$ onto fresh work registers via Bell measurements performed after the preparation (\cref{fig:teleport-y0-y2}).
\paragraph{Eliminating the read-only register $Y_{\rm ro}$.}
Before every Stage~2 pass, we remove the chain's read-only register $Y_{\rm ro}$ so that every catalyst switch depends only on fixed measurement outcomes rather than on a coherent input qubit (this eliminates both the initial $Y_{\rm ro}$ and the raw Bell outcome register $Y'_{\rm ro}$ produced by a preceding pass; see \cref{sec:count-wires}).
For each block $j$, each monomial $M$ of $D_j$, and each wire $q\in Y_{\rm ro}$ appearing in $M$, allocate one monomial-private fresh copy qubit $q^{(M)}$ in $\ket 0$ (at most $k_{\max} L$ wires in total) and fan out each $q\in Y_{\rm ro}$ onto all its copies $\{q^{(M)}\}$ in depth~$1$ (folded into $C_{\rm in}$).
Replace $q$ inside $M$ by $q^{(M)}$ and adjoin $q^{(M)}$ to $Y_j$; because no other monomial in the chain touches $q^{(M)}$, this leaves $(m, k_{\max}, L, a)$ unchanged and empties $Y_{\rm ro}$.
After the chain completes (and after the pass relabels each $q^{(M)}$ to its deterministic output wire $w_{\rm out}(q^{(M)})$), that wire has experienced only the diagonal phase $D_j$ and $H_{q^{(M)}}$ (which commutes past all later blocks).
A depth-$2$ exterior Clifford folded into $C_{\rm out}$ therefore applies $H$ on $w_{\rm out}(q^{(M)})$ and reverses the fanout from $q$ onto $w_{\rm out}(q^{(M)})$, restoring every copy wire cleanly to $\ket 0$ for arbitrary coherent inputs on $Y_{\rm ro}$.
Within each pass we may therefore assume $Y_{\rm ro}=\emptyset$.

To keep the notation simple, we first introduce the teleportations with $D_1$ and $D_2$ still unsplit.
The Bell outcomes introduce Pauli shifts on the work registers, much like the hop record $r$ in \cref{sec:merge-two}; in \cref{sec:stage2}, splitting both $D_1$ and $D_2$ with catalysts makes every piece depend only linearly on these shifts so they can be handled via switched readouts and $ZH=HX$.
Because the three registers play different roles inside the pair ($Y_0$ enters only $D_1$, $Y_1$ enters $D_1$ before $H_{Y_1}$ and $D_2$ after $H_{Y_1}$, and $Y_2$ enters only $D_2$), we use standard Bell teleportation for $Y_0$ and $Y_2$ and gate teleportation through the hop for $Y_1$.

\paragraph{Teleporting $Y_0$ and $Y_2$.}
Neither $Y_0$ nor $Y_2$ changes basis inside the pair, so we use standard Bell teleportation to move them onto fresh work registers $W_0$ and $W_2$.
For each wire $x$ of $Y_0$ or $Y_2$, we prepare on fresh wires the Bell pair
\[
    \ket\Phi \;=\; 2^{-1/2}\sum_a \ket a_{B_j}\,\ket a_{W_j},\qquad j\in\{0,2\},
\]
by preparing $\ket+$ on the Bell register $B_j$ and applying a $\CNOT$ onto $W_j$. The live wire is then Bell-measured against $B_j$ (\cref{fig:teleport-y0-y2}), transferring the state onto $W_j$ up to a Pauli byproduct that shifts the diagonal input and joins the Pauli frame.

\paragraph{Teleporting $Y_1$: gate teleportation through the hop.}
$Y_1$ is different: $D_1$ reads it before $H_{Y_1}$ and $D_2$ reads it after. Its teleportation therefore applies $H_{Y_1}$ while keeping a pre-Hadamard copy for $D_1$; this is gate teleportation~\cite{gc}, and it replaces the hop of Stage~1.
Concretely, the teleportation supplies two fresh work registers: $W_1^{\rm pre}$, which holds the value before $H_{Y_1}$ for $D_1$ to read, and $W_1^{\rm post}$, which holds the value after $H_{Y_1}$ for $D_2$ to read (so $W_1^{\rm post}$ is the hop register $W_1$ of Stage~1, and $W_1^{\rm pre}$ is its pre-Hadamard partner).
For a single wire $x$ of $Y_1$, the ideal isometry copies $x$ onto $W_1^{\rm pre}$ and applies the Hadamard onto $W_1^{\rm post}$:
\[
    V\ket x \;=\; 2^{-1/2}\sum_{b\in\{0,1\}}(-1)^{xb}\,\ket b_{W_1^{\rm post}}\,\ket x_{W_1^{\rm pre}}.
\]
On fresh wires we prepare its Choi state, with Bell register $B_1$ as input:
\[
    \ket\Omega \;=\; \tfrac12\sum_{a,b\in\{0,1\}}(-1)^{ab}\,\ket a_{B_1}\,\ket b_{W_1^{\rm post}}\,\ket a_{W_1^{\rm pre}}.
\]
This is prepared from $\ket+_{B_1}\ket+_{W_1^{\rm post}}\ket0_{W_1^{\rm pre}}$ by one $\CNOT$ from $B_1$ to $W_1^{\rm pre}$ and one hop $CZ$ between $B_1$ and $W_1^{\rm post}$ (\cref{fig:teleport-y0-y2}).

\begin{lemma}[Bell and gate teleportation]\label{lem:shared-port}
Let a live wire $x$ of $Y_j$ carry an input $\ket\psi$, and measure $x$ together with its partner wire in $B_j$ in the Bell basis with outcome $(\alpha,\beta)$, corresponding to the bra $\bra{\Phi_{\alpha\beta}}x,a\rangle=2^{-1/2}(-1)^{\beta x}[a=x\oplus\alpha]$.
\begin{enumerate}[label=(\alph*)]
    \item \emph{Bell teleportation ($Y_0$, $Y_2$).}
    \[
        \bra{\Phi_{\alpha\beta}}_{x,B_j}\,\ket\psi_x\ket\Phi \;=\; \tfrac12\,X_{W_j}^{\alpha}Z_{W_j}^{\beta}\,\ket\psi_{W_j} .
    \]
    \item \emph{Gate teleportation through the hop ($Y_1$).}
    \[
        \bra{\Phi_{\alpha\beta}}_{x,B_1}\,\ket\psi_x\ket\Omega
        \;=\;\frac{(-1)^{\alpha\beta}}{2}\,
        \Bigl(X_{W_1^{\rm post}}^{\beta}Z_{W_1^{\rm post}}^{\alpha}\otimes X_{W_1^{\rm pre}}^{\alpha}\Bigr)\,V\ket\psi .
    \]
\end{enumerate}
In both cases, fanning out extra computational-basis copies of any work wire gives each copy the same $X$ flip, and any operation applied to the work wires before the Bell measurement commutes with the measurement and acts on the flipped work wires.
\end{lemma}

\begin{proof}
For~(a), the bra enforces $a=x\oplus\alpha$ and contributes $(-1)^{\beta x}$, yielding $Z_{W_j}^\beta$ and the flip $X^\alpha$ on $W_j$.
For~(b), substituting $a=x\oplus\alpha$ and $b=b'\oplus\beta$ into $\ket\Omega$ turns $(-1)^{ab}$ into $(-1)^{xb'+\alpha b'+\beta x+\alpha\beta}$; combining with the factor $(-1)^{\beta x}$ from the Bell bra cancels $(-1)^{\beta x}$ and gives the stated branch map.
The final claim follows because the Bell measurement acts only on $(x,B_j)$ and commutes with fanout and all operations on the work wires.
\end{proof}

\paragraph{The diagonals on the work registers.}
By \cref{lem:shared-port}, we can apply $D_1$ on $(W_0,W_1^{\rm pre})$ and $D_2$ on $(W_1^{\rm post},W_2)$ inside the preparation, before the live inputs arrive (\cref{fig:teleport-y0-y2}).
Because $W_1^{\rm pre}$ remains entangled with $W_1^{\rm post}$ through $V\ket x$, we erase $W_1^{\rm pre}$ at the end by an $X$-basis measurement $M_X$ with outcome $e$ (applying $H_{W_1^{\rm pre}}$ followed by computational readout).
Projecting $W_1^{\rm pre}$ onto $\bra{e_X}$ multiplies $\ket x_{W_1^{\rm pre}}$ by $2^{-1/2}(-1)^{e x}$ (up to the branch sign $(-1)^{e\alpha_1}$), which acts as $Z^e$ before the hop and therefore flips $W_1^{\rm post}$ by $X^e$.

Moving the Pauli flips of \cref{lem:shared-port} past the diagonals shifts every diagonal input: a phase $(-1)^{f(w)}$ on a work register with flip $X^\gamma$ acts as $X^\gamma\,(-1)^{f(x\oplus\gamma)}$.
Consequently, after the Bell measurements and the erasure $M_X$,
\begin{itemize}
    \item $D_1$ acts as $D_1(y^{(0)}\oplus\alpha_0,\,y^{(1)}\oplus\alpha_1)$, and
    \item $D_2$ acts on the post-Hadamard value of $Y_1$ shifted by $\beta_1\oplus e$ and on $y^{(2)}\oplus\alpha_2$,
\end{itemize}
with Pauli frames $X^{\alpha_0}Z^{\beta_0}$ on $W_0$, $X^{\beta_1\oplus e}Z^{\alpha_1}$ on $W_1^{\rm post}$, and $X^{\alpha_2}Z^{\beta_2}$ on $W_2$.
Notice the timing difference between the shifts: the Bell outcomes $(\alpha_0,\alpha_1,\alpha_2,\beta_1)$ are available immediately after the Bell measurements, whereas the erasure bit $e$ appears only behind the final Hadamard $H_{W_1^{\rm pre}}$, playing the role of the hop record $r$ in Stage~1.
For unsplit monomial gates, the discrepancy between $D(x)$ and $D(x\oplus\gamma)$ contains products of shift bits (as in problem~1 of \cref{sec:catalyst}) and cannot be corrected directly.

\paragraph{Removing the shifts.}
As in Stage~1, \cref{sec:stage2} removes these shifts by splitting every gate of $D_1$ and $D_2$ with its catalyst: the swaps $A_{1,S}^{\,p_{1,S}}$ and $A_{2,S}^{\,p_{2,S}}$ then read the work registers in the preparation, while the shifts flip only the control parities of the catalyst pieces (\cref{lem:popout}).

\subsection{Adding an inner catalyst}\label{sec:stage2}
\emph{Why we split $D_1$.} In \cref{lem:one-pass-merge} the gates of $D_1$ stay whole, and $U_F$ substitutes into them, so the degree grows on every pass. Splitting $D_1$ with catalysts as well stops this: $U_F$ then substitutes only into the quadratic readout phases (the \emph{readout kernel} $q$) of the catalyst pieces, so $q\circ F$ has degree at most $4$ on every pass (\cref{lem:general-merge}).

\emph{Applying the catalyst to $D_1$ and $D_2$.}
After eliminating $Y_{\rm ro}$ and applying the teleportations of \cref{sec:shared-port}, $D_1$ acts on $(W_0,W_1^{\rm pre})$ and $D_2$ on $(W_1^{\rm post},W_2)$, each work register shifted by its teleportation outcomes.
We now split every gate of both $D_1$ and $D_2$ with its own outer catalyst (\cref{lem:catalyst}), writing $\kappa_1$ and $\kappa_2$ for their catalyst registers ($\kappa_2$ is the register $\kappa$ of Stage~1) and $\beta_{\kappa_1},\beta_{\kappa_2}$ for their Bell readout outcomes.
The prepared swaps $A_{1,S}^{\,p_{1,S}}$ read $(W_0,W_1^{\rm pre})$ and $A_{2,S}^{\,p_{2,S}}$ read $(W_1^{\rm post},W_2)$; since these are fresh wires, all outer swaps run in the preparation and commute, so \cref{lem:hs-parallel} parallelizes them using fanout copies that stay inside the preparation.

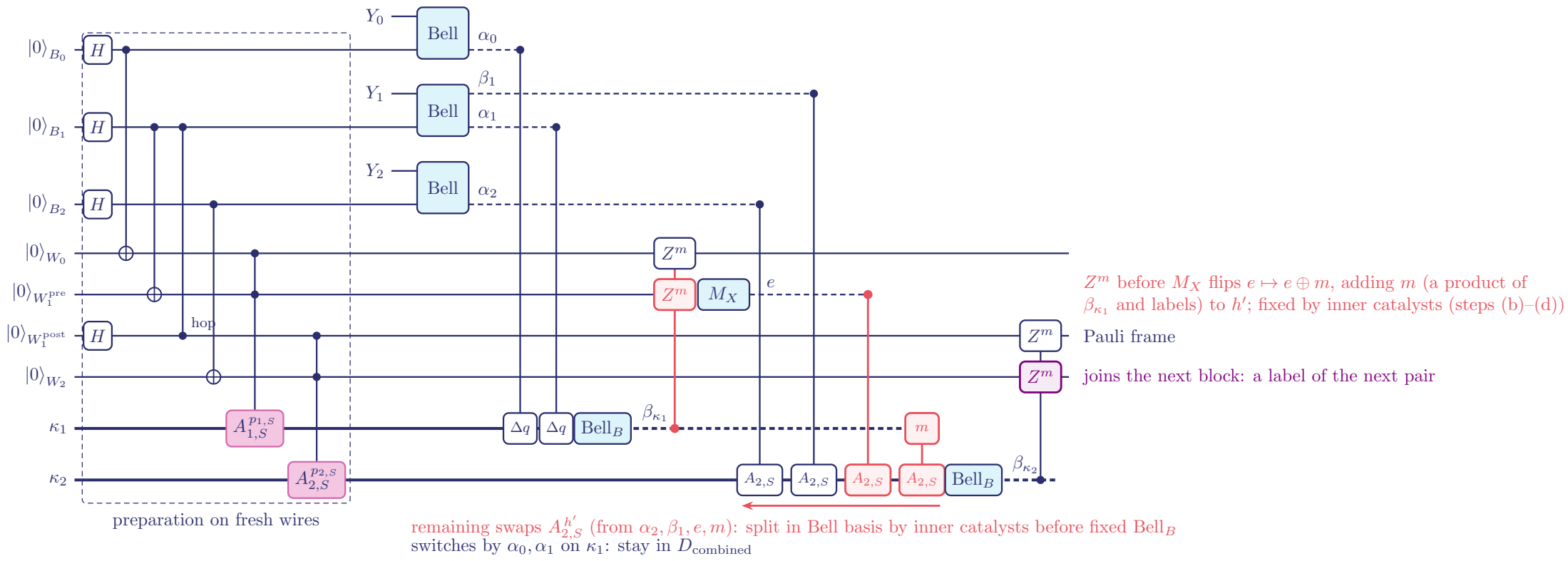
\begin{figure}[tbp]
\centering
\resizebox{\textwidth}{!}{\begin{tikzpicture}[x=1cm,y=1cm]
  \tikzset{
    swbox/.style={draw=qpink, fill=qpinklight, text=qnavy, line width=0.9pt, rounded corners=3pt, minimum height=6mm, minimum width=11mm, font=\small},
    hbox/.style={draw=qnavy, fill=white, text=qnavy, line width=0.9pt, rounded corners=3pt, minimum height=6mm, minimum width=8mm, font=\small},
    rbox/.style={draw=qred, fill=qred!8, text=qred, line width=1.1pt, rounded corners=3pt, minimum height=6mm, minimum width=8mm, font=\small},
    mbox/.style={draw=qnavy, fill=qblue!20, text=qnavy, line width=0.9pt, rounded corners=3pt, minimum height=6mm, minimum width=10mm, font=\small},
    hg/.style={gate, minimum width=5.5mm, minimum height=5.5mm, inner sep=1pt, font=\small},
    bundle/.style={draw=qnavy, line width=1.6pt},
    note/.style={font=\small, text=qnavy, align=left},
    rnote/.style={font=\small, text=qred, align=left},
    rc/.style={circle, fill=qred, inner sep=0pt, minimum size=5pt},
    targ/.style={circle, draw=qnavy, fill=white, line width=0.8pt, inner sep=0pt, minimum size=2.7mm,
                 path picture={\draw[qnavy, line width=0.7pt] (path picture bounding box.north) -- (path picture bounding box.south)
                                (path picture bounding box.west) -- (path picture bounding box.east);}},
  }
\def\yya{0} \def\yna{-0.65} \def\yyb{-1.5} \def\ynb{-2.15} \def\yyc{-3.0} \def\ync{-3.65}
  \def\ywa{-4.6} \def\ywp{-5.4} \def\ywq{-6.2} \def\ywc{-7.0}
  \def\yka{-8.0} \def\ykb{-9.0}
  \def\xb{7.15} \def\xe{19.3}
\foreach \y/\l in {\yna/{\ket0_{B_0}}, \ynb/{\ket0_{B_1}}, \ync/{\ket0_{B_2}}} {
    \draw[wire] (0,\y) -- (\xb,\y); \node[lbl, left] at (0,\y) {$\l$};
  }
  \foreach \y/\l in {\ywa/{\ket0_{W_0}}, \ywq/{\ket0_{W_1^{\rm post}}}, \ywc/{\ket0_{W_2}}} {
    \draw[wire] (0,\y) -- (\xe,\y); \node[lbl, left] at (0,\y) {$\l$};
  }
  \draw[wire] (0,\ywp) -- (12.05,\ywp); \node[lbl, left] at (0,\ywp) {$\ket0_{W_1^{\rm pre}}$};
  \draw[bundle] (0,\yka) -- (9.65,\yka); \node[lbl, left] at (0,\yka) {$\kappa_1$};
  \draw[bundle] (0,\ykb) -- (16.85,\ykb); \node[lbl, left] at (0,\ykb) {$\kappa_2$};
\node[hg] at (0.45,\yna) {$H$};
  \draw[qnavy, line width=0.9pt] (1.0,\yna) -- (1.0,\ywa); \node[ctrl] at (1.0,\yna) {}; \node[targ] at (1.0,\ywa) {};
  \node[hg] at (0.45,\ynb) {$H$}; \node[hg] at (0.45,\ywq) {$H$};
  \draw[qnavy, line width=0.9pt] (1.55,\ynb) -- (1.55,\ywp); \node[ctrl] at (1.55,\ynb) {}; \node[targ] at (1.55,\ywp) {};
  \draw[qnavy, line width=0.9pt] (2.1,\ynb) -- (2.1,\ywq); \node[ctrl] at (2.1,\ynb) {}; \node[ctrl] at (2.1,\ywq) {};
  \node[font=\scriptsize, text=qnavy, anchor=west] at (2.13,{\ywq+0.24}) {hop};
  \node[hg] at (0.45,\ync) {$H$};
  \draw[qnavy, line width=0.9pt] (2.7,\ync) -- (2.7,\ywc); \node[ctrl] at (2.7,\ync) {}; \node[targ] at (2.7,\ywc) {};
\draw[qnavy, line width=0.9pt] (3.5,\ywa) -- (3.5,\yka); \node[ctrl] at (3.5,\ywa) {}; \node[ctrl] at (3.5,\ywp) {};
  \node[swbox] at (3.5,\yka) {$A_{1,S}^{\,p_{1,S}}$};
  \draw[qnavy, line width=0.9pt] (4.7,\ywq) -- (4.7,\ykb); \node[ctrl] at (4.7,\ywq) {}; \node[ctrl] at (4.7,\ywc) {};
  \node[swbox] at (4.7,\ykb) {$A_{2,S}^{\,p_{2,S}}$};
  \draw[region] (0.15,-0.32) rectangle (5.35,-9.45);
  \node[note, anchor=north] at (2.75,-9.5) {preparation on fresh wires};
\foreach \y/\yn/\l in {\yya/\yna/{Y_0}, \yyb/\ynb/{Y_1}, \yyc/\ync/{Y_2}} {
    \draw[wire] (6.15,\y) -- (\xb,\y); \node[lbl, left] at (6.15,\y) {$\l$};
    \node[mbox, minimum height=10mm] at (\xb,{(\y+\yn)/2}) {Bell};
  }
\foreach \y/\l/\xend in {\yna/{\alpha_0}/8.65, \ynb/{\alpha_1}/9.35, \yyb/{\beta_1}/14.35, \ync/{\alpha_2}/13.30} {
    \draw[wire, densely dashed] (7.65,\y) -- (\xend,\y); \node[note, anchor=south west] at (7.70,\y) {$\l$};
  }
\foreach \x/\yo in {8.65/\yna, 9.35/\ynb} {
    \draw[qnavy, line width=0.9pt] (\x,\yo) -- (\x,{\yka+0.3}); \node[ctrl] at (\x,\yo) {};
    \node[hbox, minimum width=6.5mm, font=\scriptsize] at (\x,\yka) {$\Delta q$};
  }
  \node[mbox] at (10.25,\yka) {Bell$_B$};
  \draw[bundle, densely dashed] (10.85,\yka) -- (16.45,\yka); \node[note, anchor=south west] at (10.88,\yka) {$\beta_{\kappa_1}$};
\draw[qred, line width=1.1pt] (11.65,\yka) -- (11.65,{\ywa-0.3}); \node[rc] at (11.65,\yka) {};
  \node[hbox] at (11.65,\ywa) {$Z^{m}$};
  \node[rbox] at (11.65,\ywp) {$Z^{m}$};
\node[mbox] at (12.60,\ywp) {$M_X$};
  \draw[wire, densely dashed] (13.10,\ywp) -- (15.40,\ywp); \node[note, anchor=south west] at (13.30,\ywp) {$e$};
\foreach \x/\yo in {13.30/\ync, 14.35/\yyb} {
    \draw[qnavy, line width=0.9pt] (\x,\yo) -- (\x,{\ykb+0.3}); \node[ctrl] at (\x,\yo) {};
    \node[hbox, minimum width=7.5mm, font=\scriptsize] at (\x,\ykb) {$A_{2,S}$};
  }
  \draw[qred, line width=1.1pt] (15.40,\ywp) -- (15.40,{\ykb+0.3}); \node[rc] at (15.40,\ywp) {};
  \node[rbox, minimum width=7.5mm, font=\scriptsize] at (15.40,\ykb) {$A_{2,S}$};
\draw[qred, line width=1.1pt] (16.45,{\yka-0.3}) -- (16.45,{\ykb+0.3});
  \node[rbox, minimum width=6.5mm, font=\scriptsize] at (16.45,\yka) {$m$};
  \node[rbox, minimum width=7.5mm, font=\scriptsize] at (16.45,\ykb) {$A_{2,S}$};
  \draw[qred, line width=1.1pt, -{Stealth[length=2.2mm]}] (16.80,{\ykb-0.5}) -- (12.95,{\ykb-0.5});
  \node[rnote, anchor=north west] at (6.4,{\ykb-0.55}) {remaining swaps $A_{2,S}^{\,h'}$ (from $\alpha_2,\beta_1,e,m$): split in Bell basis by inner catalysts before fixed $\mathrm{Bell}_B$};
  \node[note, anchor=north west, align=left] at (6.4,{\ykb-1.0}) {switches by $\alpha_0,\alpha_1$ on $\kappa_1$: stay in $D_{\rm combined}$};
\node[mbox] at (17.45,\ykb) {Bell$_B$};
  \draw[bundle, densely dashed] (18.05,\ykb) -- (19.05,\ykb); \node[note, anchor=south west] at (18.07,\ykb) {$\beta_{\kappa_2}$};
  \draw[qnavy, line width=0.9pt] (18.75,\ykb) -- (18.75,{\ywq-0.3}); \node[ctrl] at (18.75,\ykb) {};
  \node[draw=violet, fill=violet!8, text=violet, line width=1.1pt, rounded corners=3pt, minimum height=6mm, minimum width=8mm, font=\small] at (18.75,\ywc) {$Z^{m}$};
  \node[hbox] at (18.75,\ywq) {$Z^{m}$};
\node[rnote, anchor=west] at (\xe+0.15,\ywp) {$Z^m$ before $M_X$ flips $e\mapsto e\oplus m$, adding $m$ (a product of\\$\beta_{\kappa_1}$ and labels) to $h'$; fixed by inner catalysts (steps~(b)--(d))};
  \node[note, anchor=west] at (\xe+0.15,\ywq) {Pauli frame};
  \node[font=\small, text=violet, anchor=west] at (\xe+0.15,\ywc) {joins the next block: a label of the next pair};
\end{tikzpicture}
 }
\caption{Stage~2 before rewriting $\kappa_2$, built on \cref{fig:teleport-y0-y2}. Both $D_1$ and $D_2$ are replaced by outer catalysts $\kappa_1,\kappa_2$, whose prepared swaps $A_{1,S}^{\,p_{1,S}},A_{2,S}^{\,p_{2,S}}$ run in the preparation on fresh work wires. On $\kappa_1$, the switches by the Bell labels $\alpha_0,\alpha_1$ stay in $D_{\rm combined}$, and its Bell readout leaves $Z^m$ on $W_1^{\rm pre}$ right before the $X$-basis erasure $M_X$ (outcome $e$). Through $M_X$ and the hop edge, $Z^m$ flips $e\mapsto e\oplus m$, so the remaining swap layer $A_{2,S}^{\,h'}$ on $\kappa_2$ is controlled by the Bell labels $\alpha_2,\beta_1$ (navy), the erasure record $e$, and the readout parity $m$ of $\kappa_1$ (red). To keep the outer readout $\mathrm{Bell}_B$ on $\kappa_2$ fixed (unswitched), steps~(b)--(d) diagonalize each swap pair of $A_{2,S}^{\,h'}$ in its Bell basis and split it with inner catalysts. After readout, the byproduct of $\kappa_2$ on $W_1^{\rm post}$ joins the Pauli frame, while its byproduct on $W_2$ (purple) becomes a label of the next pair.}
\label{fig:stage2-overview}
\end{figure}

For $D_1$, every shift on $(W_0,W_1^{\rm pre})$ is a fixed computational-basis label available before readout ($\alpha_0$ combined with any incoming frame from the previous pair, and $\alpha_1$).
\Cref{lem:popout} therefore applies directly to every gate of $D_1$: the switches by its labels stay in $D_{\rm combined}$, and its Bell readout leaves Pauli byproducts $Z^m$ on $(W_0,W_1^{\rm pre})$.
For $D_2$, the shifts include the Bell labels $\beta_1,\alpha_2$, the erasure record $e$ of $W_1^{\rm pre}$, and a new shift caused by the byproduct $Z^m$ of $\kappa_1$ on $W_1^{\rm pre}$ (\cref{fig:stage2-overview}).
Steps~(a)--(d) below trace how this byproduct reaches $D_2$ and how a second, inner catalyst removes the remaining swap layer $A_{2,S}^{\,h'}$ on $\kappa_2$ while keeping the outer Bell readout of $\kappa_2$ fixed.

\emph{(a) The correction that moves right.}
Reading out a catalyst piece of $D_1$ (\cref{lem:switched-readout}) leaves $Z^{m}$ on each wire in its parity, including wires of $W_1^{\rm pre}$.
Here $m = q_0(\beta_{\kappa_1}) + h\,\Delta q(\beta_{\kappa_1})$, where $h$ is a parity of label bits of $D_1$ (read from single computational-basis wires: $\alpha_1$ or a written label wire in $W_{\rm lab}$ holding the frame-shifted label of $Y_0$, see \cref{sec:full-merge}).
Thus $m$ has degree at most $3$ in the Bell records $\beta_{\kappa_1}$ and label bits of $D_1$, so $Z^m$ expands into a product of $C_3Z$ and $C_4Z$ gates targeting $W_1^{\rm pre}$.
On $W_0$, this byproduct simply joins the Pauli frame.
On $W_1^{\rm pre}$, however, $Z^m$ sits right before the $X$-basis erasure $M_X$ (outcome $e$).
Since $\bra{e_X}Z^m = \bra{(e\oplus m)_X}$, it shifts the erasure outcome from $e$ to $e\oplus m$; equivalently, through the hop edge ($HZ^m = X^m H$), it acts as $X^m$ on $W_1^{\rm post}$ before $D_2$.
Every catalyst piece $S$ of $D_2$ touching those wires therefore has its control parity shifted to $p_{2,S}\oplus h'$, where
\[
    h' \;=\; h_{2,S}(\beta_1, e, \alpha_2) \;\oplus\; \sum_{i\in S\cap W_1}\sum_{T\ni i} m_T \pmod 2
\]
combines the single-wire shifts $(\beta_1,e,\alpha_2)$ in $S$ with the readout parities $m_T$ of all catalyst pieces $T$ of $D_1$ touching each wire $i\in S\cap W_1$ (keeping mod-$2$ multiplicities when $S$ and $T$ share more than one wire).

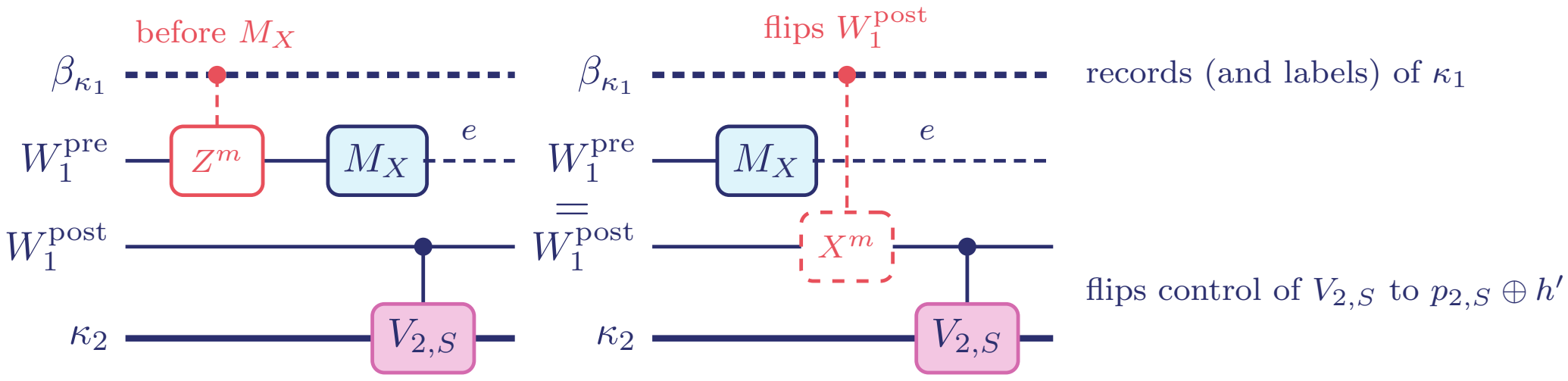
\begin{center}
\begin{tikzpicture}[x=1cm,y=1cm]
  \tikzset{
    swbox/.style={draw=qpink, fill=qpinklight, text=qnavy, line width=0.9pt, rounded corners=3pt, minimum height=6mm, minimum width=8mm, font=\small},
    rbox/.style={draw=qred, fill=white, text=qred, line width=0.9pt, rounded corners=3pt, minimum height=6mm, minimum width=8mm, font=\small},
    mbox/.style={draw=qnavy, fill=qblue!20, text=qnavy, line width=0.9pt, rounded corners=3pt, minimum height=6mm, minimum width=10mm, font=\small},
    hg/.style={gate, minimum width=5.5mm, minimum height=5.5mm, inner sep=1pt, font=\small},
    bundle/.style={draw=qnavy, line width=1.6pt},
    note/.style={font=\scriptsize, text=qnavy, align=left},
    paneltitle/.style={font=\small\bfseries, text=qnavy, anchor=west},
    eq/.style={font=\large, text=qnavy},
    rc/.style={circle, fill=qred, inner sep=0pt, minimum size=4.5pt},
    targ/.style={circle, draw=qnavy, fill=white, line width=0.8pt, inner sep=0pt, minimum size=2.7mm,
                 path picture={\draw[qnavy, line width=0.7pt] (path picture bounding box.north) -- (path picture bounding box.south)
                                (path picture bounding box.west) -- (path picture bounding box.east);}},
  }
  \newcommand{\swapx}[2][qnavy]{\draw[#1, line width=0.9pt] ($#2+(-0.09,-0.09)$) -- ($#2+(0.09,0.09)$) ($#2+(-0.09,0.09)$) -- ($#2+(0.09,-0.09)$);}
  
\begin{scope}
    \foreach \xs/\xe in {0/3.4, 4.6/8.1} {
      \draw[bundle, densely dashed] (\xs,0.75) -- (\xe,0.75); \node[lbl, left] at (\xs,0.75) {$\beta_{\kappa_1}$};
      \draw[wire] (\xs,-0.75) -- (\xe,-0.75); \node[lbl, left] at (\xs,-0.75) {$W_1^{\rm post}$};
      \draw[bundle] (\xs,-1.55) -- (\xe,-1.55); \node[lbl, left] at (\xs,-1.55) {$\kappa_2$};
    }
\draw[wire] (0,0) -- (1.8,0); \node[lbl, left] at (0,0) {$W_1^{\rm pre}$};
    \draw[qred, line width=0.8pt, densely dashed] (0.8,0.75) -- (0.8,0.3); \node[rc] at (0.8,0.75) {};
    \node[rbox, font=\scriptsize] at (0.8,0) {$Z^{m}$};
    \node[mbox, minimum width=8mm] at (2.2,0) {$M_X$};
    \draw[wire, densely dashed] (2.6,0) -- (3.4,0); \node[note, anchor=south] at (3.0,0.05) {$e$};
    \draw[qnavy, line width=0.9pt] (2.6,-0.75) -- (2.6,-1.55); \node[ctrl] at (2.6,-0.75) {};
    \node[swbox] at (2.6,-1.55) {$V_{2,S}$};
    \node[font=\scriptsize, text=qred, anchor=south] at (0.8,0.85) {before $M_X$};
    \node[eq] at (3.9,-0.45) {$=$};
\draw[wire] (4.6,0) -- (5.2,0); \node[lbl, left] at (4.6,0) {$W_1^{\rm pre}$};
    \node[mbox, minimum width=8mm] at (5.6,0) {$M_X$};
    \draw[wire, densely dashed] (6.0,0) -- (8.1,0); \node[note, anchor=south] at (7.0,0.05) {$e$};
    \draw[qred, line width=0.8pt, densely dashed] (6.3,0.75) -- (6.3,-0.45); \node[rc] at (6.3,0.75) {};
    \node[rbox, font=\scriptsize, dashed] at (6.3,-0.75) {$X^{m}$};
    \draw[qnavy, line width=0.9pt] (7.35,-0.75) -- (7.35,-1.55); \node[ctrl] at (7.35,-0.75) {};
    \node[swbox] at (7.35,-1.55) {$V_{2,S}$};
    \node[font=\scriptsize, text=qred, anchor=south] at (6.3,0.85) {flips $W_1^{\rm post}$};
    \node[font=\scriptsize, text=qnavy, anchor=west] at (8.25,0.75) {records (and labels) of $\kappa_1$};
    \node[font=\scriptsize, text=qnavy, anchor=west] at (8.25,-1.15) {flips control of $V_{2,S}$ to $p_{2,S}\oplus h'$};
  \end{scope}
\end{tikzpicture}
 \end{center}

\emph{(b) Diagonalizing the remaining swap layer before a fixed readout.}
Factoring $(BA_{2,S})^{p_{2,S}\oplus h'} = B^{p_{2,S}\oplus h'} A_{2,S}^{\,h'} A_{2,S}^{\,p_{2,S}}$ puts $A_{2,S}^{\,p_{2,S}}$ into preparation and absorbs $B^{p_{2,S}\oplus h'}$ into the Bell readout $R_B$ on $\kappa_2$, leaving the remaining swap layer $A_{2,S}^{\,h'}$ right before $R_B$.
Unlike Stage~1, we do \emph{not} fold $A_{2,S}^{\,h'}$ into $R_B$ via \cref{lem:switched-readout}.
Doing so would add $+h'\,\Delta q(\beta_{\kappa_2})$ to the singlet parity $m_S$ of $\kappa_2$; once the inner catalysts below shift $\beta_{\kappa_2}$ by a degree-$3$ correction $\delta$, the term $h'\,\Delta q(\beta_{\kappa_2}\oplus\delta)$ would have degree up to $9$ (and already $7$ even for linear $h'$) and would couple three incoming dependencies from $D_1$ instead of two, breaking both the degree-$10$ bound and the $2^{\mO(D^2)}$ width scaling.

Instead, we keep the outer Bell readout $R_B$ on $\kappa_2$ completely fixed and unswitched, and implement $A_{2,S}^{\,h'}$ directly before $R_B$.
Because $A_{2,S} = \prod_\tau \mathrm{SWAP}_\tau$ is a product of disjoint two-qubit swaps (at most $2^{k_2-1}-1$ pairs $\tau=(j_1,j_2)$ on $\kappa_{2,S}$), we conjugate each pair $\tau$ into its Bell basis by a fixed depth-$2$ Clifford $U_{{\rm Bell},\tau}$, where the two qubits carry the eigenbits $(a_\tau,b_\tau)$ of $X_{j_1}X_{j_2}$ and $Z_{j_1}Z_{j_2}$.
In this basis, $\mathrm{SWAP}_\tau$ equals the $CZ$ phase $(-1)^{a_\tau b_\tau}$ (giving $-1$ on the singlet $(a_\tau,b_\tau)=(1,1)$ and $+1$ on the three triplet states).
Expanding $h' = \bigoplus_r b_r$ into monomials $b_r = \ell_1\cdots\ell_t$ ($t\in\{1,2,3\}$) turns each controlled swap into commuting multi-controlled phase gates:
\[
    \mathrm{SWAP}_\tau^{\,h'} \;=\; U_{{\rm Bell},\tau}^\dagger\,\Bigl(\prod_r (-1)^{b_r\,a_\tau b_\tau}\Bigr)\,U_{{\rm Bell},\tau} .
\]
Here $t=1$ comes from the single-wire shifts ($\beta_1$, $\alpha_2$, and the erasure record $e$), $t=2$ comes from $q_0(\beta_{\kappa_1})$ (with $\ell_1,\ell_2$ the two Bell records $\beta_{\kappa_1,a},\beta_{\kappa_1,b}$ of one pair of $\kappa_1$), and $t=3$ comes from $h\,\Delta q(\beta_{\kappa_1})$ (adding one label bit $\ell_3$ of $D_1$).
We expand the contribution of each monomial of $D_1$ separately for each monomial of $D_2$ that reads it, so every non-native factor (from $m_T$) comes from a single monomial of $D_1$ and acts on a single monomial of $D_2$, while each native $t=1$ factor (from $\beta_1,\alpha_2$, or $e$ directly) belongs solely to its host monomial of $D_2$.
Each factor $(-1)^{b_r\,a_\tau b_\tau}$ is a $C_{t+2}Z$ gate on $k=t+2\le 5$ qubits (up to $C_5Z$ for $t=3$).
For $t\ge 2$, it acts on two Bell records $\beta_{\kappa_1,a},\beta_{\kappa_1,b}$ behind separate readout Hadamards: moving it before those Hadamards conjugates it by $H\otimes H$, which is not a basis permutation (just as in \cref{sec:merge-two}), so it cannot pop out directly via $ZH=HX$.

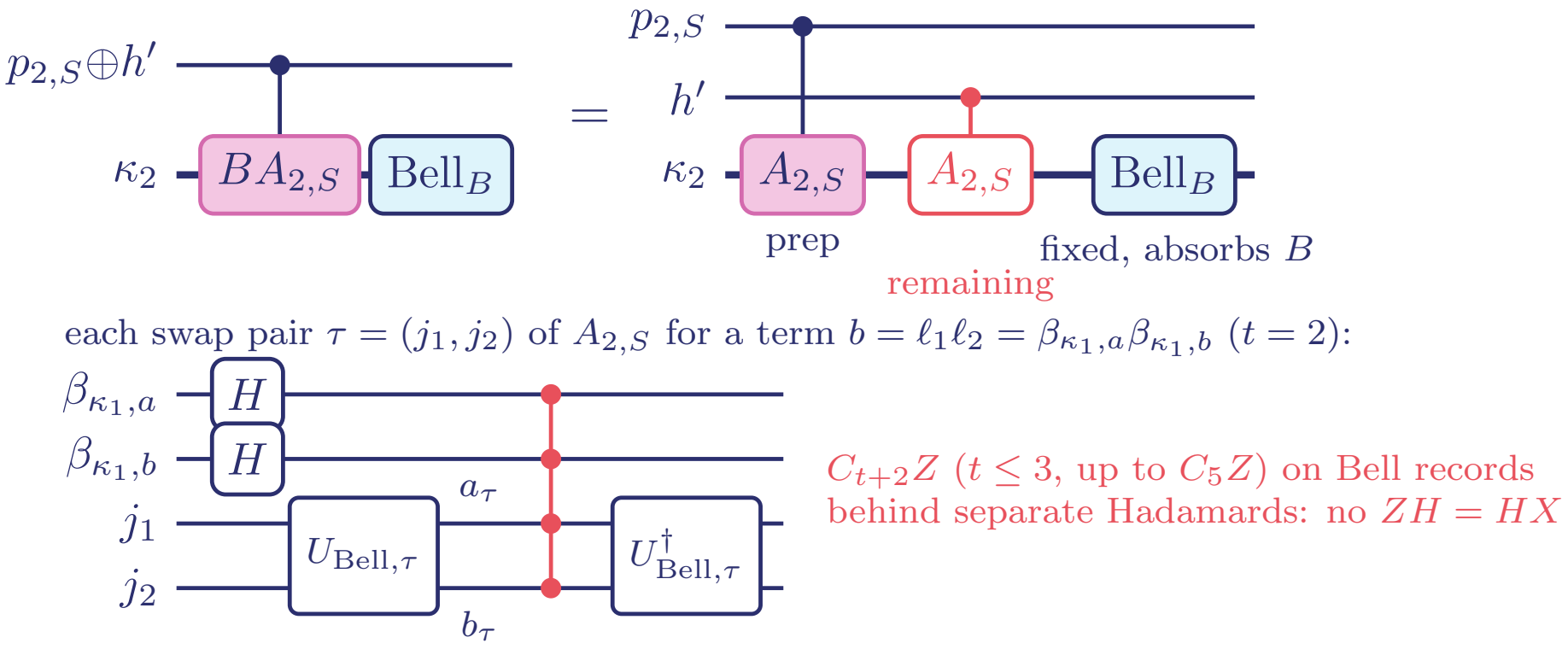
\begin{center}
\begin{tikzpicture}[x=1cm,y=1cm]
  \tikzset{
    swbox/.style={draw=qpink, fill=qpinklight, text=qnavy, line width=0.9pt, rounded corners=3pt, minimum height=6mm, minimum width=8mm, font=\small},
    rbox/.style={draw=qred, fill=white, text=qred, line width=0.9pt, rounded corners=3pt, minimum height=6mm, minimum width=8mm, font=\small},
    mbox/.style={draw=qnavy, fill=qblue!20, text=qnavy, line width=0.9pt, rounded corners=3pt, minimum height=6mm, minimum width=10mm, font=\small},
    hg/.style={gate, minimum width=5.5mm, minimum height=5.5mm, inner sep=1pt, font=\small},
    bundle/.style={draw=qnavy, line width=1.6pt},
    note/.style={font=\scriptsize, text=qnavy, align=left},
    paneltitle/.style={font=\small\bfseries, text=qnavy, anchor=west},
    eq/.style={font=\large, text=qnavy},
    rc/.style={circle, fill=qred, inner sep=0pt, minimum size=4.5pt},
    targ/.style={circle, draw=qnavy, fill=white, line width=0.8pt, inner sep=0pt, minimum size=2.7mm,
                 path picture={\draw[qnavy, line width=0.7pt] (path picture bounding box.north) -- (path picture bounding box.south)
                                (path picture bounding box.west) -- (path picture bounding box.east);}},
  }
  \newcommand{\swapx}[2][qnavy]{\draw[#1, line width=0.9pt] ($#2+(-0.09,-0.09)$) -- ($#2+(0.09,0.09)$) ($#2+(-0.09,0.09)$) -- ($#2+(0.09,-0.09)$);}
  
\begin{scope}
    \draw[wire] (0,0) -- (2.6,0); \node[lbl, left] at (0,0) {$p_{2,S}{\oplus}h'$};
    \draw[bundle] (0,-0.85) -- (2.6,-0.85); \node[lbl, left] at (0,-0.85) {$\kappa_2$};
    \draw[qnavy, line width=0.9pt] (0.8,0) -- (0.8,-0.85); \node[ctrl] at (0.8,0) {};
    \node[swbox, minimum width=11mm] at (0.8,-0.85) {$BA_{2,S}$};
    \node[mbox] at (2.05,-0.85) {Bell$_B$};
    \node[eq] at (3.2,-0.42) {$=$};
    \draw[wire] (4.25,0.3) -- (8.35,0.3); \node[lbl, left] at (4.25,0.3) {$p_{2,S}$};
    \draw[wire] (4.25,-0.25) -- (8.35,-0.25); \node[lbl, left] at (4.25,-0.25) {$h'$};
    \draw[bundle] (4.25,-0.85) -- (8.35,-0.85); \node[lbl, left] at (4.25,-0.85) {$\kappa_2$};
    \draw[qnavy, line width=0.9pt] (4.85,0.3) -- (4.85,-0.85); \node[ctrl] at (4.85,0.3) {};
    \node[swbox] at (4.85,-0.85) {$A_{2,S}$};
    \draw[qred, line width=0.9pt] (6.15,-0.25) -- (6.15,-0.85); \node[rc] at (6.15,-0.25) {};
    \node[rbox] at (6.15,-0.85) {$A_{2,S}$};
    \node[mbox] at (7.65,-0.85) {Bell$_B$};
    \node[font=\scriptsize, text=qnavy, anchor=north] at (4.85,-1.18) {prep};
    \node[font=\scriptsize, text=qred, anchor=north] at (6.15,-1.45) {remaining};
    \node[font=\scriptsize, text=qnavy, anchor=north] at (7.75,-1.18) {fixed, absorbs $B$};
  \end{scope}
\begin{scope}[yshift=-2.55cm]
    \node[font=\scriptsize, text=qnavy, anchor=west] at (-1.0,0.45) {each swap pair $\tau=(j_1,j_2)$ of $A_{2,S}$ for a term $b=\ell_1\ell_2=\beta_{\kappa_1,a}\beta_{\kappa_1,b}$ ($t=2$):};
    \foreach \y/\l in {0/{\beta_{\kappa_1,a}}, -0.5/{\beta_{\kappa_1,b}}, -1.0/{j_1}, -1.5/{j_2}} {
      \draw[wire] (0,\y) -- (4.7,\y); \node[lbl, left] at (0,\y) {$\l$};
    }
    \node[hg] at (0.55,0) {$H$}; \node[hg] at (0.55,-0.5) {$H$};
    \node[draw=qnavy, fill=white, text=qnavy, line width=0.9pt, rounded corners=2pt, minimum width=9mm, minimum height=9mm, font=\scriptsize] at (1.45,-1.25) {$U_{{\rm Bell},\tau}$};
    \draw[qred, line width=0.9pt] (2.90,0) -- (2.90,-1.5);
    \foreach \y in {0,-0.5,-1.0,-1.5} { \node[rc] at (2.90,\y) {}; }
    \node[font=\scriptsize, text=qnavy, anchor=south] at (2.35,-0.96) {$a_\tau$};
    \node[font=\scriptsize, text=qnavy, anchor=north] at (2.35,-1.54) {$b_\tau$};
    \node[draw=qnavy, fill=white, text=qnavy, line width=0.9pt, rounded corners=2pt, minimum width=9mm, minimum height=9mm, font=\scriptsize] at (3.95,-1.25) {$U_{{\rm Bell},\tau}^\dagger$};
    \node[font=\scriptsize, text=qred, anchor=west, align=left] at (4.9,-0.75) {$C_{t+2}Z$ ($t\le 3$, up to $C_5Z$) on Bell records\\behind separate Hadamards: no $ZH=HX$};
  \end{scope}
\end{tikzpicture}
 \end{center}

\emph{(c) A second catalyst.}
We therefore split every factor $(-1)^{b_r\,a_\tau b_\tau}$ ($k=t+2\in\{3,4,5\}$) with a fresh \emph{inner} catalyst $\kappa_{\rm in}$ via \cref{lem:popout}.
Its inputs fall cleanly into the three types of \cref{lem:popout}:
\begin{itemize}
    \item \emph{Prepared inputs:} the two Bell-basis wires $(a_\tau,b_\tau)$ of swap pair $\tau$, available in the preparation right after $U_{{\rm Bell},\tau}\,A_{2,S}^{\,p_{2,S}}$. Since all factors are diagonal in $(a_\tau,b_\tau)$, all inner swaps $A_S^{\rm in}$ commute and run between $U_{{\rm Bell},\tau}$ and $U_{{\rm Bell},\tau}^\dagger$ inside the preparation.
    \item \emph{Record inputs:} the erasure wire $e$ of $W_1^{\rm pre}$ (for $t=1$) and the Bell records $\ell_1,\ell_2$ of $\kappa_1$ (for $t=2,3$). Each sits behind its own readout Hadamard, so its switch $(-1)^{\ell_i\,\Delta q_S^{\rm in}}$ pops out into $U_F$ in step~(d).
    \item \emph{Label inputs:} the computational-basis Bell labels $\beta_1,\alpha_2$ (for $t=1$) and the label bit $\ell_3$ of $D_1$ (for $t=3$). Their switches $(-1)^{v\,\Delta q_S^{\rm in}}$ stay directly in $D_{\rm combined}$ without entering $U_F$ (when $\ell_3$ is a written label wire $t_{j,i}\in W_{\rm lab}$ holding $v_{0,i}=\alpha_{0,i}\oplus f^X_{{\rm in},i}$, its switch acts as $(-1)^{v_{0,i}\,\Delta q_S^{\rm in}}$ in $D_{\rm combined}$ of degree at most $6+2=8$, while the inner readout parity reads the single wire $t_{j,i}$).
\end{itemize}
Per factor, the inner catalyst uses $(2^k-1)\,2^k$ fresh wires (specifically $56$ for $t=1$, $240$ for $t=2$, and $992$ for $t=3$) and adds at most $2^{2k-1}$ quadratic terms to $\Phi$ per record literal (at most $2\cdot 2^{k-1}\cdot 2^k\le 1024$ terms per factor, since at most two literals of $b_r$ are records).
By \cref{lem:popout}(d), reading out the inner catalyst leaves $Z_{a_\tau}^{\,\delta_{a,\tau}}Z_{b_\tau}^{\,\delta_{b,\tau}}$ in the Bell basis of $\tau$ (alongside a record-and-label-only branch sign), where $\delta_{a,\tau}$ and $\delta_{b,\tau}$ sum inner singlet parities $m_S^{\rm in}$ of degree at most $3$.
Conjugating back by $U_{{\rm Bell},\tau}^\dagger$ turns this byproduct into the Pauli
\[
    (X_{j_1}X_{j_2})^{\,\delta_{a,\tau}}\,(Z_{j_1}Z_{j_2})^{\,\delta_{b,\tau}}
\]
on the swap pair $\tau=(j_1,j_2)$ of $\kappa_{2,S}$, right before the fixed Bell readout $R_B$.

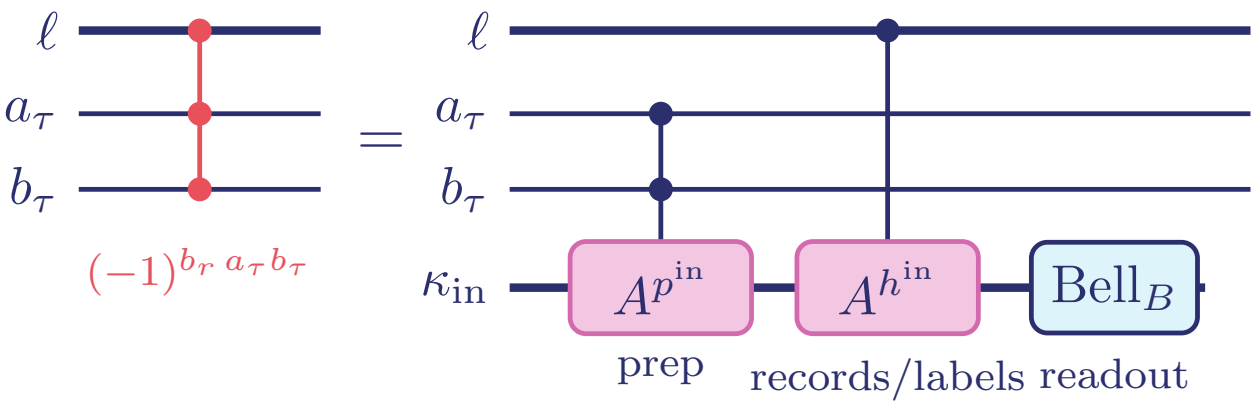
\begin{center}
\begin{tikzpicture}[x=1cm,y=1cm]
  \tikzset{
    swbox/.style={draw=qpink, fill=qpinklight, text=qnavy, line width=0.9pt, rounded corners=3pt, minimum height=6mm, minimum width=8mm, font=\small},
    rbox/.style={draw=qred, fill=white, text=qred, line width=0.9pt, rounded corners=3pt, minimum height=6mm, minimum width=8mm, font=\small},
    mbox/.style={draw=qnavy, fill=qblue!20, text=qnavy, line width=0.9pt, rounded corners=3pt, minimum height=6mm, minimum width=10mm, font=\small},
    hg/.style={gate, minimum width=5.5mm, minimum height=5.5mm, inner sep=1pt, font=\small},
    bundle/.style={draw=qnavy, line width=1.6pt},
    note/.style={font=\scriptsize, text=qnavy, align=left},
    paneltitle/.style={font=\small\bfseries, text=qnavy, anchor=west},
    eq/.style={font=\large, text=qnavy},
    rc/.style={circle, fill=qred, inner sep=0pt, minimum size=4.5pt},
    targ/.style={circle, draw=qnavy, fill=white, line width=0.8pt, inner sep=0pt, minimum size=2.7mm,
                 path picture={\draw[qnavy, line width=0.7pt] (path picture bounding box.north) -- (path picture bounding box.south)
                                (path picture bounding box.west) -- (path picture bounding box.east);}},
  }
  \newcommand{\swapx}[2][qnavy]{\draw[#1, line width=0.9pt] ($#2+(-0.09,-0.09)$) -- ($#2+(0.09,0.09)$) ($#2+(-0.09,0.09)$) -- ($#2+(0.09,-0.09)$);}
  
\begin{scope}
    \foreach \xs/\xe in {0/1.6} {
      \draw[bundle] (\xs,0) -- (\xe,0); \node[lbl, left] at (\xs,0) {$\ell$};
      \draw[wire] (\xs,-0.55) -- (\xe,-0.55); \node[lbl, left] at (\xs,-0.55) {$a_\tau$};
      \draw[wire] (\xs,-1.05) -- (\xe,-1.05); \node[lbl, left] at (\xs,-1.05) {$b_\tau$};
    }
    \draw[qred, line width=0.9pt] (0.8,0) -- (0.8,-1.05);
    \node[rc] at (0.8,0) {}; \node[rc] at (0.8,-0.55) {}; \node[rc] at (0.8,-1.05) {};
    \node[font=\scriptsize, text=qred, anchor=north] at (0.8,-1.3) {$(-1)^{b_r\,a_\tau b_\tau}$};
    \node[eq] at (2.0,-0.75) {$=$};
    \draw[bundle] (2.85,0) -- (7.75,0); \node[lbl, left] at (2.85,0) {$\ell$};
    \draw[wire] (2.85,-0.55) -- (7.75,-0.55); \node[lbl, left] at (2.85,-0.55) {$a_\tau$};
    \draw[wire] (2.85,-1.05) -- (7.75,-1.05); \node[lbl, left] at (2.85,-1.05) {$b_\tau$};
    \draw[bundle] (2.85,-1.7) -- (7.45,-1.7); \node[lbl, left] at (2.85,-1.7) {$\kappa_{\rm in}$};
\draw[qnavy, line width=0.9pt] (3.85,-0.55) -- (3.85,-1.7);
    \node[ctrl] at (3.85,-0.55) {}; \node[ctrl] at (3.85,-1.05) {};
    \node[swbox, minimum width=12mm] at (3.85,-1.7) {$A^{p^{\rm in}}$};
\draw[qnavy, line width=0.9pt] (5.35,0) -- (5.35,-1.7); \node[ctrl] at (5.35,0) {};
    \node[swbox, minimum width=12mm] at (5.35,-1.7) {$A^{h^{\rm in}}$};
    \node[mbox] at (6.85,-1.7) {Bell$_B$};
    \node[font=\scriptsize, text=qnavy, anchor=north] at (3.85,-2.03) {prep};
    \node[font=\scriptsize, text=qnavy, anchor=north] at (5.35,-2.03) {records/labels};
    \node[font=\scriptsize, text=qnavy, anchor=north] at (6.85,-2.03) {readout};
  \end{scope}\end{tikzpicture}
 \end{center}

\emph{(d) Moving the correction to the end.}
Each single-record switch $(-1)^{\ell\,\Delta q_S^{\rm in}}$ moves before that record's own Hadamard via $ZH=HX$ (adding $\Delta q_S^{\rm in}$ to $W_1^{\rm pre}$ for $e$, or to $\kappa_1$ for $\beta_{\kappa_1,a},\beta_{\kappa_1,b}$) and joins $U_F$ at the end of the preparation, after $U_{\rm sw}$ and $C_{Q_0}$.
What remains are purely Pauli corrections.
On $\kappa_2$, the inner-catalyst Pauli $(X_{j_1}X_{j_2})^{\delta_{a,\tau}}(Z_{j_1}Z_{j_2})^{\delta_{b,\tau}}$ commutes straight into the fixed, unswitched Bell readout $R_B = \bigotimes_{(u,v)\in B} R_{uv}$: on each fixed pair $(u,v)\in B$, any $X$ flips its $ZZ$ outcome $\nu_{uv}$ and any $Z$ flips its $XX$ outcome $\mu_{uv}$ by a sum of inner shifts of degree at most $3$.
Because $R_B$ is unswitched, the singlet parity of $\kappa_{2,S}$ is simply
\[
    m_S \;=\; \sum_{(u,v)\in B}(\mu_{uv}\oplus\delta_{\mu,uv})(\nu_{uv}\oplus\delta_{\nu,uv}) \pmod 2 ,
\]
with no $+h'\,\Delta q$ term.
Hence $\deg m_S \le 3+3 = 6$, and each term of $m_S$ depends on at most two inner-catalyst shifts.
These Pauli byproducts stay in the Pauli frame: those on $W_0$ and $W_1^{\rm post}$ travel to the final Clifford, while those on $W_2$ become labels of the next pair (\cref{sec:full-merge}).

Crucially, the gate degree never compounds across passes.
Because $D_1$ is split, $U_F$ is never substituted into its monomials, so the growing bound $d_{Y_0}+d_{Y_{\rm ro}}+2d_{Y_1}$ of \cref{lem:one-pass-merge} does not arise.
Instead, all popped-out switches form a single involution $U_F$ substituted once into the quadratic readout kernel $q$, giving $\deg(q\circ F)\le 4$.
Combining this with the degree-$6$ incoming Pauli frame from the preceding pair (\cref{sec:full-merge}) keeps every merged diagonal at degree at most $6+4=10$; the next pass splits this block with fresh catalysts, so its degree sets only the catalyst size.

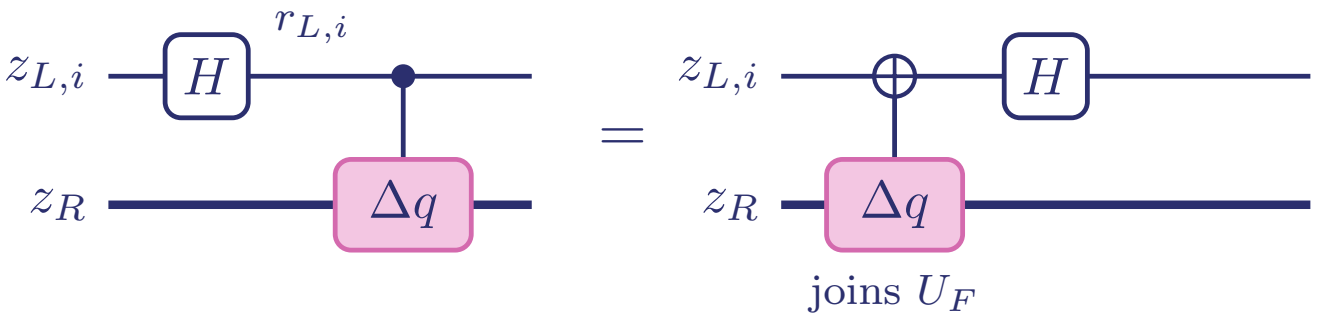
\begin{center}
\begin{tikzpicture}[x=1cm,y=1cm]
  \tikzset{
    swbox/.style={draw=qpink, fill=qpinklight, text=qnavy, line width=0.9pt, rounded corners=3pt, minimum height=6mm, minimum width=8mm, font=\small},
    rbox/.style={draw=qred, fill=white, text=qred, line width=0.9pt, rounded corners=3pt, minimum height=6mm, minimum width=8mm, font=\small},
    mbox/.style={draw=qnavy, fill=qblue!20, text=qnavy, line width=0.9pt, rounded corners=3pt, minimum height=6mm, minimum width=10mm, font=\small},
    hg/.style={gate, minimum width=5.5mm, minimum height=5.5mm, inner sep=1pt, font=\small},
    bundle/.style={draw=qnavy, line width=1.6pt},
    note/.style={font=\scriptsize, text=qnavy, align=left},
    paneltitle/.style={font=\small\bfseries, text=qnavy, anchor=west},
    eq/.style={font=\large, text=qnavy},
    rc/.style={circle, fill=qred, inner sep=0pt, minimum size=4.5pt},
    targ/.style={circle, draw=qnavy, fill=white, line width=0.8pt, inner sep=0pt, minimum size=2.7mm,
                 path picture={\draw[qnavy, line width=0.7pt] (path picture bounding box.north) -- (path picture bounding box.south)
                                (path picture bounding box.west) -- (path picture bounding box.east);}},
  }
  \newcommand{\swapx}[2][qnavy]{\draw[#1, line width=0.9pt] ($#2+(-0.09,-0.09)$) -- ($#2+(0.09,0.09)$) ($#2+(-0.09,0.09)$) -- ($#2+(0.09,-0.09)$);}
  
\begin{scope}
    \foreach \xs/\xe in {0/2.8, 4.45/7.95} {
      \draw[wire] (\xs,0) -- (\xe,0); \node[lbl, left] at (\xs,0) {$z_{L,i}$};
      \draw[bundle] (\xs,-0.85) -- (\xe,-0.85); \node[lbl, left] at (\xs,-0.85) {$z_R$};
    }
    \node[hg] at (0.65,0) {$H$};
    \draw[qnavy, line width=0.9pt] (1.95,0) -- (1.95,-0.85); \node[ctrl] at (1.95,0) {};
    \node[swbox, minimum width=9mm] at (1.95,-0.85) {$\Delta q$};
    \node[font=\scriptsize, text=qnavy, anchor=south] at (1.35,0.08) {$r_{L,i}$};
    \node[eq] at (3.4,-0.42) {$=$};
    \draw[qnavy, line width=0.9pt] (5.2,0) -- (5.2,-0.85); \node[targ] at (5.2,0) {};
    \node[swbox, minimum width=9mm] at (5.2,-0.85) {$\Delta q$};
    \node[hg] at (6.2,0) {$H$};
    \node[font=\scriptsize, text=qnavy, anchor=north] at (5.2,-1.18) {joins $U_F$};
  \end{scope}\end{tikzpicture}
 \end{center}

\subsection{Putting the full merge gadget together}\label{sec:full-merge}
We now assemble the pieces of Stage~2: the $Y_{\rm ro}$ elimination and Bell teleportations of \cref{sec:shared-port}, the outer catalysts of \cref{sec:catalyst} for both $D_1$ and $D_2$, and the Bell-basis inner catalysts of \cref{sec:stage2}.
The result is a single offline preparation on fresh wires, one combined diagonal block, and an outgoing Pauli frame passed to the next pair.
We first establish the preparation order and single permutation $U_F$, then trace how the Pauli frame moves between pairs, and state the merge as \cref{lem:general-merge}. Two parameters of the chain grow in a merge, the monomial count and the incidence. We count them for this construction in the next subsection (\cref{sec:count-wires}).

Every popped-out switch from step~(d) of \cref{sec:stage2} lands in one permutation $U_F$.
Each gate targets an early coordinate $z_L$ in $(W_1^{\rm pre}, \kappa_1)$ (either $W_1^{\rm pre}$ for the erasure record $e$, or $\kappa_1$ for a Bell record $\beta_{\kappa_1,a}$ of $D_1$) and is controlled solely by late coordinates $z_R$ in $\kappa_{\rm in}$, which $U_F$ never modifies.
All gates of $U_F$ therefore commute and form a single involution $F(z_L,z_R)=(z_L+\Phi(z_R),z_R)$, where each coordinate of $\Phi$ is quadratic in $z_R$.
Step~3 of \cref{sec:merge-two} substitutes $F$ once into the quadratic readout kernel $q$ of $\kappa_1$ (while $F$ acts trivially on $\kappa_{\rm in}$), giving $\deg(q\circ F)\le 4$.

\paragraph{The order of the preparation in Stage~2.}
Putting all preparation layers together gives
\[
    P_{\rm res} \;=\; U_F\,C_{Q_0}\,U_{\rm sw}\,U_{\rm tel} ,
\]
where $U_{\rm tel}$ prepares the teleportation resources (\cref{lem:shared-port}), the $\ket+$ label targets on $W_{\rm lab}$, and all outer and inner catalyst states $\ket{\kappa_1},\ket{\kappa_2},\ket{\kappa_{\rm in}}$ from $\ket 0$ (\cref{lem:catalyst}).
Compared to Stage~1, Stage~2 introduces two ordering constraints:
\begin{enumerate}
    \item Inside $U_{\rm sw}$, the outer swaps $A_{1,S}^{\,p_{1,S}}$ and $A_{2,S}^{\,p_{2,S}}$ read the work registers first. On each swap pair $\tau$ of $A_{2,S}$ in $\kappa_2$, the Bell-basis transform $U_{{\rm Bell},\tau}$ then maps $\tau$ to $(a_\tau,b_\tau)$, the commuting inner swaps $A_S^{\rm in}$ read $(a_\tau,b_\tau)$ in parallel, and $U_{{\rm Bell},\tau}^\dagger$ returns $\kappa_2$ to the computational basis before the fixed readout layer $C_{Q_0}$ applies $H_{\rm odd}$ and $(-1)^{q_{0,S}}$ to all catalysts.
    \item The permutation $U_F$ writes into catalyst wires of $\kappa_1$, which the outer swaps $A_{1,S}^{\,p_{1,S}}$ permute and $C_{Q_0}$ acts on. Hence $U_F$ no longer commutes with $U_{\rm sw}$, and applying $U_F$ earlier changes the prepared state:
\end{enumerate}
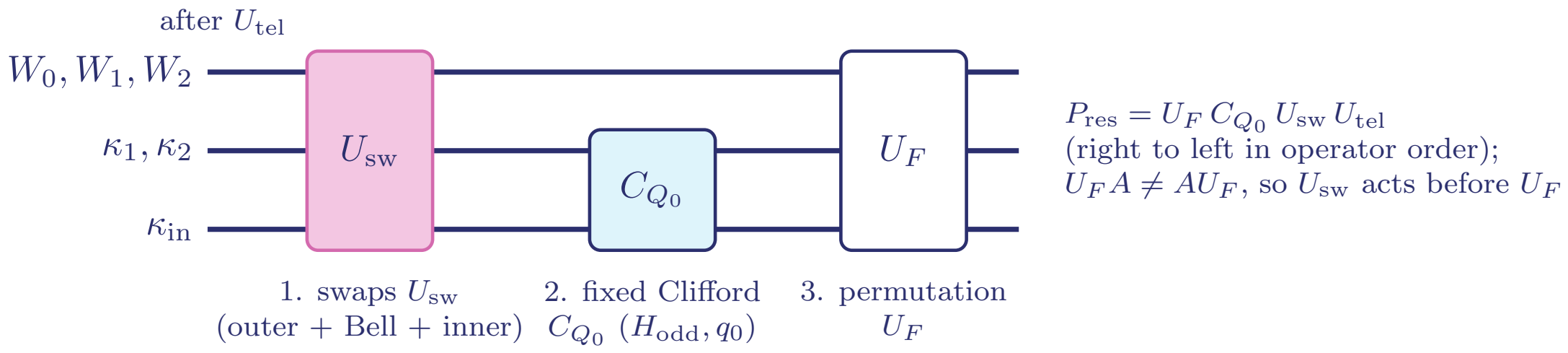
\begin{center}
\resizebox{\textwidth}{!}{\begin{tikzpicture}[x=1cm,y=1cm]
  \tikzset{
    wbox/.style={draw=qpink, fill=qpinklight, text=qnavy, line width=0.9pt, rounded corners=3pt, minimum height=19mm, minimum width=12mm, font=\small},
    qbox/.style={draw=qnavy, fill=qblue!20, text=qnavy, line width=0.9pt, rounded corners=3pt, minimum height=7mm, minimum width=12mm, font=\small},
    fbox/.style={draw=qnavy, fill=white, text=qnavy, line width=0.9pt, rounded corners=3pt, minimum height=19mm, minimum width=12mm, font=\small},
    bundle/.style={draw=qnavy, line width=1.4pt},
    note/.style={font=\scriptsize, text=qnavy, align=center},
  }
  \draw[bundle] (0,0) -- (7.75,0); \node[lbl, left] at (0,0) {$W_0,W_1,W_2$};
  \draw[bundle] (0,-0.75) -- (7.75,-0.75); \node[lbl, left] at (0,-0.75) {$\kappa_1,\kappa_2$};
  \draw[bundle] (0,-1.5) -- (7.75,-1.5); \node[lbl, left] at (0,-1.5) {$\kappa_{\rm in}$};
  \node[note, anchor=south] at (0.15,0.22) {after $U_{\rm tel}$};
  \node[wbox] at (1.55,-0.75) {$U_{\rm sw}$};
  \node[qbox,minimum height=11.5mm] at (4.25,-1.125) {$C_{Q_0}$};
  \node[fbox] at (6.65,-0.75) {$U_F$};
  \node[note, anchor=north] at (1.55,-1.85) {1. swaps $U_{\rm sw}$\\(outer + Bell + inner)};
  \node[note, anchor=north] at (4.25,-1.85) {2. fixed Clifford\\$C_{Q_0}$ ($H_{\rm odd},q_0$)};
  \node[note, anchor=north] at (6.65,-1.85) {3. permutation\\$U_F$};
  \node[note, align=left, anchor=west] at (8.05,-0.75) {$P_{\rm res} = U_F\,C_{Q_0}\,U_{\rm sw}\,U_{\rm tel}$\\(right to left in operator order);\\$U_F A \neq A U_F$, so $U_{\rm sw}$ acts before $U_F$};
\end{tikzpicture}
 }
\end{center}
Thus $P_{\rm res}$ runs entirely on fresh wires in the fixed order $U_{\rm tel}$, $U_{\rm sw}$, $C_{Q_0}$, $U_F$ before the live inputs connect (\cref{fig:stage2-final}).

\begin{figure}[p]
\centering
\resizebox{\textwidth}{!}{\begin{tikzpicture}[x=1cm,y=1cm]
  \tikzset{
    swbox/.style={draw=qpink, fill=qpinklight, text=qnavy, line width=0.9pt, rounded corners=3pt, minimum height=6mm, minimum width=11mm, font=\small},
    hbox/.style={draw=qnavy, fill=white, text=qnavy, line width=0.9pt, rounded corners=3pt, minimum height=6mm, minimum width=8mm, font=\small},
    gbox/.style={draw=qgreen!80!black, fill=qgreen!12, text=qnavy, line width=1.1pt, rounded corners=3pt, minimum height=6mm, minimum width=7mm, font=\scriptsize},
    mbox/.style={draw=qnavy, fill=qblue!20, text=qnavy, line width=0.9pt, rounded corners=3pt, minimum height=6mm, minimum width=10mm, font=\small},
    hg/.style={gate, minimum width=5.5mm, minimum height=5.5mm, inner sep=1pt, font=\small},
    bundle/.style={draw=qnavy, line width=1.6pt},
    note/.style={font=\small, text=qnavy, align=left},
    targ/.style={circle, draw=qnavy, fill=white, line width=0.8pt, inner sep=0pt, minimum size=2.7mm,
                 path picture={\draw[qnavy, line width=0.7pt] (path picture bounding box.north) -- (path picture bounding box.south)
                                (path picture bounding box.west) -- (path picture bounding box.east);}},
    gtarg/.style={targ, draw=qgreen!80!black, line width=1.1pt},
    brace/.style={decorate, decoration={brace, amplitude=5pt, mirror}, draw=qnavy, line width=0.7pt},
    defbox/.style={draw=qnavy, line width=0.9pt, rounded corners=4pt, inner sep=6pt, align=left, font=\small, text=qnavy, anchor=north west},
  }
\def\yya{0} \def\yna{-0.65} \def\yyb{-1.5} \def\ynb{-2.15} \def\yyc{-3.0} \def\ync{-3.65}
  \def\ywa{-4.6} \def\ywp{-5.4} \def\ywq{-6.2} \def\ywc{-7.0}
  \def\ykb{-8.0} \def\yka{-9.0} \def\yki{-10.0} \def\yr{-4.15} \def\yt{-10.85}
  \def\xb{11.95} \def\xe{19.95}
\foreach \y/\l in {\yna/{\ket0_{B_0}}, \ynb/{\ket0_{B_1}}, \ync/{\ket0_{B_2}}} {
    \draw[wire] (0,\y) -- (\xb,\y); \node[lbl, left] at (0,\y) {$\l$};
  }
  \foreach \y/\l in {\ywa/{\ket0_{W_0}}, \ywq/{\ket0_{W_1^{\rm post}}}, \ywc/{\ket0_{W_2}}} {
    \draw[wire] (0,\y) -- (\xe,\y); \node[lbl, left] at (0,\y) {$\l$};
  }
  \draw[wire] (0,\ywp) -- (17.15,\ywp); \node[lbl, left] at (0,\ywp) {$\ket0_{W_1^{\rm pre}}$};
  \draw[bundle] (0,\ykb) -- (17.85,\ykb); \node[lbl, left] at (0,\ykb) {$\kappa_2$};
  \draw[bundle] (0,\yka) -- (15.20,\yka); \node[lbl, left] at (0,\yka) {$\kappa_1$};
  \draw[bundle] (0,\yki) -- (15.20,\yki); \node[lbl, left] at (0,\yki) {$\kappa_{\rm in}$};
  \draw[bundle] (0,\yt) -- (16.40,\yt); \node[lbl, left] at (0,\yt) {$\ket0_{t_j}$};
  \node[hbox, minimum width=5.5mm, minimum height=5.5mm, font=\small] at (0.45,\yt) {$H$};
\node[hg] at (0.45,\yna) {$H$};
  \draw[qnavy, line width=0.9pt] (1.0,\yna) -- (1.0,\ywa); \node[ctrl] at (1.0,\yna) {}; \node[targ] at (1.0,\ywa) {};
  \node[hg] at (0.45,\ynb) {$H$}; \node[hg] at (0.45,\ywq) {$H$};
  \draw[qnavy, line width=0.9pt] (1.55,\ynb) -- (1.55,\ywp); \node[ctrl] at (1.55,\ynb) {}; \node[targ] at (1.55,\ywp) {};
  \draw[qnavy, line width=0.9pt] (2.1,\ynb) -- (2.1,\ywq); \node[ctrl] at (2.1,\ynb) {}; \node[ctrl] at (2.1,\ywq) {};
  \node[font=\scriptsize, text=qnavy, anchor=west] at (2.13,{\ywq+0.24}) {hop};
  \node[hg] at (0.45,\ync) {$H$};
  \draw[qnavy, line width=0.9pt] (2.7,\ync) -- (2.7,\ywc); \node[ctrl] at (2.7,\ync) {}; \node[targ] at (2.7,\ywc) {};
\draw[qnavy, line width=0.9pt] (3.5,\ywa) -- (3.5,\yka); \node[ctrl] at (3.5,\ywa) {}; \node[ctrl] at (3.5,\ywp) {};
  \node[swbox] at (3.5,\yka) {$A_{1,S}^{\,p_{1,S}}$};
  \draw[qnavy, line width=0.9pt] (4.5,\ywq) -- (4.5,\ykb); \node[ctrl] at (4.5,\ywq) {}; \node[ctrl] at (4.5,\ywc) {};
  \node[swbox] at (4.5,\ykb) {$A_{2,S}^{\,p_{2,S}}$};
  \node[hbox, minimum width=9mm, font=\scriptsize] at (5.65,\ykb) {$U_{{\rm Bell},\tau}$};
  \draw[qnavy, line width=0.9pt] (6.65,\ykb) -- (6.65,\yki); \node[ctrl] at (6.65,\ykb) {};
  \node[swbox] at (6.65,\yki) {$A_{S}^{{\rm in}}$};
  \node[hbox, minimum width=9mm, font=\scriptsize] at (7.7,\ykb) {$U_{{\rm Bell},\tau}^\dagger$};
\node[hbox, minimum width=8mm, minimum height=27mm] at (8.65,{(\ykb+\yki)/2}) {$C_{Q_0}$};
\draw[qgreen!80!black, line width=1.1pt] (9.4,\ywp) -- (9.4,{\yki+0.3}); \node[gtarg] at (9.4,\ywp) {};
  \node[gbox] at (9.4,\yki) {$\Phi$};
  \draw[qgreen!80!black, line width=1.1pt] (10.05,\yka) -- (10.05,{\yki+0.3}); \node[gtarg] at (10.05,\yka) {};
  \node[gbox] at (10.05,\yki) {$\Phi$};
  \draw[region] (0.15,-0.32) rectangle (10.45,-11.25);
\draw[brace] (0.25,-11.4) -- (2.95,-11.4) node[midway, below=5pt, note] {$U_{\rm tel}$};
  \draw[brace] (3.0,-11.4) -- (8.2,-11.4) node[midway, below=5pt, note] {$U_{\rm sw}$};
  \draw[brace] (8.25,-11.4) -- (9.05,-11.4) node[midway, below=5pt, note] {$C_{Q_0}$};
  \draw[brace] (9.1,-11.4) -- (10.35,-11.4) node[midway, below=5pt, note, text=qgreen!60!black] {$U_F$};
\foreach \y/\yn/\l in {\yya/\yna/{Y_0}, \yyb/\ynb/{Y_1}, \yyc/\ync/{Y_2}} {
    \draw[wire] (11.20,\y) -- (\xb,\y); \node[lbl, left] at (11.20,\y) {$\l$};
    \node[mbox, minimum height=10mm] at (\xb,{(\y+\yn)/2}) {Bell};
  }
  \node[font=\scriptsize, text=qnavy, anchor=south, align=center] at (11.20,0.3) {$Y_0$ carries the\\frame $f_{j-1}$};
  \draw[bundle, densely dashed] (12.25,\yr) -- (14.95,\yr); \node[lbl, left] at (12.25,\yr) {$\mathcal R_{j-1}$};
  \node[font=\scriptsize, text=qnavy, anchor=west] at (15.00,\yr) {$\kappa_1,\kappa_2,\kappa_{\rm in},W_{\rm lab}$ of pair $j-1$, after readout: frame $f_{j-1}$};
  \foreach \y/\l/\xend in {\yna/{\alpha_0}/13.15, \ynb/{\alpha_1}/13.55, \yyb/{\beta_1}/13.95, \ync/{\alpha_2}/14.35} {
    \draw[wire, densely dashed] (12.45,\y) -- (\xend,\y); \node[note, anchor=south west] at (12.48,\y) {$\l$};
  }
\foreach \x/\yo in {13.15/\yna, 13.55/\ynb, 13.95/\yyb, 14.35/\ync, 14.75/\yr} {
    \draw[qnavy, line width=0.9pt] (\x,\yo) -- (\x,-8.65); \node[ctrl] at (\x,\yo) {};
  }
  \node[draw=qpink, fill=qpinklight, text=qnavy, line width=1.1pt, rounded corners=4pt, minimum width=21mm, minimum height=25.5mm,
        align=center, font=\small] at (13.95,{(\yka+\yt)/2}) {$D_{\rm combined}$\\[2pt]\scriptsize $\deg\le10$};
\node[hbox, minimum width=5.5mm, minimum height=5.5mm, font=\small] at (15.80,\yt) {$H$};
  \node[note, anchor=west] at (16.45,\yt) {$v_0$: read by the next pair};
\node[mbox] at (15.80,\yka) {Bell$_B$};
  \node[mbox] at (15.80,\yki) {Bell$_B$};
  \draw[bundle, densely dashed] (16.40,\yka) -- (16.95,\yka); \node[note, anchor=north west] at (16.35,{\yka-0.05}) {$\beta_{\kappa_1}$};
  \draw[bundle, densely dashed] (16.40,\yki) -- (17.55,\yki); \node[note, anchor=north west] at (16.35,{\yki-0.05}) {$\beta_{\kappa_{\rm in}}$};
\draw[qnavy, line width=0.9pt] (16.70,\yka) -- (16.70,{\ywp-0.3}); \node[ctrl] at (16.70,\yka) {};
  \node[hbox] at (16.70,\ywp) {$Z^{m}$};
  \node[mbox] at (17.65,\ywp) {$M_X$};
  \draw[wire, densely dashed] (18.15,\ywp) -- (18.60,\ywp); \node[note, anchor=south west] at (18.17,\ywp) {$e$};
\draw[qnavy, line width=0.9pt] (17.30,\yki) -- (17.30,{\ykb-0.3}); \node[ctrl] at (17.30,\yki) {};
  \node[hbox] at (17.30,\ykb) {$P^{\delta}$};
  \node[mbox] at (18.45,\ykb) {Bell$_B$};
  \draw[bundle, densely dashed] (19.05,\ykb) -- (19.85,\ykb); \node[note, anchor=north west] at (19.00,{\ykb-0.05}) {$\beta_{\kappa_2}$};
  \draw[qnavy, line width=0.9pt] (19.55,\ykb) -- (19.55,{\ywq-0.3}); \node[ctrl] at (19.55,\ykb) {};
  \node[hbox] at (19.55,\ywq) {$Z^{m}$};
  \node[draw=violet, fill=violet!8, text=violet, line width=1.1pt, rounded corners=3pt, minimum height=6mm, minimum width=8mm, font=\small] at (19.55,\ywc) {$Z^{m}$};
  \node[note, anchor=west] at (18.65,\ywp) {frame};
  \node[note, anchor=west] at (\xe+0.15,\ywq) {Pauli frame};
  \node[font=\small, text=violet, anchor=west] at (\xe+0.15,\ywc) {next pair};
\node[defbox, fill=white, text width=10.3cm] at (-1.6,-12.75) {\textbf{Preparation} $P_{\rm res}=U_F\,C_{Q_0}\,U_{\rm sw}\,U_{\rm tel}$, on fresh wires only:\\[2pt]
    1. $U_{\rm tel}$: Bell pairs on $(B_0,W_0),(B_2,W_2)$, copy $B_1\to W_1^{\rm pre}$ and hop $CZ(B_1,W_1^{\rm post})$, $\ket+$ targets $t_j$, and catalyst states $\ket{\kappa_1},\ket{\kappa_2},\ket{\kappa_{\rm in}}$;\\
    2. $U_{\rm sw}$: outer swaps $A_{1,S}^{\,p_{1,S}}$ and $A_{2,S}^{\,p_{2,S}}$, then $U_{{\rm Bell},\tau}$, inner swaps $A_S^{\rm in}$ reading $(a_\tau,b_\tau)$, and $U_{{\rm Bell},\tau}^\dagger$;\\
    3. $C_{Q_0}$: fixed Clifford readout prep ($H_{\rm odd}$ and $(-1)^{q_{0,S}}$) on all catalysts;\\
    4. {\color{qgreen!60!black}$U_F$}, last: $W_1^{\rm pre}\mathrel{+}=\Phi(\kappa_{\rm in})$ (record $e$) and $\kappa_1\mathrel{+}=\Phi(\kappa_{\rm in})$ (records of $\kappa_1$). Together $F(z_L,z_R)=(z_L+\Phi(z_R),z_R)$.};
  \node[defbox, fill=qpinklight!45, draw=qpink, text width=9.0cm] at (10.0,-12.75) {\textbf{Combined diagonal}, controlled by the labels:\\[2pt]
    \hspace*{1.2em}$D_{\rm combined}=(-1)^{\,v\cdot G\;+\;v_0\cdot t_{\rm lab}\;+\;f_{j-1}^{\rm ret}\cdot t_{j-1}^{\rm ret}},\qquad G=q\circ F.$\\[2pt]
    $q$: the quadratic switch kernels $\Delta q_S$ of $\kappa_1$ and $\kappa_{\rm in}$ (fixed $\mathrm{Bell}_B$ on $\kappa_2$ has no switch).\\
    $U_F$ substitutes into $\kappa_1$ once: $\Delta q_1\mapsto\Delta q_1\circ F$, so $\deg G\le4$.\\
    $v$: the Bell labels $(\alpha_1,\alpha_2,\beta_1)$ plus $v_0=\alpha_0\oplus f^X_{\rm in}$ from pair $j-1$ in $\mathcal R_{j-1}$: $\deg v\le6$.\\
    $t_{\rm lab}$: fresh targets $t_j$ in $\ket+$ (plus retired-frame targets $t_{j-1}^{\rm ret}$); after $H$ they hold $v_0$ for the next pair.\\
    Total degree $\le6+4=10$.};
\end{tikzpicture}
 }
\caption{Stage~2 after the Bell-basis rewrite, the endpoint of \cref{fig:stage2-overview}. The preparation $P_{\rm res}=U_F\,C_{Q_0}\,U_{\rm sw}\,U_{\rm tel}$ runs on fresh wires only: $U_{\rm tel}$ prepares the teleportation resources, $\ket+$ targets $t_j$, and catalyst states; $U_{\rm sw}$ runs the outer swaps, conjugates each swap pair $\tau$ of $\kappa_2$ by $U_{{\rm Bell},\tau}$, runs the inner swaps on $\kappa_{\rm in}$, and applies $U_{{\rm Bell},\tau}^\dagger$; $C_{Q_0}$ applies $H_{\rm odd}$ and $(-1)^{q_{0,S}}$ to all catalysts; and $U_F$ (green) comes last, holding every popped-out record switch from $\kappa_{\rm in}$ onto $W_1^{\rm pre}$ and $\kappa_1$. After the Bell measurements, the Bell labels $(\alpha_0,\alpha_1,\alpha_2,\beta_1)$ and the preceding frame $f_{j-1}$ (read from $\mathcal R_{j-1}$) control $D_{\rm combined}$ on $(\kappa_1,\kappa_{\rm in},W_{\rm lab})$ (leaving $\kappa_2$ untouched), where $U_F$ has substituted into the readout kernel of $\kappa_1$ ($\Delta q_1\mapsto\Delta q_1\circ F$). The readouts leave only Pauli byproducts: $Z^m$ on $W_1^{\rm pre}$ flips $e$, the conjugated Pauli $P^\delta=(XX)^{\delta_a}(ZZ)^{\delta_b}$ of $\kappa_{\rm in}$ shifts the fixed readout $\mathrm{Bell}_B$ on $\kappa_2$, and the resulting $Z^m$ on $W_1^{\rm post}$ joins the frame while $Z^m$ on $W_2$ (violet) passes to the next pair.}
\label{fig:stage2-final}
\end{figure}

\paragraph{The frame between pairs.}
The degree-$6$ term in the bound $6+4=10$ is the Pauli frame that one merged pair hands to the next.
Because we never apply Pauli corrections mid-circuit, we need to understand where this frame is created, how it arrives at the next pair, and why its degree stays bounded at $6$ instead of growing from pair to pair.

\emph{Where it is made.}
In pair $j-1$, each inner catalyst leaves a Pauli byproduct $(X_{j_1}X_{j_2})^{\delta_{a,\tau}}(Z_{j_1}Z_{j_2})^{\delta_{b,\tau}}$ on its swap pair $\tau=(j_1,j_2)$ of $\kappa_2$, where every shift bit $\delta$ has degree at most $3$ (steps~(c)--(d) of \cref{sec:stage2}).
These Paulis sit directly in front of the fixed, unswitched Bell readout $R_B$ on $\kappa_2$, so they simply flip the two measurement outcomes $(\mu_{uv},\nu_{uv})$ of each fixed pair $(u,v)\in B$ by shifts $\delta_{\mu,uv},\delta_{\nu,uv}$ of degree at most $3$.
Because $R_B$ is unswitched, each pair's singlet bit is just the product of two shifted outcomes, $(\mu_{uv}\oplus\delta_{\mu,uv})(\nu_{uv}\oplus\delta_{\nu,uv})$, with no extra $+h'\,\Delta q$ term, so its degree stops at $3+3=6$.
Summing these singlet bits over $(u,v)\in B$ gives $m_S$, which controls the readout byproduct $Z^{m_S}$ on $W_1^{\rm post}$ and $W_2$ (violet in \cref{fig:stage2-overview,fig:stage2-final}).
Together with the degree-$1$ teleportation outcomes, these exponents form the outgoing frame $f_{j-1}$: a polynomial of degree at most $6$ in the post-readout wires $\mathcal R_{j-1}$ of pair $j-1$.
Here $\mathcal R_{j-1}$ is not a new register; it simply denotes the existing wires of pair $j-1$ after their readout Hadamards (the catalyst registers $\kappa_1,\kappa_2,\kappa_{\rm in}$, the Bell and erasure outcome wires, and the written label targets $W_{\rm lab}$).

\emph{How it arrives.}
In the original chain, the register $Y_2$ of pair $j-1$ passes through $H_{Y_2}$ to become the input register $Y_0$ of pair $j$.
Once pair $j-1$ teleports $Y_2$ onto its output work wire $W_2$, pair $j$'s Bell connection $\mathcal B$ consumes that output wire $W_2$ after $H_{Y_2}$ (so no original input wire is Bell-measured twice).
Because $H_{Y_2}$ converts Pauli $Z$ operators into Pauli $X$ operators ($HZ=XH$), the byproducts $Z^{m_S}$ and $Z^{\beta_2}$ on $W_2$ arrive as a bit flip $X^{m_S\oplus\beta_2}$ entering pair $j$'s Bell measurement.
Teleporting this flipped input onto $W_0$ carries the flip along, so $W_0$ holds $x\oplus\alpha_0\oplus f^X_{\rm in}$, where $f^X_{\rm in}$ collects the incoming $X$-frame bits from pair $j-1$.
The quantum state on $W_0$ cannot by itself tell pair $j$ what $f^X_{\rm in}$ is, so pair $j$'s diagonal $D_{\rm combined}$ computes it directly from the post-readout wires $\mathcal R_{j-1}$, as part of its label $v_0=\alpha_0\oplus f^X_{\rm in}$ on $Y_0$.
In the label switches $(-1)^{v\cdot G}$, this label of degree at most $6$ multiplies the substituted kernel $G=q\circ F$ of degree at most $4$, which is where the total degree bound $6+4=10$ comes from (\cref{fig:frame-handoff}).

\begin{figure}[tbp]
\centering
\resizebox{\textwidth}{!}{\begin{tikzpicture}[x=1cm,y=1cm]
  \tikzset{
    swbox/.style={draw=qpink, fill=qpinklight, text=qnavy, line width=0.9pt, rounded corners=3pt, minimum height=6mm, minimum width=11mm, font=\small},
    vbox/.style={draw=violet, fill=violet!8, text=violet, line width=1.1pt, rounded corners=3pt, minimum height=6mm, minimum width=8mm, font=\small},
    gbox/.style={draw=violet, dashed, fill=white, text=violet, line width=1.0pt, rounded corners=3pt, minimum height=6mm, minimum width=8mm, font=\small},
    mbox/.style={draw=qnavy, fill=qblue!20, text=qnavy, line width=0.9pt, rounded corners=3pt, minimum height=6mm, minimum width=10mm, font=\small},
    hg/.style={gate, minimum width=5.5mm, minimum height=5.5mm, inner sep=1pt, font=\small},
    bundle/.style={draw=qnavy, line width=1.6pt},
    vrec/.style={draw=violet, line width=1.0pt, densely dashed},
    vrecb/.style={draw=violet, line width=1.6pt, densely dashed},
    note/.style={font=\small, text=qnavy, align=left},
    vnote/.style={font=\scriptsize, text=violet, align=left},
    vc/.style={circle, fill=violet, inner sep=0pt, minimum size=5pt},
    num/.style={circle, draw=violet, fill=white, text=violet, line width=0.8pt, inner sep=0.5pt, minimum size=4mm, font=\scriptsize\bfseries},
    brace/.style={decorate, decoration={brace, amplitude=5pt}, draw=qnavy, line width=0.7pt},
    targ/.style={circle, draw=qnavy, fill=white, line width=0.8pt, inner sep=0pt, minimum size=2.7mm,
                 path picture={\draw[qnavy, line width=0.7pt] (path picture bounding box.north) -- (path picture bounding box.south)
                                (path picture bounding box.west) -- (path picture bounding box.east);}},
  }
\def\ybt{0} \def\yl{-0.7} \def\ywp{-1.4} \def\yt{-2.1} \def\yka{-2.8} \def\yki{-3.5} \def\ykb{-4.2} \def\yw{-5.2}
  \def\yB{-6.4} \def\yO{-7.2} \def\yC{-8.0}
  \def\xr{15.95} \def\xe{17.1}
\draw[vrec] (0,\ybt) -- (\xr,\ybt); \node[lbl, left] at (0,\ybt) {$\beta_2$};
  \draw[vrec] (0,\yl) -- (\xr,\yl); \node[lbl, left] at (0,\yl) {$\beta_1,\alpha_2$};
  \draw[wire] (0,\ywp) -- (3.75,\ywp); \node[lbl, left] at (0,\ywp) {$W_1^{\rm pre}$};
  \draw[wire] (0,\yt) -- (3.9,\yt); \node[lbl, left] at (0,\yt) {$t_j\in W_{\rm lab}$};
  \draw[bundle] (0,\yka) -- (3.75,\yka); \node[lbl, left] at (0,\yka) {$\kappa_1$};
  \draw[bundle] (0,\yki) -- (3.75,\yki); \node[lbl, left] at (0,\yki) {$\kappa_{\rm in}$};
  \draw[bundle] (0,\ykb) -- (6.15,\ykb); \node[lbl, left] at (0,\ykb) {$\kappa_2$};
  \draw[wire] (0,\yw) -- (11.4,\yw); \node[lbl, left] at (0,\yw) {$W_2$};
  \draw[brace] (-1.75,{\yw-0.2}) -- (-1.75,{\ybt+0.2}) node[midway, left=6pt, note] {pair $j$};
\draw[wire] (0,\yB) -- (11.4,\yB); \node[lbl, left] at (0,\yB) {$\ket0_{B_0'}$};
  \draw[wire] (0,\yO) -- (\xe,\yO); \node[lbl, left] at (0,\yO) {$\ket0_{W_0'}$};
  \draw[bundle] (0,\yC) -- (\xe,\yC); \node[lbl, left] at (0,\yC) {$\kappa_1'$};
  \draw[brace] (-1.75,{\yC-0.2}) -- (-1.75,{\yB+0.2}) node[midway, left=6pt, note] {pair $j+1$};
\node[draw=qpink, fill=qpinklight, text=qnavy, line width=0.9pt, rounded corners=3pt, minimum width=24mm, minimum height=43mm,
        font=\small, align=center] at (2.0,{(\ywp+\yw)/2}) {pair $j$:\\$P_{\rm res}$,\\$D_{\rm combined}$};
\node[hg] at (0.45,\yB) {$H$};
  \draw[qnavy, line width=0.9pt] (1.05,\yB) -- (1.05,\yO); \node[ctrl] at (1.05,\yB) {}; \node[targ] at (1.05,\yO) {};
  \draw[qnavy, line width=0.9pt] (2.2,\yO) -- (2.2,\yC); \node[ctrl] at (2.2,\yO) {};
  \node[swbox] at (2.2,\yC) {${A'}_{1,S}^{\,p'_{1,S}}$};
  \draw[region] (0.15,{\yB+0.4}) rectangle (3.05,{\yC-0.45});
  \node[note, anchor=north, font=\scriptsize] at (1.6,{\yC-0.5}) {preparation of pair $j+1$};
\node[mbox] at (4.3,\ywp) {$M_X$};
  \draw[vrec] (4.85,\ywp) -- (\xr,\ywp); \node[vnote, anchor=south west] at (9.05,\ywp) {$e$ (erasure record)};
  \node[hg] at (4.2,\yt) {$H$};
  \draw[vrec] (4.5,\yt) -- (\xr,\yt); \node[vnote, anchor=south west] at (9.05,\yt) {$v_0$ (label bits, e.g.\ $\ell_3$)};
  \node[mbox] at (4.3,\yka) {Bell$_B$};
  \draw[vrecb] (4.85,\yka) -- (\xr,\yka); \node[vnote, anchor=south west] at (9.05,\yka) {$\beta_{\kappa_1}$ (literals $\ell_1,\ell_2$)};
  \node[mbox] at (4.3,\yki) {Bell$_B$};
  \draw[vrecb] (4.85,\yki) -- (\xr,\yki); \node[vnote, anchor=south west] at (9.05,\yki) {$\beta_{\kappa_{\rm in}}$};
\draw[violet, line width=1.1pt] (5.6,\yl) -- (5.6,{\ykb+0.3});
  \foreach \y in {\yl,\ywp,\yt,\yka,\yki} {\node[vc] at (5.6,\y) {};}
  \node[vbox] at (5.6,\ykb) {$P^{\delta}$};
  \node[num] at (5.6,{\ykb-0.55}) {1};
\node[mbox] at (6.75,\ykb) {Bell$_B$};
  \draw[vrecb] (7.3,\ykb) -- (\xr,\ykb); \node[vnote, anchor=south west] at (9.05,\ykb) {$\beta_{\kappa_2}$};
\draw[violet, line width=1.1pt] (7.9,\yl) -- (7.9,{\yw+0.3});
  \foreach \y in {\yl,\ywp,\yt,\yka,\yki,\ykb} {\node[vc] at (7.9,\y) {};}
  \node[vbox] at (7.9,\yw) {$Z^{m}$};
  \node[num] at (7.9,{\yw-0.55}) {2};
\draw[violet, line width=1.1pt] (8.85,\ybt) -- (8.85,{\yw+0.3}); \node[vc] at (8.85,\ybt) {};
  \node[vbox] at (8.85,\yw) {$Z^{\beta_2}$};
  \node[num] at (8.85,{\yw-0.55}) {3};
\node[hg] at (9.55,\yw) {$H$};
  \node[font=\scriptsize, text=qnavy, anchor=north] at (9.55,{\yw-0.3}) {$H_{Y_2}$};
  \node[gbox, minimum width=11mm, inner sep=1.5pt, font=\scriptsize] at (10.7,\yw) {$X^{m\oplus\beta_2}$};
  \node[num] at (9.55,{\yw+0.5}) {4};
\node[mbox, minimum height=15mm] at (11.9,{(\yw+\yB)/2}) {Bell};
  \node[font=\scriptsize, text=qnavy, anchor=south] at (10.65,{\yw+0.3}) {$=Y_0'$};
  \draw[wire, densely dashed] (12.4,\yB) -- (14.15,\yB); \node[note, anchor=south west] at (12.45,\yB) {$\alpha_0'$};
  \node[gbox] at (13.15,\yO) {$X^{\alpha_0'\oplus m\oplus\beta_2}$};
  \node[num] at (13.15,{\yO+0.55}) {5};
\draw[qnavy, line width=0.9pt] (14.15,\yB) -- (14.15,{\yC+0.35}); \node[ctrl] at (14.15,\yB) {};
  \draw[violet, line width=1.4pt] (\xr,\ybt) -- (\xr,{\yC+0.35});
  \foreach \y in {\ybt,\yl,\ywp,\yt,\yka,\yki,\ykb} {\node[vc] at (\xr,\y) {};}
  \node[draw=qpink, fill=qpinklight, text=qnavy, line width=1.1pt, rounded corners=3pt, minimum width=25mm, minimum height=7mm,
        font=\small] at (15.05,\yC) {$D_{\rm combined}'$};
  \node[num] at (15.05,{\yC-0.6}) {6};
\node[note, anchor=north west, text width=17.6cm, font=\small] at (-2.6,-9.1) {{\color{violet}\textbf{1}}\, The inner readouts leave $P^{\delta}=(XX)^{\delta_a}(ZZ)^{\delta_b}$ on $\kappa_2$ before its fixed readout $\mathrm{Bell}_B$. Each $\delta$ reads $\beta_{\kappa_{\rm in}}$ and the literals of its inner catalyst ($\beta_1,\alpha_2,e$ for $t=1$, records $\ell_1,\ell_2$ of $\kappa_1$ and label bit $\ell_3$ on $W_{\rm lab}$ for $t=2,3$). $\deg\delta\le3$.\\
    {\color{violet}\textbf{2}}\, The fixed (unswitched) readout of $\kappa_2$ leaves $Z^{m}$ on $W_2$, with $m=\sum_{(u,v)\in B}(\mu_{uv}\oplus\delta_{\mu,uv})(\nu_{uv}\oplus\delta_{\nu,uv})$ and no $+h'\,\Delta q$ term. $\deg m\le6$.\\
    {\color{violet}\textbf{3}}\, The teleportation of $Y_2$ in pair $j$ leaves $Z^{\beta_2}$ on $W_2$.\\
    {\color{violet}\textbf{4}}\, Through $H_{Y_2}$ both become $X^{m\oplus\beta_2}$ on $Y_0'$, the input of pair $j+1$ (while $X^{\alpha_2}$ on $W_2$ becomes $Z^{\alpha_2}$ and joins the retired frame on $W_0'$).\\
    {\color{violet}\textbf{5}}\, Through the Bell measurement they relabel the outcome, $\alpha_0'\mapsto\alpha_0'\oplus m\oplus\beta_2$, hidden in the random $\alpha_0'$; so $W_0'$ holds $x\oplus\alpha_0'\oplus m\oplus\beta_2$, which the swaps $A_{1,S}'$ read.\\
    {\color{violet}\textbf{6}}\, $D_{\rm combined}'$ corrects with the label $v=\alpha_0'\oplus m\oplus\beta_2$. It reads every violet wire: all are post-readout wires of pair $j$ (including its written label targets $W_{\rm lab}$) plus raw Bell bits in $Y'_{\rm ro}$.};
\end{tikzpicture}
 }
\caption{The frame handoff between pair $j$ and pair $j+1$, showing every wire read by $D_{\rm combined}'$. Violet marks the frame entries of pair $j$ (bookkeeping, not gates) and the post-readout wires that determine them. The inner readouts leave $P^\delta=(XX)^{\delta_a}(ZZ)^{\delta_b}$ on $\kappa_2$ (1), shifting the fixed readout $\mathrm{Bell}_B$ so its byproduct $Z^m$ on $W_2$ has degree at most $6$ (2); teleporting $Y_2$ also leaves $Z^{\beta_2}$ on $W_2$ (3). After $H_{Y_2}$ on pair $j$'s output wire $W_2$, both become $X^{m\oplus\beta_2}$ (4) and feed into pair $j+1$'s Bell measurement, shifting $\alpha_0'$ to $\alpha_0'\oplus m\oplus\beta_2$ on $W_0'$ (5). Then $D_{\rm combined}'$ corrects with $v=\alpha_0'\oplus m\oplus\beta_2$, reading $\beta_{\kappa_2}$, $\beta_{\kappa_{\rm in}}$, the literals of $\kappa_1$, the erasure record $e$ on $W_1^{\rm pre}$, the $t=1$ labels $(\beta_1,\alpha_2)$, $\beta_2$, and $W_{\rm lab}$ (6). The $X$ part of the teleportation frame on $W_2$ becomes a $Z$ after $H_{Y_2}$ and joins the retired Pauli frame on $W_0'$.}
\label{fig:frame-handoff}
\end{figure}

\emph{How it is passed on and retired.}
Pair $j$ then creates its own outgoing frame $f_j$ in the same way and hands its $W_2$ component to pair $j+1$.
If pair $j$'s inner catalysts had to expand the incoming degree-$6$ polynomial $v_{0,i}=\alpha_{0,i}\oplus f^X_{{\rm in},i}$ directly, the frame degree would grow from one pair to the next.
To keep the degree fixed at $6$, we reuse the frame-writing trick of \cref{sec:relay}: a diagonal cannot copy a bit onto a data wire, but it can write any Boolean polynomial $v_{0,i}$ onto a fresh target wire $t_{j,i}\in W_{\rm lab}$ prepared in $\ket+$ via the phase $(-1)^{v_{0,i}\,t_{j,i}}$ (degree at most $6+1=7$), after which the readout Hadamard leaves $H\,Z^{v_{0,i}}\ket+ = \ket{v_{0,i}}$.
Only the active wires of $Y_0$ need this, because the other shifts $\alpha_1,\alpha_2,\beta_1$ already sit on single wires; reading $t_{j,i}$ as the single-wire literal $\ell_3$ keeps every inner shift at degree at most $3$ and hence $\deg f_j \le 6$ on every pair.
The same mechanism handles every wire that retires after pair $j$, so that the closing Clifford $C_{\rm out}$ reads only linear controls:
\begin{itemize}
    \item \emph{Boundary routing on $q\in Y_{2j}$ between pair $j$ and pair $j+1$.} There are four cases according to whether $D_{2j}$ and $D_{2j+1}$ touch $q$: (1) if both use $q$, pair $j$'s output $W_2^{(j)}(q)$ passes through $H_q$ directly into pair $j+1$'s Bell port $B_0^{(j+1)}(q)$ with incoming frame $f^X_{\rm in}=\beta_2^{(j)}\oplus m_2^{(W_2,j)}$ and $f^Z_{\rm in}=\alpha_2^{(j)}$; (2) if only $D_{2j}$ uses $q$, $W_2^{(j)}(q)$ retires as below; (3) if only $D_{2j+1}$ uses $q$, pair $j$ omits $W_2^{(j)}(q)$, so $C_{\rm in}$ applies $H_q$ directly to the original wire $q$ and feeds it into $B_0^{(j+1)}(q)$ with zero incoming frame ($f^X_{{\rm in},q}=f^Z_{{\rm in},q}=0$); (4) if neither uses $q$, it is an idle spectator whose $H_q$ commutes into $C_{\rm out}$.
    \item \emph{Left output $W_0^{(j)}$ (for every pair $j\ge 2$; pair $1$ has $Y_0=\emptyset$).} Its incoming frame after $H_{Y_{2(j-1)}}$ is $X^{f^X_{\rm in}}Z^{f^Z_{\rm in}}$ (with $f^X_{\rm in}=\beta_2^{(j-1)}\oplus m_2^{(W_2,j-1)}$ and $f^Z_{\rm in}=\alpha_2^{(j-1)}$ on two-sided boundary wires, and $f^X_{\rm in}=f^Z_{\rm in}=0$ on one-sided wires untouched by $D_{2(j-1)}$). After teleportation and the $\kappa_1$ readout, $W_0^{(j)}$ retires carrying $X^{\alpha_0^{(j)}\oplus f^X_{\rm in}}Z^{\beta_0^{(j)}\oplus f^Z_{\rm in}\oplus m_1^{(W_0)}}$. Its $X$ bit is the label $v_0^{(j)}=\alpha_0^{(j)}\oplus f^X_{\rm in}$, already written on $W_{\rm lab}^{(j)}$; its $Z$ bit splits into raw Bell bits ($\beta_0^{(j)}$ and, on two-sided wires, $\alpha_2^{(j-1)}$, read directly by $C_{\rm out}$) plus the degree-$\le 3$ polynomial $m_1^{(W_0)}$ in $(\beta_{\kappa_1}^{(j)},W_{\rm lab}^{(j)},\alpha_1^{(j)})$, which merged block $j+1$ writes onto a fresh terminal target $t_j^{{\rm ret},0}$ (phase degree $\le 4$).
    \item \emph{Middle output $W_1^{{\rm post},(j)}$ (for every pair $j$).} It retires carrying the Pauli $X^{\xi}Z^{\zeta}$ with $\xi=\beta_1^{(j)}\oplus e^{(j)}\oplus m_1^{(W_1)}$ and $\zeta=\alpha_1^{(j)}\oplus m_2^{(W_1)}$. The linear bits $(\beta_1^{(j)},e^{(j)},\alpha_1^{(j)})$ feed $C_{\rm out}$ directly, while merged block $j+1$ writes $m_1^{(W_1)}$ ($\deg\le 3$) and $m_2^{(W_1)}$ ($\deg\le 6$) onto fresh terminal targets $t_j^{{\rm ret},1X},t_j^{{\rm ret},1Z}$ (phase degrees $\le 4$ and $\le 7$).
    \item \emph{Retiring right output $W_2^{(j)}$ (final pair, one-sided wires of $Y_{2j}$ untouched by $D_{2j+1}$, or an unpaired block padded with an empty partner).} Before $H_{Y_{2j}}$ it carries $X^{\alpha_2^{(j)}}Z^{\beta_2^{(j)}\oplus m_2^{(W_2)}}$; applying $H_{Y_{2j}}$ in $C_{\rm out}$ gives $X^{\beta_2^{(j)}\oplus m_2^{(W_2)}}Z^{\alpha_2^{(j)}}$. The raw Bell bits $(\beta_2^{(j)},\alpha_2^{(j)})$ feed $C_{\rm out}$ directly, while merged block $j+1$ (or one final write-only block for the very last pair) writes $m_2^{(W_2)}$ ($\deg\le 6$) onto a fresh terminal target $t_j^{{\rm ret},2}$ (phase degree $\le 7$).
    \item \emph{Idle spectators.} Wires untouched by all monomials stay on their original wires, with their Hadamards commuting directly into $C_{\rm out}$.
\end{itemize}
By the adjacent-register structure, merged block $j+1$ (or the final write-only block) is the last block with access to pair $j$'s post-readout register $\mathcal R_j$, and every terminal target $t_j^{\rm ret}$ waits untouched for the closing controlled-Pauli Clifford $C_{\rm out}$.
Finally, all record-and-label branch signs from the readouts are independent of the logical input and join the auxiliary state $\ket\eta$.

\paragraph{The parameters of the merged chain.}
Three parameters are direct: the block count halves (plus one terminal write-only block), the degree is the label degree plus the kernel degree ($6+4=10$), and the fresh width sums the ports, catalysts, and label targets on active wires (idle wires untouched by every monomial need no ports or targets; their Hadamards commute directly into $C_{\rm out}$).
The other two parameters, the monomial count $L'$ and the incidence $a'$, grow in a merge. We count them for this construction in the next subsection (\cref{sec:count-wires}); \cref{lem:count} states the result.

\begin{lemma}[General catalytic merge]\label{lem:general-merge}
Let $D_1$ and $D_2$ be the diagonals of two consecutive blocks $H_{Y_2}D_2H_{Y_1}D_1$ of a Hadamard--diagonal chain with parameters $(m,k_{\max},L,a)$ and $Y_{\rm ro}=\emptyset$ (\cref{def:hd-chain}, after the preprocessing of \cref{sec:shared-port}), where $D_1$ acts on $(Y_0,Y_1)$ with $L_1$ monomials of degree at most $k_1$, and $D_2$ acts on $(Y_1,Y_2)$ with $L_2$ monomials of degree at most $k_2$.
Assume that idle wires untouched by $D_1$ and $D_2$ are omitted from $(Y_0,Y_1,Y_2)$.
Fix any computational-basis transcript $\sigma$ of all preceding pairs' records, determining an incoming Pauli frame $P_{\rm in}(\sigma)=X_{Y_0}^{f^X_{\rm in}(\sigma)}Z_{Y_0}^{f^Z_{\rm in}(\sigma)}$ on $Y_0$, where $f^X_{\rm in}(\sigma)$ is a polynomial of degree at most $6$ in the preceding pair's post-readout wires $\mathcal R_{j-1}$ (and raw Bell bits) and $f^Z_{\rm in}(\sigma)$ is linear in earlier Bell bits (with $f^X_{{\rm in},q}=f^Z_{{\rm in},q}=0$ on any wire $q\in Y_0$ untouched by the preceding block $D_{2(j-1)}$, and $Y_0=\emptyset$, $P_{\rm in}=I$ for the first pair).
Take a fresh register $R$ holding Bell registers $B_0,B_1,B_2$, work registers $W_0,W_1^{\rm pre},W_1^{\rm post},W_2$, one outer catalyst per monomial of $D_1$ and $D_2$ (collected in $\kappa_1,\kappa_2$), one inner catalyst per swap pair $\tau$ of $A_{2,S}$ and monomial $b_r$ of $h'$ with $t\in\{1,2,3\}$ literals (collected in $\kappa_{\rm in}$), and label targets $W_{\rm lab}$.
Then there exist a circuit $P_{\rm res}$ acting on $R$ only and a diagonal $D_{\rm combined}$ acting on $(\kappa_1,\kappa_{\rm in},W_{\rm lab})$ controlled by the pair's Bell labels and $\mathcal R_{j-1}$ such that, for every state $\ket\psi$ on $(Y_0,Y_1,Y_2)$ (possibly entangled with an arbitrary reference system) and every computational-basis readout transcript $\tau=(\alpha_0,\beta_0,\alpha_1,\beta_1,\alpha_2,\beta_2,e,\beta_{\kappa_1},\beta_{\kappa_2},\beta_{\kappa_{\rm in}},w_{\rm lab})$ of $\mathcal B$ and $H_{\rm read}$,
\[
    \bra{\tau}\,H_{\rm read}\,D_{\rm combined}(\sigma)\,\mathcal B\,P_{\rm res}\,\bigl(P_{\rm in}(\sigma)\ket\psi\otimes\ket0_R\bigr)
    \;=\;
    c_{\tau|\sigma}\,P_{\rm out}(\sigma,\tau)\,\bigl(D_2H_{Y_1}D_1\ket\psi\bigr)_{Y\to W} ,
\]
where $\mathcal B$ is the coherent Bell measurement of each $Y_i$ with $B_i$, $H_{\rm read}$ applies the readout Hadamards on $(\kappa_1,\kappa_2,\kappa_{\rm in},W_{\rm lab})$ and the erasure Hadamard on $W_1^{\rm pre}$, $(\cdot)_{Y\to W}$ relabels $(Y_0,Y_1,Y_2)$ onto $(W_0,W_1^{\rm post},W_2)$, the scalar $c_{\tau|\sigma}\in\C$ depends only on $(\sigma,\tau)$ (never on $\ket\psi$) with $\sum_\tau|c_{\tau|\sigma}|^2=1$, and $w_{\rm lab}=\alpha_0\oplus f^X_{\rm in}(\sigma)$ whenever $c_{\tau|\sigma}\neq 0$.
The outgoing Pauli frame on $(W_0,W_1^{\rm post},W_2)$ is
\[
    P_{\rm out}(\sigma,\tau)
    \;=\;
    X_{W_0}^{\,\alpha_0\oplus f^X_{\rm in}(\sigma)}Z_{W_0}^{\,\beta_0\oplus f^Z_{\rm in}(\sigma)\oplus m_1^{(W_0)}}
    \otimes
    X_{W_1^{\rm post}}^{\,\beta_1\oplus e\oplus m_1^{(W_1)}}Z_{W_1^{\rm post}}^{\,\alpha_1\oplus m_2^{(W_1)}}
    \otimes
    X_{W_2}^{\,\alpha_2}Z_{W_2}^{\,\beta_2\oplus m_2^{(W_2)}} .
\]
In particular, for an isolated pair with zero incoming frame ($f^X_{\rm in}=f^Z_{\rm in}=0$, $P_{\rm in}=I$), applying $C_{\rm correct}$ removing $P_{\rm out}(0,\tau)$ yields $C_{\rm correct}\,H_{\rm read}\,D_{\rm combined}\,\mathcal B\,P_{\rm res}\,\ket\psi\ket0_R = \ket\eta\otimes(D_2H_{Y_1}D_1\ket\psi)_{Y\to W}$ with $\ket\eta=\sum_\tau c_\tau\ket\tau$ independent of $\ket\psi$ (\cref{fig:stage2-final}).
Moreover:
\begin{enumerate}[label=(\alph*)]
    \item \emph{Preparation.} The circuit $P_{\rm res}=U_F\,C_{Q_0}\,U_{\rm sw}\,U_{\rm tel}$ has depth depending only on $k_{\max}$ (constant for $k_{\max}=\mO(1)$) using fanout gates, and never touches $Y_0$, $Y_1$, or $Y_2$.
    \item \emph{Combined diagonal.} $D_{\rm combined}=(-1)^{v\cdot G\;+\;v_0\cdot t_{\rm lab}}$, where $G=q\circ F$ has $\deg G\le4$, $\deg v\le6$, and $t_{\rm lab}$ indexes the $|Y_0|$ active label targets in $W_{\rm lab}$. Hence $k'_{\max}\le10$ independently of $k_1$ and $k_2$. (When assembling a multi-pair pass in \cref{lem:count,lem:pass-compose}, merged block $j$ additionally includes the commuting retired-frame writer $(-1)^{f_{j-1}^{\rm ret}\cdot t_{j-1}^{\rm ret}}$ on fresh $\ket+$-initialized terminal targets $t_{j-1}^{\rm ret}$, at most $|W_0^{(j-1)}|+2|W_1^{{\rm post},(j-1)}|+|W_2^{{\rm ret},(j-1)}|$ wires of phase degree $\le 7$, followed by $H_{t_{j-1}^{\rm ret}}$ in $H_{\rm read}^{(j)}$; for any fixed $\sigma$ this independently outputs $\ket{f_{j-1}^{\rm ret}(\sigma)}_{t_{j-1}^{\rm ret}}$.)
    \item \emph{Frame.} The nonlinear frame exponents satisfy $\deg m_1^{(W_0)},\deg m_1^{(W_1)}\le 3$ and $\deg m_2^{(W_1)},\deg m_2^{(W_2)}\le 6$ in the pair's post-readout wires $\mathcal R_j$ and raw Bell outcomes, and after $H_{\rm read}$ the targets $W_{\rm lab}$ hold $v_0=\alpha_0\oplus f^X_{\rm in}(\sigma)$ on single wires.
    \item \emph{Width.} Before destination-specific copies, the persistent resource uses $|Y_0|+|Y_1|+|Y_2|$ Bell wires, $|Y_0|+2|Y_1|+|Y_2|$ work wires, at most $L_1\,4^{k_1}+L_2\,4^{k_2}$ outer catalyst wires, at most $992$ wires per inner catalyst, and $|Y_0|$ label targets $W_{\rm lab}$.
\end{enumerate}
\end{lemma}

\begin{proof}
\emph{Construction.} Take
\[
    P_{\rm res}=U_F\,C_{Q_0}\,U_{\rm sw}\,U_{\rm tel},
    \qquad
    D_{\rm combined}=(-1)^{v\cdot G\;+\;v_0\cdot t_{\rm lab}},\qquad G=q\circ F,
\]
where:
\begin{itemize}
    \item $U_{\rm tel}$ prepares the teleportation resources of \cref{lem:shared-port} (Bell pairs on $(B_0,W_0)$ and $(B_2,W_2)$, the copy $B_1\to W_1^{\rm pre}$, and the hop $CZ(B_1,W_1^{\rm post})$), the $\ket+$ targets on $W_{\rm lab}$, and all outer and inner catalyst states $\ket{\kappa_1},\ket{\kappa_2},\ket{\kappa_{\rm in}}$ from $\ket 0$ (\cref{lem:catalyst}).
    \item $U_{\rm sw}$ applies the outer swaps $A_{1,S}^{\,p_{1,S}}$ (reading $W_0,W_1^{\rm pre}$) and $A_{2,S}^{\,p_{2,S}}$ (reading $W_1^{\rm post},W_2$), then on each swap pair $\tau$ of $A_{2,S}$ in $\kappa_2$ conjugates by $U_{{\rm Bell},\tau}$, applies the commuting inner swaps $A_S^{\rm in}$ on $\kappa_{\rm in}$ (reading $(a_\tau,b_\tau)$), and conjugates back by $U_{{\rm Bell},\tau}^\dagger$.
    \item $C_{Q_0}$ applies the fixed Clifford readout preparation $(-1)^{q_{0,S}}H_{{\rm odd},S}$ to all catalyst registers $\kappa_1,\kappa_2,\kappa_{\rm in}$.
    \item $U_F$ adds $\Phi(z_R)$ to $z_L$, with early coordinates $z_L=(W_1^{\rm pre},\kappa_1)$ and late coordinates $z_R=\kappa_{\rm in}$: $W_1^{\rm pre}\mathrel{+}=\Phi(\kappa_{\rm in})$ (for the erasure record $e$) and $\kappa_1\mathrel{+}=\Phi(\kappa_{\rm in})$ (for the Bell records of $\kappa_1$).
    \item $q$ collects the quadratic switch phases $\Delta q_S$ of $\kappa_1$ and $\kappa_{\rm in}$, and $F(z_L,z_R)=(z_L+\Phi(z_R),z_R)$.
    \item $v$ collects the Bell labels $(\alpha_1,\alpha_2,\beta_1)$ together with the active $Y_0$ labels $v_0=\alpha_0\oplus f^X_{\rm in}(\sigma)$, and $t_{\rm lab}$ writes $v_0$ onto $W_{\rm lab}$.
\end{itemize}

\emph{Identity.} Fix a preceding transcript $\sigma$ and a readout transcript $\tau$ for the current pair, and walk through \cref{sec:shared-port} and Stage~2, steps~(a)--(d).
First, teleporting the framed input $P_{\rm in}(\sigma)\ket\psi$ on $(Y_0,Y_1,Y_2)$ through the prepared resources of \cref{lem:shared-port} and erasing $W_1^{\rm pre}$ with $M_X$ moves every input of the pair onto the fresh work registers $(W_0,W_1^{\rm pre},W_1^{\rm post},W_2)$.
This lets the prepared parts of both diagonals act before the inputs arrive, at the price of a Pauli shift on each work register: the Bell outcomes $(\alpha_i,\beta_i)$ and the erasure outcome $e$, combined on $W_0$ with the incoming frame $X^{f^X_{\rm in}(\sigma)}Z^{f^Z_{\rm in}(\sigma)}$ (up to a transcript-dependent sign).
In particular, $D_1$ sees $X$-shifts $v_0=\alpha_0\oplus f^X_{\rm in}(\sigma)$ on $W_0$ and $\alpha_1$ on $W_1^{\rm pre}$, while $D_2$ sees $\beta_1\oplus e$ on $W_1^{\rm post}$ and $\alpha_2$ on $W_2$; the remaining $Z$ factors ($\beta_0\oplus f^Z_{\rm in}(\sigma)$ on $W_0$, $\alpha_1$ on $W_1^{\rm post}$, and $\beta_2$ on $W_2$) stay in the Pauli frame.

Second, we split every monomial of $D_1$ and $D_2$ into parity-controlled swap blocks using outer catalysts (\cref{lem:catalyst}).
For $D_1$, every shift on $(W_0,W_1^{\rm pre})$ is fixed by $(\sigma,\alpha_0,\alpha_1)$, so \cref{lem:popout} applies directly: the prepared swaps $A_{1,S}^{\,p_{1,S}}$ run in $U_{\rm sw}$, the label switches $(-1)^{h_1(v)\,\Delta q_1}$ stay in $D_{\rm combined}(\sigma)$, and reading out $\kappa_1$ leaves Pauli byproducts $Z^{m_1^{(W_0)}}$ on $W_0$ and $Z^{m_1^{(W_1)}}$ on $W_1^{\rm pre}$ right before $M_X$.
As in step~(a), $Z^{m_1^{(W_1)}}$ shifts the erasure outcome from $e$ to $e\oplus m_1^{(W_1)}$ (equivalently adding $X^{m_1^{(W_1)}}$ on $W_1^{\rm post}$ before $D_2$), which enters the shift $h'$ seen by $D_2$'s catalyst pieces.

Third, on $D_2$'s catalyst $\kappa_2$, we keep the outer Bell readout $R_B$ fixed and unswitched so that no $+h'\,\Delta q$ term can raise the frame degree.
To implement the remaining swap layer $A_{2,S}^{\,h'}$ before $R_B$, we rotate each disjoint swap pair $\tau$ of $A_{2,S}$ into its Bell basis via $U_{{\rm Bell},\tau}$, turning every monomial term of $A_{2,S}^{\,h'}$ into a diagonal gate $(-1)^{b_r\,a_\tau b_\tau}$ ($t\in\{1,2,3\}$).
Splitting each such gate with an inner catalyst via \cref{lem:popout} runs all inner swaps $A_S^{\rm in}$ in preparation between $U_{{\rm Bell},\tau}$ and $U_{{\rm Bell},\tau}^\dagger$, leaves the label switches ($\beta_1,\alpha_2$, and $\ell_3$) inside $D_{\rm combined}$, and pops every record switch ($e$ and the Bell records $\beta_{\kappa_1,a},\beta_{\kappa_1,b}$) backwards across its readout Hadamard into $U_F$.

Fourth, commuting $U_F$ past $D_{\rm combined}$ to the end of the preparation substitutes $q\mapsto q\circ F = G$ once (Step~3 of \cref{sec:merge-two}), turning the switches into $(-1)^{v\cdot G}$.
Fifth, the phase $(-1)^{v_0\cdot t_{\rm lab}}$ acting on $\ket+_{W_{\rm lab}}$, followed by $H_{W_{\rm lab}}$ in $H_{\rm read}$, forces $w_{\rm lab}=v_0(\sigma,\tau)$ (giving amplitude $0$ otherwise).
Finally, the inner readouts leave $(X_{j_1}X_{j_2})^{\delta_{a,\tau}}(Z_{j_1}Z_{j_2})^{\delta_{b,\tau}}$ right before the fixed readout $R_B$ on $\kappa_2$; commuting it into $R_B$ flips $R_B$'s outcomes and yields byproducts $Z^{m_2^{(W_1)}}$ on $W_1^{\rm post}$ and $Z^{m_2^{(W_2)}}$ on $W_2$.
Collecting all Pauli operators on $(W_0,W_1^{\rm post},W_2)$ gives $P_{\rm out}(\sigma,\tau)$ up to a $(\sigma,\tau)$-dependent sign.
Because $Y_{\rm ro}=\emptyset$, every catalyst overlap and commutation sign depends only on $(\sigma,\tau)$ and never on $\ket\psi$ (\cref{lem:catalyst-bell,lem:switched-readout,lem:popout}), so the branch operator equals $c_{\tau|\sigma}\,P_{\rm out}(\sigma,\tau)\,(D_2H_{Y_1}D_1)_{Y\to W}$ (including on inputs entangled with a reference).
Since $H_{\rm read}D_{\rm combined}(\sigma)\mathcal B P_{\rm res}$ is an isometry from $(Y_0,Y_1,Y_2)$ into $W\otimes\mathcal H_\tau$, unitarity implies $\sum_\tau|c_{\tau|\sigma}|^2=1$.

\emph{Order and depth (a).} The preparation order follows ``The order of the preparation in Stage~2'' above, and every gate of $P_{\rm res}$ acts strictly inside $R$, never touching $Y_0$, $Y_1$, or $Y_2$.
Each of the four layers has depth depending only on $k_{\max}$ (constant for $k_{\max}=\mO(1)$):
first, $U_{\rm tel}$ prepares all Bell pairs, hops, $\ket+$ targets, and catalyst states of degree at most $\max(k_{\max},5)$ (\cref{lem:catalyst}) in parallel.
Second, inside $U_{\rm sw}$, fanning out the work wires and the Bell-basis wires $(a_\tau,b_\tau)$ (together with their control parities) runs all outer controlled swaps in parallel and all inner controlled swaps in parallel on disjoint catalyst registers, separated by the depth-$2$ Cliffords $U_{{\rm Bell},\tau}$ and $U_{{\rm Bell},\tau}^\dagger$.
Third, $C_{Q_0}$ is a fixed constant-depth Clifford layer.
Fourth, conjugating the targets $(W_1^{\rm pre},\kappa_1)$ of $U_F$ by Hadamards converts $U_F$ into a product of commuting $C_3Z$ gates, which \cref{cor:parallel-phases} runs in constant depth with fanout.

\emph{Degree of $D_{\rm combined}$ (b).} Both $q$ and $\Phi$ are quadratic (\cref{lem:switched-readout,lem:popout}), and $\Phi$ reads only $\kappa_{\rm in}$, which $U_F$ never modifies. Hence $F$ is an involution and $G=q\circ F$ has degree at most $2\cdot 2=4$.
The Bell labels have degree $1$, and by~(c) the preceding frame has degree at most $6$, so $\deg v\le 6$. Expanding $D_{\rm combined}$ gives
\[
 \deg(v\cdot G)\le 6+4=10,\qquad \deg(v_0\cdot t_{\rm lab})\le 6+1=7 ,
\]
so $k'_{\max}\le 10$ independently of $k_1$ and $k_2$. Unlike \cref{lem:one-pass-merge}, where $U_F$ substitutes into unsplit monomials of $D_1$, splitting $D_1$ restricts $U_F$ to the quadratic readout kernel $q$, so the degree never compounds across passes.

\emph{Frame (c).} The largest frame exponents arise from the fixed readout $R_B$ of $\kappa_2$.
Each inner shift $\delta_{\mu,uv}$ or $\delta_{\nu,uv}$ sums inner singlet parities $q_{0,S}(\beta_{\kappa_{\rm in}}) + (h_S^{\rm in}\oplus g_S^{\rm in})\,\Delta q_S(\beta_{\kappa_{\rm in}})$ of degree at most $1+2=3$ (where any written label literal $\ell_3$ is read from its single target wire in $W_{\rm lab}$).
Because $R_B$ on $\kappa_2$ is completely unswitched, each outer singlet test expands as
\[
    (\mu_{uv}\oplus\delta_{\mu,uv})(\nu_{uv}\oplus\delta_{\nu,uv})
    \;=\;
    \underbrace{\mu_{uv}\nu_{uv}}_{\deg\le2}
    +\underbrace{\mu_{uv}\delta_{\nu,uv}+\delta_{\mu,uv}\nu_{uv}}_{\deg\le4}
    +\underbrace{\delta_{\mu,uv}\delta_{\nu,uv}}_{\deg\le3+3=6} \pmod 2 ,
\]
with no $+h'\,\Delta q$ term. Summing over $(u,v)\in B$ preserves the bound $\deg f_j\le 6$, and the other frame exponents (teleportation bits, $e$, and $\kappa_1$ readouts on $W_0$) have degree at most $3$.

\emph{Width (d).} Each active wire of $Y_0,Y_1,Y_2$ uses one Bell wire and one work wire, plus a second work wire $W_1^{\rm pre}$ per wire of $Y_1$, giving $2|Y_0|+3|Y_1|+2|Y_2|$ port wires.
A degree-$k$ monomial uses one $2^k$-qubit catalyst register for each nonempty subset of its inputs (\cref{lem:catalyst}). Its cost is $(2^k-1)2^k<4^k$. For an inner catalyst, $k=t+2$ with $1\le t\le3$, giving respectively $7\cdot8=56$, $15\cdot16=240$ and $31\cdot32=992$ qubits.
Let $I_t$ count the inner catalysts with $t$ record-and-label literals in this pair. Summing the registers listed in (d), before making destination-specific copies, gives at most
\[
  2|Y_0|+3|Y_1|+2|Y_2|
  +L_1 4^{k_1}+L_2 4^{k_2}
  +56 I_1+240 I_2+992 I_3+|Y_0|
\]
fresh qubits, where the last term counts the label targets $W_{\rm lab}$ for the active wires of $Y_0$.
\end{proof}

\subsection{Counting: how the monomials and the incidence grow}\label{sec:count-wires}
The merge of \cref{lem:general-merge} keeps the degree at most $10$, but it does not keep the chain small: the monomial count and the incidence grow. The width of the final merged circuit is dominated by the number of monomials that it contains.
We therefore need to track carefully how the number of monomials increases. There are several ways in which the number of monomials of a merged diagonal grows. The most obvious one is the splitting of a monomial into separate parts by the catalyst. One monomial of degree $k$ becomes
$\mO(4^k)$ monomials of degree $3$, where the new monomials are used to apply the correction swap inside the catalyst gadget. For constant degree $k_{\max}$ we can bound this blowup per monomial by some large constant $K$. This step on its own therefore increases the number of monomials only by a constant factor.

The second place where the number of monomials can increase is the commutation of the basis permutation $U_F$ through a diagonal block $D$. In general this increases the degree, by multiplying both degrees, and it also creates more monomials.
Take a monomial that has a control on a wire $w$. If a Toffoli gate with its target on the same wire $w$ is commuted through it, this creates one additional monomial, which sits on the union of the wires of both gates except $w$. Therefore, per gate touching the wire $w$, and per gate in $U_F$ with its target on $w$, we create one more gate, acting on the wires of both gates except $w$.
In general, $U_F$ comes from $D_2$ and the monomial it changes comes from $D_1$. So to know how many new monomials are created, we need to track how many monomials of $D_1$ and $D_2$ share a wire. This is exactly what the incidence $a$ counts.

The third and final place where the number of monomials grows is similar to $U_F$: again a multi-controlled $X$ gate (a generalized Toffoli) has its target on a wire $w$ that it shares with a monomial of the combined diagonal. But this one comes from the frame labels written by the previous merged block.
A merge of two blocks leaves byproducts in the form of multi-controlled $Z$ gates whose control exponent has degree at most $6$ (acting as phase gates of degree at most $7$ on their target). These byproducts come mostly from the Bell measurements of the catalysts of the previous block. When they move through the Hadamard gates separating two merged diagonals, they interact with the monomials in the same way as $U_F$, and therefore also create more monomials.

The incidence is the one parameter that controls how the number of monomials grows, and it itself also grows when the number of monomials in the combined diagonal grows. Therefore we need to keep track of both $L$, the total number of monomials, and $a$, the incidence across the Hadamard gates between the merged diagonals.
We first identify the different places where the monomials grow, and then bound the growth of both $a$ and $L$ at every step.

\paragraph{Names for the old monomials.}
We name an old monomial by the block it sits in, which fixes the registers it reads. $M_1^{(j)}$ is a monomial of $D_1$ of pair $j$: it reads $Y_0$ and $Y_1$, on the work registers $W_0$ and $W_1^{\rm pre}$, and its outer catalyst is $\kappa_1(M_1^{(j)})$. $M_2^{(j)}$ is a monomial of $D_2$: it reads $Y_1$ and $Y_2$, on $W_1^{\rm post}$ and $W_2$, and its outer catalyst is $\kappa_2(M_2^{(j)})$. The superscript names the pair whose diagonal the monomial comes from, so $M_2^{(j-1)}$ is a monomial of $D_2$ of pair $j-1$ and $M_1^{(j+1)}$ one of $D_1$ of pair $j+1$. A prime marks a second monomial of the same diagonal. Two monomials of consecutive blocks are \emph{neighbors} if they read a common wire of the register between them: $M_1^{(j)}$ and $M_2^{(j)}$ on $Y_1$, and $M_2^{(j-1)}$ and $M_1^{(j)}$ on $Y_0$. A monomial has at most $a$ neighbors on each side. We write $N$ for a new monomial of $D_{\rm combined}$.

\paragraph{How $U_F$ multiplies the monomials.}
The permutation $U_F$ is the last gate of the preparation, $P_{\rm res}=U_F\,C_{Q_0}\,U_{\rm sw}\,U_{\rm tel}$ (\cref{fig:stage2-final}). It adds the popped-out shifts $\Phi$ to the catalyst wires of $D_1$, and we absorb it into $D_{\rm combined}$ by substituting it into the readout kernel, $q\mapsto q\circ F$.
Follow one monomial of the kernel: an edge $z_az_b$ on the catalyst $\kappa_1(M_1^{(j)})$ of a monomial $M_1^{(j)}$ of $D_1$. The substitution turns it into
\[
    z_az_b\;\longmapsto\;(z_a+\Phi_a)(z_b+\Phi_b),\qquad \Phi_a=\sum_{M_2^{(j)}}\phi_a(M_2^{(j)}) .
\]
The sum $\Phi_a$ has one group of terms $\phi_a(M_2^{(j)})$ for every monomial $M_2^{(j)}$ of $D_2$ whose switch pops out onto the wire $z_a$. This happens only if $M_2^{(j)}$ shares a wire of $Y_1$ with $M_1^{(j)}$, so $M_2^{(j)}$ is a neighbor of $M_1^{(j)}$, and there are at most $a$ of them. Each neighbor contributes at most a constant number $K$ of terms.
So each factor has at most $1+Ka$ terms, and the product has at most $(1+Ka)^2=\mO(a^2)$: one choice of a neighbor $M_2^{(j)}$ for the first factor and one choice of a neighbor $M_2^{(j)\prime}$ for the second. The exponent $2$ is the number of factors of the kernel edge. The kernel is quadratic, so every edge is hit by $U_F$ at most twice, and one old monomial $M_1^{(j)}$ becomes at most $\mO(a^2)$ new ones.

\paragraph{How the frame of the previous pair multiplies the monomials.}
The frame is not a gate of pair $j$. It is the Pauli byproduct that the readouts of pair $j-1$ leave on its output register $W_2$. Through $H_{Y_2}$ it becomes a flip on the input $Y_0$ of pair $j$, and $D_{\rm combined}$ of pair $j$ corrects for it through its labels (\cref{fig:frame-handoff}).
Follow the same monomial $M_1^{(j)}$, and let it read the wire $i$ of $Y_0$. Its label on that wire is $v_{0,i}=\alpha_{0,i}\oplus f^X_{{\rm in},i}$, and the frame bit $f^X_{{\rm in},i}$ is a sum over the monomials $M_2^{(j-1)}$ of the previous $D_2$ that act on the wire $i$:
\begin{align*}
    f^X_{{\rm in},i}&=\beta_{2,i}^{(j-1)}\oplus\sum_{M_2^{(j-1)}}m_i(M_2^{(j-1)}),
    &
    m_i(M_2^{(j-1)})&=\sum(\mu\oplus\delta_\mu)(\nu\oplus\delta_\nu),\\
    \delta_\mu&=\delta_{\mu,{\rm native}}\oplus\sum_{M_1^{(j-1)}}\delta_\mu(M_1^{(j-1)}) .
\end{align*}
Such an $M_2^{(j-1)}$ shares the wire $i$ with $M_1^{(j)}$, so it is a neighbor of $M_1^{(j)}$, and there are at most $a$ of them. Each $m_i(M_2^{(j-1)})$ is a sum of at most $K$ singlet bits from the catalyst pieces of $\kappa_2(M_2^{(j-1)})$ touching wire $i$. The shift $\delta_\mu$ of one outcome comes from the inner catalysts on that wire of $\kappa_2(M_2^{(j-1)})$: at most $K$ native $t=1$ shifts $\delta_{\mu,{\rm native}}$ plus one group of terms $\delta_\mu(M_1^{(j-1)})$ for every monomial $M_1^{(j-1)}$ of the previous $D_1$ that is a neighbor of $M_2^{(j-1)}$, so again at most $a$ groups (neither $\beta_{2,i}^{(j-1)}$ nor $\delta_{\mu,{\rm native}}$ changes the asymptotic count).
So a singlet bit has at most $(1+Ka)^2=\mO(a^2)$ terms, by the same count as for $U_F$: one choice of a neighbor $M_1^{(j-1)}$ for the first factor and one choice of a neighbor $M_1^{(j-1)\prime}$ for the second. With the choice of $M_2^{(j-1)}$, the label $v_{0,i}$ has at most $\mO(a\cdot a^2)=\mO(a^3)$ terms.
In $D_{\rm combined}$ the label multiplies the kernel, $v\cdot(q\circ F)$. So one old monomial $M_1^{(j)}$ becomes at most $\mO(a^3)\cdot\mO(a^2)=\mO(a^5)$ new ones, which is the exponent $5$ of $L'$.

\paragraph{How the incidence changes.}
The two paragraphs above say what a new monomial looks like. It is one term of a label times one term of the kernel, and it is fixed by five choices of a neighbor: $M_2^{(j-1)}$ for $M_1^{(j)}$, then $M_1^{(j-1)}$ and $M_1^{(j-1)\prime}$ for $M_2^{(j-1)}$ in the label, and $M_2^{(j)}$ and $M_2^{(j)\prime}$ for $M_1^{(j)}$ in the kernel.
The new incidence $a'$ counts something different: for one fixed monomial $N$ of $D_{\rm combined}^{(j)}$, how many monomials $N'$ of $D_{\rm combined}^{(j+1)}$ share a wire with it. The two blocks are separated by the readout Hadamards of pair $j$, and the wires they share are the catalyst wires of pair $j$ and its label targets: $N$ acts on them before the readout, and $N'$ reads them afterwards, in its label.
Fix one shared wire $w$ of $N$. For a non-native term, $w$ is made by construction for two neighboring monomials: a wire of a non-native inner catalyst $\kappa_{\rm in}(M_1^{(j)},M_2^{(j)})$ is made for $M_1^{(j)}$ and $M_2^{(j)}$, and a record of an outer catalyst or a label target is read through a destination-specific copy, one for each sender and receiver. So $w$ fixes two monomials in the label of $N'$, for instance $M_1^{(j)}$ and $M_2^{(j)}$ of pair $j$, which sit in the label of $N'$ as $M_1^{(j-1)}$ and $M_2^{(j-1)}$ do in the label of $N$. This removes the choice of the starting monomial and one of the five choices of a neighbor. The other four remain,
\[
    \#\{N'\text{ reading }w\}\;\le\;K\cdot\underbrace{a}_{M_1^{(j)\prime}}\cdot\underbrace{a}_{M_1^{(j+1)}}\cdot\underbrace{a^2}_{M_2^{(j+1)},\,M_2^{(j+1)\prime}}=Ka^4 ,
\]
where $M_1^{(j)\prime}$ is the second monomial of $D_1$ that shifts an outcome of $\kappa_2(M_2^{(j)})$, $M_1^{(j+1)}$ is the monomial of the next $D_1$ whose label $N'$ belongs to, and $M_2^{(j+1)},M_2^{(j+1)\prime}$ are its two neighbors in the kernel. (Native $t=1$ inner catalysts and all other wire types are checked separately in the proof of \cref{lem:count}, giving the same $\mO(a^4)$ bound.) A monomial $N$ has degree at most $10$, so it has at most $10$ shared wires, and $a'\le10\,Ka^4$.
The exponent is therefore $5-1$: the five sums over neighbors of the two paragraphs above, minus the one that a shared wire already fixes. Without the destination-specific copies, a wire would fix only one monomial, all five choices would remain, and the exponent would be $5$.

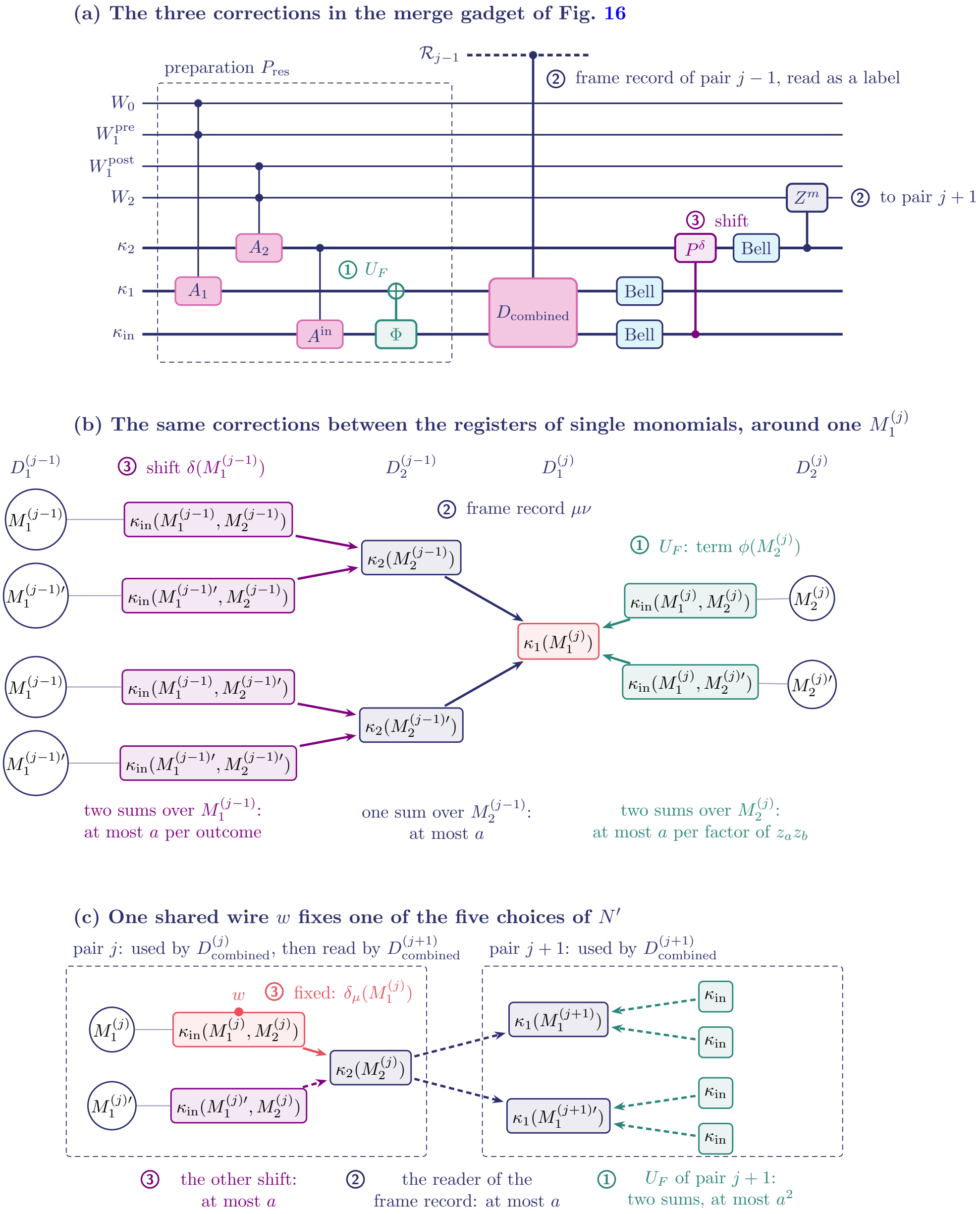
\begin{figure}[tbp]
\centering
\resizebox{0.9\textwidth}{!}{\begin{tikzpicture}[x=1cm,y=1cm]
  \colorlet{cfr}{violet}
  \colorlet{csw}{qgreen!70!black}
  \colorlet{cjn}{qnavy}
  \tikzset{
    reg/.style={draw=#1, fill=#1!9, text=black, line width=0.8pt, rounded corners=2.5pt, minimum height=6mm, inner sep=3pt, font=\small},
    old/.style={circle, draw=qnavy, fill=white, line width=0.8pt, inner sep=0pt, minimum size=6.5mm, font=\small},
    thin/.style={draw=qnavy!45, line width=0.6pt},
    go/.style={-{Stealth[length=2.2mm]}, line width=1.3pt, draw=#1, shorten <=1.5pt, shorten >=1.5pt},
    cap/.style={font=\small, align=center, text=#1},
    ptitle/.style={font=\bfseries, text=qnavy, anchor=west},
    head/.style={font=\small, text=qnavy},
    num/.style={circle, draw=#1, fill=white, text=#1, line width=0.9pt, inner sep=0.9pt, font=\scriptsize\sffamily\bfseries},
    bundle/.style={draw=qnavy, line width=1.5pt},
    swbox/.style={draw=qpink, fill=qpinklight, text=qnavy, line width=0.9pt, rounded corners=3pt, minimum height=5.5mm, minimum width=9mm, font=\small},
    mbox/.style={draw=qnavy, fill=qblue!20, text=qnavy, line width=0.9pt, rounded corners=3pt, minimum height=5.5mm, minimum width=9mm, font=\small},
    pbox/.style={draw=#1, fill=#1!9, text=#1, line width=1.1pt, rounded corners=3pt, minimum height=5.5mm, minimum width=8mm, font=\small},
  }
\begin{scope}[yshift=10.6cm]
  \def\ywa{0} \def\ywp{-0.62} \def\ywq{-1.24} \def\ywc{-1.86} \def\ykb{-2.85} \def\yka{-3.7} \def\yki{-4.55}
  \node[ptitle] at (-0.9,1.75) {(a) The three corrections in the merge gadget of Fig.~\ref{fig:stage2-final}};
  \foreach \y/\l in {\ywa/{W_0}, \ywp/{W_1^{\rm pre}}, \ywq/{W_1^{\rm post}}, \ywc/{W_2}} {\draw[wire] (0.6,\y) -- (14.4,\y); \node[lbl, left] at (0.6,\y) {$\l$};}
  \foreach \y/\l in {\ykb/{\kappa_2}, \yka/{\kappa_1}, \yki/{\kappa_{\rm in}}} {\draw[bundle] (0.6,\y) -- (14.4,\y); \node[lbl, left] at (0.6,\y) {$\l$};}
\draw[region] (0.9,0.4) rectangle (6.7,-5.1); \node[head, anchor=south west] at (0.9,0.4) {preparation $P_{\rm res}$};
  \draw[qnavy, line width=0.9pt] (1.7,\ywa) -- (1.7,\yka); \node[ctrl] at (1.7,\ywa) {}; \node[ctrl] at (1.7,\ywp) {}; \node[swbox] at (1.7,\yka) {$A_1$};
  \draw[qnavy, line width=0.9pt] (2.9,\ywq) -- (2.9,\ykb); \node[ctrl] at (2.9,\ywq) {}; \node[ctrl] at (2.9,\ywc) {}; \node[swbox] at (2.9,\ykb) {$A_2$};
  \draw[qnavy, line width=0.9pt] (4.1,\ykb) -- (4.1,\yki); \node[ctrl] at (4.1,\ykb) {}; \node[swbox] at (4.1,\yki) {$A^{\rm in}$};
  \draw[csw, line width=1.3pt] (5.6,\yki) -- (5.6,\yka);
  \node[pbox=csw] at (5.6,\yki) {$\Phi$};
  \node[circle, draw=csw, fill=white, line width=1.1pt, inner sep=0pt, minimum size=3mm] (tg) at (5.6,\yka) {};
  \draw[csw, line width=0.9pt] (tg.north) -- (tg.south) (tg.west) -- (tg.east);
  \node[num=csw] at (4.65,{\yka+0.42}) {1}; \node[cap=csw, anchor=west] at (4.85,{\yka+0.42}) {$U_F$};
\draw[bundle, densely dashed] (7.0,0.95) -- (9.4,0.95); \node[lbl, left] at (7.0,0.95) {$\mathcal R_{j-1}$};
  \draw[cjn, line width=1.3pt] (8.3,0.95) -- (8.3,-3.45); \node[ctrl] at (8.3,0.95) {};
  \node[num=cjn] at (8.75,0.48) {2}; \node[cap=cjn, anchor=west] at (9.0,0.48) {frame record of pair $j-1$, read as a label};
  \node[draw=qpink, fill=qpinklight, text=qnavy, line width=1.1pt, rounded corners=4pt, minimum width=17mm, minimum height=13.5mm, font=\small] at (8.3,-4.125) {$D_{\rm combined}$};
\node[mbox] at (10.4,\yka) {Bell}; \node[mbox] at (10.4,\yki) {Bell};
  \draw[cfr, line width=1.3pt] (11.5,\yki) -- (11.5,\ykb); \node[ctrl, fill=cfr] at (11.5,\yki) {};
  \node[pbox=cfr] at (11.5,\ykb) {$P^{\delta}$};
  \node[num=cfr] at (11.5,{\ykb+0.55}) {3}; \node[cap=cfr, anchor=west] at (11.75,{\ykb+0.55}) {shift};
  \node[mbox] at (12.7,\ykb) {Bell};
  \draw[cjn, line width=1.3pt] (13.7,\ykb) -- (13.7,\ywc); \node[ctrl] at (13.7,\ykb) {};
  \node[pbox=cjn] at (13.7,\ywc) {$Z^{m}$};
  \node[num=cjn] at (14.75,\ywc) {2}; \node[cap=cjn, anchor=west] at (15.0,\ywc) {to pair $j+1$};
  \end{scope}
\node[ptitle] at (-0.9,4.3) {(b) The same corrections between the registers of single monomials, around one $M_1^{(j)}$};
  \foreach \x/\l in {-1.5/{D_1^{(j-1)}}, 5.9/{D_2^{(j-1)}}, 8.8/{D_1^{(j)}}, 13.8/{D_2^{(j)}}} {\node[head] at (\x,3.45) {$\l$};}
  \node[old] (C1) at (-1.5,2.4) {$M_1^{(j-1)}$}; \node[old] (C2) at (-1.5,0.9) {$M_1^{(j-1)\prime}$};
  \node[old] (C3) at (-1.5,-0.9) {$M_1^{(j-1)}$}; \node[old] (C4) at (-1.5,-2.4) {$M_1^{(j-1)\prime}$};
  \node[old] (Y) at (13.8,0.85) {$M_2^{(j)}$}; \node[old] (Yp) at (13.8,-0.85) {$M_2^{(j)\prime}$};
  \node[reg=cfr] (i1) at (1.9,2.4) {$\kappa_{\rm in}(M_1^{(j-1)},M_2^{(j-1)})$}; \node[reg=cfr] (i2) at (1.9,0.9) {$\kappa_{\rm in}(M_1^{(j-1)\prime},M_2^{(j-1)})$};
  \node[reg=cfr] (i3) at (1.9,-0.9) {$\kappa_{\rm in}(M_1^{(j-1)},M_2^{(j-1)\prime})$}; \node[reg=cfr] (i4) at (1.9,-2.4) {$\kappa_{\rm in}(M_1^{(j-1)\prime},M_2^{(j-1)\prime})$};
  \node[reg=cjn] (R) at (5.9,1.65) {$\kappa_2(M_2^{(j-1)})$}; \node[reg=cjn] (Rp) at (5.9,-1.65) {$\kappa_2(M_2^{(j-1)\prime})$};
  \node[reg=qred, minimum height=7mm] (X) at (8.8,0) {$\kappa_1(M_1^{(j)})$};
  \node[reg=csw] (o1) at (11.4,0.8) {$\kappa_{\rm in}(M_1^{(j)},M_2^{(j)})$}; \node[reg=csw] (o2) at (11.4,-0.8) {$\kappa_{\rm in}(M_1^{(j)},M_2^{(j)\prime})$};
  \draw[thin] (C1) -- (i1); \draw[thin] (C2) -- (i2); \draw[thin] (C3) -- (i3); \draw[thin] (C4) -- (i4);
  \draw[thin] (Y) -- (o1); \draw[thin] (Yp) -- (o2);
  \draw[go=cfr] (i1) -- (R); \draw[go=cfr] (i2) -- (R); \draw[go=cfr] (i3) -- (Rp); \draw[go=cfr] (i4) -- (Rp);
  \draw[go=cjn] (R) -- (X); \draw[go=cjn] (Rp) -- (X);
  \draw[go=csw] (o1) -- (X); \draw[go=csw] (o2) -- (X);
  \node[num=cfr] at (0.3,3.45) {3}; \node[cap=cfr, anchor=west] at (0.55,3.45) {shift $\delta(M_1^{(j-1)})$};
  \node[num=cjn] at (6.6,2.6) {2}; \node[cap=cjn, anchor=west] at (6.85,2.6) {frame record $\mu\nu$};
  \node[num=csw] at (10.4,1.9) {1}; \node[cap=csw, anchor=west] at (10.65,1.9) {$U_F$: term $\phi(M_2^{(j)})$};
  \node[cap=cfr] at (1.2,-3.5) {two sums over $M_1^{(j-1)}$:\\at most $a$ per outcome};
  \node[cap=cjn] at (6.6,-3.5) {one sum over $M_2^{(j-1)}$:\\at most $a$};
  \node[cap=csw] at (11.6,-3.5) {two sums over $M_2^{(j)}$:\\at most $a$ per factor of $z_az_b$};
\begin{scope}[yshift=-8.4cm]
  \node[ptitle] at (-0.9,2.95) {(c) One shared wire $w$ fixes one of the five choices of $N'$};
  \draw[region] (-0.9,-1.75) rectangle (6.2,2.0);
  \draw[region] (7.3,-1.75) rectangle (14.4,2.0);
  \node[head, anchor=south west] at (-0.9,2.0) {pair $j$: used by $D_{\rm combined}^{(j)}$, then read by $D_{\rm combined}^{(j+1)}$};
  \node[head, anchor=south west] at (7.3,2.0) {pair $j+1$: used by $D_{\rm combined}^{(j+1)}$};
  \node[old] (bX) at (0,0.75) {$M_1^{(j)}$}; \node[old] (bX2) at (0,-0.75) {$M_1^{(j)\prime}$};
  \node[reg=qred] (bi1) at (2.5,0.75) {$\kappa_{\rm in}(M_1^{(j)},M_2^{(j)})$}; \node[reg=cfr] (bi2) at (2.5,-0.75) {$\kappa_{\rm in}(M_1^{(j)\prime},M_2^{(j)})$};
  \node[reg=cjn] (bY) at (5.1,0) {$\kappa_2(M_2^{(j)})$};
  \node[reg=cjn] (bA) at (8.8,0.95) {$\kappa_1(M_1^{(j+1)})$}; \node[reg=cjn] (bB) at (8.8,-0.95) {$\kappa_1(M_1^{(j+1)\prime})$};
  \foreach \y/\n in {1.4/k1, 0.5/k2, -0.5/k3, -1.4/k4} {\node[reg=csw] (\n) at (11.9,\y) {$\kappa_{\rm in}$};}
  \draw[thin] (bX) -- (bi1); \draw[thin] (bX2) -- (bi2);
  \draw[go=qred] (bi1) -- (bY); \draw[go=cfr, densely dashed] (bi2) -- (bY);
  \draw[go=cjn, densely dashed] (bY) -- (bA); \draw[go=cjn, densely dashed] (bY) -- (bB);
  \draw[go=csw, densely dashed] (k1) -- (bA); \draw[go=csw, densely dashed] (k2) -- (bA);
  \draw[go=csw, densely dashed] (k3) -- (bB); \draw[go=csw, densely dashed] (k4) -- (bB);
  \node[circle, fill=qred, inner sep=0pt, minimum size=5pt, label={[font=\small, text=qred]above:$w$}] at (bi1.north) {};
  \node[num=qred] at (3.2,1.5) {3}; \node[cap=qred, anchor=west] at (3.45,1.5) {fixed: $\delta_\mu(M_1^{(j)})$};
  \node[num=cfr] at (0.75,-2.2) {3}; \node[cap=cfr] at (2.5,-2.4) {the other shift:\\at most $a$};
  \node[num=cjn] at (4.8,-2.2) {2}; \node[cap=cjn] at (7.0,-2.4) {the reader of the\\frame record: at most $a$};
  \node[num=csw] at (9.75,-2.2) {1}; \node[cap=csw] at (11.8,-2.4) {$U_F$ of pair $j+1$:\\two sums, at most $a^2$};
  \end{scope}
\end{tikzpicture}
 }
\caption{The parameter count as corrections that travel to neighbors. The numbers mark the same corrections in all panels: \textbf{1}~the part of $U_F$ that writes into $\kappa_1$, \textbf{2}~the frame record of an outer catalyst, \textbf{3}~the shift left by an inner catalyst. (a)~Their place in the merge gadget of one pair, on the rows of \cref{fig:stage2-final} (with $D_{\rm combined}$ bypassing $\kappa_2$): \textbf{1} is its green $U_F$, \textbf{3} its Pauli shift $P^{\delta}=(XX)^{\delta_a}(ZZ)^{\delta_b}$ on $\kappa_2$, and \textbf{2} its frame record $Z^{m}$ on $W_2$, which the next pair reads as a label. (b)~The same corrections between the registers of single monomials, for $a=2$; \textbf{3} and \textbf{2} belong to pair $j-1$, and \textbf{1} to pair $j$. Each arrow represents one neighbor choice (up to $K$ local terms), and for a fixed $M_1^{(j)}$ the five sums give at most $Ka^5$ monomials. (c)~A wire $w$ of a non-native inner catalyst $\kappa_{\rm in}(M_1^{(j)},M_2^{(j)})$ is read by $D_{\rm combined}^{(j+1)}$ in one shift of one outcome of $\kappa_2(M_2^{(j)})$ (the separate native case is checked in \cref{lem:count}). This choice is fixed (red); the other four are open (dashed), so at most $Ka^4$ monomials $N'$ contain $w$.}
\label{fig:count-corrections}
\end{figure}

\Cref{fig:count-corrections} marks these corrections in the merge gadget and draws both counts.

The next lemma says by how much, for one pass that merges all pairs in parallel.

\begin{lemma}[Growth in one merge pass]\label{lem:count}
Let $V=H_{Y_m}D_m\cdots H_{Y_1}D_1$ be a Hadamard--diagonal chain with parameters $(m,k_{\max},L,a)$ (\cref{def:hd-chain}).
Apply the merge of \cref{lem:general-merge} in parallel to all consecutive disjoint pairs (routing each boundary wire $q\in Y_{2(j-1)}$ by the four-case rule of \cref{sec:full-merge}, adjoining to merged block $j$ the commuting retired-frame writer $(-1)^{f_{j-1}^{\rm ret}\cdot t_{j-1}^{\rm ret}}$ on fresh $\ket+$-initialized terminal targets $t_{j-1}^{\rm ret}$ followed by $H_{t_{j-1}^{\rm ret}}$, and adding one final write-only block for the last pair). This produces a chain satisfying properties~(i)--(v) and invariants~(a)--(b) of \cref{def:hd-chain}. For $a\ge2$, its parameters satisfy
\[
    m'\le\lceil m/2\rceil+1,\qquad k'_{\max}\le10,\qquad
    L'\le KLa^5,\qquad a'\le Ka^4 ,
\]
where $K$ is an absolute constant for $k_{\max}\le10$ (and $K(k_{\max})=2^{\mO(k_{\max})}$ on a first pass with $k_{\max}>10$).
\end{lemma}

\begin{proof}[Proof of Lemma~\ref{lem:count}]
\emph{Block count and degree.} Pairing the $m$ blocks yields $\lceil m/2\rceil$ merged blocks (padding an unpaired last block with an empty partner), and the final write-only block adds one block, so $m'\le\lceil m/2\rceil+1$.
\Cref{lem:general-merge}(b) gives $k'_{\max}\le10$ across every merged block and write term.

\emph{Register partition and copies.} We separate the new chain's wires according to whether they pass through $H_{\rm read}$.
All raw Bell outcome wires $(\alpha_0,\beta_0,\alpha_1,\beta_1,\alpha_2,\beta_2)$ are produced in the computational basis by $C_{\rm in}$ and are never acted on by $H_{\rm read}$; we place them into the new chain's read-only register $Y'_{\rm ro}$ (which contributes zero adaptive incidence across $H_{\rm read}$ and is eliminated into monomial-private copies by \cref{sec:shared-port} before the next pass).
The adaptive boundary register $Y'_j$ of merged block $j$ consists strictly of the wires passing through $H_{\rm read}^{(j)}$: the catalyst registers $\kappa_1,\kappa_2,\kappa_{\rm in}$, the erasure wires $W_1^{\rm pre}$, the active label targets $W_{\rm lab}$, and the terminal targets $t_{j-1}^{\rm ret}$.
To maintain invariant~(a) (destination-specific copies) on $Y'_j$ without inserting extra gates between blocks, whenever an adaptive record wire is read by $p$ receivers in merged block $j+1$ (each receiver being an adjacent old edge, host, or terminal write, shared among its expanded monomials, with $p=1$ wire retained for $C_{\rm out}$ when no next-block receiver reads it) we rewrite $R_p H = H^{\otimes p} E_p$ using the Clifford encoder $E_p := H^{\otimes p} R_p H$ (where $R_p\ket b = \ket b^{\otimes p}$), pushing the fanout before $H_{\rm read}^{(j)}$.
Because $D_{\rm combined}^{(j)}$ does not act on $\kappa_2$ or $W_1^{\rm pre}$ (whose outer readout $R_B$ and erasure $M_X$ are unswitched), $E_p$ on $\kappa_2$ and $W_1^{\rm pre}$ commutes trivially into the end of $P_{\rm res}$; on $\kappa_1$ and $W_{\rm lab}$, commuting $E_p$ past $D_{\rm combined}^{(j)}$ into $P_{\rm res}$ replaces each wire by the parity of its $p$ destination copies, preserving degree (and $\kappa_{\rm in}$ needs no copies).

\emph{Monomial count, inner-catalyst budget, and all shared wire types.} We count monomials and shared-wire incidences on the multilinear expansion before any mod-$2$ cancellation (cancellations only lower $L'$ and $a'$).
Every literal of a non-native inner predicate $b_r$ ($t\in\{2,3\}$) belongs to a single first-diagonal monomial $M_1^{(j)}$ (a $t=3$ predicate reads one Bell pair $(\beta_{\kappa_1,a},\beta_{\kappa_1,b})$ of $\kappa_1(M_1^{(j)})$ and one label literal of that same $M_1^{(j)}$, either a target wire in $W_{\rm lab}$ or a raw Bell bit $\alpha_1\in Y'_{\rm ro}$), so each non-native inner catalyst is uniquely indexed by an adjacent old edge $(M_1^{(j)},M_2^{(j)})$; each native $t=1$ inner catalyst (controlled solely by a raw Bell bit in $Y'_{\rm ro}$ or an erasure wire $e\in W_1^{\rm pre}$ with no $D_1$ predecessor) is indexed by its host $M_2^{(j)}$.
Hence $I_1+I_2+I_3 = \mO(L+La)$ across the pass (at fixed $k_{\max}$), and the total number of destination copies across $(\kappa_1,\kappa_2,W_{\rm lab},W_1^{\rm pre})$ is $\mO(La)$ (including $W_{\rm lab}$, whose copies across all adjacent edges sharing a wire $i$ still fit within the global $\mO(La)$ edge budget, separately from the $\mO(a)$ copies per individual $\kappa_1$ coordinate).

For the monomial count, each expanded term of $v\cdot(q\circ F)$ is fixed by a starting monomial $M_1^{(j)}$ (at most $L$ choices) and at most five neighbor choices ($M_2^{(j-1)}$, $M_1^{(j-1)},M_1^{(j-1)\prime}$, and $M_2^{(j)},M_2^{(j)\prime}$), where expanding $z_a\mapsto\bigoplus_{c=1}^p z_a^{(c)}$ on $\kappa_1(M_1^{(j)})$ adds $p=\mO(a)$ summands to $(z_a+\Phi_a)$ and keeps $(z_a+\Phi_a)(z_b+\Phi_b)$ at $\mO(a^2)$ terms.
Label-write terms $v_{0,i}\cdot t_{j,i}^{(c)}$ contribute $\mO(a^3)$ monomials per copy ($\mO(La^4)$ total), and retired-frame writes contribute $\mO(La^2)$ monomials total, giving $L'\le KLa^5$.

For the incidence $a'$ in both forward ($D_{\rm combined}^{(j)}\to D_{\rm combined}^{(j+1)}$) and backward ($D_{\rm combined}^{(j+1)}\to D_{\rm combined}^{(j)}$) directions, we check every adaptive wire $w\in Y'_j$:
\begin{itemize}
    \item \emph{Non-native inner catalyst $w\in\kappa_{\rm in}(M_1^{(j)},M_2^{(j)})$:} $w$ pins the edge $(M_1^{(j)},M_2^{(j)})$ on both sides, leaving four free neighbor choices in $D_{\rm combined}^{(j+1)}$ ($M_1^{(j)\prime}$, $M_1^{(j+1)}$, $M_2^{(j+1)}$, $M_2^{(j+1)\prime}$) and at most four in $D_{\rm combined}^{(j)}$ ($M_2^{(j-1)}$, $M_1^{(j-1)}$, $M_1^{(j-1)\prime}$, $M_2^{(j)\prime}$), hence $\mO(a^4)$ monomials on each side.
    \item \emph{Native $t=1$ inner catalyst $w\in\kappa_{\rm in}(M_2^{(j)})$:} $w$ pins $M_2^{(j)}$ on both sides. In $D_{\rm combined}^{(j)}$, $w$ appears only in the $\mO(1)$ native switch terms of $M_2^{(j)}$; in $D_{\rm combined}^{(j+1)}$, pinning $M_2^{(j)}$ fixes one shift slot of $\kappa_2(M_2^{(j)})$ to this native catalyst, leaving at most four free choices ($M_1^{(j)\prime},M_1^{(j+1)},M_2^{(j+1)},M_2^{(j+1)\prime}$), again $\mO(a^4)$.
    \item \emph{Destination copy of $\kappa_1(M_1^{(j)})$:} a copy $z_a^{(c)}$ directed to edge $(M_1^{(j)},M_2^{(j)})$ pins both endpoints in $D_{\rm combined}^{(j+1)}$ (at most four choices, $\mO(a^4)$), while a copy directed to a retired-frame write of $M_1^{(j)}$ has $\mO(1)$ terms in $D_{\rm combined}^{(j+1)}$. Backwards in $D_{\rm combined}^{(j)}$, $z_a^{(c)}$ appears only in $v_0^{(j)}\cdot z_a^{(c)}(z_b+\Phi_b)$ (never in $\Phi_a\Phi_b$), leaving $3+1=4$ choices ($\mO(a^4)$).
    \item \emph{Destination copy of $W_{\rm lab}^{(j)}$:} a copy $t_{j,i}^{(c)}$ directed to edge $(M_1^{(j)},M_2^{(j)})$ pins $(M_1^{(j)},M_2^{(j)})$ in $D_{\rm combined}^{(j+1)}$ ($\mO(a^4)$), or $\mO(1)$ terms for a retired-frame write of $M_1^{(j)}$; backwards in $D_{\rm combined}^{(j)}$, $t_{j,i}^{(c)}$ appears only in $v_{0,i}\cdot t_{j,i}^{(c)}$ ($\mO(a^3)$).
    \item \emph{Destination copy of $\kappa_2(M_2^{(j)})$ or $W_1^{\rm pre}$:} neither register is touched by $D_{\rm combined}^{(j)}$ (backward incidence $0$). Forwards in $D_{\rm combined}^{(j+1)}$, a copy of $\kappa_2(M_2^{(j)})$ directed to $(M_2^{(j)},M_1^{(j+1)})$ leaves at most $1+2=3$ choices ($\mO(a^3)$), a copy directed to a retired-frame write leaves $\mO(a^2)$, and a copy of $e_i\in W_1^{\rm pre}$ directed to $M_2^{(j)}$ or $(M_1^{(j)},M_2^{(j)})$ leaves at most $4$ choices ($\mO(a^4)$).
    \item \emph{Terminal targets $t_{j-1}^{\rm ret}$:} read solely by $C_{\rm out}$, contributing zero shared wires between merged blocks.
\end{itemize}
Because every monomial has degree at most $10$, each shares wires with at most $10\cdot K a^4$ monomials in either neighboring block.
Here $K$ collects the local catalyst choices (subset $S$, edge of $B\triangle ABA$, swap pair $\tau$, and inner catalyst index), each having $2^{\mO(k_{\max})}$ options, so $K$ is absolute for $k_{\max}\le 10$ and $K(k_{\max})=2^{\mO(k_{\max})}$ on a first pass with $k_{\max}>10$.

\emph{The chain definition.} Finally, we verify that the resulting chain satisfies \cref{def:hd-chain}.
Properties~(i)--(iii) and~(v) are the parameter bounds $m'$, $k'_{\max}$, $L'$, and $a'$ just proved.
For property~(iv) (adjacent registers), the raw Bell outcomes sit in $Y'_{\rm ro}$, while pair $j-1$'s adaptive post-readout register $Y'_{j-1}$ is read only by merged block $j$ (for its label switches and retired-frame writes onto $t_{j-1}^{\rm ret}$), so non-adjacent blocks share only $Y'_{\rm ro}$.
For the two pass invariants, the encoder $E_p$ gives destination-specific copies (invariant~(a)), and every Bell wire, work wire, catalyst, copy, and target created during the pass lies inside the fresh register $R$ disjoint from earlier registers, with earlier registers coupling to $R$ only through Bell measurements and controlled Paulis (invariant~(b)).
\end{proof}

\subsection{One pass and the compression theorem}\label{sec:passes}
One pass applies \cref{lem:general-merge} to all pairs at once, on one fresh register. \Cref{lem:pass-compose} states the pass, and \cref{thm:hd-compression} iterates it.

\begin{lemma}[One merge pass]\label{lem:pass-compose}\label{thm:one-pass}
Let $V=H_{Y_m}D_m\cdots H_{Y_1}D_1$ be a chain with parameters $(m,k_{\max},L,a)$ and $a\ge2$ (\cref{def:hd-chain}). Apply \cref{lem:general-merge} to the pairs $(D_1,D_2),(D_3,D_4),\dots$ in parallel, on one fresh register $R$. Then for every input $\ket\psi$,
\[
    C_{\rm out}\,\mathcal B_{\rm new}\,C_{\rm in}\,P\,\ket\psi\ket0_R \;=\; (V\ket\psi)_{Y\to W_{\rm out}}\otimes\ket\eta_{W_{\rm aux}} ,
\]
where $(\cdot)_{Y\to W_{\rm out}}$ is a deterministic wire relabeling mapping the original registers $(Y_{\rm ro},Y_1,\dots,Y_m)$ to the pass's designated output wires $W_{\rm out}$ (every $W_0^{(j)}$ for $j\ge 2$, every $W_1^{{\rm post},(j)}$, every retiring $W_2^{(j)}$, $Y_{\rm ro}$ in place, and idle spectators), $W_{\rm aux}:=(Y\cup R)\setminus W_{\rm out}$ is the complementary auxiliary register, and:
\begin{enumerate}[label=(\alph*)]
    \item $P$ acts on $R$ only and has constant depth;
    \item $\mathcal B_{\rm new}$ is a chain obeying \cref{def:hd-chain} (with adaptive registers $Y'_j$ passing through $H_{\rm read}^{(j)}$ and read-only register $Y'_{\rm ro}$ holding the raw Bell outcomes) with
    \[
       m'\le\lceil m/2\rceil+1,\qquad k'_{\max}\le10,\qquad L'\le K\,L\,a^5,\qquad a'\le K\,a^4 ,
    \]
    where $K$ is absolute when $k_{\max}\le10$, and a first pass from degree $k_0>10$ has $K(k_0)=2^{\mO(k_0)}$;
    \item $C_{\rm in}$ runs the $Y_{\rm ro}$ fanout preprocessing (\cref{sec:shared-port}), applies $H_q$ to one-sided boundary wires $q\in Y_{2(j-1)}$ used only by $D_{2j-1}$, and runs the Bell connections $\mathcal B$ of all pairs (with pair $j$'s $B_0$ consuming pair $j-1$'s output $W_2$ after $H_{Y_{2(j-1)}}$ on two-sided wires, and the $H_q$-transformed original wire on one-sided wires), while $C_{\rm out}$ applies retiring/spectator Hadamards, linear controlled-Pauli frame corrections, and the $Y_{\rm ro}$ uncomputation; both are constant-depth fanout Cliffords;
    \item $\ket\eta_{W_{\rm aux}}$ does not depend on $\ket\psi$.
\end{enumerate}
Passes on disjoint fresh registers $R_1,\dots,R_J$ compose: $P_1\otimes\cdots\otimes P_J$ runs first, in parallel, and the exterior Cliffords merge into one on each side.
\end{lemma}

\begin{proof}
\emph{Parameters.} First apply the monomial-private $Y_{\rm ro}$ elimination of \cref{sec:shared-port} (folding its fanout into $C_{\rm in}$ and its uncomputation on relabeled outputs into $C_{\rm out}$), leaving $(m,k_{\max},L,a)$ unchanged and $Y_{\rm ro}=\emptyset$. Consecutive pairs then share only the wires connected across $H_{Y_{2(j-1)}}$ and through their diagonals $D_{\rm combined}$, so \cref{lem:general-merge} applies to all pairs at once with preparations on disjoint parts of $R$, and $P$ has constant depth by \cref{lem:general-merge}(a). The bounds on $m'$, $k'_{\max}$, $L'$, and $a'$ and the chain properties of $\mathcal B_{\rm new}$ follow from \cref{lem:general-merge}(b) and \cref{lem:count}.

\emph{Register structure and copies.} By the proof of \cref{lem:count}, placing raw Bell outcomes into $Y'_{\rm ro}$ and appending $E_p=H^{\otimes p}R_pH$ to $P$ for adaptive record wires in $Y'_j$ establishes properties~(i)--(v) and invariants~(a)--(b) of \cref{def:hd-chain} (every new wire belongs to $R$, and non-adjacent merged blocks share only $Y'_{\rm ro}$).

\emph{Corrections.} By the retired-wire ledger of \cref{sec:full-merge}, every active output wire leaves its final Pauli frame decomposed into raw linear bits (from $Y'_{\rm ro}$, $W_1^{\rm pre}$, and $W_{\rm lab}$) plus nonlinear terms written onto terminal targets $t_j^{\rm ret}$ by merged block $j+1$ (or by the final write-only block for the last pair). After applying $H$ on any retiring $W_2^{(j)}$ and idle spectators, $C_{\rm out}$ removes every outgoing Pauli frame with linear controlled-Pauli gates and reverses the $Y_{\rm ro}$ fanout preprocessing.

\emph{Input independence.} Fix a full readout transcript $\tau=(\tau_1,\dots,\tau_{\lceil m/2\rceil})$ across all pairs. Applying the framed branch identity of \cref{lem:general-merge} inductively to pairs $j=1,\dots,\lceil m/2\rceil$ (where pair $j-1$'s outgoing $W_2$ frame passes through $H_{Y_{2(j-1)}}$ on two-sided boundary wires to supply $P_{\rm in}(\tau_{<j})$ for pair $j$, one-sided wires untouched by $D_{2(j-1)}$ arrive through $H_q$ with zero incoming frame, and each commuting retired-frame writer outputs $\ket{f_{j-1}^{\rm ret}(\tau_{<j})}_{t_{j-1}^{\rm ret}}$ deterministically), followed by $C_{\rm out}$ canceling all final frames, multiplies the logical state by $c_\tau\,(V)_{Y\to W_{\rm out}}$ with $c_\tau=\prod_j c_{\tau_j|\tau_{<j}}$ independent of $\ket\psi$ (up to transcript-only commutation signs). Summing over $\tau$ gives $\sum_\tau|c_\tau|^2=1$, so $\ket\eta_{W_{\rm aux}}=\sum_\tau c_\tau\ket{\operatorname{enc}(\tau)}_{W_{\rm aux}}$ (where $\operatorname{enc}(\tau)$ appends the deterministic destination copies, written labels $w_{\rm lab}$, and terminal targets $f_{j-1}^{\rm ret}(\tau_{<j})$) is independent of $\ket\psi$, including on inputs entangled with a reference system.

\emph{Composition.} The next pass replaces only $\mathcal B_{\rm new}$, and its preparation $P'$ acts solely on a disjoint register $R'$, commuting past $P$ and $C_{\rm in}$ to the start in parallel with $P$. Its $Y'_{\rm ro}$ fanout preprocessing acts between $C_{\rm in}$ and $\mathcal B_{\rm new}$ and folds into the combined exterior input Clifford (with its uncomputation folding into $C_{\rm out}$); no preparation reads any measurement outcome. Thus the exterior Cliffords compose into one Clifford on each side.
\end{proof}

\begin{theorem}[Constant-depth compression of Hadamard--diagonal chains]\label{thm:hd-compression}
Let $V = H_{Y_m} D_m \cdots H_{Y_1} D_1$ be an adjacent-block Boolean Hadamard--diagonal chain (\cref{def:hd-chain}) on $w_0$ wires, with $m$ blocks, initial monomial count $L_0$, initial incidence $a_0 \ge 2$, and constant initial gate degree $k_0$.
Pairing blocks until at most four remain produces an equivalent fanout circuit of the form $C_{\rm out}\,(\mathcal B_{\rm final}\otimes I)\,C_{\rm in}\,(I\otimes P)$ implementing
\[
    \ket\psi\ket0 \;\longmapsto\; (V\ket\psi)_{Y\to W_{\rm out}}\otimes\ket\eta
\]
with deterministic output relabeling $Y\to W_{\rm out}$, auxiliary state $\ket\eta$ independent of $\ket\psi$, depth $h_*(k_0)$ independent of $(m, L_0, a_0)$ (an absolute constant $h_*$ whenever $k_0 \le 10$), and width
\[
    \Wd \;\le\; \poly(w_0+L_0)\,2^{\mO\bigl((m+1)^2\log a_0\bigr)} .
\]
\end{theorem}

\begin{proof}
Let $m_j$ be the block count after $j$ passes. If $m\le 4$, set $J=0$ (no merge passes are needed). Otherwise $m\ge 5$, and since $m_{j+1}-2\le\lceil(m_j-2)/2\rceil$, taking $J=\lceil\log_2((m-2)/2)\rceil\ge 1$ leaves $m_J\le 4$ blocks. Iterating \cref{lem:pass-compose}(b), with $K(k_0)$ absorbed into the first pass, gives
\[
    \log a_J \;=\; \mO\bigl(4^J\log a_0\bigr),
    \qquad
    \log L_J \;\le\; \log L_0 + \mO\bigl(4^J\log a_0\bigr) .
\]
Since $4^J=\mO((m+1)^2)$, the pre-Clifford width $W = w_0+\sum_{j\le J}\mO(L_ja_j^5)$ satisfies $W\le \poly(w_0+L_0)\,2^{\mO((m+1)^2\log a_0)}$.
By \cref{lem:pass-compose}, all preparations run first in parallel on disjoint registers, the exterior Cliffords compose into single $W$-qubit Cliffords $C_{\rm in}$ and $C_{\rm out}$, and $\ket\eta$ does not depend on $\ket\psi$.
Every $W$-qubit exterior Clifford compiles cleanly in constant fanout depth (at most $40$ layers; \cref{rem:explicit-depth}) and width $\mO(W^2)$ via the Bravyi--Maslov normal form~\cite{bm} (see also \cref{sec:flatten}), and this quadratic overhead is absorbed into $\poly(w_0+L_0)\,2^{\mO((m+1)^2\log a_0)}$.
The at most four remaining blocks have degree at most $\max(10,k_0)$ and each runs in depth depending only on $k_0$ by \cref{cor:parallel-phases} (or via catalyst splitting from \cref{lem:catalyst} to achieve $T$-depth at most $2$ per block, as used in \cref{rem:explicit-depth}).
\end{proof}

\paragraph{Application to Clifford+$T$ circuits: proof of \cref{thm:main}.}
We now deduce our main theorem from \cref{lem:relayed,thm:hd-compression}.

\begin{corollary}[Proof of \cref{thm:main}]\label{cor:main-from-hd}
Applying \cref{thm:hd-compression} to the relayed Hadamard--diagonal form of \cref{lem:relayed} establishes both width bounds of \cref{thm:main} in clean constant depth $h_*$.
\end{corollary}

\begin{proof}
If $d=0$, then $U$ is an $n$-qubit Clifford unitary, which compiles directly in constant fanout depth (at most $40$ layers) and width $\mO(n^2)$ via the Bravyi--Maslov normal form~\cite{bm}.
Suppose now that $d\ge 1$ and $\ell\ge 2$, and write $U=C_{d+1}T_dC_d\cdots T_1C_1$ with $\tau\le nd$ gates from $\{T,T^\dagger\}$.

To obtain a clean circuit, we first build a flagged version $\widetilde U$ of $U$ using the observation of Kim and Laakkonen~\cite[Theorem~6]{kl25} that controlling only the $T^{\pm 1}$ gates of a Clifford+$T$ circuit suffices to switch between $U$ and the known Clifford product $C_0:=C_{d+1}\cdots C_1$ (we use only this $T$-flagging observation; their controlled-Clifford circuit does not enter our construction).
Assign each $T^{\pm 1}$ gate acting on a data wire $q$ its own flag qubit $f$ and a fresh zero-initialized scratch qubit $s$, and replace the gate by a Toffoli computing $s\leftarrow f\wedge q$ (using Selinger's $T$-depth-$1$ Toffoli~\cite{selinger13}, which uses four clean auxiliary qubits), the gate $T^{\pm 1}$ on $s$, and an uncomputing Toffoli on $s$ reusing those four auxiliaries.
Because all gates in a single $T$ layer act on disjoint data qubits, their replacements run in parallel on disjoint triples $(f,q,s)$ (each paired with its own four clean Toffoli auxiliaries, reused across layers): if $t_{\max}\le n$ is the largest number of $T^{\pm 1}$ gates in any single layer, each $T$ layer expands into three $T$ layers on disjoint $7$-qubit blocks, giving a Clifford+$T$ circuit $\widetilde U$ on $N'=n+2\tau+4t_{\max}\le n+6\tau=\mO(n(d+1))$ qubits with $T$-depth $d'\le 3d$ and intervening Clifford spread $\ell'=\mO(\ell)$ (since each Toffoli adds only constant-spread local Cliffords on disjoint blocks); for a bounded-arity depth-$D$ circuit, $\widetilde U$ has ordinary depth $D'=\mO(D)$.
On clean scratch wires, $\widetilde U$ acts as $U$ when all $\tau$ flags are $\ket 1$ and as $C_0$ when all $\tau$ flags are $\ket 0$, returning all scratch wires to $\ket 0$.

Applying \cref{lem:relayed} to $\widetilde U$ (with $V_{\rm prep}$ preparing $S^\dagger_{B_2}$ for $T$ gadgets and $S_{B_2}$ for $T^\dagger$ gadgets, so every merge acts on Boolean phases only) gives a chain with $m=3d+1$, $k_0\le 4$, $w_0+L_0=\poly(n,d)$, and $a_0=\mO(\ell')=\mO(\ell)$.
\Cref{thm:hd-compression} compiles $\widetilde U$ in constant depth into a circuit $W$ (absorbing the deterministic wire relabeling into the exterior permutation) such that for every data state $\ket\psi$ and every flag string $b\in\{0,1\}^\tau$,
\[
    W\,\ket\psi\ket b\ket 0_{R_{\rm aux}} \;=\; (\widetilde U_b\ket\psi)\ket b\otimes\ket\eta_{R_{\rm aux}} ,
\]
where $\widetilde U_{1^\tau}=U$, $\widetilde U_{0^\tau}=C_0$, and the auxiliary state $\ket\eta_{R_{\rm aux}}$ is independent of both $\ket\psi$ and $b$.
Because $W^\dagger\bigl((C_0\ket\phi)\ket{0^\tau}\ket\eta_{R_{\rm aux}}\bigr)=\ket\phi\ket{0^\tau}\ket 0_{R_{\rm aux}}$ for every $\ket\phi$, running $W$ forward with all flags set to $1$, flipping all flags to $0$, applying the uncontrolled constant-depth Clifford $C_0$ to the data, and running $W^\dagger$ backwards yields
\begin{align*}
    \ket\psi\ket{0^\tau}\ket 0_{R_{\rm aux}}
    &\xrightarrow{X^{\otimes\tau}} \ket\psi\ket{1^\tau}\ket 0_{R_{\rm aux}}
    \xrightarrow{W} (U\ket\psi)\ket{1^\tau}\ket\eta \\
    &\xrightarrow{X^{\otimes\tau}} (U\ket\psi)\ket{0^\tau}\ket\eta
    \xrightarrow{C_0} (C_0 U\ket\psi)\ket{0^\tau}\ket\eta
    \xrightarrow{W^\dagger} (U\ket\psi)\ket{0^\tau}\ket 0_{R_{\rm aux}} ,
\end{align*}
restoring every flag and auxiliary wire cleanly to $\ket 0$ while leaving $U\ket\psi$ on the data (this forward--flip--inverse erasure follows Bennett's uncomputation~\cite{bennett73} and Kretschmer and Tang~\cite[Section~5.3]{kt26}, with $T$-only flagging replacing their identity off-sector by the constant-depth Clifford $C_0$).
Since $d\ge 1$ and $\ell\ge 2$, the total width is $\poly(n,d)\,2^{\mO((3d+2)^2\log\ell)}=\poly(n)\,2^{\mO(d^2\log\ell)}$, establishing the second bound of \cref{thm:main}.
For a bounded-arity circuit of ordinary depth $D\ge 1$, taking each clock layer as a block gives $m=\mO(D)$ and $a_0=\mO(1)$, yielding width $\poly(n,D)\,2^{\mO(D^2)}=\poly(n)\,2^{\mO(D^2)}$.
\end{proof}

\begin{remark}[An explicit depth bound]\label{rem:explicit-depth}
A rough, unoptimized count gives $h_*\le10^4$. All catalysts in the Clifford+$T$ application have degree $k\le10$, and Selinger's $T$-depth-$1$ Toffoli and CCZ~\cite{selinger13} make each layer of ANDs, controlled swaps or CCZ cost $T$-depth $1$.
\begin{itemize}
    \item Modular sums (in $U_{\rm tel}$, alongside all initial $T$-Choi states and catalysts for $\mathcal B_{\rm final}$ in parallel): at most $1023$ ten-bit words reduce to two in $16$ levels of $3{:}2$ carry-save adders (each carry uses one AND level via $a\oplus(a\oplus b)(a\oplus c)$, and negating a sum of $r$ words complements each word and adds the hardwired constant $r$), and a ten-bit parallel prefix adder needs $1+\lceil\log_2 10\rceil=5$ AND levels ($21$ levels forward and $21$ to uncompute, giving $T$-depth $42$; adding $N/2=2^9\pmod{1024}$ flips only the top bit via Clifford gates).
    \item One-hot conversion of each ten-bit register: binary AND tree of depth $\lceil\log_2 10\rceil=4$ forward and backward ($T$-depth $8$; erasing the ten binary bits from the one-hot register is a Clifford parity).
    \item Outer controlled swaps, inner controlled swaps (copying each parity control before running parallel swaps), and $U_F$ ($H U_F H$ is commuting $C_3Z$s): $T$-depth $3$. The at most four remaining blocks in $\mathcal B_{\rm final}$, each split with pre-prepared catalysts ($A_S^{p_S}$ then $B_S^{p_S}$): $4\cdot 2=8$.
    \item Forward $T$-depth is $42+8+3+8=61$; the reverse run $W^\dagger$ doubles this to $2\cdot 61=122$ (merging $C_0$ into the middle Clifford layer).
\end{itemize}
Over $\{H,S,\CNOT,\FO\}$, each intervening or exterior Clifford in Bravyi--Maslov form~\cite{bm} takes at most $40$ layers with quadratic width overhead: two $S$ layers ($2$), two $CZ$ graphs ($2\cdot 5=10$), two invertible linear maps via $A$ and $A^{-1}$ ($2\cdot 10=20$), one middle Hadamard layer ($1$), and a trailing Pauli layer over $\{H,S\}$ ($\le 6$), totaling $39\le 40$ layers (absorbing wire permutations by relabeling and any $S^\dagger$ from $T^\dagger=S^\dagger T$ at no extra cost).
The total fanout depth is therefore at most $122+123\cdot 40=5042<10^4$.
\end{remark}
 \section{Consequences}\label{sec:consequences}

In this section we derive the consequences of \cref{thm:main}, in the two groups of the introduction: what fanout does to the $\QNC$ hierarchy (\cref{sec:cons-qnc}), and the collapse of constant-depth circuits to a fixed depth (\cref{sec:cons-collapse}).
Throughout, $h_*$ is the absolute fanout-depth constant of \cref{thm:main}.
Unless stated otherwise, every compiled circuit is over $\{H, S, T, \CNOT, \FO\}$, with all auxiliary qubits initialized in and returned cleanly to $\ket{0}$.
Error bounds are in diamond norm, on inputs whose auxiliary qubits are in $\ket0$, and $\eps(n)$ is any inverse polynomial.

We first state the one tool that takes us from Clifford+$T$ to arbitrary gates.

\begin{lemma}[Compiling arbitrary gates]\label{lem:synth}
Let $C$ be a polynomial-width circuit of depth $D$ over arbitrary single-qubit gates, $\CNOT$ and $\FO$.
Then there is a polynomial-width circuit $C'$ over $\{H,S,T,\CNOT,\FO\}$ that approximates $C$ within error $\eps(n)$, in which every single-qubit gate of $C$ is replaced by a bounded-arity Clifford+$T$ module of depth $\mO(\log\log n)$ on $\mO(\log n)$ fresh auxiliary qubits. In particular $C'$ has depth $\mO(D\log\log n)$.
\end{lemma}

\begin{proof}
Let $s=\poly(n)$ be the number of single-qubit gates of $C$. Replace each of them by the circuit of \cref{lem:vas-bounded} with error $\eps/(2s)$, on its own auxiliary qubits; since $s/\eps=\poly(n)$, a module has depth $\mO(\log\log n)$ and $\mO(\log n)$ auxiliary qubits. The errors add up to at most $\eps/2$ in operator norm, hence at most $\eps$ in diamond norm.
\end{proof}

\subsection{The $\QNC$ hierarchy with fanout}\label{sec:cons-qnc}

\begin{corollary}[Shallow circuits]\label{cor:shallow}
\leavevmode
\begin{enumerate}[label=(\roman*)]
    \item Every polynomial-width, bounded-arity Clifford+$T$ circuit of depth $\mO(\sqrt{\log n})$ has an exact, clean fanout implementation of depth at most $h_*$ and polynomial width. So these circuits are in $\QNCzf\subseteq\QACzf$.
    \item Every polynomial-width, bounded-arity circuit over arbitrary gates of depth $\mO(\sqrt{\log n}/\log\log n)$ is approximated within error $\eps(n)$ by a polynomial-width fanout circuit of depth at most $h_*$.
\end{enumerate}
\end{corollary}

\begin{proof}
Part~(i) is the ordinary-depth bound of \cref{thm:main}, since $2^{\mO(D^2)}=\poly(n)$ for $D=\mO(\sqrt{\log n})$.
For~(ii), write each gate as $\mO(1)$ single-qubit gates and $\CNOT$s. \Cref{lem:synth} gives a Clifford+$T$ circuit of depth $\mO(\sqrt{\log n})$, and part~(i) applies.
\end{proof}

\begin{proposition}[Serial chunking]\label{prop:chunks}
Let $C$ be a bounded-arity Clifford+$T$ circuit on $n \ge 2$ qubits of depth $D$.
For every integer $1 \le r \le D$, $C$ has an exact, clean fanout implementation of depth at most $r h_*$ and width $\poly(n,\lceil D/r\rceil)\,2^{\mO(\lceil D/r\rceil^2)}$.
In particular, $C$ has one of polynomial width and depth $\mO\bigl(1 + D/\sqrt{\log n}\bigr)$.
\end{proposition}

\begin{proof}
Cut $C$ into $r$ consecutive chunks of at most $\lceil D/r\rceil$ layers. Compile each chunk with the ordinary-depth bound of \cref{thm:main}, and run the compiled chunks one after the other on the same auxiliary register, which each chunk returns to $\ket0$.
For the last claim take chunks of $\lceil\sqrt{\log n}\rceil$ layers.
\end{proof}

For example, a circuit of depth $D=n$ compresses to fanout depth $\mO(n^{3/4})$ at width $2^{\mO(\sqrt n)}$, with $r=\lceil n^{3/4}\rceil$.

\begin{corollary}[$\QNC^k$ and classical $\mathsf{NC}^k$]\label{cor:nc1}
Fix an integer $k \ge 1$, and let $C$ be either a polynomial-width, bounded-arity Clifford+$T$ circuit of depth $\mO(\log^k n)$, or a clean oracle $\ket{x,y}\mapsto\ket{x,y\oplus f(x)}$ for a classical $\mathsf{NC}^k$ function $f:\{0,1\}^n\to\{0,1\}^m$ with $m=\poly(n)$.
\begin{enumerate}[label=(\roman*)]
    \item $C$ has an exact, clean fanout implementation of polynomial width and depth $\mO(\log^{k-1/2} n)$. For $k=1$ this is depth $\mO(\sqrt{\log n})$.
    \item $C$ has an exact, clean fanout implementation of depth at most $h_*$ and width $2^{\mO(\log^{2k} n)}$.
    \item If $C$ is instead a polynomial-width, bounded-arity circuit over arbitrary gates of depth $\mO(\log^k n)$, then (i) and (ii) hold within error $\eps(n)$, with depth $\mO(\log^{k-1/2} n\,\log\log n)$ in~(i) and width $2^{\mO(\log^{2k} n\,(\log\log n)^2)}$ in~(ii).
\end{enumerate}
In particular, Clifford+$T$ $\QNC$ and classical $\NC$ lie in $\QNCzf[2^{\polylog(n)}]$ at the fixed depth $h_*$, and so does $\QNC$ over arbitrary gates up to error $\eps(n)$.
Read the other way, polynomial-width fanout circuits of depth $\mO(\log^k n)$ simulate arbitrary-gate circuits of depth $\mO(\log^{k+1/2}(n)/\log\log n)$ up to error $\eps(n)$.
\end{corollary}

\begin{proof}
\emph{Quantum circuits.} For a Clifford+$T$ circuit, (i) is \cref{prop:chunks} and (ii) is the ordinary-depth bound of \cref{thm:main}. For~(iii), \cref{lem:synth} gives a Clifford+$T$ circuit of depth $D'=\mO(\log^k n\,\log\log n)$, to which we apply (i) and (ii). The last sentence of the corollary is (iii) with $D'=\mO(\log^{k+1/2} n)$.

\emph{Classical circuits, part (ii).} Let $f$ have a fan-in-$2$ circuit of depth $D=\mO(\log^k n)$. Unroll each of the $m$ outputs into a binary tree of depth $D$, with $L\le m\,2^D$ leaves in total. Copy each input bit onto its leaves with a $\CNOT$ tree of depth $\mO(\log L)=\mO(\log^k n)$, evaluate the trees layer by layer with Toffoli gates into fresh qubits, copy the roots into $y$, and run everything backwards. This is a bounded-arity Clifford+$T$ circuit of depth $\mO(\log^k n)$ and width $\mO(n+L)$, and \cref{thm:main} compiles it to depth $h_*$ and width $2^{\mO(\log^{2k} n)}$.

\emph{Classical circuits, part (i).} Cut the circuit into $r=\mO(\log^{k-1/2} n)$ slices of depth $b=\lceil\sqrt{\log n}\rceil$, and keep one qubit for the value of every gate. Inside one slice, each gate is a tree of depth at most $b$ over the values that enter the slice, with $2^b=n^{o(1)}$ leaves. One layer of $\FO$ gates copies the entering values onto all leaves. The trees are then evaluated as in part~(ii), by a Clifford+$T$ circuit of depth $\mO(b)$ and polynomial width, which \cref{thm:main} compiles to depth $h_*$ and width $\poly(n)\,2^{\mO(b^2)}=\poly(n)$. A second $\FO$ layer erases the copies. After the $r$ slices we copy the outputs into $y$ with one $\FO$ layer and run the slices backwards. The depth is $2r(h_*+2)+1$.
\end{proof}

In the classical setting it is open whether $\NCone \subseteq \mathsf{qTC}^0$~\cite{barrington92,ct19}, and the depth $\mO(\log n/\log\log n)$ is the best known for $\NCone$ even with threshold gates. Grier and Schaeffer conjecture that $\NCone \not\subseteq \QNCzf$~\cite[Conjecture~8]{gs20}. \Cref{cor:nc1}(ii) rules out the quasipolynomial-width version of this conjecture and leaves the polynomial-width version open.

\subsection{Collapse of constant-depth circuits}\label{sec:cons-collapse}

\begin{corollary}[Collapse of constant-$T$-depth circuits]\label{cor:const-t}
Every $n$-qubit Clifford+$T$ circuit with $d$ layers of $T$ gates separated by arbitrary Clifford circuits has an exact, clean fanout implementation of depth at most $h_*$ and width $\poly(n,d)\,2^{\mO((d+1)^2\log(2+n))}$, which is polynomial in $n$ for constant $d$.
Moreover, every Clifford+$T$ circuit family of constant $T$-depth compiles cleanly to a bounded-arity Clifford+$T$ circuit of $T$-depth at most $h_*$, polynomial width and depth $\mO(\log n)$.
\end{corollary}

\begin{proof}
An $n$-qubit Clifford has spread $\ell\le 2n$, so the first claim is the second bound of \cref{thm:main}.
For the second, each fanout gate $\FO_k$ is a Clifford gate with a clean $\CNOT$ circuit of depth $\mO(\log k)$: copy the control onto $k$ fresh qubits with a binary tree, apply $k$ parallel $\CNOT$s, and undo the tree. This adds no $T$ gates.
\end{proof}

\begin{corollary}[Fixed-depth collapse of $\QACzf$ and the magic hierarchy]\label{cor:approximate-magic-hierarchy}
Every polynomial-width $\QACzf$ circuit family, of any constant depth, over arbitrary single-qubit gates, generalized Toffoli gates and fanout, is approximated within error $\eps(n)$ by a nonuniform polynomial-width circuit family of the fixed depth $h_*$ over $\{H, S, T, \CNOT, \FO\}$, whose auxiliary qubits return to $\ket0$ within $\eps(n)$.
In particular, there is an absolute constant $K$ such that every polynomial-size circuit family at any fixed level of Parham's magic hierarchy~\cite{parham}, with arbitrary two-qubit local gates, is approximated within error $\eps(n)$ at level $K$, using only Clifford circuits and layers of single-qubit $T$ gates. If the local layers are constant-depth Clifford+$T$ circuits, the collapse to level $K$ is exact.
\end{corollary}

\begin{proof}
Remove the generalized Toffoli gates with the exact reduction $\QACzf = \QNCzf$ of Takahashi and Tani~\cite{tt}, which uses arbitrary single-qubit gates, $\CNOT$ and $\FO$. For a circuit of the magic hierarchy, write every local gate as $\mO(1)$ single-qubit gates and $\CNOT$s. Either way we have a polynomial-width circuit with $\mO(1)$ layers of single-qubit gates between Clifford circuits.

Apply \cref{lem:synth}. Every module is a bounded-arity Clifford+$T$ circuit of depth $\mO(\log\log n)$ on $\mO(\log n)$ qubits, so the ordinary-depth bound of \cref{thm:main} compiles it exactly to fanout depth $h_*$ and width $2^{\mO((\log\log n)^2)}=n^{o(1)}$. No generalized Toffoli gates are needed for this step.
The modules of one layer act on disjoint qubits, so the whole circuit now has constant $T$-depth and polynomial width, and \cref{cor:const-t} compiles it to depth $h_*$.
Because $\FO$ is a Clifford gate, this circuit sits at an absolute level $K$ of the magic hierarchy. If the local layers are already Clifford+$T$, we skip \cref{lem:synth} and the collapse is exact.
\end{proof}

\begin{corollary}[Collapse by a constant factor]\label{cor:general-collapse}
Let $c\ge1$ be a constant and $f(n)\le\poly(n)$. Every polynomial-width circuit of depth $c\cdot f(n)$ over arbitrary single-qubit gates, generalized Toffoli gates, $\CNOT$ and $\FO$ is approximated within error $\eps(n)$ by a polynomial-width circuit of depth $h_*\cdot f(n)$ over $\{H, S, T, \CNOT, \FO\}$.
\end{corollary}

\begin{proof}
Cut the circuit into $f(n)$ blocks of $c$ layers. Each block is a $\QACzf$ circuit of depth $c$, so \cref{cor:approximate-magic-hierarchy} replaces it by a circuit of depth $h_*$ with error $\eps/f(n)$. The blocks run one after the other and the errors add.
\end{proof}

In particular, every state family prepared by a $\QACzf$ circuit (or at any fixed level of the magic hierarchy) can be approximated at fixed fanout depth $h_*$ and level $K$ to arbitrary inverse-polynomial trace distance.
This state-preparation consequence resolves Parham's Open Problem~5~\cite[\S1.6]{parham} negatively above level $K$ for inverse-polynomially approximate preparation (while our unitary approximation is stronger).
Because the compiled circuit uses only $\{H, S, T, \CNOT, \FO\}$, \cref{cor:approximate-magic-hierarchy} also resolves the first half of Vasconcelos's Open Question~1~\cite[Open Question~1]{vas} in the nonuniform approximate setting, and answers negatively the open question of~\cite{hsieh26} on whether their bounded-error $\QNCz$ depth hierarchy extends to parity-assisted circuits above an absolute depth (directly substituting $\FO = H^{\otimes(k+1)}\,\mathsf{PARITY}_k\,H^{\otimes(k+1)}$ gives parity-assisted depth at most $3h_*$).
 \section{Open problems}\label{sec:open}

\paragraph{Optimizing the exponent.}
To compress a bounded-arity Clifford+$T$ circuit of depth $D$ on $n$ qubits to constant fanout depth, we currently require width $\poly(n)\,2^{\mO(D^2)}$.
A natural question is whether this can be improved to $\poly(n)\,2^{\mO(D^\alpha)}$ for some exponent $\alpha < 2$.
An improvement all the way to $\poly(n)\,2^{\mO(D)}$ would give polynomial width at $D=\mO(\log n)$, and so collapse Clifford+$T$ $\QNCone$ into $\QNCzf$. Via classical reversible simulation, it would also place $\NCone$ in $\QNCzf$, which contradicts the conjecture $\NCone \not\subseteq \QNCzf$ of Grier and Schaeffer~\cite[Conjecture~8]{gs20}.

\paragraph{Arbitrary angles.}
Our main theorem works specifically for Clifford+$T$ gates. It relies crucially on the fact that commuting a Pauli through a $T$ gate produces a Clifford gate, which is not true for arbitrary angles. Therefore, all the consequences for circuits with arbitrary angles rely on the compiler of Vasconcelos~\cite{vas}. This has two notable effects on the results. First, the compiler in general requires depth $\mO(\log\log n)$ for each gate with an arbitrary angle, so the flattening procedure loses a factor $\log\log n$ in circuit depth. Second, the compiler is only exact up to an approximation error $\epsilon$.
A general question is whether we can remedy both of these effects. A preliminary investigation with ChatGPT Astra 6.2 suggests that the approximation error $\epsilon$ can be removed. This result is not fully digested yet, and we will add it to the open GitHub repository\footnote{\url{https://github.com/marten2/shallow-circuits-additional-material}} among the AI results that are still to be investigated.

\paragraph{Comparison with classical circuit complexity.}
Maybe the most striking consequence of the full result is the disparity in depth reduction between classical circuits with fan-in and fan-out and quantum circuits with fan-in and fan-out. There does not seem to be a direct way to port the quantum result to the classical setting, as it relies heavily on quantum teleportation, which does not seem to have a natural counterpart in the classical world.
This opens up two questions. First, is there a way to find a similar depth-compression result for classical circuits? And second, is the result truly inherently quantum, and can it teach us something about the nature of teleportation and entanglement?

\paragraph{The value of the fixed depth $h_*$.}
The construction shows that we can compress circuits to a fixed fanout depth $h_*$, so that only the width depends on the depth of the original circuit.
We did not do the full bookkeeping of all the steps involved that would give the best possible bound on $h_*$.
A rough count in \cref{rem:explicit-depth} gives $h_* \le 10^4$ for the construction presented here, without attempting to optimize the constant. Preliminary explorations with an AI agent indicate that a construction of depth at most $144$ should be possible if all components are optimized for depth, disregarding the precise constants in the resulting width, but we have not verified this carefully. This result can also be found in the GitHub repository, among the AI results that are still to be investigated.
 
\section*{Acknowledgments}
\addcontentsline{toc}{section}{Acknowledgments}
FS was supported by the Dutch Ministry of Economic Affairs and Climate Policy (EZK), as part of the Quantum Delta NL program, and the project Divide and Quantum `D\&Q' NWA.1389.20.241 of the program `NWA-ORC', which is partly funded by the Dutch Research Council (NWO).
MF acknowledges funding from the Quantum Software Consortium.

\bibliographystyle{alphaurl}
\newcommand{\etalchar}[1]{$^{#1}$}

\appendix
\section{The coherent rail swap}\label{app:coherent-rail-swap}
This appendix gives the coherent rail swap of \cref{sec:coherent} explicitly.
Use three columns $k=0,1,2$, each with two vertices $A_k,B_k$.
The input state sits on $(A_0,B_0)$; the vertices of columns $1$ and $2$ start in $\ket+$.
Apply the phase $(-1)^{R(x,y)}$ with
\[
    R(x,y) = \underbrace{y_{A_0}y_{A_1}+y_{B_0}y_{B_1}}_{\text{straight hop }0\to1}
    \;+\; x\,\underbrace{(y_{A_0}+y_{B_0})(y_{A_1}+y_{B_1})}_{\text{switch graph }0\to1}
    \;+\; \underbrace{y_{A_1}y_{A_2}+y_{B_1}y_{B_2}}_{\text{straight hop }1\to2},
\]
and measure columns $0$ and $1$ in the $X$ basis.
For $x=0$ the first hop is straight, and for $x=1$ the switch graph toggles it to crossed (\cref{fig:edge-toggle}).
Each hop applies a Hadamard to the routed state, and the two hops cancel.
Explicitly, let $r_{A_0},r_{B_0},r_{A_1},r_{B_1}\in\F_2$ be the $X$-measurement outcomes on columns $0$ and $1$.
Since two consecutive $X$ measurements with outcomes $s_1,s_2$ along a path apply $X^{s_2}H X^{s_1}H = X^{s_2}Z^{s_1}$, for $x=0$ (paths $A_0\text{--}A_1\text{--}A_2$ and $B_0\text{--}B_1\text{--}B_2$) the outputs $(A_2,B_2)$ receive $(X^{r_{A_1}}Z^{r_{A_0}}\otimes X^{r_{B_1}}Z^{r_{B_0}})\ket\psi$; for $x=1$ (paths $A_0\text{--}B_1\text{--}B_2$ and $B_0\text{--}A_1\text{--}A_2$) they receive $(X^{r_{A_1}}Z^{r_{B_0}}\otimes X^{r_{B_1}}Z^{r_{A_0}})\,\SWAP\ket\psi$.

Only the middle term depends on $x$.
The two straight hops are fixed $CZ$ edges (independent of $x$): the edges on fresh vertices can be prepared offline, and once the input arrives (in the full circuit, $A_0$ is already available at the start as the $T$-Choi output inside $V_{\rm prep}$), all $x$-independent phases are applied together beforehand.
With $x$ a qubit, the middle term is a product of $CCZ$ gates, one per term $x\,y_uy_v$, as in \cref{sec:coherent}.
The full gadget of \cref{sec:hdh} is two coherent rail swaps, on columns $0\to2$ and $2\to4$, with $S^\dagger$ on $B_2$; its Boolean phase is two copies of $R$.

\section{The switched Bell readout}\label{app:switched-readout}
We give the full statement and the proof of \cref{lem:switched-readout}.
\paragraph{Full statement.}
Let $B$ be a matching on a catalyst register $\kappa_S$ pairing every even wire with an odd wire, and let $A$ be a swap layer preserving even and odd wires, with $A^2=B^2=I$.
Write the Bell readout along any such matching $\pi$ as a $CZ$ layer boxed in by Hadamards,
\[
    R_\pi \;=\; H_{\kappa_S}\,(-1)^{q_\pi}\,H_{\rm odd},
    \qquad
    q_\pi(z) \;=\; \sum_{(u,v)\in\pi} z_u z_v ,
\]
where $H_{\kappa_S}$ acts on all wires of $\kappa_S$ and $H_{\rm odd}$ acts on its odd wires.
Set $q_0 := q_B$ and $\Delta q := q_B + q_{ABA}$ (the edges of the symmetric difference $B\,\triangle\,ABA$).
Then for every control bit $h$ and every measurement outcome $\beta'_{\kappa_S}$, writing $\beta_{\kappa_S} := A^{h} \beta'_{\kappa_S}$:
\begin{enumerate}[label=(\alph*)]
    \item \emph{Controlled-$Z$ form boxed in by Hadamards.}
    \[
        \bra{\beta'_{\kappa_S}}\,R_B\,A^{h} \;=\; \bra{\beta_{\kappa_S}}\;H_{\kappa_S}\;(-1)^{h\,\Delta q}\,(-1)^{q_0}\;H_{\rm odd} .
    \]
    Thus $(-1)^{q_0}H_{\rm odd}$ is fixed, while the missing swap layer $A^{h}$ becomes a layer of $CZ$ gates on $B\,\triangle\,ABA$ each with one control on $h$ (i.e., $CCZ$ gates), boxed between $H_{\rm odd}$ and $H_{\kappa_S}$.
    \item \emph{Pauli-frame update $Z^{m_S}$.} Absorbing $B^{p\oplus h}$ into $R_B$ (\cref{lem:catalyst-bell}) adds a Pauli $Z^{m_S}$ to the Pauli frame on every wire contributing to the parity $p$ (together with the record-only sign $(-1)^{m_S h}$).
    Here $m_S$ is the singlet parity of the Bell outcome on $\kappa_S$ (the parity of pairs of $B$ whose two outcome bits are both $1$); in terms of the post-Hadamard outcome $\beta_{\kappa_S}$,
    \[
        m_S \;=\; q_0(\beta'_{\kappa_S}) \;=\; q_0(\beta_{\kappa_S}) + h\,\Delta q(\beta_{\kappa_S}) ,
    \]
    which has degree at most $3$ in the measurement outcomes whenever $h$ is linear in the records.
\end{enumerate}

\begin{proof}
A Bell measurement on a pair $(u,v)$ with $u$ even and $v$ odd applies $H_v$, then $CZ_{uv}$, then $H_u H_v$, and measures in the computational basis; multiplying over all pairs of $\pi$ gives $R_\pi = H_{\kappa_S}(-1)^{q_\pi}H_{\rm odd}$, where outcome $(\beta'_{\kappa_S})_u=(\beta'_{\kappa_S})_v=1$ marks the singlet $\ket{\Psi^-}$ and hence $q_\pi(\beta'_{\kappa_S})$ is the singlet parity.
Because $A$ permutes wires while preserving even and odd parity, $A^h$ commutes with both $H_{\rm odd}$ and $H_{\kappa_S}$.
Conjugating the $CZ$ layer by $A$ sends $CZ_{uv}$ to $CZ_{A(u)A(v)}$, so $(-1)^{q_0}A^h = A^h\,(-1)^{q_{A^hBA^h}} = A^h\,(-1)^{q_0+h\,\Delta q}$.
Thus $R_B A^h = A^h\,H_{\kappa_S}(-1)^{h\,\Delta q}(-1)^{q_0}H_{\rm odd}$, and $\bra{\beta'_{\kappa_S}} A^h = \bra{A^h \beta'_{\kappa_S}} = \bra{\beta_{\kappa_S}}$ since $A^h$ is a self-inverse wire permutation, proving~(a).
For~(b), \cref{lem:catalyst-bell} gives $\bra{\beta'_{\kappa_S}} R_B B^{p\oplus h} = (-1)^{m_S(p\oplus h)}\bra{\beta'_{\kappa_S}} R_B$ with singlet parity $m_S = q_0(\beta'_{\kappa_S})$, which puts $Z^{m_S}$ on every wire in $p$ and leaves $(-1)^{m_S h}$.
Since $\beta'_{\kappa_S} = A^h \beta_{\kappa_S}$, we have $m_S = q_0(A^h \beta_{\kappa_S}) = q_{A^hBA^h}(\beta_{\kappa_S}) = q_0(\beta_{\kappa_S}) + h\,\Delta q(\beta_{\kappa_S})$, of degree at most $2+1=3$ when $h$ is linear.
Finally, since $A^2=I$, the block factors as $(BA)^{p\oplus h}=B^{p\oplus h}A^hA^p$. Applying~(b) to $B^{p\oplus h}$ and~(a) to $A^h$, with $\beta'_{\kappa_S}=A^h\beta_{\kappa_S}$, gives the identity of \cref{lem:switched-readout}.
\end{proof}
 \end{document}